\documentclass[11pt,x11names,a4paper]{article}
\usepackage{multirow}
\usepackage[utf8]{inputenc}
\usepackage{lmodern}
\usepackage[T1]{fontenc}
\usepackage{microtype}
\usepackage[a4paper, left=25mm, right=25mm, top=30mm, bottom=25mm]{geometry}
\usepackage{abstract}
\usepackage{xcolor}
\usepackage{cite}
\usepackage{hyperref}
\hypersetup{colorlinks=true, linkcolor=Blue4, citecolor=Red4, urlcolor=Green4, linktoc=page}
\usepackage{amsmath,amssymb,slashed,mathtools}
\numberwithin{equation}{section}
\usepackage{booktabs,longtable,array}
\usepackage{graphicx}
\usepackage{tikz}
\usetikzlibrary{positioning,arrows.meta,calc}

\newcommand{\rme}{\mathrm{e}}
\newcommand{\rmd}{\mathrm{d}}

\newcommand{\rmi}{\mathrm{i}}
\newcommand{\w}{\wedge}
\newcommand{\vol}{\mathrm{vol}}
\newcommand{\Vol}{\mathrm{Vol}}
\newcommand{\Tr}{\operatorname{tr}}
\newcommand{\eps}{\epsilon}
\newcommand{\lp}{\ell_p}
\newcommand{\JM}{J_{\!M}}

\newcommand{\AdS}{\mathrm{AdS}}

\title{\fontsize{20pt}{24pt}\selectfont\textbf{The eight-derivative action of eleven-dimensional supergravity}\vspace{2mm}}
\author{Nikolay Bobev$^{\,a}$ \quad and \quad Fri\dh rik Freyr Gautason$^{\,b}$\\[10pt]
{\small $^a$\,Institute for Theoretical Physics and Leuven Gravity Institute, KU Leuven,}\\
{\small Celestijnenlaan 200D, B-3001 Leuven, Belgium}\\[6pt]
{\small $^b$\,STAG Research Centre \& Mathematical Sciences, University of Southampton,}\\
{\small University Road, Southampton SO17 1BJ, UK}\\[10pt]
\multicolumn{1}{c}{\small
  \href{mailto:nikolay.bobev@kuleuven.be}{\texttt{nikolay.bobev@kuleuven.be}},\quad
  \href{mailto:ffg@soton.ac.uk}{\texttt{ffg@soton.ac.uk}}}}

\begin{document}
{\hypersetup{urlcolor=black}\maketitle}
\thispagestyle{empty}

\begin{abstract}
\noindent We present the complete bosonic local effective action of eleven-dimensional supergravity at eight derivatives. This represents the leading M-theory correction to eleven-dimensional supergravity in the Planck length expansion. To obtain this result we use that supersymmetry of tree-level scattering amplitudes with up to eight particles fixes all couplings of
the metric and the four-form field strength, up to field redefinitions and an overall normalization. The resulting effective action contains 1623 terms which all have rational coefficients. This strongly suggests that the eight-derivative bosonic effective action arises from a single supersymmetry invariant. The effective action agrees with previous partial results in the literature and passes several non-trivial consistency checks based on string amplitudes, compactifications to lower-dimensional supergravity and string dualities. We also perform numerous tests of the effective action using precision holography for asymptotically locally supersymmetric AdS$_3$, AdS$_4$, AdS$_5$ and AdS$_7$ flux vacua in M-theory and in all cases find perfect agreement with results in the dual SCFT. In addition, we derive the eight-derivative bosonic effective action of 4d $\mathcal{N}=2$ minimal gauged supergravity after reducing the 11d action on a Sasaki-Einstein manifold. To illustrate the utility of the effective action beyond the supersymmetric sector we compute the leading corrections to black hole thermodynamics of charged rotating black holes in AdS$_4$, AdS$_5$ and AdS$_7$. In addition we find the genus-one type IIA string theory corrections to the thermodynamics of D0-, D2- and D4-branes. These results constitute new M-theory predictions for the strong coupling dynamics of the dual field theories.

\end{abstract}

\newpage
\tableofcontents
\newpage

\section{Introduction}\label{sec:intro}

At low energies M-theory is described by eleven-dimensional supergravity \cite{CJS78}. The first correction to this
description is local, has eight derivatives and is suppressed by a power of the Planck length, $\lp^6$, relative to the two-derivative action. Two parts of this effective action have been known for a long time. The first is the quartic curvature invariant $t_8t_8R^4$, familiar from string
amplitudes \cite{GSB82,GrossWitten86}, together with an Euler-type density quartic in the Riemann tensor
\cite{hepth9707013,hepth0005072}. The normalization of $t_8t_8R^4$ was determined by comparing the one-loop four-graviton amplitude of
eleven-dimensional supergravity on a two-torus with type IIB string theory
\cite{hepth9704145,hepth9706175,hepth9707134}. The second is the Chern--Simons coupling $A_3\w X_8$ of the three-form
potential to the curvature, which is related to a one-loop term of type IIA string theory
\cite{hepth9505053,hepth9506126} and is required for the cancellation of anomalies on the M5-brane \cite{hepth9803205}.

Much less is known about the terms that contain the four-form field strength $G_4=\rmd A_3$. The terms with four fields
were obtained from superparticle amplitudes in \cite{hepth0507178} and recently rederived in a compact form in
\cite{Aggarwal:2025lxf}. For terms with more fields only partial results are available, from the Noether method at low
orders in $G_4$ \cite{hepth0508204,hepth0601092,hepth0703154}, from lifts of type IIA couplings \cite{1304_3137} and
from superspace \cite{hepth0512333,hepth0305129,hepth0409107,hepth0603165,1612_02021} (see \cite{2401_08945} for a recent
review). The problem is technically challenging since there are many possible eight-derivative terms that can be written down and despite the fact that it is expected that the maximal supersymmetry of the theory constrains their coefficients there is no simple and efficient method to implement these constraints. More specifically, as we discuss in Section~\ref{sec:sugra}, there are 1623 independent bosonic terms (modulo field redefinitions and total derivatives) in the eight-derivative effective action.

This status quo is unfortunate since these eight-derivative corrections of M-theory are important for applications to holography, black holes and the physics of flux vacua. For example, in the well-known AdS$_4\times S^7$ and AdS$_7\times S^4$ solutions of 11d supergravity the $G_4$ flux is of the order of the square root of the curvature, so
that every eight-derivative term has the same scaling as $t_8t_8R^4$ and can contribute to the first correction to the
large $N$ limit of observables in the holographically dual 3d ABJM \cite{0806_1218} and 6d $\mathcal{N}=(2,0)$ theories, at order $N^{1/2}$ and $N$, respectively. At precisely these
orders exact results are available in field theory. For instance, supersymmetric localization gives the sphere partition function of
the ABJM theory as an Airy function \cite{0909_4559,1007_3837,1106_4631,1110_4066} and can also be used to calculate the superconformal and topologically twisted indices of the theory at large $N$ \cite{1504_03698,2210_15326}. The anomaly polynomial determines the 't Hooft and conformal anomalies of the 6d $\mathcal{N}=(2,0)$ theory and is known exactly in $N$, see \cite{hepth9808060,1506_03807,1510_02685}.

There are additional reasons to be interested in the complete eight-derivative action. Compactifications of M-theory on Calabi--Yau threefolds and
fourfolds receive corrections from the eight-derivative terms that bear on the effective lower-dimensional
theories of their moduli \cite{1408_5136,1702_08404,1901_04758}. The thermodynamics of the BFSS and BMN matrix models and of
maximally supersymmetric Yang--Mills theory in three and five dimensions receives its first correction in $1/N^2$ from
the action evaluated on uplifted black branes \cite{hepth9610043,1311_7526,1606_04951,2010_00026}. More formally, it is important to understand the structure of the M-theory effective action and explicit low-order results are scarce and invaluable in this context. For example, the basic question of whether
eleven-dimensional supergravity has one or more supersymmetric invariants at the eight-derivative order has been debated for a long
time, see \cite{hepth0703154,1505_05861,1612_02021}.

In this paper we determine the complete bosonic eight-derivative action of eleven-dimensional supergravity, modulo field
redefinitions. The basic idea is to use tree-level scattering of the bosonic fields and impose supersymmetry on the scattering amplitudes. To first
order in $\lp^6$ the tree amplitude with one insertion of the eight-derivative action is linear in the unknown
couplings, and a term with $n$ fields can first contribute to the $n$-point amplitude, through a contact term. Requiring that the $n$-point amplitude lies in the space of supersymmetric amplitudes, which can be constructed from the supersymmetry algebra, therefore gives linear equations for the couplings with $n$ fields in terms
of those with fewer. We solve these equations exactly for $n=4,\dots,8$, which exhausts the terms at this order. A similar strategy was used in \cite{1003_5018,1012_3401} for the candidate counterterms of four-dimensional $\mathcal N=8$ supergravity and in \cite{1502_03810,1505_05861} to constrain the higher-derivative couplings of maximal supergravity. The only inputs for this method are the two-derivative theory, the supersymmetry algebra and the previously known coefficient of the $t_8t_8R^4$ eight-derivative term.

We find 1623 independent eight-derivative terms whose couplings are fixed, as rational numbers, in terms of the coefficient of $t_8t_8R^4$. This structure indicates that there is a single supersymmetry invariant at this order in the derivative expansion of the M-theory effective action. The fact that we obtain rational relative coefficients in the effective action is non-trivial and is a strong indication that it is correct. Nevertheless there are independent consistency checks that can be performed. The coefficient of the Euler-type density and the coupling $A_3\w X_8$, including its sign and the relative weight of its two traces, follow from the five-point amplitudes. Since these coefficients can be independently determined by arguments from anomalies and charge quantization this yields a consistency check of the result. In addition, it can be shown that the eight-derivative action reproduces known one-loop string amplitudes with five, six and seven particles and constraints from compactifications on special holonomy manifolds, string dualities and BPS M2-M5 branes. These consistency checks increase our confidence that the action is correct. The complete action is given in
Appendix~\ref{app:action}, and its part without derivatives of $G_4$ takes a relatively compact
form in terms of a curvature shifted by bilinears in the flux as presented in Appendix~\ref{app:shifted}.

We also perform a large number of additional consistency checks of the eight-derivative effective action using holography for SCFTs arising on the worldvolume of M2- and M5-branes and their dual supersymmetric AdS flux vacua. As a first basic check we find that the spectrum of KK modes on the maximally supersymmetric AdS$_4\times X_7$ and AdS$_7\times S^4$ backgrounds of 11d supergravity is not modified by the eight-derivative corrections. This is in harmony with the fact that these modes are dual to BPS operators in the dual SCFTs which have protected conformal dimensions. Additional holographic checks can be performed by exploiting the fact that one can use two-derivative solutions of 11d supergravity and evaluate them on the eight-derivative effective action in order to obtain the leading $1/N$ corrections in the large $N$ expansion of the partition function in the dual SCFT.

For M2-branes we can perform a number of non-trivial consistency checks of the 11d action by exploiting the fact that there is a universal consistent truncation of the 11d supergravity on 7d Sasaki-Einstein manifolds that leads to minimal 4d $\mathcal{N}=2$ gauged supergravity. This was the premise of the analysis in \cite{2006_09390,2106_04581} where the leading four-derivative corrections to the 4d supergravity action were determined via holography and then tested on various supersymmetric Euclidean partition functions computed by supersymmetric localization for the ABJM SCFTs and related M2-brane models. Using the 11d eight-derivative action we put these precision holographic results on a solid footing. Reducing the 11d theory on a 7d Sasaki-Einstein manifold we obtain the full bosonic eight-derivative action of the 4d $\mathcal{N}=2$ minimal gauged supergravity. We show that on supersymmetric backgrounds only the four-derivative F-terms contribute to the on-shell action which serves as a derivation of the results in \cite{2006_09390,2106_04581} and automatically leads to a large number of precision holographic tests established in \cite{2006_09390,2106_04581} and subsequent related work. This includes the calculation of the large $N$ squashed $S^3$ partition function, the topologically twisted index and the superconformal index of the so-called ``universal limit'' of the 3d $\mathcal{N}=2$ SCFTs. We can also use the 11d eight-derivative action for precision holographic checks beyond the realm of minimal gauged supergravity. To this end we use various deformations of the ABJM theory that can be accessed by supersymmetric localization methods and for which there are known two-derivative supergravity solutions. This includes real mass deformations, as well as quadratic and cubic superpotential deformations that lead to RG flows and 3d $\mathcal{N}=2$ SCFTs captured by AdS$_4$ flux vacua with non-trivial $G_4$ flux. The complicated nature of these supergravity solutions and the agreement between the eight-derivative supergravity and the supersymmetric localization results in the dual field theory serves as a non-trivial check of the validity of the 11d effective action and a precision test of holography.

A useful vantage point for M2-brane holography was recently emphasized in \cite{Gautason:2025plx,vanMuiden:2026nsp,2607_06493}. The natural boundary condition for asymptotically AdS$_4$ background arising from M2-branes is to fix the asymptotic value of the $A_3$ field that couples to the branes. This in turn implies that one should work in an ensemble with fixed M2-brane chemical potential $\mu$ which is the thermodynamic dual variable to the usual flux quantum number $N$. At fixed $\mu$ the two-derivative 11d action leads to terms cubic in $\mu$ while the eight-derivative correction is linear in $\mu$. As discussed in \cite{Gautason:2025plx,vanMuiden:2026nsp,2607_06493} (see also \cite{BenettiGenolini:2026cyc,BenettiGenolini:2026kjy}) there are strong indications that this simple polynomial behavior, supplemented by a $\log \mu$ and a constant term, provides the full perturbative answer for the M2-brane partition function to all orders in the $\ell_p$ expansion. Our work provides further evidence for this structure by deriving the coefficient of the linear $\mu$ term in the M2-brane free energy on AdS$_4$ backgrounds with $S^3$ and $S^1\times S^2$ boundary and finding a precise agreement with dual supersymmetric localization results.

For SCFT arising from M5-branes many of the consistency checks we perform are based on the knowledge of the 't Hooft and conformal anomalies of the 6d $\mathcal{N}=(2,0)$ SCFT at large $N$. On AdS$_7\times S^4$ the eight-derivative action reproduces the terms of order $N$ in the Weyl anomalies $a$ and $c$ of the 6d $\mathcal{N}=(2,0)$ SCFT.
A separate test is provided by the type-B anomalies that govern the stress-tensor three-point function of the 6d theory.
The four-dimensional $\mathcal N=1$ class $\mathcal{S}$ theories of $N$ M5-branes wrapped on a Riemann surface \cite{Maldacena:2000mw,Gaiotto:2009gz,1203_0303} are dual to warped AdS$_5$ solutions on which the four-form varies over the internal space, so that the eight-derivative couplings with derivatives of the four-form contribute.
On these supergravity solutions we have compared the difference in conformal anomalies $c-a$ at order $N$ for several values of the topological twist parameters and we find precise agreement between supergravity and field theory in all cases. Similar precision holographic checks based on anomalies are performed for supersymmetric AdS$_3$ vacua arising from M5-branes wrapped on compact four-manifolds. We also perform holographic checks of the eight-derivative effective action for 3d theories of class $\mathcal{R}$ and their dual AdS$_4$ vacua obtained from M5-branes wrapping compact three-manifolds. In this setup we rely on large $N$ field theory results obtained by the 3d-3d correspondence that are not fixed by anomalies. Yet another non-trivial consistency check is provided by the evaluation of the entropy of supersymmetric Kerr-Newmann black holes in AdS$_7$ which agrees with the large  $N$ expansion of the superconformal index of the 6d $\mathcal{N}=(2,0)$ SCFT on $S^1 \times S^5$.

Finally, we use the eight-derivative action combined with holography to compute quantities that are not protected by supersymmetry.
We find the leading corrections to the thermodynamics of charged rotating black holes in AdS$_4$, AdS$_5$ and AdS$_7$, which include the thermal free
energies of the ABJM and 6d $\mathcal{N}=(2,0)$ theories. We also find the shift of the Hawking--Page temperature due to the $1/N$ corrections and discuss the
correction to the extremality bound of charged black holes in AdS$_4$. Additionally, we can reduce the 11d effective action on a circle and compute the genus-one string corrections to the thermodynamics of D0-, D2- and D4-branes in type IIA string theory. For D0-branes this results in a closed form expression for the $T^{2/5}$ correction to the BFSS thermal free energy. We generalize this BFSS result in two ways: we include rotation of the D0-branes in the internal space and we study the BMN mass term deformation. In both cases we determine the combine effects of the rotation and mass deformation on the eight-derivative thermodynamics. These results constitute new holographic predictions for the strongly coupled thermal physics of these supersymmetric QFTs.

The paper is organized as follows. In Section~\ref{sec:sugra} we review the two-derivative theory, summarize the known results about the eight-derivative action and present a count of the possible eight-derivative terms. In Section~\ref{sec:determination} we discuss how to use supersymmetry and scattering amplitude methods to fix the coefficients in the effective action. In Section~\ref{sec:holo} we summarize a number of precision holographic checks of the eight-derivative action by using asymptotically AdS supersymmetric vacua of M-theory together with anomalies and supersymmetric localization in the dual SCFTs. In Section~\ref{sec:bh} we study non-supersymmetric black holes and black branes and the implications for their thermodynamics due to the eight-derivative correction. In Section~\ref{sec:discussion} we discusses some open problems. The appendices contain many technical details including a summary of our conventions and some details on the consistency and precision holographic checks of the effective action and its application to thermal black holes and branes. We also present the explicit form of all 1623 terms in the effective action and summarize the content of the GitHub repository that accompany this paper.

\medskip

\paragraph{Comments on AI and recent work:} This project grew out of discussions by the authors that started in 2021 in the context of the 4d higher-derivative supergravity results in \cite{2006_09390,Bobev:2020zov,Bobev:2021oku} and large $N$ supersymmetric localization calculations in the ABJM theory and related M2-brane models. The first author attempted to derive and constrain terms in the 11d eight-derivative effective action in unpublished work with Junho Hong, Valentin Reys and Saman Soltani in 2023. We were prompted to revisit this old problem due to the rapid advances in the development of AI models over the past few months. Essentially all calculations reported in this work were performed by AI models, i.e. Claude (Anthropic) and ChatGPT (OpenAI), after significant interaction, guidance and directing by the two authors. The scattering amplitude method presented in Seection~\ref{sec:determination} and the numerical algorithm to implement it are based on previous published literature in lower-dimensional QFT and gravitational theories but were developed from scratch in the context of 11d supergravity by AI. The numerous consistency checks of the eight-derivative action based on string theory, dualities, and holography, were all suggested by the authors and the calculations were implemented by AI. The new results on non-supersymmetric holographic observables summarized in Section~\ref{sec:bh} were also obtained after suggestions and guidance by the authors and implemented by AI. Summarizing and presenting the large body of results we report here also benefitted from assistance by AI models. In the last stages of the completion of this work we became aware of \cite{Herderschee:2026aub} which uses similar methods to derive the leading corrections to the type IIA and type IIB supergravity effective action. In the context of type IIA supergravity our results are complementary to the ones in \cite{Herderschee:2026aub}. The results in \cite{Herderschee:2026aub} pertain to the local eight-derivative terms in type IIA supergravity at order $\alpha'^3$ arising from tree-level string theory. These terms do not appear as local derivative corrections in the 11d supergravity effective action and are due to winding modes on the 11d circle. In contrast, the 11d eight-derivative corrections we study here are local and upon a reduction on $S^1$ lead to $\alpha'^3$ one-loop corrections to IIA supergravity.

\section{Eleven-dimensional supergravity at eight derivatives}\label{sec:sugra}

In this section we set the stage: we review the two-derivative theory and what is known at eight derivatives, and we
organize and count the possible terms. We also explain which differences between two eight-derivative actions are
physical and which are a choice of basis or of field variables, and we pose the question of how many supersymmetric
invariants exist at this order, which we answer in Section~\ref{sec:determination}. Our conventions are collected in
Appendix~\ref{app:conventions}.

\subsection{The two-derivative theory}\label{sec:W1-twoder}

The bosonic fields of eleven-dimensional supergravity \cite{CJS78} are the metric and a three-form potential $A_3$ with
field strength $G_4=\rmd A_3$. We work in mostly-plus signature with $[\nabla_M,\nabla_N]V^P=R^P{}_{QMN}V^Q$ and
$R_{MN}=R^P{}_{MPN}$,  and with the orientation
$\epsilon_{01\cdots10}=+\sqrt{-g}$. The two-derivative action is
\begin{equation}\label{eq:S2}
S_2=\frac{1}{2\kappa_{11}^2}\int\Big[R\star1-\frac12\,G_4\w\star G_4-\frac16\,A_3\w G_4\w G_4\Big]\,,
\qquad 2\kappa_{11}^2=(2\pi)^8\lp^9\,,
\end{equation}
which agrees with eq.~(3.1) of \cite{hepth0005072}.
In components $G_{MNPQ}=4\partial_{[M}A_{NPQ]}$, and the
kinetic term is $-\tfrac1{48}\sqrt{-g}\,G_{MNPQ}G^{MNPQ}$. In component expressions and in the schematic names of
eight-derivative terms we write $G$ for $G_4$. The field equations are
\begin{equation}\label{eq:W1-eom}
\rmd\star G_4+\frac12\,G_4\w G_4=0\,,\qquad
R_{MN}=\frac1{12}\Big(G_{MPQR}G_N{}^{PQR}-\frac1{12}\,g_{MN}\,G_{PQRS}G^{PQRS}\Big)\,.
\end{equation}
Reversing the orientation reverses the sign of the Chern--Simons term in \eqref{eq:S2}, and with it the sign of every
parity-odd coupling and amplitude.
The tension of the M2-brane is $T_{M2}=1/\big((2\pi)^2\lp^3\big)$.

Two families of solutions recur in this paper. The first are the Freund--Rubin backgrounds
\begin{equation}\label{eq:W1-FR}
\rmd s_{11}^2=L^2\,\rmd s^2(\AdS_4)+(2L)^2\,\rmd s^2(X_7)\,,\qquad G_4=3L^3\,\vol(\AdS_4)\,,
\end{equation}
in which both metrics on the right have unit radius, $\vol(\AdS_4)$ is the volume form of the unit-radius metric, and
$X_7$ is an Einstein manifold with $R_{mn}=6g_{mn}$, and in the supersymmetric backgrounds of this paper a
Sasaki--Einstein manifold. One verifies with \eqref{eq:W1-eom} that the flux supports both factors. The supersymmetric solution has
$G_4=+3L^3\,\vol(\AdS_4)$ with $\vol(\AdS_4)\wedge\vol(X_7)$ the orientation of the eleven-dimensional space and $X_7$
oriented by its Sasakian structure; the opposite sign is the skew-whiffed solution.
Quantization of the flux through $X_7$ gives
\begin{equation}\label{eq:W1-FRquant}
L^6=\frac{(2\pi)^6N\lp^6}{384\,\Vol(X_7)}\,,
\end{equation}
so that $(2L)^6=32\pi^2kN\lp^6$ for $X_7=S^7/\mathbb Z_k$. The background $\AdS_7\times S^4$ is the analogous solution
with magnetic flux through the four-sphere. The second family are the BPS M2- and M5-brane solutions, determined by a
harmonic function on the transverse space, whose near-horizon limits are $\AdS_4\times S^7$ and $\AdS_7\times S^4$.

\subsection{What is known at eight derivatives}\label{sec:W1-known}

At order $\lp^6$ relative to \eqref{eq:S2} the action receives a local correction with eight derivatives. We write it as
\begin{equation}\label{eq:S8}
S_8=b_1T_{M2}\int\rmd^{11}x\,\sqrt{-g}\,\big(\JM+\mathcal L_G\big)-T_{M2}\int A_3\w X_8\,,\qquad
b_1=\frac{1}{(2\pi)^4\,3^2\,2^{13}}\,,
\end{equation}
so that $b_1T_{M2}=\frac{\pi^2}{18432}\,\lp^6/(2\kappa_{11}^2)$. Here $\mathcal L_G$ contains every local term with at
least one four-form, the pure-curvature part is
\begin{equation}\label{eq:JM}
\JM=t_8t_8R^4+4L_4=t_8t_8R^4-\frac1{4!}\,\epsilon_{11}\epsilon_{11}R^4\,,\qquad
L_4=\frac1{2^4}\,\delta^{M_1\cdots M_8}_{N_1\cdots N_8}\,R_{M_1M_2}{}^{N_1N_2}\cdots R_{M_7M_8}{}^{N_7N_8}\,,
\end{equation}
with $\delta^{M_1\cdots M_8}_{N_1\cdots N_8}=8!\,\delta^{[M_1}_{N_1}\cdots\delta^{M_8]}_{N_8}$, so that $L_4$ is the
eight-derivative Lovelock density,\footnote{In this normalization $L_1=R$.} which we refer to as the Euler-type
density, and the tensor $t_8$ is defined in Appendix~\ref{app:conventions}. The eight-form in the Chern--Simons coupling is
\begin{equation}\label{eq:X8}
X_8=\frac{1}{(2\pi)^4}\Big[\frac1{192}\,\Tr R^4-\frac1{768}\,\big(\Tr R^2\big)^2\Big]
=\frac1{48}\Big(\frac{p_1^2}{4}-p_2\Big)\,,
\end{equation}
where the traces are over the curvature two-form and $p_1$, $p_2$ are the Pontryagin forms. Several parts of
\eqref{eq:S8} have been known for a long time.

The structure $t_8t_8R^4$ is the eight-derivative term of the four-graviton amplitude. In any theory with 32
supercharges the eight-derivative four-point amplitude is a constant times $stu$ times the tree amplitude
\cite{GSB82,GrossWitten86}, and in M-theory the constant follows from one-loop eleven-dimensional supergravity on a
two-torus matched to the type IIB string \cite{hepth9704145,hepth9706175,hepth9707134}; Tseytlin wrote the result in
eleven-dimensional form and fixed $b_1$ \cite{hepth0005072}. The Euler-type density does
not contribute to the four-graviton amplitude, and its weight relative to $t_8t_8R^4$ distinguishes two combinations,
$\JM$ and $J_0=t_8t_8R^4-4L_4$. Reduced on a circle, $J_0$ gives the tree-level $\alpha'^3$ term of type IIA string theory
and $\JM$ the one-loop term \cite{hepth9707013,hepth0005072}. Applying the Noether method with the variations that
contain the four-form neglected, Hyakutake and Ogushi found both combinations \cite{hepth0508204,hepth0601092};
once the variations linear in the four-form are included, only $\JM$ admits a supersymmetric completion in eleven
dimensions \cite{hepth0703154}.

The Chern--Simons coupling $A_3\w X_8$ is required by the cancellation of anomalies on the M5-brane and descends from the
one-loop $B_2\w X_8$ term of type IIA \cite{hepth9505053,hepth9506126,hepth9803205}. Its sign relative to the
Chern--Simons term of \eqref{eq:S2} is the one of the twelve-dimensional form of the two couplings obtained from index
theory \cite{hepth9609122}, the one required by the inflow that cancels the anomaly of the M5-brane
\cite{hepth9808060}, and the one for which supersymmetric flux and the curvature of a Calabi--Yau fourfold carry
M2-brane charge of opposite sign, as in the tadpole condition $N+\frac12\int G_4\w G_4/(2\pi\lp)^6=\chi/24$
\cite{hepth9606122,hepth9908088}.\footnote{Some of the earlier literature, among it
\cite{hepth9506126,hepth9605053,0902_1743}, writes the same $X_8$ with the opposite relative sign.} 
In the determination of Section~\ref{sec:determination} both the magnitude and the sign of this coupling, and the
relative weight of the two traces in \eqref{eq:X8}, come out of the five-point amplitudes, so that these arguments become
checks.

The terms with the four-form are known only in part. Peeters, Plefka and Stern obtained the terms $(\nabla G)^2R^2$ and
$(\nabla G)^4$ from four-point amplitudes of the eleven-dimensional superparticle in the light-cone gauge, up to an overall
normalization \cite{hepth0507178}. They also pointed out that a parity-odd term $\epsilon_{11}(\nabla G)^3R$ cannot be
seen in that gauge, and Aggarwal, Chakrabarti, Hsia, Kamal and Wulff, who recently rederived the four-field terms in a
compact form with traces of gamma matrices, set such terms aside \cite{Aggarwal:2025lxf}. At five fields,
the same analysis of Hyakutake fixes 8 of the 30 independent $G^2R^3$ terms in terms of the others \cite{hepth0703154}, Liu
and Minasian proposed $G^2R^3$-type terms by lifting one-loop couplings of type IIA string theory \cite{1304_3137}, and
Grimm, Mayer, Pugh and Weissenbacher studied the $G^2R^3$ terms that matter for Calabi--Yau compactifications
\cite{1408_5136,1702_08404,1901_04758}. Rajaraman proposed to write the whole action as a superfield integral in eight
dimensions \cite{hepth0512333}, and superspace analyses \cite{hepth0305129,hepth0409107,hepth0603165,1612_02021}
clarified the structure of the problem; neither approach has produced the component terms with the four-form. Garousi
counted the parity-even couplings at this order without fixing them, and found 1062 in a generic number of dimensions
\cite{2102_00639}, and the state of the subject is
reviewed in \cite{2401_08945}. The terms with four or more four-forms and more than four fields, $G^4R^2$, $G^6R$,
$G^8$ and their partners with derivatives of $G$, have not been determined.

These terms are needed whenever the action is evaluated on a background with flux. On the Freund--Rubin background
\eqref{eq:W1-FR} the four-form is of the same order as the square root of the curvature, $G\sim R^{1/2}\sim1/L$. A term
with $n_R$ Riemann tensors, $n_G$ four-forms and $n_\nabla$ further derivatives, with $2n_R+n_G+n_\nabla=8$, therefore
scales as $L^{-8}$ whatever its field content, and every term in $\mathcal L_G$ that does not vanish on the background contributes at the same relative order
$\lp^6/L^6$ as $t_8t_8R^4$. On $\AdS_4\times S^7/\mathbb Z_k$ this is the order $N^{1/2}$ of the free energy, and on
$\AdS_7\times S^4$ the order $N$. 

\subsection{Classes and the number of couplings}\label{sec:W1-classes}

The building blocks of an eight-derivative term are the Riemann tensor, which counts as two derivatives, the four-form,
which counts as one, and explicit covariant derivatives. A monomial with $n_R$ Riemann tensors, $n_G$ four-forms and
$n_\nabla$ explicit derivatives has
\begin{equation}\label{eq:W1-class}
2n_R+n_G+n_\nabla=8\,,
\end{equation}
and we call the set of terms with given $(n_R,n_G,n_\nabla)$ a class. Since every Riemann tensor and every four-form is at
least linear in the fluctuations, a term of class $(n_R,n_G,n_\nabla)$ has at least $n=n_R+n_G$ fields, and it can first contribute to contact amplitudes with $n$ external particles. Expanding the inverse metrics, the measure and the connection
inside it produces terms with more fields, which form its covariant completion and contribute to amplitudes with more
particles. The largest number of fields is eight, for $G^8$.

Not every class can be built without an epsilon tensor. A scalar contraction in eleven dimensions needs one
$\epsilon_{11}$ when the number of indices to be contracted is odd, which happens when $n_\nabla$ is odd, or equivalently,
by \eqref{eq:W1-class}, when $n_G$ is odd. A product of two epsilon tensors can be written without them, so every coupling
is either parity even, without $\epsilon_{11}$, or parity odd, with one. Parity here counts the alternating tensors,
with $A_3$ treated as an ordinary three-form; under a reflection accompanied by $A_3\to-A_3$, which is a symmetry of
\eqref{eq:S2}, every term of either kind is invariant, since a parity-odd term has an odd number of four-forms. The two Chern--Simons structures
$A_3\w\Tr R^4$ and $A_3\w(\Tr R^2)^2$ are parity odd as well, and they first contribute at five points. The fourteen
classes are listed in Table~\ref{tab:classes}. We denote by $\mathcal L_{(n_R,n_G,n_\nabla)}$ the terms of the class
$(n_R,n_G,n_\nabla)$, so that the local part of \eqref{eq:S8} is
\begin{equation}\label{eq:W1-L8}
\mathcal L_8\equiv\JM+\mathcal L_G=\JM+\sum_{n_G\geq1}\mathcal L_{(n_R,n_G,n_\nabla)}\,,
\end{equation}
with the sum over the thirteen classes with at least one four-form, and the Chern--Simons term $A_3\w X_8$ is kept
separate. In the text we give the schematic form of the table with the first mention of a class, as in
$\mathcal L_{(2,4,0)}\sim G^4R^2$.

The table contains every class that first contributes at four or more points. Of the solutions of \eqref{eq:W1-class}
with $n_R+n_G\geq4$ it omits one, $(3,1,1)$, of the form $\epsilon_{11}R^3\nabla G$: a parity-odd amplitude of three
gravitons and one three-form quantum needs eleven independent indices on the alternating tensor, while the
polarizations and the three independent momenta supply at most nine, so this class has no contact amplitude and no
independent coupling. Terms with two or three fields, such as $R\,(\nabla R)^2$, have no eight-derivative on-shell
amplitude either: at three points every $k_i\cdot k_j$ vanishes, and the polarizations can absorb at most two momenta
per graviton and one per three-form, so that such terms are removed by field redefinitions and total derivatives.
Terms such as $R^2G\nabla\nabla G$ belong to the class $(2,2,2)$, since in the basis of Section~\ref{sec:W1-schemes}
derivatives are moved onto the four-forms.

\begin{table}[t]
\centering
\begin{tabular}{cllcr}
\toprule
$n$ & class $(n_R,n_G,n_\nabla)$ & schematic form & parity & couplings\\
\midrule
4 & $(4,0,0)$ & $R^4$ & even & 7\\
4 & $(2,2,2)$ & $(\nabla G)^2R^2$ & even & 19\\
4 & $(0,4,4)$ & $(\nabla G)^4$ & even & 15\\
4 & $(1,3,3)$ & $\epsilon_{11}(\nabla G)^3R$ & odd & 5\\
\midrule
5 & $(3,2,0)$ & $G^2R^3$ & even & 30\\
5 & $(2,3,1)$ & $\epsilon_{11}G^2\nabla G\,R^2$ & odd & 42\\
5 & $(1,4,2)$ & $G^2(\nabla G)^2R$ & even & 147\\
5 & $(0,5,3)$ & $\epsilon_{11}G^2(\nabla G)^3$ & odd & 72\\
5 & -- & $A_3\w\Tr R^4$, $A_3\w(\Tr R^2)^2$ & odd & 2\\
\midrule
6 & $(2,4,0)$ & $G^4R^2$ & even & 120\\
6 & $(1,5,1)$ & $\epsilon_{11}G^4\nabla G\,R$ & odd & 237\\
6 & $(0,6,2)$ & $G^4(\nabla G)^2$ & even & 348\\
\midrule
7 & $(1,6,0)$ & $G^6R$ & even & 172\\
7 & $(0,7,1)$ & $\epsilon_{11}G^6\nabla G$ & odd & 260\\
\midrule
8 & $(0,8,0)$ & $G^8$ & even & 147\\
\midrule
 & & & & 1623\\
\bottomrule
\end{tabular}
\caption{The independent bosonic eight-derivative couplings of eleven-dimensional supergravity, modulo field
redefinitions, total derivatives and identities, by class $(n_R,n_G,n_\nabla)$ and by the number $n=n_R+n_G$ of fields
with which the class can first contribute to amplitudes. The schematic form
gives the field content in the scheme of Section~\ref{sec:W1-schemes}, in which every explicit derivative acts on a
four-form. The seven couplings of $R^4$ include the Euler-type density $\epsilon_{11}\epsilon_{11}R^4$, the only
coupling of a class that is not fixed by the $n$-point amplitudes: it has no four-point amplitude and is fixed at five
points together with the two Chern--Simons structures.}
\label{tab:classes}
\end{table}

The number of independent couplings in a class is the number of independent contact amplitudes it produces. Scattering
amplitudes do not change under field redefinitions and total derivatives and automatically respect all identities
among monomials, and independent operators with $n$ fields are in one-to-one correspondence with independent local
$n$-point contact amplitudes that are Bose symmetric and gauge invariant \cite{1706_08520,1910_14392}. For thirteen
of the fourteen classes we enumerate every contraction of the linearized field strengths and their derivatives with
every monomial in the Mandelstam invariants, so that the Bose-symmetrized contractions span all contact amplitudes of
the class, and their rank, computed exactly at more kinematic points than the rank, is the number of couplings. The
Hilbert series of on-shell operators \cite{1706_08520} bounds the number of couplings from above if the Koszul complex
of the total momentum has no higher homology for four or more fields, an assumption that its equality with the exact
ranks in the twelve classes where both are known supports. It equals the rank in every class except $R^4$, where the
Euler-type density has no four-point amplitude, and since it counts operators rather than amplitudes, this shows that
no other coupling built from field strengths has a vanishing leading amplitude. For $\mathcal L_{(0,7,1)}$, whose
contractions are too many to evaluate, the rank of a subset reaches the bound, 260 (Appendix~\ref{app:W1-unknowns}).
Three further couplings are not counted by these ranks. The seven independent quartic curvature invariants
give only six independent four-graviton amplitudes, the missing one being the Euler-type density, and the two
Chern--Simons structures, which contain the potential rather than its field strength, belong to no class. They are the only couplings of this kind: a Lagrangian of gravity and abelian $p$-form gauge
fields that is invariant only up to a total derivative is
the field strengths and their covariant derivatives, a Chern--Simons eleven-form whose exterior derivative is an
invariant polynomial in $G_4$ and the curvature two-form \cite{hepth9505173,hepth9812140,hepth0002245}. Such a form
contains $11-3(n_A+n_G)$ derivatives, with $n_A$ and $n_G$ the numbers of factors $A_3$ and $G_4$, so that at eight
derivatives it is, up to a total derivative, $A_3\w P_8(R)$ with $P_8$ a combination of $\Tr R^4$ and $(\Tr R^2)^2$.
With these the total is
\begin{equation}\label{eq:W1-1623}
1623=1005\;(\text{parity even})+616\;(\text{one }\epsilon_{11})+2\;(A_3\w\Tr R^4,\ A_3\w(\Tr R^2)^2)\,.
\end{equation}

\subsection{Field redefinitions, bases and schemes}\label{sec:W1-schemes}

An effective action is defined only up to three kinds of redundancy. Total derivatives do not change the field
equations. Identities, namely the cyclic identity of the Riemann tensor, the Bianchi identity $\rmd G_4=0$ and the
identities that follow from antisymmetrizing over twelve indices in eleven dimensions, relate monomials that look
different. Field redefinitions $g\to g+\lp^6\,\delta g$, $A_3\to A_3+\lp^6\,\delta A_3$ change the action at first order by
the two-derivative field equations contracted with $\delta g$ and $\delta A_3$. For example, a term $R_{MN}X^{MN}$, with
$X^{MN}$ built from fields with six derivatives, can be removed by a redefinition of the metric up to the term in which
the Ricci tensor is replaced by its value on the field equations \eqref{eq:W1-eom},
\begin{equation}\label{eq:W1-ricci}
R_{MN}X^{MN}\;\simeq\;\frac1{12}\Big(G_{MPQR}G_N{}^{PQR}-\frac1{12}\,g_{MN}\,G_{PQRS}G^{PQRS}\Big)X^{MN}\,,
\end{equation}
and a divergence $\nabla^MG_{MNPQ}$ can likewise be traded, through the three-form equation, for a term with one more
four-form. A coupling can thus move from one class to another, and only the action as a whole is physical. On-shell
amplitudes, and every observable computed at first order in $\lp^6$ on a solution of the two-derivative theory, such as
on-shell actions, black-hole entropies and spectra, are insensitive to these choices, provided boundary terms are treated
consistently. All results of Sections~\ref{sec:holo} and~\ref{sec:bh} are of this kind.

The coefficients of the terms with more fields depend, however, on the off-shell form chosen for the terms with
fewer. In an amplitude with more particles than fields in a term, the term enters off shell: in an exchange diagram
one of its legs is a propagator, and in its covariant completion several fields combine into one composite. Two forms of
an operator that agree on shell can therefore contribute differently at higher multiplicity, and the coefficients of the
terms with more fields that make the total supersymmetric differ accordingly. We call the choice of off-shell forms the
scheme. A change of scheme shifts the coefficients found at higher multiplicity. We have verified this at seven points: two sets of six-field operators that differ by terms
vanishing at six points, each completed by its own seven-field coefficients, give the same seven-point amplitude.

The action of this paper is given in the following scheme. The pure-curvature part is $\JM$ of \eqref{eq:JM}, with the
Lovelock density written out in full, and every coefficient is in units of $b_1T_{M2}$, with unit weight on
$t_8t_8R^4$. Every explicit derivative acts on a four-form, and no four-form carries more than one. Apart from $L_4$, no
monomial contains a contraction between two indices of the same factor, so there are no Ricci tensors and no divergences
of $G$: both have been traded, as in \eqref{eq:W1-ricci}, for terms with more four-forms. A consequence that is used
repeatedly in Section~\ref{sec:holo} is that every class containing $\nabla G$ vanishes on backgrounds whose flux is
covariantly constant, $\nabla_MG_{NPQR}=0$, such as \eqref{eq:W1-FR}. On such backgrounds, which we refer to as
backgrounds with parallel flux, the local part of the action reduces to
$\JM+\mathcal L_{(3,2,0)}+\mathcal L_{(2,4,0)}+\mathcal L_{(1,6,0)}+\mathcal L_{(0,8,0)}$.
The split of the value of the action among these classes depends on the basis, while the total does not.

\subsection{Superinvariants}\label{sec:W1-superinv}

A superinvariant at eight derivatives is a local functional of all the fields, bosons and fermions, whose supersymmetry
variation vanishes up to terms proportional to the two-derivative field equations and total derivatives, with the
supersymmetry transformations corrected at order $\lp^6$ where necessary. Its bosonic part is a linear combination of the
1623 couplings, and the eight-derivative action of M-theory is one element of the space of superinvariants. A
superinvariant with a non-vanishing four-point amplitude is fixed, up to normalization, by that amplitude, which
supersymmetry determines up to a constant. A superinvariant whose first non-vanishing amplitude has $n>4$ particles
would have an $n$-point amplitude that is a contact term and is supersymmetric by itself.

Whether there is one superinvariant at this order or several has been discussed for a long time. In ten dimensions there
are two, the tree-level and one-loop invariants of type IIA string theory, and in eleven dimensions the superspace
analysis of Sou\`eres and Tsimpis indicates at least two \cite{1612_02021}, while the Noether method
\cite{hepth0703154} and the constraints from supervertices \cite{1502_03810,1505_05861} point to a single
local invariant. The determination of Section~\ref{sec:determination} gives a direct way to ask the question, since a
second invariant would appear as a combination of contact terms that is supersymmetric by itself. We return to it in
Section~\ref{sec:det-exact} and in Appendix~\ref{app:tests}.

\section{Determining the action}\label{sec:determination}

At eight derivatives in eleven dimensions the Noether procedure, in which a bosonic term is varied under supersymmetry
and completed order by order by fermionic terms and corrections to the transformation rules, is not feasible by hand;
the Noether analyses of \cite{hepth0508204,hepth0601092,hepth0703154} stopped at linear order in the four-form, and the
superspace formulations \cite{hepth0305129,hepth0409107,1612_02021} have not been reduced to components. Instead of
making the action supersymmetric, we therefore make its amplitudes supersymmetric: at first order in $\lp^6$ the unknown
couplings enter them linearly, and on-shell amplitudes are blind to the redundancies of the action discussed in
Section~\ref{sec:W1-schemes} while being sensitive to all of its physical content. In four-dimensional $\mathcal N=8$
supergravity, Elvang, Freedman and Kiermaier used supersymmetry Ward identities and locality in this way to decide which
candidate counterterms admit a supersymmetric completion \cite{1003_5018,1012_3401}; the six-point matrix elements of
$R^4$, $D^4R^4$ and $D^6R^4$ were obtained from string amplitudes \cite{1007_4813,1009_1643}, and Wang and Yin used
supervertices to constrain the higher-derivative couplings of maximal supergravity \cite{1502_03810,1505_05861}. We
impose the supersymmetry Ward identities successively at four through eight points, on all terms with the four-form;
technical details are collected in Appendix~\ref{app:determination}.

\subsection{The principle}\label{sec:det-principle}

Let us write the most general eight-derivative Lagrangian with an unknown coefficient $\theta_k$ for every independent coupling $\mathcal O_k$,
and consider the tree-level $n$-point amplitude with exactly one insertion of it. Every coupling with fewer than $n$
fields has been fixed at an earlier step and contributes through exchange diagrams and through its covariant completion,
while the couplings with $n$ fields enter only through their contact amplitudes $\mathcal A_n[\mathcal O_k]$. Supersymmetry requires
\begin{equation}\label{eq:W1-bootstrap}
\mathcal A_n(\theta)=\mathcal A_n^{(<n)}+\sum_k\theta_k\,\mathcal A_n[\mathcal O_k]\;\in\;\mathcal S_n\,,
\end{equation}
where $\mathcal A_n$ denotes an $n$-point amplitude with one insertion of the eight-derivative action, $\mathcal A_n^{(<n)}$ is the contribution of all terms with fewer than $n$ fields and $\mathcal S_n$ is the space of supersymmetric
$n$-point amplitudes at the given momenta. Let us comment on why this condition is practical. First, it is linear in
the unknowns, so the problem is one of linear algebra. Second, amplitudes do not see field redefinitions or total
derivatives, so the redundancies of the action never have to be removed by hand, and the number of unknowns is the
number of independent contact amplitudes counted in Section~\ref{sec:W1-classes}. Third, the unknowns appear only in
the part of the amplitude that is polynomial in the momenta, since everything with a pole is determined by lower-point
data through factorization. Finally, no fermion has to be included in the field theory: the space $\mathcal S_n$ is
defined on all states of the multiplet, but its restriction to bosonic external states gives necessary conditions on
the couplings.

These conditions determine the action by the following argument. We assume that M-theory has a local supersymmetric
effective action at this order. Its couplings then satisfy the conditions, and if the conditions have a single solution,
this solution is the bosonic part of that action. The conditions are overdetermined for every $n$
(Table~\ref{tab:W1-systems}), so that the existence of a solution is itself evidence for the assumption.

For each $n$ there are two possibilities. If $\mathcal A_n^{(<n)}$ vanishes, the system is homogeneous and its solutions are
combinations of contact terms that are supersymmetric by themselves. Every superinvariant whose first
non-vanishing amplitude is the $n$-point one, discussed in Section~\ref{sec:W1-superinv}, gives such a solution, whose
normalization is not fixed; conversely, a solution found on bosonic states and at $n$ points is only a candidate. If $\mathcal A_n^{(<n)}$ does not vanish, the system is inhomogeneous, and a solution
exists only if the lower-point couplings are correct. A class is fixed when the system is consistent and its rank equals
the number of couplings; it then also has no homogeneous solution, so that no superinvariant starts in that class.

Let us illustrate the procedure with a simple example. Ten-dimensional super-Yang--Mills theory has a unique four-point kinematic factor
\cite{GSB82}, which on gluons is $t_8F_1F_2F_3F_4$ and can be computed as $st$ times the colour-ordered tree amplitude.
Consider an abelian vector field in ten dimensions with the two independent quartic terms $a\,\Tr F^4+b\,(\Tr F^2)^2$, the
traces being over Lorentz indices, and suppose that we do not know which combination is supersymmetric. At given momenta a
four-photon amplitude is a list of numbers, one for each choice of the four polarizations, the space $\mathcal S_4$ is spanned by the
kinematic factor, and the contact amplitudes $V_1$, $V_2$ of the two operators are two further lists. The condition that
$aV_1+bV_2$ lie in $\mathcal S_4$ has a single solution up to normalization, $(a,b)\propto(1,-\tfrac14)$, which is
\begin{equation}\label{eq:W1-t8F4}
\Tr F^4-\frac14\big(\Tr F^2\big)^2=\frac1{24}\,t_8F^4\,,\qquad
\sqrt{\det(1+F)}=1-\frac14\Tr F^2-\frac18\Big[\Tr F^4-\frac14\big(\Tr F^2\big)^2\Big]+\dots\,,
\end{equation}
the $F^4$ term of the abelian Born--Infeld action. Here the system is homogeneous, its one solution is a superinvariant
starting at four points, and supersymmetry fixes its form but not its coefficient, which in the open superstring is
proportional to $\zeta(2)\alpha'^2$ \cite{hepth9701125}. If instead the normalization is supplied from outside, by setting
$a=1$, the system for the remaining unknown is inhomogeneous and of full rank, and it returns $b=-\tfrac14$. This is the
situation for every $n\ge5$ in eleven dimensions, where the normalization is supplied by the terms with fewer
fields.

\subsection{Amplitudes from the classical solution}\label{sec:det-perturbiner}

The field-theory side of \eqref{eq:W1-bootstrap} is the tree amplitude with one insertion of the eight-derivative action.
With $n$ particles it contains the contact terms of the new couplings, the exchange diagrams in which lower-point
eight-derivative vertices are connected by propagators to two-derivative vertices, and the covariant completions of the
terms with fewer fields. Deriving all the vertices of $S_2+S_8$ would be impractical, and we use instead the fact that
tree amplitudes are encoded in classical solutions. If one solves the field equations with $n$ plane waves as sources and
keeps the part of the solution that is linear in each source, its coefficients are the tree-level currents of
Berends and Giele \cite{BerendsGiele88}. Moreover, to first order in a small correction to the action the change of the
on-shell action is the correction evaluated on the uncorrected solution, because the uncorrected action is stationary
there. For an eight-derivative operator $\mathcal O$ the amplitude is therefore
\begin{equation}\label{eq:W1-onshell}
\mathcal A_n[\mathcal O]=\int\rmd^{11}x\,\sqrt{-g}\;\mathcal O[g,A_3]\,\Big|_{\text{multilinear in the $n$ polarizations}}\,,
\end{equation}
evaluated on the solution $(g,A_3)$ of the two-derivative field equations \eqref{eq:W1-eom} sourced by the $n$ plane waves,
and it contains the contact term, the exchange diagrams and the covariant completion with the correct relative weights.

To see how this works consider a scalar field with $\mathcal L_2=-\frac12(\partial\phi)^2-\frac{g_3}{3!}\phi^3$, whose
field equation is $\Box\phi=\frac{g_3}2\phi^2$. Starting from $\phi^{(1)}=\sum_i\varepsilon_i\,\rme^{\rmi k_i\cdot x}$ with $k_i^2=0$ and
solving order by order in the $\varepsilon_i$, one finds at second order
\begin{equation}\label{eq:W1-phi2}
\phi^{(2)}=-g_3\sum_{i<j}\frac{\varepsilon_i\varepsilon_j}{(k_i+k_j)^2}\,\rme^{\rmi(k_i+k_j)\cdot x}\,,
\end{equation}
a cubic vertex followed by a propagator. Evaluating a correction $\mathcal L'=-\frac{g_4}{4!}\phi^4$ on
$\phi^{(1)}+\phi^{(2)}+\dots$, the coefficient of $\varepsilon_1\cdots\varepsilon_4$ is $-g_4$, the contact amplitude,
and the coefficient of $\varepsilon_1\cdots\varepsilon_5$, from $-\frac{g_4}{3!}(\phi^{(1)})^3\phi^{(2)}$, is
$g_3g_4\sum_{i<j}(k_i+k_j)^{-2}$, the ten exchange diagrams with one vertex of each kind and the correct relative
weights. Nothing has to be derived diagram by diagram.

In eleven dimensions we solve the two-derivative field equations of the metric and the three-form in de Donder and Lorenz
gauge, recursively in the subsets of the external particles, treating the inverse metric and $\sqrt{-g}$ as fields of
their own so that every step is a polynomial operation (Appendix~\ref{app:W1-trees}). The two-derivative tree amplitude
is the contraction of the polarization of the last particle with the residual of the field equations on the currents of
the others. We have verified that it vanishes when any polarization is replaced by a pure-gauge one, and that it does not
depend on which particle is taken last, including the exchange of a graviton for a three-form quantum, which tests the
relative normalization of the two field equations. The four-graviton amplitude reproduces the classic result, which in
the normalization of this paper reads
\begin{equation}\label{eq:W1-192}
\mathcal A_4[t_8t_8R^4]=192\,stu\,M_\text{tree}\,,
\end{equation}
where $s=(k_1+k_2)^2$, $t=(k_1+k_3)^2$ and $u=(k_2+k_3)^2$ are the Mandelstam invariants, with all momenta incoming,
and $M_\text{tree}$ is the two-derivative tree amplitude of the same four gravitons; we write $M$ for two-derivative amplitudes throughout.\footnote{With real plane waves and derivatives
replaced by momenta without a factor of $\rmi$ the right-hand side of \eqref{eq:W1-192} is
$-192\,stu\,M_\text{tree}$. The action does not depend on this choice.} The amplitude \eqref{eq:W1-onshell} of each
eight-derivative monomial is gauge invariant by itself, since it is the value of a diffeomorphism- and gauge-invariant
functional on a solution; we have verified this at five points for gravitons and three-form quanta alike.

\subsection{The space of supersymmetric amplitudes}\label{sec:det-susy}

At fixed momenta an amplitude is a list of numbers, one for each choice of the external states, and supersymmetry acts
on the states by linear maps. The space $\mathcal S_n$ is the space of linear functionals on the states of $n$ particles that are
annihilated by every supercharge. Its construction requires the supersymmetry algebra and nothing else; the difficulty
is one of size, since the supergravity multiplet has 256 states.

We take all external momenta in a ten-dimensional hyperplane, orthogonal to the eleventh direction. This is no
restriction: at most eight momenta that sum to zero span at most seven dimensions, so that a Lorentz transformation
brings any configuration into such a hyperplane, and every state of each particle remains available. Eleven-dimensional
supergravity with such momenta is type IIA supergravity, with all 32 supercharges, and its states are products of the
states of two copies of the on-shell multiplet of ten-dimensional super-Yang--Mills theory, with gluinos of opposite
chirality. A product of two gluons gives the graviton, the components $A_{MNy}$ of the three-form, with $y$ the eleventh direction, which form the NS--NS
two-form, and, through the polarizations along the eleventh direction, the dilaton; a product of two gluinos gives the
Ramond--Ramond states, the components $g_{My}$ of the metric and $A_{MNP}$ of the three-form with no index along the
eleventh direction. The 32 supercharges split into sixteen acting on each copy. On $n$ multiplets of one copy the sixteen
supercharges anticommute, because their anticommutator is proportional to the total momentum, and the states form a free
module over the algebra they generate. The space of invariant functionals of one copy therefore has dimension
\begin{equation}\label{eq:W1-oneCopy}
\dim\mathcal I_n=\frac{16^n}{2^{16}}\,,
\end{equation}
which is one at four points and sixteen at five. We construct these invariants explicitly from the first two legs, on
whose 256 states the supercharges act as the irreducible representation of a Clifford algebra, so that an invariant is
determined by its values on the vacuum of that representation times the states of the other legs (Appendix~\ref{app:W1-space}).
On bosonic states, whose Ramond--Ramond legs carry one gluino in each copy, an amplitude of the type IIA theory is a
sum of products of an even invariant of each copy, one that vanishes on states with an odd number of gluinos, and it
must be invariant under the rotations of the ten-dimensional hyperplane that fix all the momenta, which act on both
copies:
\begin{equation}\label{eq:W1-Sn}
\mathcal S_n=\big(\mathcal I_n^{\rm L,even}\otimes\mathcal I_n^{\rm R,even}\big)^{\rm rot}\,.
\end{equation}
Products of two odd invariants vanish on states with an even number of Ramond--Ramond legs, the only bosonic states on
which the amplitudes do not vanish (Appendix~\ref{app:W1-states}), and the dimensions quoted below are those of this
space.
For generic momenta this space has dimension one at four points, five at five points and 322 at six points. At four
points $\mathcal S_4$ is spanned by the product of the two kinematic factors, which is $stu$ times the tree amplitude, so the
uniqueness of the four-point superamplitude follows from the algebra alone.

The double copy of super-Yang--Mills amplitudes enters in two places only. At four and five points the two-derivative
amplitudes of eleven-dimensional supergravity, with momenta in the ten-dimensional hyperplane, are given by the relations
of Kawai, Lewellen and Tye \cite{KLT86} in terms of two copies of super-Yang--Mills amplitudes with gluons and gluinos.
Requiring this for gravitons and three-forms of every kind fixes the dictionary between eleven-dimensional
polarizations and pairs of super-Yang--Mills states, including the normalizations, and the same dictionary holds
at four and five points (Appendix~\ref{app:W1-states}). It also tests the two-derivative theory: the double copy fails when
the coefficient of the Chern--Simons term in \eqref{eq:S2} is set to zero or doubled, while a reversal of its sign is
compensated by a reflection of the eleventh direction. With this dictionary the two-derivative amplitudes lie in $\mathcal S_n$ for
Ramond--Ramond and NS--NS states alike, which is the first test of the construction. Beyond the dictionary we do not
use any amplitude of string theory or of super-Yang--Mills theory, since the space $\mathcal S_n$ is built from the
algebra.

At seven and eight points the space grows quickly: for generic momenta it has dimension 92\,633 at seven points and
64\,834\,550 at eight. For seven and eight particles we therefore take the momenta in a three-dimensional subspace; why
this is sufficient is explained in Section~\ref{sec:det-exact}. The rotations of the ten-dimensional hyperplane that fix the momenta then form the group $SO(7)$,
acting on both copies, and $\mathcal S_7$ has dimension 640. We construct it by decomposing the invariants of each copy into
irreducible representations of $SO(7)$ and pairing equal representations of the two copies. At eight points $\mathcal S_8$ still
has dimension 26\,902, and we use instead product states that are weight vectors of $SO(7)$, with opposite weights in the
two copies. Restricted to the states of a suitable weight, the space of supersymmetric eight-point amplitudes becomes
one-dimensional, and the condition \eqref{eq:W1-bootstrap} becomes the statement that the eight-derivative amplitude be
proportional to a single known functional (Appendix~\ref{app:W1-space}).

\subsection{Solving the constraints}\label{sec:det-exact}

At given momenta and on a given set of external states, the condition \eqref{eq:W1-bootstrap} is a set of linear equations
on the couplings, obtained by projecting out the restriction of $\mathcal S_n$ to these states, its image on the
sampled bosonic states rather than the full space of invariants. A coupling can be fixed only on states on which
its contact amplitude does not vanish, and states of the NS--NS sector see only part of most classes, for instance 78 of
the 120 couplings of $\mathcal L_{(2,4,0)}\sim G^4R^2$ and 36 of the 172 of $\mathcal L_{(1,6,0)}\sim G^6R$
(Appendix~\ref{app:states}). We therefore always include states with two Ramond--Ramond legs and, where needed, with
four. Since a class with fewer fields enters the amplitudes with more particles off shell, every class is fixed
completely before the next number of particles is considered, including combinations of its couplings that the states
used there would not see.
All amplitudes, spaces and linear systems are computed in exact arithmetic, modulo large primes at rational kinematics,
and the rational coefficients are reconstructed from the solutions at one to three primes. For twelve of the fourteen
classes the reconstructed coefficients were verified against the conditions at a further prime. The coefficients of
$\mathcal L_{(1,5,1)}$ and $\mathcal L_{(0,6,2)}$, reconstructed from two primes, enter the seven-point systems, which
are consistent at primes that were not used to reconstruct them. The coefficients are provided in a GitHub repository accompanying this manuscript (Appendix~\ref{app:data}).
The systems that we solve are summarized in Table~\ref{tab:W1-systems}. In every class there are more conditions than
couplings, up to almost thirty times as many for $\mathcal L_{(3,2,0)}$, the rank of the system equals the number of couplings, and the system is consistent.

\begin{table}[t]
\centering
\begin{tabular}{clclrrr}
\toprule
$n$ & class & external states & RR legs & couplings & conditions & points\\
\midrule
4 & $(4,0,0)$ & $h^4$ & -- & 6 & 40 & 40\\
4 & $(2,2,2)$ & $h^2A^2$ & -- & 19 & 40 & 40\\
4 & $(0,4,4)$ & $A^4$ & -- & 15 & 40 & 40\\
4 & $(1,3,3)$ & $hA^3$ & -- & 5 & 40 & 40\\
\midrule
5 & $\JM$, $A_3\w X_8$ & $h^5$, $h^4A$ & 0 & 3 & 8 & 1\\
5 & $(3,2,0)$ & $h^3A^2$ & 2 & 30 & 852 & 24\\
5 & $(2,3,1)$ & $h^2A^3$ & 2 & 42 & 838 & 23\\
5 & $(1,4,2)$ & $hA^4$ & 2 & 147 & 816 & 23\\
5 & $(0,5,3)$ & $A^5$ & 2 & 72 & 376 & 19\\
\midrule
6 & $(2,4,0)$ & $h^2A^4$ & 2 & 120 & 412 & 2\\
6 & $(1,5,1)$ & $hA^5$ & 2 & 237 & 660 & 2\\
6 & $(0,6,2)$ & $A^6$ & 4 & 348 & 660 & 2\\
\midrule
7 & $(1,6,0)$ & $hA^6$ & 4 & 172 & $236+228$ & 2\\
7 & $(0,7,1)$ & $A^7$ & 4 & 260 & $704+704$ & 2\\
\midrule
8 & $(0,8,0)$ & $A^8$ & 4 & 147 & $169+169$ & 2\\
\bottomrule
\end{tabular}
\caption{The linear systems that fix each class. The external states are gravitons $h$ and quanta of the three-form
$A_3$, written $A$, $n$ in all. For $n\ge5$ the momenta lie in ten dimensions (in a three-dimensional subspace for
$n=7$ and $n=8$), and the fourth column gives the largest number of Ramond--Ramond legs among the states used. The
conditions are the linear equations on the couplings that remain after the space of supersymmetric amplitudes is
projected out, at the number of kinematic points in the last column; at each point the amplitude is evaluated on many
choices of polarizations. For the classes with seven and eight fields the conditions at the two kinematic points are
listed separately, since each point alone already determines all couplings. The four-field classes are fixed by the
single relation \eqref{eq:W1-192} and its analogues with three-form quanta, imposed at generic eleven-dimensional
momenta with one choice of polarizations at each point, so that each point gives one condition and the split into
NS--NS and Ramond--Ramond legs does not arise. The row of $\JM$ and $A_3\w X_8$ fixes the weights of $L_4$ and of the
two Chern--Simons traces; its conditions are those of the last step, on the two weights that remain once the ratio of
the traces is fixed. The column of external states gives the field content on which the class first contributes; the
product states used carry metric and three-form components, and the amplitude of the known couplings is evaluated on
all of them.}
\label{tab:W1-systems}
\end{table}

At four points the space $\mathcal S_4$ is one-dimensional, so every eight-derivative four-point amplitude is the same
multiple of $stu$ times the tree amplitude, for gravitons and three-form quanta alike, and \eqref{eq:W1-192} fixes the
multiple. This determines the couplings of the four classes with four fields in terms of the coefficient of
$t_8t_8R^4$. The one coupling left open is the Euler-type density, which has no four-point amplitude.

At five points the first system fixes the weight of $L_4$, which has no four-point amplitude, and those of the two
Chern--Simons structures. It uses two sets of states, projected together on the space of supersymmetric amplitudes at
the same momenta: five gravitons, to which only the pure-curvature terms contribute, and four gravitons with one
NS--NS two-form, to which only the Chern--Simons structures contribute. On these states exactly two combinations of
$t_8t_8R^4$, $L_4$ and the two Chern--Simons structures are supersymmetric, and the system leaves the one-parameter
family
\begin{equation}\label{eq:W1-family}
S_\lambda=b_1T_{M2}\int\rmd^{11}x\,\sqrt{-g}\,\big(t_8t_8R^4-4L_4\big)
+\lambda\,\Big[8\,b_1T_{M2}\int\rmd^{11}x\,\sqrt{-g}\,L_4-T_{M2}\int A_3\w X_8\Big]\,,
\end{equation}
in which the relative weight $-\tfrac14$ of the two traces in $X_8$ is itself determined. The first term is $J_0$, the
tree-level invariant of type IIA string theory, and the bracket is $-2\mathcal I_2$ in the notation of
\cite{hepth0005072}, so that $\lambda=1$ gives $J_0-2\mathcal I_2$, the one-loop invariant that contains $B_2\w X_8$.
Both $J_0$ and $J_0-2\mathcal I_2$ are supersymmetric on these states, as they must be, since both are terms of the type IIA effective action, at tree level and at one loop. They differ in their
dependence on the dilaton, which in eleven dimensions is a component of the metric and is therefore dictated by
covariance. With one graviton polarized along the eleventh direction, which in ten-dimensional terms is a combination
of a graviton and a dilaton, the only supersymmetric member of the family is $\lambda=1$ (at one choice of momenta, thirteen states, two of five
gravitons, six with a two-form and five with a leg along the eleventh direction, give eight conditions on the two
remaining weights, with the single solution $\lambda=1$; with $\gamma=\tfrac14$ in place of $-\tfrac12$ in the state
\eqref{eq:W1-ystate} they have no solution), which is $\JM$ together with
the Chern--Simons term of \eqref{eq:S8}. Supersymmetry of the five-point amplitudes thus fixes the coefficient of the
Euler-type density, the magnitude of the coefficient of $A_3\w X_8$, the relative weight of its two traces and its sign
relative to the Chern--Simons term of \eqref{eq:S2}, and the arguments from anomalies and charge quantization recalled
in Section~\ref{sec:W1-known} become checks. The combination $J_0$, with the dependence on the dilaton that
eleven-dimensional covariance dictates, is not supersymmetric.

The four classes with five fields then follow, each on the external states on which it first contributes. On the
ten-dimensional slice every diagram of an amplitude with an odd number of three-form legs, Ramond--Ramond or NS--NS,
contains an odd number of alternating tensors, from parity-odd terms and Chern--Simons vertices, and with an even number
of legs an even number (Appendix~\ref{app:W1-states}), so that the contact amplitudes of a parity-even class have an even
number of three-form legs and those of a parity-odd class an odd number. Each of the four classes has a unique solution. The
couplings of $\mathcal L_{(3,2,0)}\sim G^2R^3$ satisfy the relation between two of them found by Hyakutake
\cite{hepth0703154}, in whose basis we give them in Appendix~\ref{app:W1-five}. The lift of type IIA couplings proposed
by Liu and Minasian \cite{1304_3137}, on the other hand, does not satisfy the five-point conditions for any
normalization of its two structures (Appendix~\ref{sec:W4-strings}). The later computation of five-point contact terms
by the same authors \cite{1912_10974} concerns the tree-level couplings $e^{-2\phi}H^2R^3$ of type II strings, which
do not lift to eleven dimensions, and takes the one-loop couplings from \cite{1304_3137}.

At six points the classes $\mathcal L_{(2,4,0)}$, $\mathcal L_{(1,5,1)}\sim \epsilon_{11}G^4\nabla G\,R$ and
$\mathcal L_{(0,6,2)}\sim G^4(\nabla G)^2$ each have a unique solution, the last eight combinations of the couplings of
$\mathcal L_{(0,6,2)}$ being seen only by states with four Ramond--Ramond legs. The six-point systems are also a test of
the five-field results: when the weight of any one of the four- or five-field classes that enter them is changed,
they have no solution (Appendix~\ref{sec:W4-internal}). In addition, the $\mathcal L_{(2,4,0)}$ couplings make the amplitudes supersymmetric on states with dilatons,
which were not used to fix them.

At seven and eight points we take the momenta in a three-dimensional subspace. The supersymmetry conditions on a subset of
kinematics are necessary conditions, and they suffice if they still determine the couplings uniquely, which requires that
no contact amplitude of the class vanish there. This is not automatic. With momenta in three dimensions any four momenta
are linearly dependent, and contact amplitudes antisymmetric in four momenta vanish; at five points this removes contact
terms from every class tested, and we have not used such kinematics there. For the classes
$\mathcal L_{(1,6,0)}$, $\mathcal L_{(0,7,1)}\sim \epsilon_{11}G^6\nabla G$ and $\mathcal L_{(0,8,0)}\sim G^8$, however,
the contact amplitudes have the same rank with momenta in three dimensions as at generic momenta, so that no coupling
is lost (Appendix~\ref{app:W1-threed}). On these kinematics the two-derivative amplitudes with an odd number of
particles vanish, while the eight-derivative ones do not. The classes $\mathcal L_{(1,6,0)}$ and $\mathcal L_{(0,7,1)}$
have unique solutions at seven points, the last five combinations of the couplings of $\mathcal L_{(1,6,0)}$ again
requiring four Ramond--Ramond legs, and $\mathcal L_{(0,8,0)}$ has a unique solution at eight points, on states of a
single weight with four Ramond--Ramond legs, on which the two-derivative amplitude vanishes as well.

To summarize, the only freedom that the supersymmetry conditions leave between five and eight points is the parameter
$\lambda$ of \eqref{eq:W1-family}, which a graviton polarized along the eleventh direction removes. No combination of
contact terms of any class is supersymmetric by itself, so that, among local actions whose tree amplitudes are
supersymmetric, the bosonic part of an eight-derivative superinvariant is determined by its four-point amplitude, and
hence, up to normalization, by the coefficient of $t_8t_8R^4$. This statement rests on bosonic external states only,
which is all that the bosonic action requires; its relation to the superspace arguments for a second invariant is
discussed in Appendix~\ref{sec:W4-superinvariants}.

The codes were developed on a workstation and run on the Iridis cluster at the University of Southampton. The cost is
dominated by the evaluation of the terms with fewer fields on the six-, seven- and eight-point solutions: a complete
set of amplitudes for one class at one kinematic point and one prime takes a few hundred core-hours there, with up to
13 GB of memory per task. In total the run used about 7000 core-hours, of which a few hundred were spent on
the terms with four and five fields, about 2000 at six points, about 3000 at seven points and about 1500 at eight
points.

\subsection{The result}\label{sec:det-result}

The computation fixes all 1623 couplings of Table~\ref{tab:classes} in terms of $b_1$, as exact rational numbers, and
by derivative counting there is nothing beyond $\mathcal L_{(0,8,0)}$ at this order. The terms with four fields are
$\JM$, $\mathcal L_{(2,2,2)}$, $\mathcal L_{(0,4,4)}$ and $\mathcal L_{(1,3,3)}$,
where $\mathcal L_{(2,2,2)}$ and $\mathcal L_{(0,4,4)}$ are $16$ and $\tfrac83$ times the structures of eqs.~(3.2)
and~(3.3) of Peeters, Plefka and Stern \cite{hepth0507178}, written out in Appendix~\ref{app:action}, and the
parity-odd class, in our basis, is the single monomial
\begin{equation}\label{eq:W1-Lodd}
\mathcal L_{(1,3,3)}=16\,\epsilon^{M_1\cdots M_{11}}\,R_{M_1M_2}{}^{PQ}\,\nabla_{M_3}G_{M_4M_5}{}^{RS}\,
\nabla_{M_6}G_{M_7M_8RQ}\,\nabla_PG_{M_9M_{10}M_{11}S}\,.
\end{equation}
The weights $16$ and $\tfrac83$ express the superparticle result of \cite{hepth0507178} in our normalization, and on shell
the parity-even four-field terms with the four-form coincide with the trace form of \cite{Aggarwal:2025lxf}, with the coefficients
given there. The parity-odd term $\mathcal L_{(1,3,3)}$ is required because the two-derivative amplitude of one graviton
and three three-form quanta, which arises from the Chern--Simons vertex, does not vanish; its four-point amplitude is
$192\,stu$ times that tree amplitude. To our knowledge this term is new.

The complete action is printed in Appendix~\ref{app:action} and supplied in the GitHub repository with this submission as described in Appendix~\ref{app:data}.

The terms without derivatives of the four-form, the only ones that survive on backgrounds with parallel flux, have a
structure that the monomials hide. With the bilinears $H_{MN,PQ}=G_{MNRS}G_{PQ}{}^{RS}$,
$M_{MN}=G_{MPQR}G_N{}^{PQR}$ and $S=G_{MNPQ}G^{MNPQ}$, consider the shifted curvature
\begin{equation}\label{eq:W1-shift}
\mathcal R_{MNPQ}=R_{MNPQ}-\frac16\,H_{MN,PQ}-\frac1{24}\big(H_{MP,NQ}-H_{MQ,NP}\big)
+\frac1{24}\,\mathcal K(M)_{MNPQ}-\frac{S}{288}\,I_{MNPQ}\,,
\end{equation}
with $I_{MNPQ}=g_{MP}g_{NQ}-g_{MQ}g_{NP}$ and
$\mathcal K(M)_{MNPQ}=g_{MP}M_{NQ}+g_{NQ}M_{MP}-g_{MQ}M_{NP}-g_{NP}M_{MQ}$. On solutions with parallel flux the
quartic invariant $J(\mathcal R)$ of this tensor, $\JM$ with $R$ replaced by $\mathcal R$, generates all the
terms of $\mathcal L_{(3,2,0)}$. Requiring that the expansion of $J(\mathcal R)$ to first order in the shift reproduce
$\mathcal L_{(3,2,0)}$ fixes the four coefficients of \eqref{eq:W1-shift} and imposes three further conditions, and
all three hold for the coefficients that supersymmetry selects at five points. On such solutions $\JM$ and the 461
monomials of $\mathcal L_{(3,2,0)}$, $\mathcal L_{(2,4,0)}$, $\mathcal L_{(1,6,0)}$ and $\mathcal L_{(0,8,0)}$ then
reduce to $J(\mathcal R)+Q(\mathcal R)+\widetilde{\mathcal L}_{(0,8,0)}$, where $Q(\mathcal R)$ collects fifteen further
contractions that contain the shifted curvature, fourteen quadratic and one linear in it, and
$\widetilde{\mathcal L}_{(0,8,0)}$ fifty-nine contractions of the flux alone (Appendix~\ref{app:shifted}). Whether
$\mathcal R$ is the curvature of a connection that supersymmetry singles out is open; it is not the curvature of the
supercovariant derivative that appears in the variation of the gravitino.

The action agrees with a number of results that were not used to determine it, which are described in
Appendix~\ref{app:tests}: the six- and seven-point amplitudes on states that receive no new contact term, which are
supersymmetric with no free parameter, the low-energy limit of the one-loop amplitudes of type IIA string theory, the
reductions on Calabi--Yau threefolds and on K3 with the dualities they must respect, and the absence of forces between
parallel BPS branes. An independent computation in floating-point arithmetic agrees with the action wherever the two
overlap. The holographic consequences of the action are the subject of Section~\ref{sec:holo}.

\section{Holography}\label{sec:holo}

The Freund--Rubin vacua provide a first application of the action determined in Section~\ref{sec:determination}.
In the flat-space amplitudes the four-form occurs only as a fluctuation.
On $\AdS_4\times S^7/\mathbb Z_k$ and $\AdS_7\times S^4$ its background value is of the order of the square root of the curvature.
Replacing a curvature by two powers of the flux therefore costs no power of $N$.
The eight-derivative terms contribute at order $N^{1/2}$ in the ABJM theory \cite{0806_1218} and at order $N$ in the six-dimensional $(2,0)$ theory.

The two vacua differ in the boundary conditions for the three-form.
For $\AdS_4$ the flux is electric and the natural variable in the bulk is the chemical potential conjugate to $N$.
After evaluating the action on both vacua, we derive the four-dimensional action of the metric and graviphoton and use it to compute protected partition functions at fixed chemical potential.
We then turn to deformations of the ABJM theory which excite fields outside this truncation.
For M5-branes the flux is magnetic and we work at fixed $N$ throughout.
We compare with the anomalies of the $(2,0)$ theory and of its compactifications on supersymmetric cycles.
None of these observables entered the determination of the action.
Appendix~\ref{app:holography} gives the details of the comparisons.

\subsection{The action on Freund--Rubin backgrounds}\label{sec:holo-FR}

At first order in $\lp^6$ the correction to the on-shell action is the eight-derivative action evaluated on the two-derivative solution, including the boundary terms appropriate to the variational problem \cite{1901_11535}.
Indeed, at fixed boundary data the two-derivative action is stationary, so the shift of the solution drops out.
For the same reason the result is invariant under field redefinitions, and the analogous statement holds for the entropy of extremal black holes by stationarity of Sen's entropy function at fixed charges \cite{hepth0506177,hepth0606244}.

We hold fixed the boundary value of $A_3$ in both Freund--Rubin solutions \cite{2505_21633}.
What this fixes in the dual field theory depends on which factor carries the flux.
On $\AdS_4\times X_7$ the four-form is electric.
At leading order the M2-brane number $N$ is measured by the flux of $\star G_4$ through $X_7$.
The boundary value of $A_3$ along the three-dimensional boundary of $\AdS_4$ fixes the conjugate chemical potential $\mu$.
We thus compute the grand potential, from which we obtain the partition function at fixed $N$ by a Laplace transform (Section~\ref{sec:holo-mu}).
On $\AdS_7\times S^4$ the flux is magnetic.
Fixing the boundary gauge field fixes the flux of $G_4$ through $S^4$ and hence the M5-brane number $N$ itself.

Throughout this comparison $L$ denotes the radius of the four-dimensional factor.
For $\AdS_4$ it is the AdS radius in \eqref{eq:W1-FR}, whereas for $\AdS_7$ the metric and flux are
\[
 \rmd s^2_{11}=(2L)^2\rmd s^2(\AdS_7)+L^2\rmd s^2(S^4)\,,\qquad G_4=3L^3\vol(S^4)\,,
\]
where the metrics and volume form on the right are those of unit radius.
Flux quantization gives $(2L)^6=32\pi^2 kN\lp^6$ on $S^7/\mathbb Z_k$ by \eqref{eq:W1-FRquant}, and $L^3=\pi N\lp^3$ on $S^4$.
Thus the relative correction $(\lp/L)^6$ is of order $N^{-1}$ for $\AdS_4$ at fixed $k$ and $N^{-2}$ for $\AdS_7$.
Applied to the leading terms of order $N^{3/2}$ and $N^3$, respectively, it gives the orders $N^{1/2}$ and $N$ that we will compare with field theory.

On the AdS vacuum itself the external Weyl tensor vanishes.
To extract its couplings we replace the AdS metric by an arbitrary Einstein metric with the same cosmological constant.
To treat the two cases together, take a product $M_4\times M_7$ of Einstein spaces with $G_4$ proportional to the volume form of $M_4$.
The four-form is parallel, so every term containing a derivative of $G_4$ vanishes.
In the scheme of Section~\ref{sec:W1-schemes} this eliminates all parity-odd local terms as well.
We are left with $\JM$, $\mathcal L_{(3,2,0)}$, $\mathcal L_{(2,4,0)}$, $\mathcal L_{(1,6,0)}$ and $\mathcal L_{(0,8,0)}$.
We return to $A_3\wedge X_8$ below.

Set $\varrho=G_{MNPQ}G^{MNPQ}/864$ and $I_{abcd}=g_{ac}g_{bd}-g_{ad}g_{bc}$.
By the Einstein equation the Riemann tensors of the two factors are $W_4+4\varrho\,I$ and $W_7-\varrho\,I$, where $W_4$ and $W_7$ are their Weyl tensors.
The sign of $\varrho$ distinguishes electric flux on a Lorentzian $M_4$ from magnetic flux on a Riemannian $M_4$.
Substituting these curvatures into the local terms of \eqref{eq:S8} gives, in units of $b_1T_{M2}$,
\begin{equation}\label{eq:W2-FRdensity}
\begin{split}
\mathcal L_8\big|_{M_4\times M_7}={}&t_8t_8W_4^4+t_8t_8W_7^4+48\,W_4^2\,W_7^2\\
&+1152\,\varrho\Big[L_3(W_7)+12\varrho\big(4W_4^2-W_7^2\big)+6912\,\varrho^3\Big]\,,
\end{split}
\end{equation}
where $W^2=W_{abcd}W^{abcd}$, $t_8t_8W^4$ is the pure-curvature tensor structure of \eqref{eq:JM} evaluated on $W$, and $L_3(W)=4W_{abcd}W_{abef}W_{cdef}-8W_{abcd}W_{aecf}W_{bedf}$ is the cubic Lovelock scalar of a Weyl tensor.
The mixed term $W_4^2W_7^2$ requires four Riemann tensors.
The two terms in $\JM$, $t_8t_8R^4$ and the Euler-type density, each supply half of its coefficient.
All five classes contribute to the term proportional to $\varrho^4$.
We give the derivation in Appendix~\ref{app:W2-FR}.

Consider first a round internal space.
For $\AdS_4$ we set $W_7=0$ and $\varrho=-1/(4L^2)$, leaving $W=W_4$ as the external Weyl tensor.
For $\AdS_7$ we set $W_4=0$ and $\varrho=1/(4L^2)$, so that $W=W_7$.
Writing the first two terms in the expansion in $W$ as $a_0L^{-8}+a_2L^{-4}W^2$, we find
\begin{equation}\label{eq:FRvalues}
\AdS_4\times S^7/\mathbb Z_k:\quad a_0=31104\,,\quad a_2=3456\,;\qquad\AdS_7\times S^4:\quad a_0=31104\,,\quad a_2=-864\,.
\end{equation}
The equality of the two values of $a_0$ has a simple origin.
On either vacuum each curvature and each pair of four-forms supplies one power of $\varrho$.
The constant term is therefore even in $\varrho$, and equals $1152\cdot6912\,\varrho^4$.
For $a_2$ we must instead pick out the external Weyl tensor in $13824\,\varrho^2(4W_4^2-W_7^2)$.
For instance, on the $\AdS_4$ background we obtain $a_2=13824\cdot4/16=3456$.
Interchanging the roles of the two factors multiplies this answer by $-1/4$.

The distinction between the factors is even more pronounced at cubic order.
In seven dimensions we obtain $288\,L^{-2}L_3(W)$, which contributes to the black hole thermodynamics of Section~\ref{sec:bh}.
In four dimensions the cubic terms cancel, although individual contractions in $\mathcal L_{(3,2,0)}$ generate them.
This is consistent with the absence of a supersymmetric completion of $W^3$ \cite{1506_03757,GPvN77,GP77}.
A cubic Weyl term in $\AdS_4$ would change the tensor structure of the stress-tensor three-point function in the dual theory.
In a three-dimensional $\mathcal N\geq1$ superconformal theory supersymmetry fixes the parity-even part of $\langle TTT\rangle$ up to normalization \cite{1503_04961}, in agreement with the Einstein gravity result \cite{1511_08025}.

Table~\ref{tab:W2-FR} shows which terms of the eleven-dimensional action these comparisons probe.
Only the classes with at least two curvatures can contribute to $a_2$.
For M2-branes the three entries give $2538-6048+6966=3456$, while for M5-branes the flux terms reverse the sign of the pure-curvature result.
The vacuum coefficient $a_0$ also probes $\mathcal L_{(1,6,0)}$ and $\mathcal L_{(0,8,0)}$.
In the basis of Appendix~\ref{app:action} each of these contributes about $3\times10^6$ times the final answer, with opposite signs.
Similar cancellations occur throughout this section and the next.
Their size depends on the choice of field variables (Section~\ref{sec:W1-schemes}) and is smaller in the shifted-curvature representation of Appendix~\ref{app:W2-FR}.
Only the sums are independent of this choice.

\begin{table}[t]
\centering\small
\begin{tabular}{lrrr}
\toprule
terms & $a_0$ & $a_2$ on AdS$_4$ & $a_2$ on AdS$_7$\\
\midrule
$\JM$ & $\tfrac{131841}{4}$ & $2538$ & $378$\\[2pt]
$\mathcal L_{(3,2,0)}$ & $-1020654$ & $-6048$ & $-6264$\\[2pt]
$\mathcal L_{(2,4,0)}$ & $-\tfrac{29286117}{2}$ & $6966$ & $5022$\\[2pt]
$\mathcal L_{(1,6,0)}$ & $-95597033004$ & $0$ & $0$\\[2pt]
$\mathcal L_{(0,8,0)}$ & $\tfrac{382450779441}{4}$ & $0$ & $0$\\
\midrule
total & $31104$ & $3456$ & $-864$\\
\bottomrule
\end{tabular}
\caption{Contributions of the classes of the action to the constant $a_0$, common to the two vacua, and to the
Weyl-squared coefficients $a_2$ on AdS$_4\times S^7/\mathbb Z_k$ and on AdS$_7\times S^4$, in the normalization of
\eqref{eq:FRvalues}, in units of $b_1T_{M2}$ and in the basis of Appendix~\ref{app:action}. The classes containing
$\nabla G_4$, among them all parity-odd local classes, vanish on these backgrounds, and $A_3\wedge X_8$ is not
included.}
\label{tab:W2-FR}
\end{table}

There is one further contribution to the M2-brane grand potential.
Since $X_8$ vanishes pointwise on the Freund--Rubin vacua, one might expect to be able to drop $A_3\wedge X_8$.
This would miss the contribution of the Chern--Simons coupling to the charge conjugate to the boundary value of $A_3$.
The local terms replace $\star G_4$ in the electric displacement by a form that also contains their variation with respect to $G_4$.
The curvature source in \eqref{eq:W4-formeq} then distinguishes the flux of this displacement from the conserved Page charge $N$ (Appendix~\ref{app:W2-reduction}).
It is the latter that couples to $\mu$.
We will see how this distinction enters the partition function in Section~\ref{sec:holo-mu}.

\subsection{Four-dimensional minimal gauged supergravity at eight-derivative order}\label{sec:holo-4d}

In the three-dimensional $\mathcal N=2$ theory on M2-branes at the tip of a Calabi--Yau cone, the stress tensor and the R-symmetry current belong to the same supermultiplet.
The corresponding bulk fields are the metric and the graviphoton of four-dimensional minimal gauged supergravity.
In \cite{2006_09390,2106_04581}, henceforth BCHR, the authors showed that adding two four-derivative supersymmetric invariants to this theory accounts for the order-$N^{1/2}$ corrections to a large class of supersymmetric observables.
They determined the two couplings from the round-sphere free energy and the stress-tensor two-point coefficient $C_T$.
Here we derive the two combinations of couplings accessible on shell directly from eleven dimensions.
The reduction also yields an eight-derivative invariant whose contribution is of the same order in $N$.

At two derivatives every solution of minimal gauged supergravity lifts to eleven dimensions on any Sasaki--Einstein manifold $X_7$ \cite{0707_2315}.
For the explicit reduction we take $X_7$ to be regular, so that it is a circle bundle over a K\"ahler--Einstein base $\mathrm{KE}_6$.
The graviphoton $A$ enters both the connection on this bundle and the four-form flux,
\begin{equation}\label{eq:W2-uplift}
\begin{split}
\rmd s_{11}^2&=g_4+(2L)^2\Big[\big(\rmd\psi+\sigma+\tfrac1{4L}A\big)^2+\rmd s^2(\mathrm{KE}_6)\Big]\,,\qquad
G_4=\frac3L\,\vol_4-2L^2\,{\star_4}F\wedge J\,,
\end{split}
\end{equation}
with $\rmd\sigma=2J$, $\mathrm{Ric}(\mathrm{KE}_6)=8\,g(\mathrm{KE}_6)$, $F=\rmd A$ and $L$ the radius of AdS$_4$.
The relative sign of the two terms in $G_4$ follows from the three-form equation with the orientation and Chern--Simons coupling of \eqref{eq:S2}.
The internal Weyl tensor $W_7$, evaluated at radius $2L$, has no component along the Reeb vector.
On the base it is $(2L)^{-2}$ times the Bochner tensor of the K\"ahler--Einstein metric.
For $X_7=S^7/\mathbb Z_k$ the base is $\mathbb{CP}^3$ with the Fubini--Study metric and $W_7=0$, so that the round quotient is the special case $W_7=0$ of every statement below.
The four-dimensional fields obey the equations of motion of
\begin{equation}\label{eq:W2-S4two}
S_4^{(0)}=\frac1{16\pi G_N}\int\rmd^4x\sqrt{-g}\,\Big[R+\frac6{L^2}-\frac14F_{\mu\nu}F^{\mu\nu}\Big]\,,\qquad
\frac1{16\pi G_N}=\frac{(2L)^7\Vol(X_7)}{2\kappa_{11}^2}\,.
\end{equation}

To compute the first correction to the on-shell action we need only the two-derivative solution, by the argument of Section~\ref{sec:holo-FR}.
To conclude that solutions of the corrected four-dimensional theory themselves lift to eleven dimensions we must assume, as in BCHR, that the consistent truncation persists at order $\lp^6$.
Our comparisons of on-shell actions do not require this additional assumption.

We begin with $F=0$, keeping an arbitrary Einstein metric $g_4$ of the prescribed Ricci curvature.
The uplift is then a product and we can integrate \eqref{eq:W2-FRdensity} directly over $X_7$.
In Euclidean signature the local correction is
\begin{equation}\label{eq:W2-4dred}
\delta I=-K\int\rmd^4x\sqrt{g_4}\,\Big[a_0L^{-4}+a_2\,W^2+96\,L^4\,(W^+)^2(W^-)^2\Big]\,,\qquad
K=\frac{b_1T_{M2}\,\Vol(X_7)\,(2L)^7}{L^4}\,,
\end{equation}
where $W$ is the Weyl tensor of $g_4$, $W^\pm$ are its self-dual and anti-self-dual parts, and
\begin{equation}\label{eq:W2-a0SE}
a_0=31104-864\,L^4\,W_7^2-288\,L^6L_3(W_7)\,,\qquad a_2=3456+48\,L^4\,W_7^2\,.
\end{equation}
Here and below the internal curvature invariants are integrated over $X_7$, normalized by the volume, even though not explicitly stated.
The term $48\,W_4^2W_7^2$ in \eqref{eq:W2-FRdensity} accounts for the entire change in $a_2$ from its round-sphere value.
The internal quartic contraction $t_8t_8W_7^4$ vanishes because $W_7$ takes values in $\mathfrak{su}(3)$ in each index pair, and $t_8$ vanishes on this algebra.
The external contraction $t_8t_8W_4^4=96\,(W^+)^2(W^-)^2$ survives for a general Einstein metric.
Its coefficient comes from $t_8t_8R^4$ alone.

The three terms in \eqref{eq:W2-4dred} have very different numbers of derivatives.
Nevertheless, on a solution of curvature scale $L^{-2}$ each term in brackets scales as $L^{-4}$, which cancels the factor $L^4$ from the volume integral.
With $\mathcal V=\Vol(X_7)/\Vol(S^7)$ we have $K=\mathcal V(L/\lp)^3/(110592\,\pi^2)$ and $(L/\lp)^6=\pi^2 N/(2\mathcal V)$ at leading order.
Thus even the quartic Weyl term contributes at order $N^{1/2}$.
It is invisible in the round-sphere free energy because the corresponding bulk metric is conformally flat.

In the Euclidean conventions of BCHR, the Weyl-squared and Gauss--Bonnet invariants $S_{W^2}$ and $S_\text{GB}$ have densities $W^2$ and $W^2+24/L^4$ on an Einstein metric with $F=0$.
Their difference is proportional to the volume, just as a shift $\delta n$ of $1/(16\pi G_N)$ in the two-derivative action produces the constant $6\,\delta n/L^2$.
The constant and $W^2$ terms therefore determine two combinations of these three couplings.

The quartic Weyl term fixes the normalization of an additional invariant.
It is the gravitational component of the full superspace integral \cite{1010_2150}
\[
 S_D=\int\rmd^8\theta\,\left|\frac{\mathbb W^2}{X^2}\right|^2\,,
\]
where $\mathbb W$ is the Weyl multiplet and $X$ is the compensating vector multiplet.
We normalize $S_D$ so that its gravitational density is $96\,L^4(W^+)^2(W^-)^2$.

The graviphoton provides an independent test of this identification.
At order $F^2$ and $W F^2$ the predicted correction in units of $-K$, with $L=1$, is
\[
 \alpha F^2+\gamma\,W_{\mu\nu\rho\sigma}F^{\mu\nu}F^{\rho\sigma}\,,\qquad
 \alpha=\frac{a_0}{24}-a_2\,,\qquad \gamma=0\,.
\]
On shell the shift of the two-derivative action gives $\delta n(6+F^2/4)$, while the Weyl-squared invariant contains $W^2-F^2$ at this order.
The Gauss--Bonnet density has no term quadratic in $F$.
Thus, for each invariant, the coefficient of $F^2$ is one twenty-fourth of the constant term minus the coefficient of $W^2$.
The relation for $\alpha$ expresses the fact that $C_T$ fixes the R-current two-point coefficient $C_J$, and $\gamma=0$ precludes a second independent tensor structure in $\langle TJJ\rangle$ \cite{1511_08025}.

Inserting \eqref{eq:W2-uplift} into the eleven-dimensional action now brings in the terms containing $\nabla G_4$, which vanished on the vacuum.
On $S^7/\mathbb Z_k$ the reduction gives $\alpha=-2160$. %
For $\gamma$ the terms with up to four derivatives give $-5508$ after integration by parts.
The class $\mathcal L_{(1,4,2)}$ also produces a term $W_{\mu\nu\rho\sigma}\nabla_\lambda F^{\mu\nu}\nabla^\lambda F^{\rho\sigma}$ with coefficient $5508$.
Commuting covariant derivatives on $\AdS_4$ converts this term into precisely the missing contribution to $\gamma$, together with a term quartic in the graviphoton.
This cancellation would be lost in a reduction truncated at four derivatives.

For generic $W_7$ the Chern--Simons term is essential for the same cancellation.
In addition to shifting the vacuum charge by $\delta N$, it produces local graviphoton couplings.
One comes from the change $\Phi$ of the electric displacement at fixed Page charge and the other from the exact part of the four-form in the uplift.
Their sum gives the cubic dependence of $\alpha$ on $W_7$ required by \eqref{eq:W2-a0SE} and cancels the remaining term in $\gamma$.

The quartic couplings distinguish $S_D$ from other possible supersymmetric completions.
In particular the chiral invariant $\int\rmd^4\theta\,(\mathbb W^2)^2/X^2$ would contribute an independent coupling of two gravitons to two graviphotons.
We recover the $W^2F^2$ terms of $S_D$ with the normalization fixed by the quartic Weyl term.
There is no residual coupling of this form to be accounted for by the chiral invariant.
The four-photon couplings test all the eleven-dimensional classes, including $\mathcal L_{(1,6,0)}$, $\mathcal L_{(0,7,1)}$ and $\mathcal L_{(0,8,0)}$.
After including the quartic term generated in the calculation of $\gamma$, the terms with four, six and eight derivatives all agree with the supersymmetric prediction.

The same invariant also predicts interactions such as $W\!F^4$ and $W^2F^4$ which the quartic couplings alone cannot fix.
To test them we allow both chiralities of the Weyl tensor and the graviphoton to be nonzero.
A comparison at a fixed power of $F$ would miss an important effect.
When we integrate by parts, the commutator of two covariant derivatives introduces the Riemann tensor.
Its Ricci part contains the Maxwell stress tensor and hence generates two additional powers of $F$.
We therefore keep all the terms generated in this way and compare the two densities up to a single total derivative.

Parity further restricts the couplings that can appear in this comparison.
Under a reflection of the four-dimensional spacetime, with $A$ transforming as an ordinary one-form, both $\vol_4$ and $\star_4 F$ acquire a minus sign relative to their pullbacks.
Thus by \eqref{eq:W2-uplift} the reflection lifts to eleven-dimensional parity, which reverses the sign of $A_3$ (Section~\ref{sec:W1-classes}).
Since the reflection leaves the internal point fixed, the reduced density is parity even before any integration by parts.
This also holds for the contribution of $A_3\wedge X_8$.

For a regular Sasaki--Einstein manifold we thus obtain the local bosonic action through order $\lp^6$, modulo the leading equations of motion and total derivatives,
\begin{equation}\label{eq:4daction}
S_4=S_{2\partial}+(c_1-c_2)\,S_{W^2}+c_2\,S_\text{GB}-K\,S_D\,.
\end{equation}
Here $S_D$ includes its full dependence on the graviphoton.
The comparison extends through eight powers of the field strength, the highest power in the reduction.
To see why the same comparison suffices for different $X_7$, recall that the internal Weyl tensor is trace-free also with respect to the K\"ahler form.
It must occur at least twice to contribute, leaving room for at most four derivatives in four dimensions.
The dependence on the internal geometry beyond the overall volume is thus already accounted for by $a_0$ and $a_2$.
In particular, once the coefficient of $(W^+)^2(W^-)^2$ is fixed, we find no further independent coupling on shell.
We give the comparison and its limitations in Appendix~\ref{app:W2-Dterm}.

We have written the coefficients of the two BCHR invariants as $c_1-c_2$ and $c_2$ so that their combined contribution to $W^2$ is $c_1$.
The shift $\delta n$ of $1/(16\pi G_N)$ is included in $S_{2\partial}$.
Matching the coefficients of $W^2$ and of the volume term in \eqref{eq:W2-4dred} gives
\begin{equation}\label{eq:W2-4dcoeffs}
c_1=-a_2\,K\,,\qquad \frac{6\,\delta n}{L^2}+\frac{24\,c_2}{L^4}=-\frac{a_0\,K}{L^4}\,,
\end{equation}
with $a_0$ and $a_2$ as in \eqref{eq:W2-a0SE}.
Thus the reduction fixes $L^2\delta n+4c_2=-a_0K/6$.
Even for nonzero $F$, the on-shell actions $S_\text{GB}$ and $S_{W^2}$ differ by $24+F^2$ in units of $L=1$, four times the two-derivative action which multiplies $\delta n$ (Appendix~\ref{app:W2-reduction}).
We may, for example, set $c_2=0$, in which case $\delta n=-a_0K/(6L^2)$.
The choice $c_1=3c_2$ of \cite{2210_09318} gives the same on-shell observables.

We note that our reduction of the actions does not establish a consistent truncation of the corrected field equations.
In particular it leaves open whether the corrections source massive Kaluza--Klein modes.

\subsection{M2-brane partition functions at fixed chemical potential}\label{sec:holo-mu}

We now use \eqref{eq:4daction} to compute the first subleading correction to the sphere free energy and the supersymmetric indices of ABJM theory.
Following \cite{2505_21633,2607_06493}, we first fix the chemical potential $\mu$ conjugate to the M2-brane Page charge $N$.
At fixed $\mu$ the leading solution extremizes the action, so we can evaluate the correction on the two-derivative solution.

For a Euclidean filling with Euler characteristic $\chi$, the normalized two-derivative action fixes the leading relation between $\mu$ and $L$ \cite{2607_06493},
\begin{equation}\label{eq:W2-calF}
\mathcal F[F]=\frac1{(2\pi)^2}\int\star_4\Big(3+\frac18F_{\mu\nu}F^{\mu\nu}\Big)\,,\qquad\mu=\mathcal F\,\frac{L^3}{\lp^3}\,,
\end{equation}
where we set $L=1$ in the integral.
For the ABJM fillings considered below the integrated $D$-term vanishes.
The grand potential $\mathcal Z_\text{M2}=-I_\mu$ then takes the form
\begin{equation}\label{eq:W2-Zmu}
 \mathcal Z_\text{M2}(\mu)=\frac{\mathcal C}{3}\mu^3+\mathcal B\mu+\dots\,,
 \qquad \mathcal C=\frac{2\mathcal V}{\pi^2\mathcal F^2}\,.
\end{equation}
Combining the local terms in \eqref{eq:4daction} with the vacuum charge shift $\delta N$, we find
\begin{equation}\label{eq:W2-bmatch}
 \mathcal B=\mathcal B_{S^3}+\frac{\mathcal V a_2}{3456}\Big(\frac{\chi}{\mathcal F}-1\Big)\,,
 \qquad \mathcal B_{S^3}=\frac{\mathcal V a_0}{82944}+\delta N\,.
\end{equation}
Indeed, the two-derivative density and the Euler density integrate to $8\pi^2\mathcal F$ and $32\pi^2\chi$, respectively, including boundary terms.
Using \eqref{eq:W2-4dcoeffs}, the local correction to the grand potential is therefore
\[
 -\delta I_\mu^{\text{local}}
 =32\pi^2 K\Big[\frac{a_0}{24}\mathcal F+a_2(\chi-\mathcal F)\Big]\,,
 \qquad 32\pi^2 K=\frac{\mathcal V\mu}{3456\mathcal F}\,.
\]
The chemical potential couples to the Page charge $N$, whereas differentiating the local grand potential with respect to $\mu$ gives the electric displacement at infinity, $N-\delta N$.
The difference $\delta N$ is independent of $\mu$ and hence contributes $+\mu\,\delta N$ to $\mathcal Z_\text{M2}$.
We compute it by integrating the four-form equation of motion over a transverse eight-manifold $Y$ asymptotic to the cone over $X_7$.
The curvature contribution is $-\int_Y X_8$, with an additional contribution from internal flux when present, as in \eqref{eq:W2-chibnd}.

For Euclidean $\AdS_4$ we have $\mathcal F=\chi=1$ and $W=F=0$.
On $S^7/\mathbb Z_k$ we have $\mathcal V=1/k$, $a_0=31104$ and $a_2=3456$.
The curvature of $\mathbb C^4/\mathbb Z_k$ shifts the charge by $\delta N=(k-1/k)/24$ \cite{0902_1743,0906_2390}, so
\begin{equation}\label{eq:W2-bvalues}
 \mathcal B_{S^3}=\frac{3}{8k}+\frac{1}{24}\Big(k-\frac1k\Big)
 =\frac{k}{24}+\frac1{3k}\,.
\end{equation}
Together with $\mathcal V a_2/3456=1/k$, this reproduces the two constants inferred from the squashed-sphere partition function in \cite{2607_06493}.

To obtain the free energy at fixed rank we extremize $N\mu-\mathcal Z_\text{M2}(\mu)$.
Using $\mathcal C=2/(\pi^2 k)$ and $\mathcal C\mu^2=N-\mathcal B_{S^3}$ to this order, we find
\[
 F_{S^3}=\frac{\pi\sqrt{2k}}{3}\left[N^{3/2}
 -\left(\frac{k}{16}+\frac1{2k}\right)N^{1/2}\right]+O(\log N)\,,
\]
in agreement with the large-$N$ expansion of the ABJM Airy function \cite{1007_3837,1106_4631,1110_4066}.
Obtaining the full Airy function from gravity would also require the measure of \cite{2607_06493} and the conjecture that the perturbative grand potential truncates to \eqref{eq:W2-Zmu} up to a constant \cite{2505_21633,2607_06493}.

At fixed $k$ the charge shift cancels in $\mathcal B-\mathcal B_{S^3}$, so changing the filling isolates the Weyl-squared coupling.
For the squashed sphere \cite{1110_6400,1111_6930} the Weyl tensor and graviphoton are anti-self-dual, and \eqref{eq:W2-LD} vanishes pointwise.
For the supersymmetric Kerr--Newman and Reissner--Nordstr\"om fillings of the superconformal and topologically twisted indices the density is generally nonzero, but its integral vanishes.
Substituting $\mathcal F$ and $\chi$ from \cite{2006_09390,2106_04581} into \eqref{eq:W2-bmatch} gives
\begin{equation}\label{eq:W2-BCsaddles}
\begin{array}{@{}r@{\quad}l@{\qquad}l@{\qquad}l@{}}
S^3_b: & \mathcal F_\text{TN}=\tfrac14\big(b+b^{-1}\big)^2\,, & \chi_\text{TN}=1\,, &
\mathcal B=\dfrac k{24}-\dfrac2{3k}+\dfrac4{k\,(b+b^{-1})^2}\,,\\[10pt]
S^1\times_\omega S^2: & \mathcal F_\text{KN}=\dfrac{(\omega+1)^2}{2\omega}\,, & \chi_\text{KN}=2\,, &
\mathcal B=\dfrac k{24}-\dfrac2{3k}+\dfrac{4\,\omega}{k\,(\omega+1)^2}\,,\\[10pt]
S^1\times\Sigma_{\mathfrak g}: & \mathcal F_\text{RN}=1-\mathfrak g\,, & \chi_\text{RN}=2(1-\mathfrak g)\,, &
\mathcal B=\dfrac k{24}+\dfrac4{3k}\,,
\end{array}
\end{equation}
with $b$ the squashing parameter, $\omega$ the rotation parameter of the Kerr--Newman solution and $\mathfrak g\neq1$ the genus of the Riemann surface.
At $b=1$ we recover \eqref{eq:W2-bvalues}, while $\partial_b^2\mathcal B|_{b=1}=-2/k$ probes the Weyl-squared coupling through the stress-tensor two-point function \cite{1711_07343,2102_05643}.
The twisted index has $\chi/\mathcal F=2$ for every $\mathfrak g\ne1$.

For general parameters the field theory comparison uses conjectured all-orders expressions \cite{1102_4716,2210_09318,2210_15326,1504_03698,Hristov:2021qsw,Hristov:2022plc,Hristov:2022lcw}.
They have been confirmed on the squashed sphere at $b^2=3$ \cite{1601_02728} and with masses on a two-parameter slice \cite{2411_07334}.
For the twisted index they are supported by high-precision numerics \cite{2210_09318}.

Direct evaluation of the eleven-dimensional action on the uplifts reproduces \eqref{eq:W2-BCsaddles} with relative errors between $10^{-5}$ and $10^{-4}$ (Appendix~\ref{app:W2-tests}).
In particular, two Romans solutions with the same boundary give the same twisted index only when we include the Chern--Simons contributions beyond the vacuum charge shift.
The vanishing of the integrated $D$-term on the squashed sphere is consistent with the fourth squashing derivative in \cite{2102_05643}.
The stress-tensor four-point function still probes the coefficient of $(W^+)^2(W^-)^2$ through its $R^4$ contact term \cite{1711_07343,1804_00949,1906_07195}.
On non-supersymmetric black holes the $D$-term generally contributes at the same order as the BCHR invariants (Section~\ref{sec:bh}).

To obtain the entropy at fixed $N$ we further Legendre transform the index with respect to the potentials conjugate to the black-hole charges.
At first order we evaluate the correction at the leading saddle.
For supersymmetric Kerr--Newman--$\AdS_4$ black holes \cite{hepth9808097} we checked the result against the eleven-dimensional entropy function at three rotations (Appendix~\ref{app:W2-tests}).
For the universal twist \cite{1707_04257} the horizon contribution to $\mathcal B$ is $11/(8k)$, including the exact part of $A_3\wedge X_8$ and the $\Phi$ density.
Adding $\delta N$ once gives $k/24+4/(3k)$, as in \eqref{eq:W2-BCsaddles} \cite{2210_09318}.

\phantomsection\label{sec:holo-SE}%
For a regular $X_7$ the round-sphere calculation requires only $a_0$, $\mathcal V$ and the charge shift.
On a Calabi--Yau fourfold $Y$ asymptotic to the cone over $X_7$, the latter is \cite{0902_1743}
\begin{equation}\label{eq:W2-chibnd}
\delta N=\frac{\chi(Y)-\chi_\text{bnd}}{24}-\frac12\int_Y\frac{G_4\wedge G_4}{(2\pi\lp)^6}\,,\qquad
\chi_\text{bnd}=\frac1{\Vol(S^7)}\int_{X_7}\Big[1+\frac{L^4W_7^2}{12}+\frac{L^6L_3(W_7)}{36}\Big]\,,
\end{equation}
where $\chi_\text{bnd}$ is the contribution of the conical end to the Euler characteristic (Appendix~\ref{app:W2-SE}).
For the round quotient the orbifold Euler number is $k$, $\chi_\text{bnd}=1/k$ and the flux vanishes.
For $G_4=0$ on $Y$, combining \eqref{eq:W2-a0SE} and \eqref{eq:W2-bmatch} gives
\begin{equation}\label{eq:W2-bSE}
\mathcal B=\frac{\chi(Y)}{24}+\frac1{\Vol(S^7)}\int_{X_7}\Big[\frac13-\frac{L^4W_7^2}{72}
-\frac{L^6L_3(W_7)}{216}\Big]\,,
\end{equation}
while $\mathcal V a_2/3456=\mathcal V\big(1+L^4W_7^2/72\big)$.
The first term of $\mathcal B$ is topological, and the integrand of the second combines the local terms of the eight-derivative action with the boundary term of $A_3\wedge X_8$.

\begin{table}[t]
\centering\small
\renewcommand{\arraystretch}{1.3}
\setlength{\tabcolsep}{4.5pt}
\begin{tabular}{@{}lccrrrcccccc@{}}
\toprule
$X_7$ & $\mathcal V$ & $W_7^2$ & $L_3(W_7)$ & $a_0$ & $a_2$ & $\frac{\mathcal V a_2}{3456}$ &
$\frac{\mathcal V a_0}{82944}$ & $\chi_\text{bnd}$ & $\chi(Y)$ & $\delta N$ & $\mathcal B$\\
\midrule
$S^7$ & $1$ & $0$ & $0$ & $31104$ & $3456$ & $1$ & $\frac38$ & $1$ & $1$ & $0$ & $\frac38$\\
$V^{5,2}$ & $\frac{81}{128}$ & $\frac{40}3$ & $-\frac{160}3$ & $34944$ & $4096$ & $\frac34$ & $\frac{273}{1024}$ &
$\frac{51}{128}$ & $2$ & $\frac{205}{3072}$ & $\frac13$\\
$Q^{1,1,1}$ & $\frac38$ & $24$ & $96$ & $-17280$ & $4608$ & $\frac12$ & $-\frac5{64}$ & $\frac{17}8$ & $4$ &
$\frac5{64}$ & $0$\\
$M^{1,1,1}$ & $\frac{27}{128}$ & $\frac{40}3$ & $32$ & $10368$ & $4096$ & $\frac14$ & $\frac{27}{1024}$ &
$\frac{81}{128}$ & $6$ & $\frac{229}{1024}$ & $\frac14$\\
$N^{0,1,0}$ & $\frac38$ & $24$ & $0$ & $10368$ & $4608$ & $\frac12$ & $\frac3{64}$ & $\frac98$ & $3$ &
$\frac7{192}$ & $\frac1{12}$\\
\bottomrule
\end{tabular}
\caption{The four-dimensional effective action and the constants of the partition function at fixed $\mu$ on
AdS$_4\times X_7$ for homogeneous Sasaki--Einstein manifolds, with $L=1$ and in the normalization of
\eqref{eq:W2-4dred}. Here $\mathcal V=\Vol(X_7)/\Vol(S^7)$, $W_7^2$ and $L_3(W_7)$ are the quadratic and
cubic invariants of the Weyl tensor of $X_7$, $a_0$ and $a_2$ are given in \eqref{eq:W2-a0SE},
$\mathcal V a_2/3456$ multiplies $\chi/\mathcal F-1$ in \eqref{eq:W2-bmatch}, and $\mathcal V a_0/82944$ is the
contribution of the local terms to $\mathcal B$. The charge shift $\delta N$ of \eqref{eq:W2-chibnd} is evaluated on
the Calabi--Yau manifolds $Y$ given in the text, with $G_4=0$ on $Y$ except for $N^{0,1,0}$, where $\delta N$ includes
the contribution $-\frac1{24}$ of the flux $x=\pm\frac16$ described in the text. In every row
$\mathcal C=2\mathcal V/\pi^2$.}
\label{tab:W2-SE7}
\end{table}

Table~\ref{tab:W2-SE7} lists these quantities for the round sphere and for the homogeneous manifolds $V^{5,2}$, $Q^{1,1,1}$, $M^{1,1,1}$ and $N^{0,1,0}$, whose curvature we computed from their description as coset spaces.
The Calabi--Yau fillings $Y$ are listed in Appendix~\ref{app:W2-SE}.
For $V^{5,2}$ we find $\mathcal B=\frac13$, the value conjectured from the matrix model of the dual Chern--Simons-matter theory \cite{2405_00845,2502_04606} (see also \cite{2609_31829}).
For $Q^{1,1,1}$ the local contribution $-5/64$ cancels the charge shift $5/64$ exactly.
Thus $\mathcal B=0$, in agreement with the quantum curve \cite{2603_19159} and in conflict with the earlier conjecture $\mathcal B=1/6$ \cite{2405_00845}.
For $M^{1,1,1}$ our prediction $\mathcal B=1/4$ agrees with the geometric conjecture of \cite{2603_19159} (Appendix~\ref{app:W2-SE}).

For $N^{0,1,0}$ the filling $T^*\mathbb{CP}^2$ does not admit $G_4=0$: flux quantization \cite{hepth9609122} requires a normalizable flux through the zero section, labelled by $x\in\frac16+\frac13\mathbb Z$, which carries M2-brane charge $\frac32x^2$ (Appendix~\ref{app:W2-SE}).
For $x=\pm\frac16$ this gives $\mathcal B=\frac1{12}$, while without the flux one would find $\frac18$.
The proposed dual is the $\mathcal N=3$ theory $U(N)_1\times U(N)_{-1}$ with a single fundamental hypermultiplet on one node \cite{0903_1730,0903_2175,0903_2194,1102_4273}.
Its sphere partition function admits an ideal Fermi gas description \cite{1110_4066}.
The assignment of the two equal-rank theories to $x\equiv\pm\frac16$ also follows from the brane construction if fractional branes shift the torsion class additively and nontrivially and parity exchanges the two theories (Appendix~\ref{app:W2-SE}).
This argument leaves the sign undetermined.

The values $\mathcal V a_2/3456=\frac34$ and $\frac12$ for $V^{5,2}$ and $Q^{1,1,1}$ agree with those extracted from the topologically twisted and superconformal indices of the dual $\mathcal N=2$ Chern--Simons-matter theories \cite{2304_01734,2407_13177}, for $Q^{1,1,1}$ once the round-sphere constant of \cite{2603_19159} is used.
For these spaces a direct calculation of the twisted index still requires the graviphoton dependence of the M2-brane charge and, when several fillings exist, a prescription for choosing $Y$.

For use in the next subsection we also give the result in terms of the constant and Weyl-squared couplings $\xi_0$ and $\xi_2$ defined in \eqref{eq:W3-reduced}.
For vacua admitting the reduction \eqref{eq:4daction}, the local contributions are
\begin{equation}\label{eq:W2-xib}
 \mathcal B_{S^3}-\delta N=\tfrac19 N\xi_0\,,\qquad
 \frac{\mathcal V a_2}{3456}=\tfrac83 N\xi_2\,.
\end{equation}

\subsection{Deformations of ABJM theory}\label{sec:holo-def}

The minimal truncation keeps the internal metric fixed apart from the fibration by the graviphoton.
We now allow the scalars dual to mass operators to vary.
Their uplift deforms the internal metric and introduces internal components of $G_4$ which depend on position.
The resulting gradients probe new combinations of the $\mathcal L_{(a,b,c)}$.

We consider two uses of the sphere partition function at $k=1$.
A real mass is a continuous source on the sphere, and derivatives with respect to it measure integrated correlation functions of the ABJM theory.
A superpotential deformation instead drives the theory to another conformal fixed point.
Both are described in field theory by the ABJM theory with general R-charges $\Delta_a$ of its four bifundamental fields, with $\sum_a\Delta_a=2$, whose $S^3_b$ partition function was conjectured in \cite{2210_09318} (see also \cite{Hristov:2022lcw,2502_04606}) to be an Airy function with
\begin{equation}\label{eq:W2-BDelta}
\begin{aligned}
\mathcal C&=\frac1{8\pi^2k\,\Delta_1\Delta_2\Delta_3\Delta_4\,\mathcal F_\text{TN}^2}\,,\\
\mathcal B&=\frac k{24}-\frac1{12k}\sum_a\frac1{\Delta_a}
+\frac{1-\frac14\sum_a\Delta_a^2}{12\,k\,\Delta_1\Delta_2\Delta_3\Delta_4\,\mathcal F_\text{TN}}\,,
\end{aligned}
\end{equation}
with $\mathcal F_\text{TN}$ as in \eqref{eq:W2-BCsaddles}.
For $\Delta_a=\frac12$ this is \eqref{eq:W2-BCsaddles}.
The squashing dependence in \eqref{eq:W2-BDelta} was inferred in \cite{2210_09318} using four-dimensional four-derivative supergravity.
Agreement with the coefficient of $1/\mathcal F_\text{TN}$ therefore provides a consistency check.

For the continuous deformation we set $b=1$ and use the parameters $(c_1,c_2,c_3)$ of the Euclidean solutions of \cite{1302_7310}.
We work with the analytic continuation in which the $\Delta_a$ are real.
Let $J$ be the ratio of the leading sphere free energy to its value at zero mass.
Since $16\prod_a\Delta_a=J^2$, the correction at fixed rank is
\[
 \frac{\delta F_{S^3}}{\sqrt{N/2}}=-\pi J\mathcal B\,.
\]
The factor $J$ is important when comparing coefficients at different orders in the mass.

On the $\mathcal N=4$ slice $(c,0,0)$ the four-dimensional metric remains Euclidean AdS$_4$, $J=1-c^2$ and the R-charges are $\big(\frac{1+c}2,\frac{1+c}2,\frac{1-c}2,\frac{1-c}2\big)$.
Here the Fermi gas derivation of the Airy function \cite{1512_02862} gives an independent prediction,
\begin{equation}\label{eq:W2-Bmass}
(1-c^2)\,\mathcal B(c)=\frac{1-c^2}{24}+\frac{1+c^2}{3\,(1-c^2)}\,.
\end{equation}
Every even power starting at $c^4$ thus has coefficient $2/3$.
On this slice the reflections of the three round three-spheres in the uplift imply $X_8=0$.
The comparison therefore tests the local action alone.
We reproduce the predicted coefficients at fourth, sixth and eighth order, despite cancellations of seven orders of magnitude among the individual contributions (Appendix~\ref{app:W2-tests}).

Turning on a second independent mass removes the reflection symmetry used above.
Consider the line $(c,c,0)$ in the parameters of \cite{1302_7310}.
Here $J=(1-c^2)^2$ and the four R-charges are $\tfrac12\big((1+c)^2,1-c^2,1-c^2,(1-c)^2\big)$.
The conjecture \eqref{eq:W2-BDelta} gives
\[
 J\mathcal B=\frac{c^4-2c^2-23}{24}+\frac{4}{3(1-c^2)}\,.
\]
In particular the sixth and eighth orders now test a coefficient twice as large as on the first slice.
The sixth-order bulk result agrees at the level of two per cent.
On this line $X_8$ is nonzero locally.
The available eighth-order integration does not resolve the sign of the Chern--Simons contribution.

The scalars that the real masses source belong, with the massless graviton, to the four-dimensional $\mathcal N=8$ supergravity multiplet, dual to the stress-tensor multiplet of the ABJM theory at $k=1$.
Including the shift of the Freund--Rubin vacuum, we find that the first-order mass shifts vanish within numerical precision for the seventy scalars and for the spin-two modes with $\ell=0,\ldots,4$, including the massless graviton and massive modes in half-BPS multiplets (Appendix~\ref{app:W2-tests}).

We now turn to the infrared fixed points reached by adding a superpotential of degree $p$ in one bifundamental field \cite{1207_3082}.
For $p=2$ the resulting $\mathcal N=2$ theory, mABJM, has $SU(3)\times U(1)_R$ symmetry and R-charges $(1,\tfrac13,\tfrac13,\tfrac13)$ \cite{0809_3773,1103_1181}.
Its dual is the Corrado--Pilch--Warner (CPW) vacuum \cite{hepth0107220}.
For $p=3$ the superpotential fixes the first charge to $2/3$ and $SU(3)$ symmetry fixes the remaining three to $4/9$ in the absence of accidental symmetries.
The dual GMPS solution is known numerically \cite{1207_3082} (see also \cite{Halmagyi:2012ic}).

Localization relates the sphere partition function at each fixed point to that of ABJM theory evaluated at the allowed R-charges \cite{1012_3210,1103_1181}.
Using the proposed Airy constants \eqref{eq:W2-BDelta} at these charges is a separate step.
On the gravity side the graviphoton gauges the superconformal R-symmetry.
We assume that the coefficient of $1/\mathcal F_\text{TN}$ is still $\tfrac83 N\xi_2$ as in \eqref{eq:W2-bmatch} and \eqref{eq:W2-xib}, although we have not performed the full minimal reduction for these warped vacua.

For mABJM, \eqref{eq:W2-BDelta} gives $\mathcal C=27/(8\pi^2)$ and $\mathcal B=17/24$ at $b=1$.
There is an independent determination of $\mathcal B$ in this example.
At $k=1$ the mirror description is the ADHM theory with one flavour.
At the mABJM point its Fermi gas is described by the quantized mirror curve of local $\mathbb{CP}^2$ at $\hbar=2\pi/3$ \cite{2609_31829}.
The Airy constants of eq.~(5.12) of \cite{1503_07883} give the same $17/24$.
For the coefficient of $1/\mathcal F_\text{TN}$ we have only the prediction of \eqref{eq:W2-BDelta}, namely $3/2$ compared with $1$ for ABJM at $k=1$.
The Weyl-squared term on the CPW vacuum gives precisely $\tfrac83 N\xi_2=3/2$.
The local terms alone fall short of $\mathcal B$ by $0.06\%$, about three hundred times the numerical uncertainty.

For the GMPS cubic point, evaluating \eqref{eq:W2-BDelta} at the superconformal R-charges gives $\mathcal B=157/384$ at $b=1$ and a coefficient $135/128$ for $1/\mathcal F_\text{TN}$ (see also \cite{2607_07255,2609_31829}).
The Weyl-squared term again reproduces this coefficient, but here the local terms slightly overshoot the proposed $\mathcal B$.

In both cases the deformation changes the integral of $Y_7$ and hence the coefficient of $\mu$ in the grand potential.
The transgression term measures this change by integrating $X_8=\rmd Y_7$ over the interpolating cylinder (Appendix~\ref{app:W2-transgression}).
The boundary metrics enter this integral, and the combination of curvature traces in \eqref{eq:X8} has no definite sign.
With the same orientation it raises $\mathcal B$ for CPW and lowers it for GMPS, compensating the respective deficit and excess.
For GMPS the correction is about twenty times smaller in magnitude and only twice the quadrature uncertainty of the local terms.
The agreement for GMPS thus supports the conjectured use of \eqref{eq:W2-BDelta} at these R-charges.
For ABJM, mABJM and the cubic point the values of $\mathcal B$ coincide with the predictions of equivariant localization \cite{2607_07255,2609_31829}.
That approach uses a conjecture about the local terms and displays only the Chern--Simons couplings explicitly.
In the direct evaluation on the two deformed vacua the local terms give a finite contribution after cancellations of about seven orders of magnitude.

\subsection{AdS\texorpdfstring{$_7\times S^4$}{7 x S4} and the \texorpdfstring{$(2,0)$}{(2,0)} theory}\label{sec:holo-ads7}

For $N$ coincident M5-branes the flux is magnetic.
Fixing its integral over $S^4$ selects the $(2,0)$ theory of type $A_{N-1}$, so the comparison with field theory requires no Laplace transform.
The Weyl anomalies $a$ and $c$ of this theory are known exactly in $N$.
Their terms linear in $N$ give two tests of the action on AdS$_7\times S^4$ \cite{hepth9711200}.
With $G_4=3L^3\vol(S^4)$ on the four-sphere of radius $L$, flux quantization gives $L^3=\pi N\lp^3$, and the eight-derivative action, of relative order $\lp^6/L^6\sim N^{-2}$, contributes at order $N$ to quantities whose leading term is of order $N^3$.

The product formula \eqref{eq:W2-FRdensity} applies with $\varrho=+1/(4L^2)$, the four-dimensional factor being the round $S^4$ of radius $L$, with $W_4=0$, and the seven-dimensional factor an Einstein metric of radius $2L$, which is AdS$_7$ on the vacuum and may be any Einstein metric with the same cosmological constant away from it.
The eight-derivative density is then
\begin{equation}\label{eq:W2-ads7density}
\mathcal L_8\big|_{M_7\times S^4}=31104\,L^{-8}-864\,L^{-4}\,W^2+288\,L^{-2}\,L_3(W)+t_8t_8W^4\,,
\end{equation}
where $W$ is the Weyl tensor of the seven-dimensional metric, and the expression is exact in $W$, since the action contains at most four Riemann tensors.
The coupling $A_3\wedge X_8$ does not contribute to it, since on the product of an Einstein seven-manifold with the round four-sphere $X_8$ vanishes pointwise: the Pontryagin forms of the round sphere vanish, and an eight-form built from the curvature of the seven-dimensional factor alone vanishes identically.
Integrated over $S^4$, \eqref{eq:W2-ads7density} gives the reduced action \eqref{eq:W3-reduced} of Einstein metrics in seven dimensions, whose coefficients $\xi_0,\dots,\xi_4$ are listed in Table~\ref{tab:W3-reduced}, with the conversion between the two normalizations given below \eqref{eq:W3-reduced}.
The pure-curvature invariant $\JM$ by itself would give $a_2=378$ (Table~\ref{tab:W2-FR}), with the wrong sign, so that on this background the couplings with $G_4$ determine the Weyl-squared term.

The four terms of \eqref{eq:W2-ads7density} enter the observables of the $(2,0)$ theory differently.
On the vacuum only the constant survives, and since it multiplies the volume it rescales the two-derivative on-shell action, and with it every quantity that two-derivative gravity determines, by the factor $1-\xi_0/12$ (Section~\ref{sec:W3-method}), which is the whole correction to $a$.
The anomaly $c$ of \eqref{eq:W2-ac20} below is fixed by $C_T$, which follows from the action to second order in the fluctuation of the metric around AdS$_7$, and this the Weyl-squared term reaches while the cubic and quartic terms do not, so that $a$ and $C_T$ are determined by $\xi_0$ and $\xi_2$ alone.
The cubic term first enters the stress-tensor three-point function, which determines the two type-B anomaly coefficients left free by $C_T$.
The $(2,0)$ Ward identities \cite{Cordova:2019wns} imply $c_1=4c_2=-12c_3$ in the conventions of \cite{1510_02685}.
At first order, this relation on the Einstein restriction \eqref{eq:W3-reduced} requires (Appendix~\ref{app:W2-ads7})
\begin{equation}\label{eq:W2-xi3}
\xi_3=-\tfrac13\xi_2\qquad\text{(unit AdS radius)}\,.
\end{equation}
The eleven-dimensional values $N^2\xi_2=-\frac3{256}$ and $N^2\xi_3=\frac1{256}$ satisfy this relation independently of the tests of $a$ and $C_T$.
The cubic term receives contributions from $\JM$ and $G^2R^3$, while $\xi_2$ also receives $G^4R^2$ (Table~\ref{tab:W2-FR}), so this checks the six-field couplings against the lower-field ones.
The quartic term first contributes at four stress tensors and enters none of the Weyl anomaly coefficients.
The action we have derived is that of neutral configurations, in which the metric varies and the four-form keeps its vacuum value: the terms of a seven-dimensional action with the $SO(5)$ gauge fields and the scalars of the truncation on $S^4$ are not determined here, apart from the kinetic term of the gauge fields tested below.

In the normalization in which a free tensor multiplet has $a=c=1$, the Weyl anomalies of the $(2,0)$ theory of type $A_{N-1}$, which follow from its anomaly polynomial \cite{hepth9803205,hepth9808060}, are
\begin{equation}\label{eq:W2-ac20}
a=\frac{16}7N^3-\frac97N-1\,,\qquad c=4N^3-3N-1\,,
\end{equation}
where $a$ was obtained in \cite{1506_03807} and $c$ in \cite{1404_1079,1510_02685}.
The terms of order $N^3$ follow from two-derivative supergravity on AdS$_7\times S^4$ \cite{hepth0001041}, the constant term is the contribution of the decoupled free tensor multiplet and lies beyond the order considered here, and the terms of order $N$ were anticipated to come from the eight-derivative action in \cite{hepth0005072,1510_02685}.
With $N^2\xi_0=\frac{27}4$ the constant gives $\delta a/a=\delta c/c=-\frac9{16}N^{-2}$, which is $-\frac97N$ in $a$ and $-\frac94N$ in $c$, and it therefore accounts for the whole order-$N$ term of $a$.
The Weyl-squared coefficient supplies the remaining $-\frac34N$ of $c$, a relative correction $-\frac3{16}N^{-2}$, so that the action reproduces both order-$N$ terms of \eqref{eq:W2-ac20} (Appendix~\ref{app:W2-ads7}).
The agreement for $a$ is not independent of the M2-brane test of Section~\ref{sec:holo-mu}: both measure the constant $a_0$, which is the same number on the two vacua, class by class, and in which $\mathcal L_{(1,6,0)}$ and $\mathcal L_{(0,8,0)}$ cancel over many orders of magnitude (Table~\ref{tab:W2-FR}).
The Weyl-squared coefficient, on the other hand, receives contributions only from the classes with at least two Riemann tensors, which have at most six fields (Appendix~\ref{app:W3-reduced}), and on AdS$_7$ it tests them in a combination different from that of AdS$_4$.

The anomalies are properties of the vacuum and of the fluctuations of the metric, and the dual theory fixes further protected quantities that involve the fluctuations of $G_4$ and of the gauge fields, and therefore combinations of couplings that \eqref{eq:W2-ads7density} does not contain.
The $SO(5)$ R-symmetry currents sit in the stress-tensor multiplet, and their two-point coefficient $C_J$ is proportional to $c$ \cite{1404_1079}, which is the six-dimensional counterpart of the condition \eqref{eq:W2-C1} on AdS$_4$.
In the bulk $C_J$ is the coefficient of the kinetic term of the $SO(5)$ gauge fields, and evaluating the action with a gauge field in the Cartan subalgebra of $SO(5)$ switched on we find the correction of order $N$ that the proportionality to $c$ requires.

The half-BPS scalars in the representation $[n,0]$ of $SO(5)$, of protected dimension $2n$, are dual to Kaluza--Klein scalars on $S^4$, with the $n=2$ mode dual to the superconformal primary of the stress-tensor multiplet.
Including the shift of the vacuum, we find vanishing first-order mass shifts within numerical precision for $n=2,3,4$ and for the spin-two modes with $\ell=0,\ldots,4$, which include the massless graviton and massive modes in half-BPS multiplets (Appendix~\ref{app:W2-ads7}).

The supersymmetric rotating and charged black holes in AdS$_7$ test the action away from the vacuum, on geometries with rotation and with the $SO(5)$ gauge fields switched on, where the cubic and quartic Weyl terms and $A_3\wedge X_8$ all contribute.
Their entropy follows from the superconformal index of the $(2,0)$ theory on $S^1\times S^5$, which in a Cardy-like limit of small rotation parameter $\omega$ is governed by the anomaly polynomial \cite{1907_12582,2112_13445}.
Its term of order $N^3$ accounts for the entropy of the two-derivative black holes \cite{1810_12067,1803_07568}, and the term of order $N$ follows from the equivariant integral of the anomaly polynomial \cite{1907_12582}, whose term linear in $N$ is supplied in the bulk by $A_3\wedge X_8$ \cite{hepth9808060}.
The leading Cardy terms are established, while beyond them the equivariant formula is conjectural, though supported by an all-orders Cardy formula \cite{2112_13445}, by an exact formula for the index \cite{2612_04212,2612_04211} and by the localization of $A_3\wedge X_8$ \cite{2607_07621}, all of which give the coefficient $-\frac5{32}$ of the term linear in $\omega$.

We have evaluated the eight-derivative action on the uplifted near-horizon geometry of the supersymmetric black holes of \cite{2307_06364} with equal rotations and equal charges, using Sen's entropy function \cite{hepth0506177,hepth0606244}, which at first order gives the correction to the entropy at fixed charges from the near-horizon geometry alone.
We compare $\delta S/N$ at fixed $(J,Q)$ with $-\mathrm{Re}(I_N/N)$, where $I_N$ is the order-$N$ term of the action for the index at the leading saddle.

The comparison requires a common choice of the zero of angular momentum.
In the field theory the vacuum is a singlet, whereas the seven-dimensional gravitational Chern--Simons term assigns global AdS$_7$ a nonzero Kaluza--Klein charge along the Hopf circle.
For equal rotations the same generator acts on every solution.
The difference between the two charges is therefore a constant fixed on the vacuum, of magnitude $N/64$ (Appendix~\ref{app:W2-ads7}).
With the relative orientation used in the entropy comparison the subtraction adds $+\mathrm{Re}\,\omega^*/64$ to $\delta S/N$.
It changes the coefficient of $\omega$ in the index convention from $-9/64$ to $-5/32$.

The discrepancy in the black-hole entropy led us to compute this vacuum contribution.
After the subtraction the absolute residuals in $\delta S/N$ are $3\times10^{-6}$ and $8\times10^{-6}$ at the two points we tested.
The numerical uncertainty at the second point is of order $10^{-4}$.
The result supports the equivariant formula beyond the leading Cardy terms, subject to the identification of the charge conventions.

\subsection{Wrapped M5-branes and four-dimensional anomalies}\label{sec:holo-M5}

On $\AdS_7\times S^4$ the four-form is parallel, and none of the terms containing $\nabla G_4$ enter the comparison with anomalies.
Wrapping the M5-branes on a Riemann surface changes this property while preserving enough supersymmetry to determine the anomalies exactly.
In the solutions of Bah, Beem, Bobev and Wecht (BBBW) \cite{1112_5487,1203_0303} the four-sphere is squashed and fibred over the surface.
The warp factor and the flux vary over the resulting six-manifold.
Varying the twist changes both profiles and hence the relative contributions of the different $\mathcal L_{(a,b,c)}$.
The family includes the two solutions of Maldacena and N\'u\~nez \cite{hepth0007018}.

Let $\mathcal C_{\mathfrak g}$ be a Riemann surface of genus $\mathfrak g>1$ holomorphically embedded in a Calabi--Yau threefold whose normal bundle splits into two line bundles, $\mathcal L_1\oplus\mathcal L_2\to\mathcal C_{\mathfrak g}$.
The Calabi--Yau condition requires $\mathcal L_1\otimes\mathcal L_2=K_{\mathcal C_{\mathfrak g}}$, so that the degrees $p$ and $q$ of the two line bundles satisfy $p+q=2\mathfrak g-2$, and following \cite{1203_0303} we write
\begin{equation}\label{eq:W2-pq}
p=(1+z)(\mathfrak g-1)\,,\qquad q=(1-z)(\mathfrak g-1)\,,
\end{equation}
where the twist parameter $z$ is rational, with $z(\mathfrak g-1)\in\mathbb Z$ (eqs.~(2.12) and (2.13) of \cite{1203_0303}), and $z\to-z$ exchanges the two line bundles.
The $(2,0)$ theory on $\mathcal C_{\mathfrak g}$ with this twist preserves four supercharges and two abelian symmetries, which rotate the fibres of the two line bundles and of which the symmetric combination is an R-symmetry and the antisymmetric one a flavour symmetry, and it flows to a four-dimensional $\mathcal N=1$ superconformal theory.
The degrees determine the line bundles only up to flat connections, which are moduli of the construction \cite{1203_0303}, and we refer to the standard choices in which these flat twists are switched off.
At $z=0$ the two bundles then coincide with one square root of the canonical bundle and give the $\mathcal N=1$ theory of Maldacena and N\'u\~nez.
At $|z|=1$ the bundle of degree zero is trivial, the threefold is locally $\mathbb C\times T^*\mathcal C_{\mathfrak g}$ and the theory is their $\mathcal N=2$ theory \cite{hepth0007018}, a theory of class $\mathcal S$ \cite{0904_2715,0904_4466}.
For other values of $z$ the theories are new $\mathcal N=1$ theories \cite{1112_5487,1203_0303}.

The central charges follow from integrating the anomaly polynomial of the $(2,0)$ theory over $\mathcal C_{\mathfrak g}$ and maximizing the trial central charge $a$, and they are exact in $N$ (eq.~(2.20) of \cite{1203_0303}), under the assumption, made there, that no accidental symmetry appears along the flow.
At large $N$ they are proportional to $\mathfrak g-1$, and we define their expansions through order $N$ by
\begin{equation}\label{eq:W2-acN}
a=(\mathfrak g-1)\big(a^{(3)}N^3+a^{(1)}N+O(N^0)\big)\,,\qquad
c=(\mathfrak g-1)\big(a^{(3)}N^3+c^{(1)}N+O(N^0)\big)\,,
\end{equation}
with the same leading coefficient in both, as for any theory with a dual described by two-derivative gravity.
The coefficients are irrational functions of $z$, given in \eqref{eq:W2-bbbwcoeffs} and, for the five twists that we consider, in Table~\ref{tab:W3-bbbw-full} (Appendix~\ref{app:W2-M5}).

On the gravity side the twisted compactification is described by the truncation of seven-dimensional maximal gauged supergravity to the metric, two abelian gauge fields in the Cartan subalgebra of $SO(5)$ and two scalars that squash the four-sphere, which lifts to eleven dimensions \cite{hepth9903214}.
For every $z$ BBBW found an AdS$_5\times\mathcal C_{\mathfrak g}$ solution with constant scalars and with the gauge fields equal to the connections on $\mathcal L_1$ and $\mathcal L_2$ \cite{1203_0303}.
Its uplift is a warped product AdS$_5\times M_6(z)$, in which $M_6(z)$ is a squashed four-sphere fibred over $\mathcal C_{\mathfrak g}$ and the four-form has components along the fibre and components with two legs along $\mathcal C_{\mathfrak g}$, all of which vary over the four-sphere (Section~4.1 of \cite{1203_0303}).
The two-derivative action reproduces $a^{(3)}$ (eq.~(4.7) of \cite{1203_0303}), and since minimal five-dimensional gauged supergravity is a consistent truncation on every such solution \cite{0707_2315}, the uplift of any Einstein metric $g_5$ with the cosmological constant of AdS$_5$ solves the eleven-dimensional equations of motion.

As on AdS$_7\times S^4$, the vacuum and the uplifts of Einstein metrics isolate the two lowest terms of the reduced action.
On the uplift of an Einstein metric $g_5$ with the graviphoton switched off, the density of the local terms is a polynomial in the Weyl tensor $W$ of $g_5$, which gives the reduced action \eqref{eq:W3-reduced} with $d=5$, where the cubic term vanishes identically, and its constant $\xi_0$ and Weyl-squared coefficient $\xi_2$ are the only terms that enter the central charges, through
\begin{equation}\label{eq:W2-ac5d}
\frac{\delta a}a=-\frac{\xi_0}8\,,\qquad\frac{c-a}a=8\,\xi_2\,.
\end{equation}
The first relation expresses that the constant rescales the two-derivative on-shell action (Section~\ref{sec:W3-method}), and the second follows from the holographic central charges of four-derivative gravity on AdS$_5$, as used in \cite{1408_2538,2208_01007}.
The two central charges therefore probe different classes of the action.
The external Weyl tensor enters only through the eleven-dimensional Riemann tensor.
A contribution to $c-a$ therefore requires at least two curvatures.
This selects the classes $\mathcal L_{(a,b,c)}$ with $a\geq2$, which contain at most six fields (Appendix~\ref{app:W3-reduced}).
The constant has no such restriction, and $a$ is sensitive in addition to the couplings with seven and eight fields.
That the four-form varies over $M_6(z)$ is what brings in the couplings with derivatives of the flux, among them $(\nabla G_4)^2R^2$.
In the basis in which the pure-curvature part of the action is $\JM$, this invariant by itself gives $c-a$ with the wrong sign, so that the couplings with $G_4$ fix the sign as well as the size of the order-$N$ term, as they do for the Weyl-squared coefficient on AdS$_7\times S^4$.

The first gravitational derivation of the order-$N$ terms in $a$ and $c$ used five-dimensional supersymmetry \cite{1408_2538}.
Reducing $A_3\wedge X_8$ gives a coupling $A\wedge\Tr R\wedge R$ dual to the anomaly $\Tr R$ and hence to $c-a=-\tfrac1{16}\Tr R$.
Supersymmetry then fixes the accompanying parity-even couplings.

In eleven dimensions we can isolate the parity-even couplings directly.
With the graviphoton switched off and the flux entirely internal, integrating $A_3\wedge X_8$ over the internal space gives a top form constructed from the external metric.
Relative to the external volume form its coefficient is a pseudoscalar.
It therefore cannot contribute to the constant or the Weyl-squared coupling.
In four external dimensions the corresponding curvature form is the Pontryagin form.
This argument also applies to the magnetic examples below, but the electric flux of the M2-brane solutions falls outside its hypotheses.

On the vacuum AdS$_5\times M_6(z)$ $X_8$ vanishes pointwise, and the quantities that we evaluate are the local terms of the action on the vacuum, for $a$, and on the uplift of an Einstein metric, for $c-a$.
The agreement therefore tests in eleven dimensions the relation between $A_3\wedge X_8$ and the local terms that five-dimensional supersymmetry imposes in \cite{1408_2538}, and which in our derivation follows from the supersymmetry of the amplitudes (Section~\ref{sec:determination}).
The pointwise vanishing of $X_8$ on the vacuum says nothing about the Chern--Simons functional away from the vacuum, where it produces the Chern--Simons terms of \cite{1408_2538} once the five-dimensional gauge fields are switched on.

We work out the $\mathcal N=2$ theory at $z=1$ in full.
Its exact central charges, $a=\frac1{24}(\mathfrak g-1)(8N^3-3N-5)$ and $c=\frac16(\mathfrak g-1)(2N^3-N-1)$ \cite{0904_4466}, give $a^{(3)}=\frac13$, $a^{(1)}=-\frac18$ and $c^{(1)}=-\frac16$, so that at order $N$ the field theory requires $\delta a/a=-\frac38N^{-2}$ and $(c-a)/a=-\frac18N^{-2}$.
By \eqref{eq:W2-ac5d} these are $N^2\xi_0=3$ and $N^2\xi_2=-\frac1{64}$, the values listed in Table~\ref{tab:W3-reduced}, and we find both from the eleven-dimensional action evaluated on AdS$_5\times M_6(1)$.
The Weyl-squared coefficient, which involves only the classes with at most six fields, agrees to $9\times10^{-9}$, and the constant, which involves the classes with seven and eight fields and in which the contributions of individual classes are about $10^7$ times larger than the total, agrees to better than $10^{-5}$ (Appendix~\ref{app:W2-M5}).
This is the analogue for the $\mathcal N=2$ theories of class $\mathcal S$ of the comparison on AdS$_7\times S^4$, now on a background on which the four-form is not parallel.

For general $z$ the field theory expressions \eqref{eq:W2-bbbwcoeffs} fix both coefficients.
We have evaluated $c-a$ directly in eleven dimensions for $z=0,\frac13,\frac12,1,2$ and $a$ for $z=0,1,2$.
All eight comparisons agree within the numerical accuracy of the integrals over $M_6(z)$ (Appendix~\ref{app:W2-M5}).
At $z=\frac13,\frac12$ we use $a$ as an input in Section~\ref{sec:W3-ads57}.
The thermal free energy also probes $\xi_4\,t_8t_8W^4$, which first appears at fourth order in fluctuations about AdS and is invisible to both central charges.

\subsection{M5-branes on three- and four-cycles}\label{sec:holo-M5cycles}

For a three-cycle the dual theory is three-dimensional and we return to the sphere free energy.
For a four-cycle the two-dimensional theory has separate left- and right-moving central charges.
Their sum and difference distinguish the local terms from the gravitational Chern--Simons term.
In both cases the flux is magnetic and $N$ is held fixed.

M5-branes on a compact hyperbolic three-manifold $M_3=H^3/\Gamma$ give the three-dimensional $\mathcal N=2$ theories of class $\mathcal R$ \cite{1108_4389}, dual to the vacuum AdS$_4\times H^3/\Gamma\ltimes S^4$ \cite{PerniciSezgin85,hepth0012195}, in which the four-sphere is fibred over $M_3$ and on which minimal four-dimensional gauged supergravity is again a consistent truncation \cite{1009_3805}.
Their free energies are of order $N^3\Vol(M_3)$ \cite{1409_6206,1808_02797}, and the four-derivative couplings of the four-dimensional theory were proposed in \cite{2011_05971}, partly on the basis of conjectures for the terms of order $N$ that follow from the 3d-3d correspondence \cite{1808_02797,1905_01559}.
Evaluating the local terms of the action on this background we find the Weyl-squared coefficient $N^2\xi_2=-\frac1{16}$ and the constant $N^2\xi_0=\frac92$ of Table~\ref{tab:W3-reduced}, in agreement with these proposals, and since the targets are partly conjectural, this comparison supports them rather than testing the action against an established result.

M5-branes on a very ample divisor $P$ of a Calabi--Yau threefold give the two-dimensional $(0,4)$ theory of Maldacena, Strominger and Witten \cite{hepth9711053}, with $c_L=6D+c_2\cdot P$ and $c_R=6D+\frac12c_2\cdot P$, where $6D$ is the triple self-intersection of $P$ and $c_2$ the second Chern class of the threefold.
The near-horizon geometry is AdS$_3\times S^2\times\mathrm{CY}_3$, which is not an uplift of the truncation on $S^4$ but a solution of M-theory on the Calabi--Yau threefold, and on it $X_8$ vanishes pointwise.
The difference $c_L-c_R$ is the gravitational anomaly, which in the bulk comes from the Chern--Simons term in AdS$_3$ that $A_3\wedge X_8$ gives, while the average has to come from the local terms, and we find $\frac12(c_L+c_R)-6D=\frac34c_2\cdot P$, with no term proportional to the volume or to the Euler characteristic of the threefold, as the field theory requires.
The coefficient of $c_2\cdot P$ comes from the classes with at most six fields, while the absence of a term proportional to the volume is sensitive to the classes with seven and eight fields.

Finally, M5-branes on a product $\Sigma_1\times\Sigma_2$ of two Riemann surfaces, with a twist on each factor labelled by $z_i$ as in \eqref{eq:W2-pq}, give two-dimensional $(0,2)$ theories, whose central charges follow from $c$-extremization and whose duals AdS$_3\times\Sigma_1\times\Sigma_2\ltimes S^4$ are solutions of the same seven-dimensional truncation as the BBBW solutions \cite{1302_4451}.
The order-$N$ term of $c_R-c_L$, eq.~(2.21) of \cite{1408_2538}, is a gravitational anomaly, and we find it from $A_3\wedge X_8$, which tests the normalization of this coupling independently of the charge shift of M2-branes (Appendix~\ref{app:W2-M5}).

\providecommand{\cG}{\mathcal G}
\providecommand{\cF}{\mathcal F}

\section{Black hole and brane thermodynamics}\label{sec:bh}

One of the appealing features of the supersymmetric observables discussed in Section~\ref{sec:holo} is that we can often compute them independently on the two sides of the holographic duality.
For instance, using supersymmetric localization we can determine the term of order $N^{1/2}$ in the free energy of the ABJM theory on $S^3$.
The term of the same order in the thermal free energy of the ABJM theory is inaccessible to supersymmetric localization since the antiperiodic boundary conditions for the fermions around the thermal circle break supersymmetry.
For most of the theories we consider below we know of no way to compute this correction directly in the strongly coupled field theory.
The BFSS and BMN matrix models are particularly interesting in this respect since we can use lattice simulations of the dual quantum mechanics to test holographic predictions at finite $N$.
Indeed, for the BFSS model the Monte Carlo results of \cite{1311_5607} are consistent with the first $1/N^2$ correction to the energy computed in \cite{1311_7526}.

The eight-derivative action allows us to make such predictions also for the higher-dimensional theories and to relate them to the supersymmetric observables of Section~\ref{sec:holo}.
In the ABJM example, the free energy on the round sphere and the stress-tensor two-point function fix two of the couplings that enter the free energy of a neutral black hole in AdS$_4$.
The black hole also probes a term quartic in the Weyl tensor which contributes to neither of these observables.

Earlier computations of $\alpha'^3$ and $\lp^6$ corrections to black-hole thermodynamics used only the part of the $R^4$ term quartic in the Weyl tensor \cite{hepth9805156,hepth9808126,hepth9903078,1311_7526}.
For AdS$_5\times S^5$ this is justified, since the background is conformally flat and the $R^4$ term and its known five-form completion vanish on it \cite{hepth9805156,hepth9804170,hepth0308061,0804_0763}, so that the correction begins at fourth order in the deviation from the vacuum.
On the flux backgrounds of M-theory it is not, since there the couplings of the four-form contribute at the same order as the curvature terms (Section~\ref{sec:sugra}), and on the uplift of an Einstein metric they produce a constant and a Weyl-squared term (Section~\ref{sec:holo-FR}) that are as large as the quartic term or larger.
For the $(2,0)$ theory the quartic term by itself would give a correction to the thermal free energy sixteen times larger than that of the complete action, and for the ABJM theory at $k=1$ it supplies about four per cent of the correction.

The corrections are of relative order $1/(kN)$ for ABJM theory, of order $N^{-2}$ for the theories on M5-branes, and of order $N^{-2}$ times a power of the effective coupling for the thermal D-branes.
In Section~\ref{sec:W3-method} we state the method and reduce the action on neutral configurations to a polynomial in the Weyl tensor whose two lowest coefficients are those of Section~\ref{sec:holo}.
We treat black holes in AdS$_4$ in Section~\ref{sec:W3-ads4} and in AdS$_5$ and AdS$_7$ in Section~\ref{sec:W3-ads57}, give the shifts of the Hawking--Page transition and of the extremality bound in Section~\ref{sec:W3-phases}, and turn to thermal D-branes and the BMN matrix model in Section~\ref{sec:W3-branes}.
Derivations, longer tables and the results for other AdS$_4$ vacua are in Appendix~\ref{app:blackholes}.

\subsection{The method}\label{sec:W3-method}

We work at fixed $N$ throughout, since we are comparing thermal states of a given theory.
For a black hole in global AdS$_d$ the boundary is $S^1\times S^{d-2}$, with the identification around the circle twisted by the angular velocities.
Its circumference is $1/T$.
We fix the electric potentials and the magnetic charges, so that the Euclidean action computes the Gibbs free energy $\cG$ through $I=-\log Z=\cG/T$ \cite{hepth9711200,hepth9802109,hepth9802150}.

For M2-branes two electric potentials enter this prescription.
The boundary value of the graviphoton fixes the R-charge potential $\mu_R$.
The boundary value $\mu$ of $A_3$ is conjugate to $N$ and must be eliminated.
At the leading saddle the derivative of $N\mu-\mathcal Z_\text{M2}(\mu)$ with respect to $\mu$ vanishes.
Consequently the shift of $\mu$ drops out at first order and $\delta\cG=-T\,\delta\mathcal Z_\text{M2}$ at the leading value of $\mu$.
The R-charge potential is held fixed in this step.
For M5-branes fixing the magnetic flux already fixes $N$.

As in Section~\ref{sec:holo-FR}, to first order in $\lp^6$ the change of the solution does not contribute, so that $\delta\cG$ is $T$ times the Euclidean eight-derivative action, including $A_3\wedge X_8$, evaluated on the uncorrected solution \cite{1901_11535}.
Field redefinitions change this action by terms proportional to the two-derivative equations of motion, so the result does not depend on the basis of Section~\ref{sec:sugra}, and the first-order corrections to the thermodynamic potentials agree when each is expressed in its natural variables \cite{1901_11535}.
The entropy follows from $\delta S=-\partial_T\delta\cG$ at fixed angular velocities, electric potentials and magnetic charges, and from $\delta S|_{E,J,Q}=-\delta\cG/T$ at fixed energy, angular momenta and charges.
On a neutral M2-brane background $A_3\wedge X_8$ contributes through the vacuum charge shift.
With the graviphoton present we must also include the local densities derived in Section~\ref{sec:holo-4d}.
For purely internal flux with the graviphoton switched off, the parity argument of Section~\ref{sec:holo-M5} excludes a contribution to the parity-even coefficients below.

For neutral black holes the computation reduces to a universal form.
All the AdS backgrounds we consider are uplifts of an Einstein metric $g_d$ through a consistent truncation to minimal gauged supergravity: AdS$_4\times X_7$ with $X_7$ any Sasaki--Einstein manifold \cite{0707_2315}, the vacuum AdS$_4\times H^3/\Gamma\ltimes S^4$ dual to the theories of class $\mathcal R$ \cite{1009_3805}, the BBBW family AdS$_5\times M_6(z)$ \cite{1203_0303,0707_2315}, and AdS$_7\times S^4$.
To see how the reduction works, replace the AdS metric by the Schwarzschild--AdS metric of the same radius.
Both obey the same Einstein equation, so their Ricci tensors in an orthonormal frame coincide.
The difference of their Riemann tensors is precisely the Weyl tensor $W$ of the black hole.
In eleven dimensions this replacement changes only the external curvature, by the warped Weyl tensor.
The flux and its covariant derivative retain their vacuum expressions.
Since $W$ is traceless the linear term vanishes, and since the action contains at most four curvatures the expansion terminates at $W^4$.
The argument applies equally to a rotating Einstein metric and to the planar limit, provided all other fields of the truncation retain their vacuum values.
With the AdS radius set to one the reduced action is
\begin{equation}\label{eq:W3-reduced}
S_d=\frac1{16\pi G_N^{(d)}}\int\rmd^dx\sqrt{-g}\,\Big[R+(d-1)(d-2)+\xi_0+\xi_2\,W^2
+\tfrac14\,\xi_3\,L_3(W)+\xi_4\,t_8t_8W^4\Big]\,,
\end{equation}
where $W$ is the Weyl tensor of $g_d$, $W^2=W_{abcd}W^{abcd}$, and $L_3(W)$ is the cubic Lovelock scalar of \eqref{eq:W2-FRdensity}, so that $\frac14L_3(W)$ is the combination \eqref{eq:W3-L3} of the two cubic contractions of the Weyl tensor.
On AdS$_4\times X_7$ the coefficients $\xi_0$ and $\xi_2$ are related to $a_0$ and $a_2$ of \eqref{eq:W2-4dred} by $\xi_n=a_n\,\pi^2\lp^6/(18432\,L^6)$, so that $kN\xi_n=a_n/9216$ on $S^7/\mathbb Z_k$, and on AdS$_7\times S^4$, where the AdS radius is $2L$, the same conversion gives $N^2\xi_0=a_0/4608$ and $N^2\xi_2=a_2/73728$, with $a_0$ and $a_2$ of \eqref{eq:FRvalues} and $L^3=\pi N\lp^3$.
There is no second quartic term, because the quartic part of $\eps_{11}\eps_{11}R^4$ is an eight-fold antisymmetrization, which vanishes on a tensor in fewer than eight dimensions.
The coefficients $\xi_n$ describe neutral configurations only, and the terms with the graviphoton have to be derived separately: in $d=4$ these terms on regular Sasaki--Einstein spaces are given by \eqref{eq:4daction} (Section~\ref{sec:holo-4d}), while in $d=5$ and $d=7$ we have not derived them.

The four coefficients enter the thermodynamics differently.
The constant $\xi_0$ rescales the two-derivative on-shell action at fixed boundary data, and with it every quantity that two-derivative gravity determines: in $d=5$ and $d=7$ it shifts the $a$-anomaly by $\delta a/a=-\xi_0/(2(d-1))$, and in $d=4$ the effective Newton constant and, together with the charge shift, the constant $\mathcal B$ of the sphere partition function \eqref{eq:W2-xib}.
The stress-tensor two-point function fixes the Weyl-squared coupling $\xi_2$ through its normalization $C_T$.
In $d=4$ the BCHR invariant \cite{2006_09390,2106_04581} gives the coefficient $\tfrac83 N\xi_2$ of $\chi/\mathcal F-1$ in \eqref{eq:W2-bmatch}, as follows from \eqref{eq:W2-xib}.
In $d=5$ the combination $c-a$ fixes $\xi_2$ through \eqref{eq:W2-ac5d} \cite{2208_01007}, and in $d=7$ the anomaly coefficient $c$ fixes it.
The cubic and quartic terms are of third and fourth order in the deviation from the vacuum, so that they enter neither the $a$-anomaly nor $C_T$, which depend on the action only to second order around the vacuum, nor any partition function computed on a conformally flat saddle.
The cubic term matters only in $d=7$, since it is absent in $d=4$ (Section~\ref{sec:holo-FR}) and $L_3(W)$ vanishes identically in $d=5$, and it receives contributions from $\JM$ and $\mathcal L_{(3,2,0)}$.
It enters the three-point function of the stress tensor of the $(2,0)$ theory, whose supersymmetry fixes $\xi_3=-\xi_2/3$ as in \eqref{eq:W2-xi3}.
The quartic term comes from $t_8t_8R^4$ alone (Appendix~\ref{app:W3-reduced}) and depends only on the overall normalization $b_1$.
On non-supersymmetric black holes the higher powers of $W$ contribute at the same order as $\xi_0$ and $\xi_2$.
In seven dimensions the quartic term is the only coefficient beyond the anomaly constraints.
Their values are listed in Table~\ref{tab:W3-reduced}, and the corrections to the high-temperature free energy that follow from the four coefficients in any $d$ are given in \eqref{eq:W3-highT}.

In four dimensions $t_8t_8W^4=96\,(W^+)^2(W^-)^2$ is the gravitational component of $S_D$.
Its supersymmetric completion integrates to zero on the saddles of Section~\ref{sec:holo-mu}.
For thermal black holes there is no such cancellation in general.

\begin{table}[t]
\centering
\renewcommand{\arraystretch}{1.25}
\begin{tabular}{lccccc}
\toprule
background & $d$ & $N^2\xi_0$ & $N^2\xi_2$ & $N^2\xi_3$ & $N^2\xi_4$\\
\midrule
AdS$_4\times S^7/\mathbb Z_k$\,$^*$ & 4 & $\frac{27}8$ & $\frac38$ & 0 & $\frac1{9216}$\\
class $\mathcal R$ & 4 & $\frac92$ & $-\frac1{16}$ & 0 & $1.00281\times10^{-5}$\\
BBBW, $z=0$ & 5 & $\frac83$ & $-\frac1{36}$ & 0& $3.36290\times10^{-6}$\\
BBBW, $z=1$ & 5 & $3$ & $-\frac1{64}$ & 0 & $4.36609\times10^{-6}$\\
AdS$_7\times S^4$ & 7 & $\frac{27}4$ & $-\frac3{256}$ & $\frac1{256}$ & $\frac1{1179648}$\\
\bottomrule
\end{tabular}
\caption{Coefficients of the reduced action \eqref{eq:W3-reduced} of neutral configurations, with the AdS radius set to
one. Each coefficient is multiplied by $N^2$, except in the row marked $^*$, where it is multiplied by $kN$. Decimal entries are known numerically. On the BBBW family the values of
$\xi_0$ and $\xi_2$ are those fixed by $a$ and $c-a$, and on the vacuum of class $\mathcal R$ those proposed in
\cite{2011_05971}. We checked $\xi_2$ for all five twists and $\xi_0$ at $z=0,1,2$ (Sections~\ref{sec:holo-M5}
and~\ref{sec:holo-M5cycles}).}
\label{tab:W3-reduced}
\end{table}

The black holes we consider are all asymptotically locally AdS, and the eight-derivative terms require no new counterterms.
The constant $\xi_0$ rescales the two-derivative action at fixed boundary data, and the Weyl terms do not need boundary terms as their integrals converge, and the boundary term of a Lagrangian built from the Riemann tensor is proportional to the Weyl tensor contracted with the traceless part of the extrinsic curvature, which vanishes at the conformal boundary.
We have verified this prescription against the Gauss--Bonnet identity in $d=4$ and against the four-derivative on-shell action of Kerr--AdS$_5$ \cite{2208_01007}, and in $d=7$ it agrees with the black M5-brane embedded in flat space, where no boundary terms are needed (Section~\ref{sec:W3-branes}).

\subsection{Black holes in AdS\texorpdfstring{$_4$}{4}}\label{sec:W3-ads4}

For the ABJM theory on a sphere the leading thermal free energy scales as $N^{3/2}$ \cite{hepth9604089,1007_3837}.
We first compute the term of order $N^{1/2}$ for the Schwarzschild--AdS$_4$ black hole uplifted on $S^7/\mathbb Z_k$ \cite{0707_2315}.
Writing the rescaled horizon radius as $x=r_+^2/L^2$, the temperature is $TL=(1+3x)/(4\pi\sqrt x)$.
The large black hole dominates over thermal AdS above $T_\text{HP}L=1/\pi$ at leading order \cite{HawkingPage83,hepth9803131}.

The two parts of the correction have been studied separately.
The quartic Weyl term was evaluated for the planar black M2-brane in \cite{hepth9805156} and for Schwarzschild--AdS$_4$ in \cite{hepth9903078}.
The four-derivative action of BCHR \cite{2006_09390,2106_04581} gives the contribution computed in \cite{2309_06469}.
We recover both results, with their relative normalization fixed by the reduction.

The four-dimensional action at order $N^{1/2}$ is \eqref{eq:4daction}.
On $S^7/\mathbb Z_k$ the common factor in the correction is $(L/\lp)^3/k=\pi\sqrt{N/(2k)}$ at leading order.
On an Einstein four-manifold with the graviphoton switched off we find
\begin{equation}\label{eq:W3-IBH}
I_{N^{1/2}}=\frac1k\Big(\frac{L}{\lp}\Big)^3\Bigg[\Big(\frac58\,\cF-\chi\Big)-\frac{k^2-1}{24}\,\cF
-\frac1{110592\pi^2}\int\rmd^4x\sqrt g\;96\,(W^+)^2(W^-)^2\Bigg]\,,
\end{equation}
where $\cF$ is the normalized two-derivative on-shell action of \eqref{eq:W2-calF} and $\chi$ is the Euler characteristic.
The combination $\tfrac58\cF-\chi$ comes from the local terms of BCHR, while $-(k^2-1)\cF/24$ implements the shift to fixed integer charge.
Together these terms are fixed by the sphere free energy and $C_T$.
The remaining integral comes from $S_D$.
In the notation of \eqref{eq:W3-reduced} the three local coefficients are $kN(\xi_0,\xi_2,\xi_4)=(27/8,3/8,1/9216)$.

For Schwarzschild--AdS$_4$ the Euclidean time circle closes off at the horizon, leaving a two-sphere, so $\chi=2$.
The renormalized two-derivative action gives $\cF=2x(1-x)/(1+3x)$.
Multiplying \eqref{eq:W3-IBH} by $T$ we thus obtain a rescaling of the leading free energy and a term linear in $T$.
The integral of the fourth power of the Weyl tensor adds the term proportional to $(1+x)^4/x^{5/2}$ in \eqref{eq:W3-G4terms}.
To obtain the entropy we differentiate along the leading black-hole branch, using $\partial_T=(\partial_x T)^{-1}\partial_x$.
This gives
\begin{equation}\label{eq:W3-dS4}
\delta S(T)=\frac1k\Big(\frac{L}{\lp}\Big)^3\Big[2-\frac{(k^2-16)\,x}{12}+\frac{(1+x)^3(3x-5)}{18\,x^2(3x-1)}\Big]\,,
\end{equation}
where the last term comes from $(W^+)^2(W^-)^2$.
Its pole at $3x=1$ occurs where $\partial_x T$ vanishes.
The free energy itself is regular there.
At high temperature the black hole becomes the planar black brane, dual to ABJM theory on $S^1\times\mathbb R^2$, with free-energy density $f_T\,T^3$, where
\begin{equation}\label{eq:W3-fT}
\begin{gathered}
f_T=-\frac{8\pi^2\sqrt{2k}}{81}\,N^{3/2}\Big[1-\frac{3k^2-50}{48kN}+O(N^{-3/2}\log N)\Big]\,,\\
\frac{f_T}{C_T}=-\frac{\pi^3}{216}\Big[1+\frac1{24kN}+O(N^{-3/2}\log N)\Big]\,.
\end{gathered}
\end{equation}
The density $f_T$ also fixes the thermal one-point function of the stress tensor \cite{2309_06469}.
For $k\le4$ the correction increases $|f_T|$.
At $k=1$ the coefficient of $1/N$ in the bracket is $\frac{47}{48}$, of which $\frac{45}{48}$ is the contribution of the BCHR terms \cite{2309_06469}, and at $k=4$ the contributions of the BCHR terms and of the charge shift cancel, so that the quartic term is the entire correction.
The ratio to the coefficient $C_T$ of the stress-tensor two-point function does not depend on the BCHR coefficients, which rescale $f_T$ and $C_T$ alike, and its correction $1/(24kN)$ comes entirely from the quartic term, so that it isolates the information that $C_T$ and the sphere free energy do not contain; we are not aware of a field-theory computation of this ratio at this order.
The Hawking--Page temperature is lowered, $T_\text{HP}L=\frac1\pi\big[1-\frac5{3kN}\big]$, as was found from the quartic term in \cite{hepth9903078}.
The quartic term dominates for small black holes, where it grows like $x^{-2}$, so that the first-order treatment breaks down there.\footnote{Such black holes have negative specific heat and are in any case expected to localize on the
internal space \cite{hepth0202189}.}

Let us now turn to rotating Kerr--AdS$_4$ black holes \cite{Carter68,hepth9811056,hepth0408217} which are dual to the field theory on $S^1\times S^2$ with a chemical potential for the angular momentum.
At high temperature its free energy is described by a thermal effective action \cite{2306_08031}, with the leading term fixed by $f_T$ and the first subleading ones by two constants $c^\text{th}_1$ and $c^\text{th}_2$, which control the density of states at high energy and its dependence on spin \cite{2306_08031,2309_06469}.
Holographically $I=\frac{4\pi}{1-\Omega^2}\big[f_TT^2+2c^\text{th}_1(1-\Omega^2)-\frac83c^\text{th}_2\Omega^2\big]+O(T^{-2})$ \cite{2309_06469}, and from Kerr--AdS$_4$ we find
\begin{equation}\label{eq:W3-c1c2}
c^\text{th}_1=\sqrt{\frac{N}{2k}}\,\Big[\frac{kN}9-\frac{k^2+21}{144}\Big]\,,\qquad
c^\text{th}_2=\sqrt{\frac{N}{2k}}\,\Big[-\frac{kN}{24}+\frac{k^2-16}{384}+\frac{31}{3168}\Big]\,.
\end{equation}
Without the quartic term one finds $-\frac{k^2+20}{144}$ in $c^\text{th}_1$ and no term $\frac{31}{3168}$ in $c^\text{th}_2$ \cite{2309_06469}.
The quartic contribution is a complicated function of the horizon radius and of the rotation, and we find that at high temperature it takes the two-parameter form required by the thermal effective action.

Consider the dyonic Reissner--Nordstr\"om--AdS$_4$ black hole with mass parameter $m$, electric charge $q$ and magnetic charge $p$, and horizon radius determined by $2mr_+=r_+^2(1+r_+^2)+\frac14(q^2+p^2)$. The contribution of the $D$-term of \eqref{eq:4daction} to the free energy at fixed temperature, electric potential and magnetic charge is
\begin{equation}\label{eq:W3-GqRN}
\pi k\Big(\frac{\lp}{L}\Big)^3\delta\cG_D=-\frac{(4m^2-q^2-p^2)^2}{72\,r_+^9}
+\frac{p^2\big[7(q^2+p^2)^2-63\,m\,r_+(q^2+p^2)+144\,m^2r_+^2\big]}{504\,r_+^9}\,.
\end{equation}
For $p=0$ only the negative square survives.
The $D$-term therefore increases the entropy at fixed energy and charge and its contribution vanishes quadratically at the BPS bound.
A magnetic field introduces a second term which can reverse this sign.

The planar limit provides a check on the choice of ensemble.
At fixed $\mu_R/T$ the electric charge parameter scales with the horizon radius so that the correction has the same $T^3$ dependence as the leading free-energy density.
At zero potential the coefficient reduces to \eqref{eq:W3-fT}.
We give the charged result and the corresponding checks for Kerr--Newman--AdS$_4$ in Appendix~\ref{app:W3-ads4}.

The supersymmetric black holes of Section~\ref{sec:holo-mu} do not probe the $D$-term: on supersymmetric Kerr--Newman--AdS$_4$ black holes it vanishes together with its first derivatives, and on the near-horizon geometry of the static black hole of the universal twist it vanishes pointwise.
The non-supersymmetric black holes are therefore where the $D$-term, with its normalization fixed by $t_8t_8R^4$ and its other components by supersymmetry, first enters the thermodynamics.

A further test at fixed charge takes us outside minimal gauged supergravity.
In the STU model the four magnetic fluxes can be varied independently subject to the twist condition.
Unequal fluxes excite scalar fields on the horizon, so this comparison probes couplings absent from \eqref{eq:4daction}.
For genus two at $k=1$, with vanishing electric charges, we obtain
\[
 \mathfrak n=-\left(\frac7{20},\frac35,\frac9{20},\frac35\right)\,,\qquad
 N\frac{\delta S}{S_0}=-2.398429\pm0.000002\,,
\]
in agreement with the twisted index \cite{2210_09318} on the branch specified in Appendix~\ref{app:W2-tests}.
The contribution from the exact part of the four-form is about $-0.031$ in these units and is essential for agreement.

These results hold in the M-theory regime of ABJM theory, large $N$ at fixed $k$, and should be the complete corrections of order $N^{1/2}$, since further higher-derivative terms are suppressed by more powers of $\lp$ and loop effects are expected to start at order $N^0$, up to logarithms \cite{1210_6057}.
At large $k$ the winding modes on the M-theory circle, non-local in eleven dimensions, contribute a term of order $\zeta(3)k^2$ to the sphere free energy \cite{2611_25022}, which is small compared with the terms computed here when $N\gg k^5$, the familiar condition for the M-theory regime \cite{0806_1218}.
The reduced action \eqref{eq:W3-reduced} applies equally to other AdS$_4$ vacua of M-theory; the corrections for the theories of class $\mathcal R$ and the Weyl-squared coefficient of the $\mathcal N=1$ vacuum with $G_2$ symmetry are given in Appendix~\ref{app:W3-vacua}.

\subsection{Black holes in AdS\texorpdfstring{$_5$}{5} and AdS\texorpdfstring{$_7$}{7}}\label{sec:W3-ads57}

On the backgrounds of M5-branes the separation between the anomaly data and the new information is sharpest, since the constant and Weyl-squared terms of the reduced action are fixed exactly by the central charges.
On the BBBW solutions AdS$_5\times M_6(z)$ the central charges \eqref{eq:W2-acN} fix $\xi_0$ by $a$ and $\xi_2$ by $c-a$ through \eqref{eq:W2-ac5d} (Section~\ref{sec:holo-M5}).
We use these exact values as inputs at all five twists of Table~\ref{tab:W3-bbbw}, whereas the direct evaluation of the eleven-dimensional action has confirmed $c-a$ at all five and $a$ only at $z=0,1,2$ (Appendix~\ref{app:W2-M5}).
Minimal five-dimensional gauged supergravity is a consistent truncation \cite{0707_2315}, so that Schwarzschild--AdS$_5$, the Kerr--AdS$_5$ black holes with two rotations \cite{hepth9811056} and their charged generalizations \cite{hepth0506029} uplift.
For $\mathcal N=4$ super-Yang--Mills theory the $\alpha'^3$ correction of \cite{hepth9805156,hepth9808126} comes entirely from the Weyl tensor and is a correction in the 't~Hooft coupling, while on the BBBW backgrounds there is no coupling, the correction is of relative order $N^{-2}$, and the constant and Weyl-squared terms contribute.
These four-derivative contributions are those of minimal gauged supergravity with the exact $a$ and $c$, obtained in \cite{2208_01007} and, for supersymmetric black holes, in \cite{2207_10671}, with which we agree.

The new ingredient is the quartic coefficient $\xi_4$, which comes from $t_8t_8R^4$ alone (Appendix~\ref{app:W3-reduced}) and which neither central charge can see, since it is of fourth order in the deviation from AdS$_5$.
It depends on the twist through the squashing and warping of $M_6(z)$, over which the eleven-dimensional density is integrated numerically.
For Schwarzschild--AdS$_5$, with $x=r_+^2$, $T=(2x+1)/(2\pi\sqrt x)$ and two-derivative free energy $\cG_0=(\mathfrak g-1)\,a^{(3)}N^3(x-x^2)$, we find
\begin{equation}\label{eq:W3-G5}
\frac{\delta\cG(T)}{\mathfrak g-1}=a^{(1)}N(x-x^2)-\frac94(c^{(1)}-a^{(1)})N(1+x)^2-11520\,N^2\xi_4\,a^{(3)}N\,\frac{(1+x)^4}{x^2}\,,
\end{equation}
where the three terms come from $\xi_0$, $\xi_2$ and $\xi_4$, the first two being fixed by $a$ and $c-a$ and the third new.
Table~\ref{tab:W3-bbbw} gives the high-temperature correction, $f/f_0-1=N^{-2}\big[a^{(1)}/a^{(3)}+\frac94(c^{(1)}-a^{(1)})/a^{(3)}+11520\,N^2\xi_4\big]$, and the shifts of the Hawking--Page and minimal temperatures (Section~\ref{sec:W3-phases}) along the family.
The free energy is reduced in magnitude, by between $0.46/N^2$ and $0.79/N^2$, mostly through the anomalies, and the quartic term offsets between about five and twelve per cent of the anomaly contribution, about eight per cent at $z=1$ (Appendix~\ref{app:W3-kerr7}).

The phase structure depends on the quartic term more strongly than the free energy does.
The constant $\xi_0$ drops out of both temperatures (Section~\ref{sec:W3-phases}), and the Weyl-squared term, with $c<a$ at order $N$, raises the Hawking--Page temperature at every twist, by the relative amount $-\frac32(c^{(1)}-a^{(1)})/(a^{(3)}N^2)$, while the quartic term lowers it by $30720\,\xi_4$.
The two are comparable: at $z=0$ the quartic term cancels about a third of the anomaly contribution, at $z=1$ about seventy per cent, and at $z=2$ it is larger, so that the change of sign of $\delta T_\text{HP}$ between $z=1$ and $z=2$ in Table~\ref{tab:W3-bbbw} is due to the term that the anomalies do not fix.
The minimal temperature is raised by both terms, and the quartic term supplies from about two fifths of the shift at $z=0$ to more than nine tenths at $z=2$.
For Kerr--AdS$_5$ we keep the energy and the two angular momenta fixed when comparing entropies.
The quartic Weyl term raises the entropy, whereas the Weyl-squared term lowers it for $c<a$.
The competition between them depends on the size of the black hole and on the twist.
Our numerical corrections satisfy the first law and reduce to \eqref{eq:W3-G5} in the static limit.
For charged non-supersymmetric black holes every derivative order of the reduced action enters at the same order in $N$, and the terms of the reduced five-dimensional action with the graviphoton and six or eight derivatives are fixed neither by the anomalies (Section~\ref{sec:holo-M5}) nor by the computations of this paper, so that we give no results for them.

\begin{table}[t]
\centering
\renewcommand{\arraystretch}{1.3}
\begin{tabular}{ccccc}
\toprule
$z$ & $10^6N^2\xi_4$ & $N^2(f/f_0-1)$ & $N^2\,\delta T_\text{HP}/T_\text{HP}$ & $N^2\,\delta T_\text{min}/T_\text{min}$\\
\midrule
$0$ & $3.36290$ & $-0.7945927$ & $+0.2300249$ & $+0.424333$\\
$\frac13$ & $3.54863$ & $-0.7560754$ & $+0.1989989$ & $+0.414971$\\
$\frac12$ & $3.73614$ & $-0.7189910$ & $+0.1668283$ & $+0.404883$\\
$1$ & $4.36609$ & $-0.6059527$ & $+0.0533739$ & $+0.366963$\\
$2$ & $5.34109$ & $-0.4592008$ & $-0.1351710$ & $+0.298562$\\
\bottomrule
\end{tabular}
\caption{Schwarzschild--AdS$_5$ on the BBBW family at relative order $N^{-2}$: the quartic coefficient of
\eqref{eq:W3-reduced}, the relative correction to the free-energy density at high temperature, and the relative shifts
of the Hawking--Page temperature $T_\text{HP}=3/(2\pi)$ and of the minimal black-hole temperature $T_\text{min}=\sqrt2/\pi$
on a unit $S^3$. The constant and Weyl-squared contributions are fixed by the exact central charges of
Table~\ref{tab:W3-bbbw-full}, and the quartic coefficient is known numerically.}
\label{tab:W3-bbbw}
\end{table}

On AdS$_7\times S^4$ the anomalies $a$ and $c$ of the $(2,0)$ theory fix $\xi_0$ and $\xi_2$, and the type-B relation \eqref{eq:W2-xi3} fixes $\xi_3$.
The black holes describe the theory on $S^1\times S^5$ and probe the quartic term alongside these anomaly-determined contributions.
They are Schwarzschild--AdS$_7$, the Kerr--AdS$_7$ black holes with three rotations \cite{hepth0404008,hepth0408217}, and charged rotating black holes \cite{hepth0412094,2307_06364,2509_02833}.
With $1/(16\pi G_N^{(7)})=N^3/(3\pi^3)$, unit radius and $x=r_+^2$, Schwarzschild--AdS$_7$ has $\cG_0=\frac{N^3}3x^2(1-x)$, $T=(3x+2)/(2\pi\sqrt x)$ and $S_0=\frac{4\pi}3N^3x^{5/2}$, and with the coefficients of Table~\ref{tab:W3-reduced}, which give $\delta a/a=-\frac9{16N^2}$ and $\delta c/c=-\frac3{4N^2}$ in agreement with the anomalies, the corrections are
\begin{equation}\label{eq:W3-G7}
\delta\cG(T)=-\frac{N\,P(x)}{2304\,x}\,,\qquad
\delta S\big|_E=\frac{\pi N\,P(x)}{1152\sqrt x\,(3x+2)}\,,
\end{equation}
with $P(x)=23x^4+3062x^3+4260x^2+2450x+365$, and at high temperature
\begin{equation}\label{eq:W3-f7}
\frac f{f_0}=1+\frac{23}{768N^2}\,.
\end{equation}
In units of $1/(768N^2)$ the constant, quadratic, cubic and quartic terms contribute $-432$, $-900$, $+990$ and $+365$ to $\delta f/f_0$, respectively.
By \eqref{eq:W2-xi3}, the first three give $-\xi_0/12-10\,\xi_2=\delta a/a^{(0)}-\frac58(\delta c/c^{(0)}-\delta a/a^{(0)})$, or $-342$ in these units.
This part reduces the magnitude of the free-energy density, while the quartic term retained in \cite{hepth9805156,hepth9903078} overturns it.
We do not know of a reason for this near cancellation, which makes the correction three quarters of a per cent at $N=2$, much smaller than the corrections to the anomalies.
In two dimensions the thermal free energy of a conformal field theory is fixed by its central charge, but in six dimensions it is not, so that \eqref{eq:W3-f7} is a dynamical property of the $(2,0)$ theory, for which we are not aware of a field-theory result.

For Kerr--AdS$_7$ with three equal rotations the corrections are given in Table~\ref{tab:W3-kerr7}.
The corrections at fixed temperature and angular velocity become large near the line of minimal temperature, while those at fixed energy and angular momenta stay regular, and the Weyl terms increase the entropy at fixed energy and angular momenta.
Charged black holes require the terms of the reduced seven-dimensional action with the $SO(5)$ gauge fields and the scalars of the truncation on $S^4$, which we have not derived, apart from the kinetic term of the gauge fields that determines $C_J$ (Section~\ref{sec:holo-ads7}), so that we give no results for charged non-supersymmetric black holes in AdS$_7$.
The supersymmetric rotating and charged black holes, whose entropy is compared with the prediction of the anomaly polynomial, are treated in Section~\ref{sec:holo-ads7} through their near-horizon geometry, which is all that the entropy at fixed charges requires.

\subsection{Phase structure and extremality}\label{sec:W3-phases}

The Hawking--Page temperature is determined by equality of the black-hole and thermal AdS free energies.
Denote their difference by $\Delta\cG$ and the leading transition temperature by $T_0$.
Expanding $\Delta\cG(T_0+\delta T_\text{HP})=0$ and using $\partial_T\Delta\cG_0=-\Delta S_0$ gives
\[
 \delta T_\text{HP}=\frac{\delta\Delta\cG(T_0)}{\Delta S_0(T_0)}\,.
\]
In particular, a common rescaling of the two actions drops out at the crossing.
For Schwarzschild--AdS$_4$ this occurs at $x=1$, where the first term in \eqref{eq:W3-G4terms} vanishes.
The other two terms both lower the transition temperature.

The minimum temperature instead marks the merger of the two black-hole branches.
It is determined by a stationary point of the temperature along the family, independently of the free energy of thermal AdS.
The rescalings drop out here as well (Appendix~\ref{app:W3-reduced}).
For ABJM theory on a unit $S^2$ and for the $(2,0)$ theory on a unit $S^5$ we find
\begin{equation}\label{eq:W3-THP}
\begin{aligned}
\text{ABJM:}&\qquad T_\text{HP}=\frac1\pi\Big[1-\frac5{3kN}+\dots\Big]\,,&\qquad
T_\text{min}&=\frac{\sqrt3}{2\pi}\Big[1+\frac8{3kN}+\dots\Big]\,,\\
(2,0):&\qquad T_\text{HP}=\frac5{2\pi}\Big[1-\frac{127}{96N^2}+\dots\Big]\,,&\qquad
T_\text{min}&=\frac{\sqrt6}{\pi}\Big[1-\frac{18125}{24576\,N^2}+\dots\Big]\,.
\end{aligned}
\end{equation}
For ABJM theory, $-\frac3{2kN}$ of the shift of $T_\text{HP}$ comes from the Gauss--Bonnet term of BCHR and $-\frac1{6kN}$ from
the $D$-term, and the shift of $T_\text{min}$ comes entirely from the $D$-term, since the Gauss--Bonnet term contributes $-2T(L/\lp)^3/k$
to $\cG$. The transition is lowered and the end of the black-hole branch raised, so that the window in which a black hole
exists but does not dominate becomes narrower. For the $(2,0)$ theory both temperatures are lowered, and only the Weyl
terms contribute.
The Weyl-squared and cubic terms give $+\frac{15}{32}-\frac{33}{32}=-\frac9{16}$ to $N^2\delta T_\text{HP}/T_\text{HP}^{(0)}$, as fixed by the anomalies, and the quartic term adds $-\frac{73}{96}$.
For $N^2\delta T_\text{min}/T_\text{min}^{(0)}$ the same split is $+\frac{225}{512}-\frac{825}{1024}=-\frac{375}{1024}$ from the quadratic and cubic terms and $-\frac{9125}{24576}$ from the quartic term.
The shifts for the BBBW family are given in Table~\ref{tab:W3-bbbw} and discussed in Section~\ref{sec:W3-ads57}. We have verified \eqref{eq:W3-THP} against \eqref{eq:W3-G4terms} and \eqref{eq:W3-G7}.

For charged black holes a third distinguished temperature is $T=0$.
At fixed charges the extremal entropy depends only on the near-horizon geometry, while the extremal mass depends on the entire exterior.
On the uplift of $\AdS_2\times\Sigma$ we find that the eleven-dimensional density, including the contribution of $A_3\wedge X_8$ beyond the Page charge, agrees with the BCHR terms and \eqref{eq:W2-LD} for arbitrary electric and magnetic charges.
This also checks the dyonic horizon directly.
The field-strength density implements Sen's entropy function at fixed Page charge $N$, conserved graviphoton electric charge $Q$ and magnetic flux $p$ (Appendix~\ref{app:W2-tests}).
At fixed effective Newton constant the resulting entropy correction agrees with the one obtained from \eqref{eq:W3-GqRN},
\begin{equation}\label{eq:W3-Sext}
\delta S_\text{ext}=\frac2k\Big(\frac{L}{\lp}\Big)^3\bigg[1-\frac{2}{1+6r_+^2}\Big((1+4r_+^2)^2-4r_+^2(1+3r_+^2)\sin^2\theta\Big)\bigg]\,,
\end{equation}
where $r_+$ is the horizon radius, the charges obey $q^2+p^2=4r_+^2(1+3r_+^2)$ and $p=\sqrt{q^2+p^2}\,\sin\theta$. It is
negative for every charge.
Outside the horizon $\nabla F$ is nonzero and the near-horizon comparison alone no longer suffices.
We therefore use the nonlinear reduction of Section~\ref{sec:holo-4d} throughout the exterior, allowing for both electric and magnetic charges.

To first order the shift of the extremal mass at fixed charges is the correction to the free energy at fixed
temperature, electric potential and magnetic charge, evaluated on the two-derivative extremal solution
\cite{1901_11535,1909_05254}. The terms that rescale the action rescale the Newton constant and the gauge coupling
alike, and we absorb them in their values measured at low energy, through $C_T$. At fixed $N$ and $k$ they would add
$\epsilon\,\cG_0$ to the extremal mass, with $\epsilon=(16-k^2)/(16kN)$ from \eqref{eq:W3-IBH}, and for large
electric black holes $kN\,\delta M_\text{ext}/M_0$ would become $(3k^2-176)/96$ in place of $-\frac43$, so that its
sign depends on this choice. The remaining shift comes entirely from the $D$-term, since the Gauss--Bonnet term
vanishes at zero temperature. For the extremal Reissner--Nordstr\"om--AdS$_4$ black holes with horizon radius $r_+$, in
units of the AdS radius, \eqref{eq:W3-GqRN} gives
\begin{equation}\label{eq:W3-dMext-em}
\pi k\Big(\frac{\lp}{L}\Big)^3\delta M_\text{ext}=
\begin{cases}
-\dfrac{2\,(1+4r_+^2)^2}{9\,r_+}&\text{electric}\,,\\[6pt]
-\dfrac{2\,(1+2r_+^2)(29r_+^4+9r_+^2-1)}{63\,r_+^3}&\text{magnetic}\,,
\end{cases}
\end{equation}
and the dyonic case is given in \eqref{eq:W3-dMext}. The extremal mass is lowered for every electric black hole and,
whatever the charges, for every black hole with $r_+>r_*\simeq0.2947$, which increases the charge-to-mass ratio by a
relative amount of order $1/(kN)$. This is the sign required by the mild form of the weak gravity conjecture
\cite{hepth0601001,hepth0606100,1801_08546,1912_11161}. The region with the opposite sign, magnetic black holes with
$r_+<r_*$, consists of black holes smaller than the internal space, whose uplifts may be unstable to localization on
$S^7$ \cite{hepth0202189}. We discuss this region and the
assumptions behind \eqref{eq:W3-dMext-em} in Appendix~\ref{app:W3-ext}.

\subsection{Thermal D-branes and the BMN matrix model}\label{sec:W3-branes}

The thermal D$p$-branes give access to maximally supersymmetric Yang--Mills theory in $p+1$ dimensions at strong coupling \cite{hepth9802042}.
For $p=0,2,4$ the coupling $\lambda=g_\text{YM}^2N$ has mass dimension $3-p$.
We specify the temperature range separately in each case, requiring both small curvature in string units and small string coupling.

The eleven-dimensional description separates two contributions at order $\alpha'^3$.
Winding modes of the one-loop amplitude give the genus-zero term proportional to $\zeta(3)$ \cite{2611_25022}.
The local action determines the genus-one correction, suppressed by $1/N^2$ at fixed effective coupling.
The three uplifts probe successively different fluxes.
For the undeformed D0-brane $G_4=0$, the D2-brane carries electric flux and the D4-brane lifts to a black M5-brane with magnetic flux.
For the last two examples we must also remove the contribution of the extremal throat.
We subtract the extremal solution for the D2-brane and use the asymptotically flat embedding for the D4-brane, relying in each case on the no-force property of Appendix~\ref{app:tests}.

The BFSS matrix model of $N$ D0-branes \cite{hepth9610043} is dual at finite temperature to the near-horizon black
D0-brane \cite{hepth9802042}, which predicts $E/N^2=7.41\,T^{14/5}$ in units of $\lambda^{1/3}$, $\lambda=g_\text{YM}^2N$,
for $N^{-10/21}\ll T\ll1$. This is one of the cleanest tests of holography for a non-conformal theory, because the model
can be simulated directly at strong coupling \cite{0707_4454,1606_04951}. The leading deviation in the simulations has
the temperature dependence of the genus-zero correction \cite{0811_3102}, which was derived from the winding sector by
Herderschee, Ivo, Lin and Wang \cite{2611_25022}, and Hyakutake computed the genus-one correction by solving the
eleven-dimensional equations of motion with the $R^4$ term \cite{1311_7526}, with which the Monte Carlo data at finite $N$
are consistent \cite{1311_5607}. With an angular velocity $\Omega$ in one plane of $\mathbb R^9$ and $w=\Omega/T$,
\begin{equation}\label{eq:W3-d0exp}
\frac{E}{N^2}=e_0(w)\,T^{14/5}+e_1(w)\,T^{23/5}+\frac{\tilde e_0(w)}{N^2}\,T^{2/5}+\dots\,,
\end{equation}
where $e_1$ is the genus-zero term of \cite{2611_25022} and $\tilde e_0$ the genus-one term. The uplift of the black D0-brane
has $SO(9)$ symmetry and admits no invariant four- or seven-form, so $G_4=0$ at all orders and only $\JM$ contributes;
with one angular momentum the same follows from reflection of the residual $S^6$ and M-theory parity, and we have
verified that $X_8$ vanishes on the rotating uplift. The uplift of the non-rotating brane is $\mathbb R$ times the
ten-dimensional Euclidean Schwarzschild solution, which is Ricci flat, and we find
\begin{equation}\label{eq:W3-b0}
\tilde e_0(0)=-\frac{61}{140}\,14^{3/5}\,15^{1/5}\,\pi^{2/5}\simeq-5.76709\,,
\end{equation}
in agreement with Hyakutake's value $-5.77$ \cite{1311_7526}. The agreement tests the normalization $b_1T_{M2}$ and
the sign of $\eps_{11}\eps_{11}R^4$ in $\JM$, since the opposite sign, which gives $J_0$, would give $-4.54$. Since
$\tilde e_0(0)<0$ the specific heat becomes negative at a temperature of order $N^{-5/6}$, Hyakutake's instability, below the
window of the IIA description, where first-order perturbation theory signals the instability but cannot describe it
(Appendix~\ref{app:W3-branes}). For the singly spinning brane, whose uplift is locally the ten-dimensional Myers--Perry
black hole \cite{MyersPerry86} times a line \cite{hepth9910036,2611_13122}, the correction reduces to an elementary
one-dimensional integral, \eqref{eq:W3-d0rot}, and at small rotation
\begin{equation}\label{eq:W3-d0small}
\frac{\tilde e_0(w)}{\tilde e_0(0)}=1+\frac{203777}{283040}\frac{w^2}{\pi^2}+\frac{143667666751}{30885324800}\frac{w^4}{\pi^4}
+\dots
\end{equation}
Rotation increases the correction relative to the leading term, by a factor $1.123$ at the onset of the quadrupolar
instability found by Liu and Santos \cite{2611_13122}, where the temperature of Hyakutake's instability at fixed $w$
is raised by about five per cent. We are not aware of earlier computations for rotating D0-branes.

The BMN mass deformation of the BFSS matrix model gives a way to probe the four-form couplings in the thermodynamics of D0-branes.
We set the angular velocity to zero and follow the deconfined branch which reduces to the BFSS solution at $\mu=0$ \cite{1411_5541,2610_02305}.
Here $\mu$ is the physical BMN mass.
The deformation sources a four-form linear in $\mu$, while the metric first changes at order $\mu^2$.
At this order the terms $\mathcal L_{(3,2,0)}$ and $\mathcal L_{(2,2,2)}$ therefore contribute alongside the change in $\JM$.

Restoring units and writing $t=T/\lambda^{1/3}$ and $x=\mu/T$, we find the following genus-one corrections to the free energy and the energy for $x\ll1$,
\begin{equation}\label{eq:W3-bmn}
\begin{aligned}
 \frac{\delta F}{\lambda^{1/3}}&=t^{2/5}\big[f_0+f_2x^2+O(x^4)\big]\,, & f_2&\simeq 0.209891\,,\\
 \frac{\delta E}{\lambda^{1/3}}&=t^{2/5}\big[\tilde e_0(0)+b_2x^2+O(x^4)\big]\,, & b_2&=\frac{13}{5}f_2\simeq 0.545716\,.
\end{aligned}
\end{equation}
The constant $f_0=\tfrac53\tilde e_0(0)$ is fixed by the BFSS result \eqref{eq:W3-b0}.
To obtain the energy we apply $1-T\partial_T$ to the free energy at fixed $N$, $\lambda$ and $\mu$.
The constant and quadratic terms scale as $T^{2/5}$ and $T^{-8/5}$, respectively, which accounts for the different factors $3/5$ and $13/5$.
Since $f_0<0$, a small mass reduces the magnitude of the genus-one correction to the free energy.
In our basis the four-form terms reduce the curvature contribution to $f_2$ by about $45\%$ (Appendix~\ref{app:W3-branes}).

The theory on $N$ D2-branes is three-dimensional maximally supersymmetric Yang--Mills theory, whose 't~Hooft coupling
$\lambda$ has dimensions of mass. For $\lambda N^{-6/5}\ll T\ll\lambda$ it is described by the black D2-brane
\cite{hepth9802042}, and at lower temperatures it flows to ABJM theory at $k=1$ \cite{0806_1218}, whose thermodynamics is
that of Section~\ref{sec:W3-ads4}. In the supergravity window the free-energy density is
\begin{equation}\label{eq:W3-fD2}
f=-\varphi_0\,N^2\lambda^{-1/3}T^{10/3}\Big[1+\varphi_1\frac{T}{\lambda}+\dots\Big]
+\tilde\varphi_0\,\lambda^{1/3}T^{8/3}+\dots\,,\qquad
\varphi_0=\Big(\frac{2^{13}3^5\pi^8}{5^{13}}\Big)^{1/3},
\end{equation}
where $\varphi_0$ follows from the black D2-brane \cite{hepth9802042} and has been tested by lattice simulations
\cite{2010_00026}, $\varphi_1$ is the genus-zero term, and $\tilde\varphi_0$ the genus-one term, of relative order
$N^{-2}(\lambda/T)^{2/3}$. The uplift is the non-extremal M2-brane smeared on the M-theory circle, \eqref{eq:W3-M2}, on
which every parity-even class contributes while the parity-odd ones and $A_3\wedge X_8$ vanish. The four-form is
decomposable, so that the seven- and eight-field couplings enter through the same two combinations as on
AdS$_4\times S^7$. We find
\begin{equation}\label{eq:W3-b0D2}
\tilde\varphi_0=-\frac{31901}{768000}\,60^{1/3}\pi^{4/3}\simeq-0.748215\,.
\end{equation}
The curvature terms $\JM$ by themselves would give $+0.586$, so that the couplings of the four-form reverse the sign of
the correction. The relative correction is
$+0.300\,N^{-2}(\lambda/T)^{2/3}$, and the corrections to the entropy and the energy are both positive, so that, unlike
for D0-branes, there is no instability at this order. In the supergravity window the correction is at most of order
$N^{-6/5}$, reached at its lower edge, and smaller than the genus-zero term, which requires the winding action on a
background with flux and has not been computed. For the lattice data of \cite{2010_00026}, at $N=8$ and
$T/\lambda\approx0.3$, it is a correction of one per cent.

Five-dimensional maximally supersymmetric Yang--Mills theory arises from the $(2,0)$ theory on a circle of radius
proportional to $g_\text{YM}^2$, and it has been argued to capture the $(2,0)$ theory on the circle completely
\cite{1012_2880,1012_2882}. At high temperature, $\lambda T\gg N^{2/3}$, the M-theory circle at the horizon is large and
the theory is described by the black M5-brane \cite{hepth9604089}, and Tseytlin pointed out that the Euler-type
density, supplemented by terms with the four-form, gives a correction of order $N$ to its entropy
\cite{hepth0005072}. The
uplift of the thermal D4-brane, \eqref{eq:W3-M5}, is the planar black brane of AdS$_7$ times a round $S^4$, so that the
same computation gives the free energy of the $(2,0)$ theory and of five-dimensional Yang--Mills theory. The constant
term of the density is the one that gives the order-$N$ part of the $a$-anomaly (Section~\ref{sec:holo-ads7}), and its
contribution to the free energy is fixed by embedding the brane in flat space (Appendix~\ref{app:W3-branes}); the
quartic Weyl term agrees with that of \cite{hepth9805156}. We find
\begin{equation}\label{eq:W3-f6}
f_{(2,0)}=-\frac{2^6\pi^3}{3^7}\,T^6\Big[N^3+\frac{23}{768}\,N+\dots\Big]\,,\qquad
f_\text{D4}=-\frac{2^5\pi^2}{3^7}\,\lambda T^6\Big[N^2+\frac{23}{768}+\dots\Big]\,.
\end{equation}
The coefficient is that of \eqref{eq:W3-f7}, obtained there with holographic renormalization, and the agreement of the
two computations tests the treatment of the boundary terms. For the $(2,0)$ theory, which is conformal,
$\frac{23}{768}N$ is the complete term of order $N$ in the free energy at any temperature, since higher-derivative terms
are suppressed by further powers of $N$ and we expect one-loop effects at order $N^0$. For five-dimensional Yang--Mills
theory it is the genus-one term in the window $1\ll\lambda T\ll N^{2/3}$, where the genus-zero term, which we have not
computed, is larger. The correction increases the effective number of degrees of freedom, $N^3\to N^3+\frac{23}{768}N$,
while the corrections of order $N$ to the anomalies have the opposite sign, so that the thermal free energy and the
anomalies are independent data about the $(2,0)$ theory.

\section{Discussion}\label{sec:discussion}

In this paper we presented the complete bosonic eight-derivative action of eleven-dimensional supergravity by
demanding that its tree level amplitudes with up to eight particles are supersymmetric. The inputs are the two-derivative
supergravity theory, the supersymmetry algebra and the coefficient of $t_8t_8R^4$. All 1623 couplings in the eight-derivative action are then determined as rational coefficients in terms of this input. We discussed numerous consistency checks of this result, including string scattering amplitudes, reduction to lower-dimensional supergravity and string duality. Further stringent consistency checks were performed using asymptotically AdS vacua of M-theory and holography. These can be viewed as either highly-nontrivial evidence for the correctness of the eight-derivative action or as new precision tests of AdS/CFT for theories arising from M2- and M5-branes. The new eight-derivative action can be used to study non-supersymmetric observables and we illustrated this by explicitly computing the leading corrections to the thermodynamic variables of AdS black holes as well as thermal D0-, D2-, and D4-branes.

While we have performed numerous checks and showcased several applications of the eight-derivative action there are undoubtedly other questions in string theory, M-theory and holography that it can be used for. Here we discuss some selected examples. In the holographic context we can in principle push the thermal BMN and BFSS analysis further by extending the BMN thermal calculations to higher order in the small mass expansion and the rotating BFSS analysis to more general angular momenta. It will be very interesting to test any of these M-theory predictions with numerical Monte Carlo methods. It is well-known that 4d $\mathcal{N}=8$ gauged supergravity has many stable AdS$_4$ vacua that preserve less than maximal supersymmetry and uplift to solutions of 11d supergravity with internal $G_4$ flux, see \cite{Comsa:2019rcz,Bobev:2019dik} and references therein. Using exceptional field theory methods one can compute the full mass spectrum of 11d KK modes for each of these vacua as discussed in \cite{Malek:2019eaz}, see \cite{Samtleben:2025fta} for a review and further references. A notable feature of these spectra is that with the exception of the maximally supersymmetric AdS$_4\times S^7$ vacuum they always contain modes dual to non-BPS operators in the dual CFT in addition to the familiar KK towers of BPS operators. In the presence of the eight-derivative terms in 11d the KK spectrum of these AdS vacua is modified and it is expected that the unprotected modes will receive corrections to their masses which will translate to $1/N$ corrections to the conformal dimensions of the dual CFT operators. Preliminary numerical investigations indeed confirm this expectation for the AdS$_4$ $\mathcal{N}=2$ supersymmetric solution of \cite{Warner:1983vz,Corrado:2001nv}. It will be interesting to study these corrections systematically and perhaps adapt the ExFT methods to calculate them. More generally, we expect that the eight-derivative corrections we discussed in this work will modify holographic three- and higher-point correlators and it will be interesting to understand how to attack these technically challenging calculations in an efficient manner.

We showed how our eight-derivative results in 11d can be used to derive the bosonic action of 4d $\mathcal{N}=2$ minimal gauged supergravity up to eight-derivatives. We have however not rigorously established the consistency of this truncation at the level of the equations of motion. Presumably this should be doable, albeit probably it is technically challenging. It should be possible to perform similar calculations to find explicit higher-derivative corrections to other lower-dimensional gauged supergravities in various dimensions and varying amount of supersymmetry. Two notable examples that will be most interesting to work out are the higher-derivative actions of the 4d and 7d maximally supersymmetric gauged supergravities arising from reductions of M-theory on $S^7$ and $S^4$, respectively. Another interesting target that deserves special attention is the higher-derivative modification of the STU model of 4d $\mathcal{N}=2$ gauged supergravity. These theories are of particular interest in the AdS/CFT correspondence and enjoy special symmetry and duality structures that may help elucidate and organize their higher-derivative corrections.

Recently, methods from equivariant localization in 11d supergravity have been used to elegantly compute the on-shell action of supersymmetric backgrounds of the theory including the effects of the $A_3\wedge X_8$ higher derivative correction, see \cite{BenettiGenolini:2026cdw,BenettiGenolini:2026cyc}. It will be interesting to employ these methods on the full eight-derivative effective action and understand which terms in it play a role in the calculation of supersymmetric observables.

The eight-derivative effective action can also be used to study compactifications of M-theory on special holonomy manifolds. On Calabi--Yau fourfolds it determines the
corrections to the three-dimensional effective theory, and through the duality with F-theory to four-dimensional
vacua, including the contributions of the $\mathcal L_{(1,6,0)}$ and $\mathcal L_{(0,8,0)}$ terms in the presence of flux
\cite{1408_5136,1702_08404,1901_04758}. Reductions on manifolds of $G_2$ holonomy as well as Calabi--Yau threefolds are other natural areas for further exploration. Upon a reduction on $S^1$ the 11d  action is expected to provide the one-loop eight-derivative terms of the type IIA string theory
effective action together with their dependence on the dilaton, the NS--NS two-form and the Ramond--Ramond fields. Working this action out explicitly and studying its potential applications is an interesting open problem.

Our results also provide a concrete target for superspace and pure-spinor constructions of the eight-derivative
invariant \cite{hepth0305129,hepth0409107,1612_02021}. We find no second supersymmetry invariant with a non-vanishing bosonic amplitude with up to
eight particles, while the superspace analysis of \cite{1612_02021} finds two. With momenta and polarizations in ten
dimensions we also find two, $J_0$ and $\JM$ with $A_3\w X_8$, which are the tree-level and one-loop terms of the type
IIA effective action and differ in their dependence on the dilaton. In eleven dimensions the dilaton is a component
of the metric and therefore covariance admits only the second invariant. It would be interesting to establish whether the second invariant
of \cite{1612_02021} is the lift of $J_0$ with a dependence on the component of the metric forbidden by covariance.

The action we presented determines the eight-derivative tree amplitudes of M-theory in flat space with any number of external
bosons. It reproduces the known four- and five-point amplitudes
\cite{hepth9704145,hepth9706175,hepth9707134,hepth0507178,0807_2421,1307_3534},
which are equivalent to the type IIA one-loop string amplitudes.
It gives the six-point amplitudes with all external states in components;
in pure-spinor superspace these are known in compact form \cite{1603_04790,1812_10971}.
It predicts the seven- and eight-point amplitudes (from $G^6R$ and $G^8$),
for which string theory provides at present only conjectural superspace
expressions \cite{1812_10971}. Needless to say it is important to understand better these relations to string theory amplitudes. In AdS$_4$ these amplitudes control, through the flat-space limit, holographic correlators at order $C_T^{-5/3}$ in the dual ABJM theory beyond the four-point function of the stress-tensor multiplet, and the higher mass derivatives of the free energy on $S^3$. These derivatives compute integrated correlators of the ABJM theory, see \cite{1711_07343,1804_00949,1808_10554,1906_07195,2102_05643,2107_10274},
and it will be interesting to unpack this structure.

The methods in this paper can in principle be used to compute the next order in the M-theory effective action. This is a collection of 14-derivative terms at order $\ell_{p}^{12}$ of the schematic form $D^6R^4$ and its completion with terms involving the four-form. Counting the number of independent bosonic terms, as we did in Section~\ref{sec:sugra}, leads to a daunting conclusion. There are 909,399,830 terms, i.e. almost a billion bosonic terms. Clearly if this action is to be used for the type of applications we described in this paper it needs to be organized and presented in a more efficient way. To this end it is important to understand structural questions about the M-theory effective action and seek principles and methods to efficiently organize it. Perhaps techniques from exceptional field theory \cite{Samtleben:2025fta} and exceptional geometry \cite{PiresPacheco:2008qik} relying on the E$_7$ or E$_8$ structure of the reduction of the theory to 4 and 3 dimensions will play an important role? Or maybe ideas from the E$_{11}$ structure studied by West and collaborators, see \cite{West:2016xro} for a review, will be illuminating?

We hope that some readers can use the results in this paper and the accompanying online repository to find other applications of the eleven-dimensional eight-derivative action and to perhaps employ these results as a stepping stone towards a better understanding of the structure of  M-theory.

\section*{Acknowledgements}
We thank Anthony Charles, Junho Hong, Kiril Hristov, Silviu Pufu, Valentin Reys, Saman Soltani, and Jesse van Muiden for useful discussions. NB is supported in part by FWO projects G003523N, G094523N, and G0E2723N, as well as by the KU Leuven C1 project C16/25/01. FFG is supported in part by the Science and Technology Facilities Council
(Consolidated Grant ST/C004240/1). We acknowledge the use of the IRIDIS High Performance Computing Facility, and associated support services at the University of Southampton, for the derivation of some of the results in this work.

\appendix
\section{Conventions}\label{app:conventions}

In this appendix we collect the conventions used throughout the paper, together with the normalizations that enter
the comparisons with the literature: the definitions of $t_8$, of the Lovelock densities and of the Pontryagin
forms, and the dictionary to the notation of the papers with which we compare most often.

\subsection{Geometry, forms and the action}\label{sec:W4-conv-geometry}

We use mostly-plus signature. Eleven-dimensional coordinate indices are $M,N,P,\dots$, four-dimensional ones
$\mu,\nu,\dots$, and frame indices $a,b,\dots$. The Riemann tensor is defined by
\begin{equation}\label{eq:W4-riemann}
[\nabla_M,\nabla_N]V^P=R^P{}_{QMN}V^Q\,,\qquad R_{MN}=R^P{}_{MPN}\,,
\end{equation}
so that spheres have positive scalar curvature. A $p$-form is $\omega_p=\frac1{p!}\,\omega_{M_1\cdots M_p}\,\rmd
x^{M_1}\wedge\dots\wedge\rmd x^{M_p}$, and the four-form field strength and its potential are related by
$G_4=\rmd A_3$, in components $G_{MNPQ}=4\,\partial_{[M}A_{NPQ]}$. In long contractions, such as the printed action of
Appendix~\ref{app:action}, we write the components of $G_4$ as $G_{MNPQ}$ and use $G\equiv G_4$ when no form degree
needs to be shown. The orientation is fixed by $\eps_{01\cdots10}=+\sqrt{-g}$.
The curvature two-form is $R^a{}_b=\frac12R^a{}_{bMN}\,\rmd x^M\wedge\rmd x^N$, traces of its powers are
$\Tr R^n=R^{a_1}{}_{a_2}\wedge R^{a_2}{}_{a_3}\wedge\dots\wedge R^{a_n}{}_{a_1}$, and the Pontryagin forms are
\begin{equation}\label{eq:W4-pontryagin}
p_1=-\frac1{8\pi^2}\Tr R^2\,,\qquad p_2=\frac1{128\pi^4}\Big[(\Tr R^2)^2-2\Tr R^4\Big]\,.
\end{equation}

The two-derivative action is \eqref{eq:S2} and its field equations are \eqref{eq:W1-eom}, with the Einstein equation in
trace-reversed form. The gravitational coupling, the M2-brane tension and the
coefficient of the eight-derivative action are
\begin{equation}\label{eq:W4-normalizations}
2\kappa_{11}^2=(2\pi)^8\lp^9\,,\qquad T_{M2}=\frac1{(2\pi)^2\lp^3}\,,\qquad b_1=\frac1{(2\pi)^4\,3^2\,2^{13}}\,,
\end{equation}
so that
\begin{equation}\label{eq:W4-b1T}
b_1T_{M2}=\frac1{2\kappa_{11}^2}\,\frac{\pi^2}{18432}\,\lp^6\,.
\end{equation}
The eight-derivative action \eqref{eq:S8} is normalized by $b_1T_{M2}$, with unit weight on $t_8t_8R^4$, and every
coefficient quoted in this paper is in these units. The value of $b_1$ comes from the one-loop amplitude of
eleven-dimensional supergravity on a torus matched to type IIB string theory
\cite{hepth9706175,hepth9707134} and was put in this form in \cite{hepth0005072}; it multiplies the whole action and
plays no role in the determination of any ratio of couplings.

\subsection{Tensors in the action}\label{sec:W4-conv-tensors}

The tensor $t_8$ \cite{Green:1987mn,Polchinski:1998rr} is defined by its contraction with four antisymmetric
matrices $M_i$,
\begin{equation}\label{eq:W4-t8}
\begin{split}
t_8M_1M_2M_3M_4={}&8\Tr\big(M_1M_2M_3M_4+M_1M_3M_2M_4+M_1M_3M_4M_2\big)\\
&-2\big(\Tr M_1M_2\,\Tr M_3M_4+\Tr M_1M_3\,\Tr M_2M_4+\Tr M_1M_4\,\Tr M_2M_3\big)\,,
\end{split}
\end{equation}
so that $t_8M^4=24\Tr M^4-6(\Tr M^2)^2$. The three single traces in \eqref{eq:W4-t8} are the three inequivalent
cyclic orderings of four matrices, which makes $t_8$ symmetric under permutations of its arguments.\footnote{A
version of \eqref{eq:W4-t8} with a third single trace that is not equivalent to $\Tr M_1M_3M_4M_2$ is not
permutation symmetric, although it gives the same $t_8M^4$.} With it,
$t_8t_8R^4=t^{a_1\cdots a_8}\,t^{b_1\cdots b_8}\,R_{a_1a_2b_1b_2}\cdots R_{a_7a_8b_7b_8}$, one $t_8$ acting on the
first index pair of each Riemann tensor and the other on the second.

The Lovelock densities are
\begin{equation}\label{eq:W4-lovelock}
L_p=\frac1{2^p}\,\delta^{a_1\cdots a_{2p}}_{b_1\cdots b_{2p}}\,
R_{a_1a_2}{}^{b_1b_2}\cdots R_{a_{2p-1}a_{2p}}{}^{b_{2p-1}b_{2p}}\,,
\end{equation}
with $L_1=R$ and $L_2$ the Gauss--Bonnet density. We refer to $L_4$ as the Euler-type density, and the two combinations
of $t_8t_8R^4$ with it that appear at this order are
\begin{equation}\label{eq:W4-J0JM}
J_0=t_8t_8R^4-4L_4\,,\qquad \JM=t_8t_8R^4+4L_4\,.
\end{equation}
In Lorentzian signature $4L_4=-\frac1{4!}\eps_{11}\eps_{11}R^4$, so that $J_0$ and $\JM$ are
$t_8t_8R^4\pm\frac1{4!}\eps_{11}\eps_{11}R^4$, where in $\eps_{11}\eps_{11}R^4$ the last three indices of the two
$\eps$ tensors are contracted with each other. On a product manifold the Lovelock densities factorize as
$L_n(M\times N)=\sum_p\binom np L_p(M)\,L_{n-p}(N)$. The combination $J_0$ is the tree-level $\alpha'^3$ term of type
II string theory; $\JM$ is the combination that appears in the eleven-dimensional action.

The eight-form $X_8$ is \eqref{eq:X8}, and the action contains $-T_{M2}\int A_3\wedge X_8$, with the same sign as the
Chern--Simons term of \eqref{eq:S2}. This relative sign is a statement about forms and does not depend on how the
alternating tensor is represented in components.
With the coupling $A_3\wedge X_8$ the three-form equation of \eqref{eq:W1-eom} becomes
\begin{equation}\label{eq:W4-formeq}
\rmd\star G_4+\frac12\,G_4\wedge G_4+(2\pi\lp)^6X_8=(2\pi\lp)^6\,q\,\delta_8\,,
\end{equation}
where $\delta_8$ is the Poincar\'e dual of the worldvolume of an M2-brane source of charge $q$, and where we have
omitted the contribution $\rmd\star\mathcal P_8$ of the local eight-derivative terms, with $\mathcal P_8$ the
variational derivative of $\mathcal L_8$ with respect to $G_4$, which for the classes with $\nabla G_4$ includes the
term $-\nabla_M\big(\partial\mathcal L_8/\partial\nabla_MG_4\big)$. This contribution is exact in the bulk, but its
integral over the internal space at infinity, the local part of the electric displacement, adds to the charge measured
there, and it is included in the charge conjugate to $\mu$ in Section~\ref{sec:holo-mu}. The curvature
therefore contributes to the M2-brane charge measured at infinity, which is the origin of the shift of the charge on
$\AdS_4\times S^7/\mathbb Z_k$ quoted in Section~\ref{sec:W1-known}.

\subsection{Relation to other notation}\label{sec:W4-conv-literature}

Tseytlin \cite{hepth0005072} writes $\sqrt g$ for the eleven-dimensional measure and $F_4$, $\mathcal C_3$ for our
$G_4$, $A_3$. In his notation $J_0=t_8t_8R^4+\frac14E_8$ with $E_8=\frac1{3!}\eps_{11}\eps_{11}R^4$, which is the
$J_0$ of \eqref{eq:W4-J0JM}, and $\mathcal I_2=\frac14E_8+2\,\eps_{11}\mathcal C_3\big[\Tr R^4-\frac14(\Tr
R^2)^2\big]$, so that the eight-derivative action of M-theory is $b_1T_{M2}\int(J_0-2\mathcal I_2)$, whose curvature
part is $\JM$. His alternating tensor is minus ours, as follows from the Chern--Simons term of his two-derivative
action, $-\frac1{6\cdot3!\cdot(4!)^2}\,\eps_{11}\mathcal C_3F_4F_4$ in eq.~(3.1) of \cite{hepth0005072}, which is
the Chern--Simons term of \eqref{eq:S2} only with this sign. With it the terms of $-2\mathcal I_2$ with one $\eps_{11}$
are the two monomials of \eqref{eq:W5-CS} with their weights $4$ and $-1$, and the relative sign of the two
Chern--Simons terms, which does not depend on the convention, is the same as ours.

In \cite{2607_06493} the two-derivative action is written in Euclidean signature as
$S=-\frac{2\pi}{(2\pi\lp)^9}\int\big\{\star(R-\frac12|G_4|^2)+\frac{\rmi}6A_3\wedge G_4\wedge G_4\big\}$ with
$G_4=\rmd A_3$. The prefactor is $\frac1{2\kappa_{11}^2}$ with $2\kappa_{11}^2=(2\pi)^8\lp^9$, the terms of
this action have the normalizations of those of \eqref{eq:S2}, and the AdS radius $L$ used there is ours, so that
$N=\frac{2}{\pi^2k}\frac{L^6}{\lp^6}$ for $\AdS_4\times S^7/\mathbb Z_k$, in agreement with \eqref{eq:W1-FRquant}.
In \cite{2106_04581} the four-derivative action of minimal gauged supergravity is written in Euclidean signature in
terms of $L^2/G_N$, with $G_N$ the four-dimensional Newton constant, and two constants $c_1$, $c_2$.
The four-dimensional action of Section~\ref{sec:holo-4d} is written in the conventions of \cite{2106_04581}.

\section{Contact amplitudes on restricted states}\label{app:states}

The numbers of independent couplings in each class are given in Table~\ref{tab:classes}.
The rank of the contact amplitudes on a given set of external states counts the independent combinations of couplings those states can probe and bounds the number the supersymmetry conditions can determine.
Table~\ref{tab:ranks} gives the contact ranks for the classes with five to eight fields.
The four-field classes are fixed by a single relation on any states.

\begin{table}[t]
\centering
\begin{tabular}{llrrr}
\toprule
class & schematic & generic & NS--NS & RR $\le2$\\
\midrule
$(3,2,0)$ & $G^2R^3$ & 30 & 24 & 30\\
$(2,3,1)$ & $\eps_{11}G^2\nabla G\,R^2$ & 42 & 13 & 42\\
$(1,4,2)$ & $G^2(\nabla G)^2R$ & 147 & 85 & 147\\
$(0,5,3)$ & $\eps_{11}G^2(\nabla G)^3$ & 72 & -- & 72\\
$(2,4,0)$ & $G^4R^2$ & 120 & 78 & 120\\
$(1,5,1)$ & $\eps_{11}G^4\nabla G\,R$ & 237 & -- & 237\\
$(0,6,2)$ & $G^4(\nabla G)^2$ & 348 & 75 & 340\\
$(1,6,0)$ & $G^6R$ & 172 & 36 & 167\\
$(0,7,1)$ & $\eps_{11}G^6\nabla G$ & 260 & 22 & 241\\
$(0,8,0)$ & $G^8$ & 147 & 24 & --\\
\bottomrule
\end{tabular}
\caption{Ranks of the contact amplitudes of the classes with five to eight fields. The third column gives the rank
at generic momenta in eleven dimensions, which is the number of couplings. The last two columns give the rank on NS--NS
states and on states with at most two Ramond--Ramond legs.
The NS--NS column uses ten-dimensional gravitons and two-forms and also includes the dilaton for $(1,4,2)$ and $(2,4,0)$.
For the last two columns the momenta span up to ten dimensions for the five- and six-field classes and three dimensions for the seven- and eight-field classes.
A dash marks a rank that we did not need.}
\label{tab:ranks}
\end{table}

On NS--NS states the contact ranks of $\mathcal L_{(3,2,0)}$ and $\mathcal L_{(2,3,1)}$ are twenty-four and thirteen, while the ranks in the supersymmetry conditions on these states are twenty-three and twelve, respectively.
Including the ten-dimensional dilaton raises the contact ranks of $\mathcal L_{(1,4,2)}$ from sixty-eight to eighty-five and of $\mathcal L_{(2,4,0)}$ from fifty-four to seventy-eight. States with two Ramond--Ramond legs see all couplings of the five-field
classes, of $\mathcal L_{(2,4,0)}$ and of $\mathcal L_{(1,5,1)}$, but not all of the others. Eight combinations of the $\mathcal L_{(0,6,2)}$ couplings, five
of the $\mathcal L_{(1,6,0)}$ couplings and nineteen of the $\mathcal L_{(0,7,1)}$ couplings vanish on every state with at most two
Ramond--Ramond legs and are seen only by states with four. For $\mathcal L_{(0,6,2)}$ these eight combinations
vanish also with the Ramond--Ramond pair on any two legs, as Bose symmetry requires, and on states whose six legs are all
Ramond--Ramond, at random and hence at generic momenta. States with
four Ramond--Ramond legs alone see all 147 couplings of $\mathcal L_{(0,8,0)}$. The string tests on NS--NS states in Section~\ref{sec:W4-strings} probe only the combinations visible on the momenta and polarizations actually used in each comparison.

With momenta in a three-dimensional subspace any four momenta are linearly dependent, and contact amplitudes
antisymmetric in four momenta vanish. At five points this removes one combination of the couplings of $\mathcal L_{(3,2,0)}$, five of
$\mathcal L_{(2,3,1)}$ and nine of $\mathcal L_{(1,4,2)}$, whose ranks drop to 29, 37 and 138. The ranks of $\mathcal L_{(2,4,0)}$,
$\mathcal L_{(1,6,0)}$, $\mathcal L_{(0,7,1)}$ and $\mathcal L_{(0,8,0)}$, on the other hand, are the same as at generic momenta, 120, 172, 260 and 147,
which is why such momenta are used only at seven and eight points (Appendix~\ref{app:W1-threed}).

\section{Tree amplitudes and supersymmetric invariants}\label{app:determination}

This appendix collects the technical ingredients of Section~\ref{sec:determination}: the recursive solution of the
two-derivative field equations that gives the tree amplitudes, the external states and their relation to pairs of
super-Yang--Mills states, the construction of the supersymmetric invariants, the unknowns of each class and the way
lower-point couplings enter off shell, the five-point results in more detail, and the justification for taking the momenta in a
three-dimensional subspace at seven and eight points.

\subsection{Tree amplitudes from the field equations}\label{app:W1-trees}

Let the external particles $1,\dots,n$ have null momenta $k_i$, all incoming, and polarizations $e_{i\,MN}$ for a
graviton, symmetric, transverse and traceless, or $a_{i\,MNP}$ for a three-form quantum, antisymmetric and transverse.
We write $g_{MN}=\eta_{MN}+h_{MN}$ and expand the fields in the plane waves of the first $n-1$ particles,
\begin{equation}\label{eq:W1-ansatz}
h_{MN}(x)=\sum_P h_{P\,MN}\,\rme^{\rmi k_P\cdot x}\,,\qquad A_{MNP}(x)=\sum_P A_{P\,MNP}\,\rme^{\rmi k_P\cdot x}\,,\qquad
k_P=\sum_{i\in P}k_i\,,
\end{equation}
where $P$ runs over the non-empty subsets of $\{1,\dots,n-1\}$, the coefficients of the one-element subsets are the
polarizations, and only terms in which each particle appears at most once are kept. A product of two such expansions has
the coefficients $(XY)_P=\sum_{Q\subseteq P}X_QY_{P\setminus Q}$, and a derivative acts as $\partial_M\to\rmi k_{P\,M}$.
The field equations \eqref{eq:W1-eom} contain the inverse metric and $\sqrt{-g}$, which are not polynomial in $h$, but
both are determined by polynomial recursions. The inverse metric follows from $g_{MK}g^{KN}=\delta_M^N$, and the density
from $\delta\sqrt{-g}=\frac12\sqrt{-g}\,g^{MN}\delta g_{MN}$ applied to the variation that multiplies the coefficient of
each subset by its number of elements $|P|$:
\begin{equation}\label{eq:W1-ginv}
\begin{split}
(g^{-1})_P&=-\eta^{-1}\sum_{\emptyset\neq Q\subseteq P}h_Q\,(g^{-1})_{P\setminus Q}\,,\qquad
(g^{-1})_\emptyset=\eta^{-1}\,,\\
|P|\,(\sqrt{-g})_P&=\frac12\sum_{\emptyset\neq Q\subseteq P}\tau_Q\,(\sqrt{-g})_{P\setminus Q}\,,\qquad
\tau_P=\sum_{\emptyset\neq Q\subseteq P}|Q|\,\Tr\big[(g^{-1})_{P\setminus Q}\,h_Q\big]\,.
\end{split}
\end{equation}
With these, the connection, the Ricci tensor, the field strength with raised indices and the right-hand sides of
\eqref{eq:W1-eom} follow by successive products. We fix the gauge by
\begin{equation}\label{eq:W1-gauge}
\partial^Mh_{MN}=\frac12\,\partial_Nh^M{}_M\,,\qquad \partial^MA_{MNP}=0\,,
\end{equation}
with indices raised by $\eta$, which the external polarizations satisfy. In this gauge the linear parts of the Ricci
tensor and of the three-form equation reduce to $-\frac12\Box h_{MN}$ and $\Box A_{MNP}$ up to normalization, so that the
coefficient of a subset with two or more elements is given by the non-linear terms of the field equations, evaluated on
the coefficients of its proper subsets, divided by $k_P^2$. The gauge conditions are preserved by the recursion: the
contracted Bianchi identity and the conservation of the source of the Einstein equation imply that the violation of the
first condition obeys a homogeneous equation with the operator $\Box$, and the divergence of the three-form equation
vanishes identically. We have verified that the coefficients constructed in this way satisfy the complete non-linear
field equations and the gauge conditions.

At the last step, $P=\{1,\dots,n-1\}$, the momentum $k_P=-k_n$ is null and the field equations cannot be solved for the
coefficient. Their residual on the lower coefficients is the amputated current, and its contraction with the polarization
of particle $n$ is the amplitude. The residuals of the Einstein equation and of the three-form equation enter with the
relative weight given by the ratio of the variations of \eqref{eq:S2} with respect to the metric and to the three-form,
\begin{equation}\label{eq:W1-variation}
\delta S_2=\frac1{2\kappa_{11}^2}\int\rmd^{11}x\,\Big[-\sqrt{-g}\,\mathcal E^{MN}\delta g_{MN}
+\frac16\,\mathcal E_A^{NPQ}\delta A_{NPQ}\Big]\,,
\end{equation}
with $\mathcal E^{MN}$ the Einstein tensor minus the stress tensor and $\mathcal E_A$ the difference of the two sides of
the three-form equation, so that the three-form residual enters with the relative weight $-\tfrac16$.
This weight, and the coefficient of the stress tensor in \eqref{eq:W1-eom}, are tested by Bose symmetry between graviton
and three-form legs: with either of them changed the amplitude depends on which particle is taken last. The trace term of
the Einstein equation is tested by the consistency of the gauge condition. The amplitude of one graviton and three
three-form quanta is linear in the Chern--Simons coefficient, and that of four three-form quanta contains a part
quadratic in it from the exchange of a three-form between two Chern--Simons vertices; since gauge invariance and Bose
symmetry hold for each power of this coefficient separately, its value is tested only by supersymmetry
(Appendix~\ref{app:W1-states}).

For an eight-derivative operator the same solution, now sourced by all $n$ particles, is inserted in
\eqref{eq:W1-onshell}. At five points, for example, the fifth particle is distributed over a monomial of four factors in
three ways: one factor carries a two-particle current, in which case it is the full non-linear curvature or covariant
derivative of that current; one inverse metric that contracts two indices carries a graviton; or the measure carries a
graviton, which does not contribute for traceless polarizations. We have verified that the amplitude of every monomial of
$t_8t_8R^4$, $\mathcal L_{(2,2,2)}$ and $\mathcal L_{(0,4,4)}$ is gauge invariant by itself at five points, and that the test fails for
graviton legs when either the gravitons on the inverse metrics or the quadratic terms of the curvature are omitted.

Besides gauge invariance and Bose symmetry, the amplitudes pass two further tests before they are used, neither of which
is built into the construction: they do not depend on the gauge parameter when the gauge condition is deformed within
the family of de Donder gauges, and they factorize on two-particle poles into amplitudes with fewer particles.

\subsection{Product states and the eleventh direction}\label{app:W1-states}

With momenta in the hyperplane orthogonal to the eleventh direction, which we denote by $y$, the external states are
products of the states of two copies of ten-dimensional super-Yang--Mills theory. For the super-Yang--Mills side we use
the Lagrangian $\Tr\big[-\frac14F_{mn}F^{mn}-\frac12\chi^TC\,\Gamma^mD_m\chi\big]$ with $D_m=\partial_m+[A_m,\,\cdot\,]$, in a
real Majorana representation with $C=\Gamma^0$, and compute its colour-ordered amplitudes with gluons and gluinos by the
same recursion as in Appendix~\ref{app:W1-trees}. A product of two gluons with orthogonal polarizations $\epsilon$,
$\tilde\epsilon$ is a graviton with polarization $\frac12(\epsilon_M\tilde\epsilon_N+\epsilon_N\tilde\epsilon_M)$ together
with a two-form, the components of the three-form along $y$; a product of two gluinos of opposite chirality, with wave
functions $\zeta$ and $\tilde\zeta$, is a Ramond--Ramond state, the components of the metric with one index along $y$ and of the
three-form with none:
\begin{equation}\label{eq:W1-dc}
\begin{split}
A_{MNy}&=\frac{d_B}{2}\big(\epsilon_M\tilde\epsilon_N-\epsilon_N\tilde\epsilon_M\big)\,,\\
k_{[M}h_{N]y}&=\frac{d_2}{2}\,\tilde\zeta^TC\,\Gamma_{MN}\zeta\,,\qquad
4\,k_{[M}A_{NPQ]}=d_4\,\tilde\zeta^TC\,\Gamma_{MNPQ}\zeta\,.
\end{split}
\end{equation}
The constants are not assumed. At four and five points the two-derivative amplitude summed over the eleven-dimensional
fields of each particle must equal the relation of Kawai, Lewellen and Tye \cite{KLT86},
\begin{equation}\label{eq:W1-klt}
\begin{split}
M_4&=\mathsf K_4\,s_{12}\,A(1,2,3,4)\,\tilde A(1,2,4,3)\,,\\
M_5&=\mathsf K_5\,\big[s_{12}s_{34}\,A(1,2,3,4,5)\,\tilde A(2,1,4,3,5)+s_{13}s_{24}\,A(1,3,2,4,5)\,\tilde A(3,1,4,2,5)\big]\,,
\end{split}
\end{equation}
with $s_{ij}=(k_i+k_j)^2$, for every combination of gluon and gluino states. The supergravity side is a polynomial in $d_B$,
$d_2$, $d_4$ and the other side is proportional to $\mathsf K_n$, and the two must agree for every choice of states. For four products of gluons, for two of gluons and two of
gluinos in every position, for four of gluinos, and for the corresponding five-point configurations, the same constants
solve these equations for every choice of states, which in the normalization in which every derivative is replaced by a momentum
without a factor of $\rmi$ are
\begin{equation}\label{eq:W1-dcconst}
\mathsf K_4=-\frac1{32}\,,\qquad \mathsf K_5=\frac1{128}\,,\qquad d_B=-1\,,\qquad d_2=d_4=\pm\frac18\,.
\end{equation}
Among the amplitudes tested are that of a graviton, a two-form and two three-forms, which is linear in the Chern--Simons
coefficient of \eqref{eq:S2}, and that of four three-forms, which is in part quadratic in it. When the coefficient is set
to zero or doubled, the double copy is no longer reproduced; when its sign is reversed, it is reproduced with
$d_B=+1$ and $d_2=-d_4=\pm\frac18$, as it must be, since the sign can be absorbed in a reflection of $y$.

The states with both indices along $y$ correspond to the dilaton and are not covered by orthogonal polarizations. The
simplest eleven-dimensional state that probes $y$ is a graviton with polarization
\begin{equation}\label{eq:W1-ystate}
e=a\,a-(a\cdot a)\,y\,y\,,\qquad a\cdot k=a\cdot y=0\,,
\end{equation}
which is traceless in eleven dimensions and in ten dimensions is a combination of a graviton and a dilaton. In terms of
product states it is $(a,a)+\gamma\,(a\cdot a)\sum_{i=1}^8(w_i,w_i)/(w_i\cdot w_i)$, where the $w_i$ form an orthogonal
basis of the polarizations transverse to $k$ and to a reference vector. The two-derivative amplitudes with two such legs
at four points allow $\gamma=-\frac12$ and $\gamma=\frac14$, which differ by the sign of the dilaton, and the amplitude
with two Ramond--Ramond states, linear in $\gamma$, selects $\gamma=-\frac12$, the value implied by the relation between
the eleven-dimensional metric and the string-frame metric.

On the ten-dimensional slice the reflection $y\to-y$ together with $A_3\to-A_3$ acts as $(-1)^{F_L}$: it is odd on the
Ramond--Ramond states $A_{MNP}$, $h_{My}$ and even on $A_{MNy}$, $h_{MN}$, $h_{yy}$. Every amplitude with an odd number of
Ramond--Ramond legs therefore vanishes. In eleven-dimensional terms, every diagram of an amplitude with an odd number of
three-form legs contains an odd number of epsilon tensors, from parity-odd terms and Chern--Simons vertices, and with an
even number of legs an even number of them, so that the classes with $n$ fields separate by their content of three-form
legs.

\subsection{The supersymmetric invariants}\label{app:W1-space}

With thirty-two supercharges in ten and eleven dimensions the four-point superamplitude is a unique kinematic factor
times a symmetric function of the Mandelstam invariants \cite{GSB82}. The uniqueness can be seen from the
supersymmetry algebra alone. For one copy of ten-dimensional super-Yang--Mills theory the sixteen states
of each of four particles span a space of dimension $16^4=65536$. On it the sixteen supercharges anticommute, since
their anticommutator is proportional to the total momentum, and they generate an exterior algebra of dimension
$2^{16}=65536$. The space of states is a free module of rank one over this algebra, a copy of the algebra itself, whose
only invariant functional is its top component: the kinematic factor of the open superstring. The amplitudes of type
IIA supergravity at four points are therefore multiples of the product of the two kinematic factors, which is $stu$
times the tree amplitude, for every choice of external states, and this single relation fixes all couplings with four
fields in terms of the weight of $t_8t_8R^4$.

At $n$ points the same argument gives the number of supersymmetric functionals of one copy. The sixteen supercharges
act on the tensor product $H$ of the $n$ multiplets and anticommute on it, so that $H$ is a module over the exterior
algebra $\Lambda(\mathbb C^{16})$. A module over an exterior algebra is free precisely when it is free over every
subalgebra $\mathbb C[v]/(v^2)$ generated by a single element. For a single supercharge the only obstruction would be a
spinor annihilated by every $\slashed k_i$, and none exists as long as the momenta do not span a null subspace, since
$(\sum_ia_i\slashed k_i)^2=(\sum_ia_ik_i)^2$ is non-zero for some choice of the $a_i$. A free module of rank $r$ has an
$r$-dimensional space of invariant functionals, so that
\begin{equation}\label{eq:W4-sym}
\dim\mathcal I_n=\frac{16^n}{2^{16}}=1,\,16,\,256,\,4096,\,65536\qquad(n=4,\dots,8)\,,
\end{equation}
with $\mathcal I_n$ the space of invariant functionals of one copy introduced in \eqref{eq:W1-oneCopy}, in agreement
with the explicit construction below. Freeness is also what makes the dimension of the space of type IIA
amplitudes a count of invariants of the rotations that fix the momenta, computable from characters.

On the sixteen states of a super-Yang--Mills multiplet of momentum $k$ the supercharge with parameter $\eta$ maps a gluino
$\zeta$ to the gluon $\epsilon_m=\eta^TC\,\Gamma_m\zeta$ and a gluon $\epsilon$ to the gluino $-\Gamma\cdot k\,\Gamma\cdot\epsilon\,\eta$,
and satisfies $\{Q_\eta,Q_{\eta'}\}=2\,\eta^TC\,\Gamma\cdot k\,\eta'$. An invariant of $n$ multiplets is a linear functional
on the product of their state spaces that is annihilated by all sixteen supercharges. On the first two multiplets the
supercharges generate the Clifford algebra of the non-degenerate form associated with $k_1+k_2$, whose irreducible module
is the space of the 256 states of the two multiplets. An invariant is therefore determined by its values on a vacuum
state of this module times the states of the remaining multiplets, where it must vanish on the image of the eight
supercharges that annihilate the vacuum. Solving this condition gives one invariant at four points and eight bosonic and
eight fermionic ones at five points, in agreement with \eqref{eq:W1-oneCopy}, and the super-Yang--Mills amplitudes lie in
their span. The type IIA amplitudes on bosonic states are the combinations of products of an even, bosonic invariant of each
chirality that are invariant under the rotations fixing all momenta, \eqref{eq:W1-Sn}, and the two-derivative amplitudes lie in this space for NS--NS
and Ramond--Ramond states together, with the dictionary \eqref{eq:W1-dc}.

For momenta spanning a subspace of dimension $d$, the dimensions of $\mathcal S_n$ obtained from the characters are
\begin{equation}\label{eq:W1-dims}
\begin{aligned}
&n=6: && 24,\ 97,\ 322 && (d=3,4,5)\,,\\
&n=7: && 640,\ 4010,\ 20\,694,\ 92\,633 && (d=3,\dots,6)\,,\\
&n=8: && 26\,902,\ 247\,550,\ 1\,858\,604,\ 11\,827\,460,\ 64\,834\,550 && (d=3,\dots,7)\,,
\end{aligned}
\end{equation}
and at four and five points the generic values are 1 and 5. The explicit constructions reproduce these numbers.

With momenta in three dimensions the rotations that fix them form $SO(7)$, and each copy has 2048 bosonic invariants at
seven points. We evaluate the invariants on weight states and read off the action of the generators of $SO(7)$; the
highest-weight vectors are the kernels of the simple raising operators, and each generates an irreducible representation.
Each copy decomposes as
\begin{equation}\label{eq:W1-irreps}
[0,0,0]^{10}\,[1,0,0]^{15}\,[1,1,0]^{12}\,[1,1,1]^{10}\,[2,0,0]^{6}\,[2,1,0]^{5}\,[2,1,1]^{3}\,[3,0,0]\,,
\end{equation}
with the multiplicity of each representation as exponent, in agreement with the characters. The invariant pairings of
equal representations of the two copies span $\mathcal S_7$, whose dimension is the sum of the squares of the multiplicities,
$100+225+144+100+36+25+9+1=640$. We have verified that every element of this space is invariant under a further generic
rotation, and that the product of two seven-point super-Yang--Mills amplitudes lies in it for NS--NS and Ramond--Ramond
states. The latter test replaces the one with the two-derivative supergravity amplitude, which vanishes at seven points on
these kinematics.

At eight points we use product states that are weight vectors, with weight $\varpi$ in one copy and $-\varpi$ in the
other, and their eleven-dimensional polarizations, which have metric and three-form components. A
basis element of $\mathcal S_8$ built from the pairing of a representation $\rho$ is non-zero on such a state only if $\rho$
contains the weight $\varpi$, so that the states of weight $\varpi$ involve $\sum_{\rho\ni\varpi}m_\rho^2$ elements of the space,
with $m_\rho$ the multiplicities. For a few weights this number is one: on the states of such a weight the space of
supersymmetric amplitudes is one-dimensional, and the condition \eqref{eq:W1-bootstrap} states that the eight-derivative
amplitude is proportional to one known functional. We use the weight $\varpi=4e_1$, with $e_i$ an orthonormal basis
of weights of $SO(7)$, for which a single pairing of multiplicity one contributes, and about 170 such states with
gluons and gluinos at each kinematic point. The two-derivative amplitude, a double copy, is invariant under the
rotations of each copy separately and vanishes on these states. We have tested the method at seven points, on states of a
weight of the same kind, where the action with the seven-field couplings already fixed satisfies every condition, and
the conditions fail when a single seven-field coefficient is changed.

Besides these tests, the construction distinguishes the two type II
theories: at five points the type IIA one-loop amplitude written in pure-spinor superspace lies in the space built from
functionals of opposite chiralities and not in the one built from functionals of equal chiralities, which is the space of
type IIB. The colour-ordered super-Yang--Mills amplitudes with gluons and gluinos lie in the span of the invariants of
one copy up to six points, while a non-supersymmetric deformation of them does not.

\subsection{The unknowns and couplings off shell}\label{app:W1-unknowns}

The unknowns of a class are the coefficients of its independent contact amplitudes. To enumerate them we use
polarizations of product form, $e=\varepsilon\otimes\bar\varepsilon+\bar\varepsilon\otimes\varepsilon$ with
$\varepsilon\cdot\bar\varepsilon=0$ for a graviton and $a=u_1\wedge u_2\wedge u_3$ for a three-form, which together
span all polarizations. The linearized Riemann tensor is then a sum of products of the two-forms $k\wedge\varepsilon$
and $k\wedge\bar\varepsilon$, and the linearized field strength is the decomposable four-form $k\wedge u_1\wedge
u_2\wedge u_3$. A full contraction of decomposable forms is fixed, up to normalization, by the number of index pairs
contracted between each two of them, so that the most general contact amplitude of a class is a combination of terms
labelled by these numbers, by the momenta contracted into each form, and by a monomial in the Mandelstam invariants.
Each term is a signed sum of products of minors of the matrix of scalar products of the momenta and polarizations, and
for the parity-odd classes $\eps_{11}$ enters as one more decomposable form, whose contraction with eleven vectors is a
determinant. The enumeration contains every such term, so that after summing each term over the permutations of identical
particles the resulting functions span all contact amplitudes of the class. We compute their rank modulo a large prime
at rational momenta in eleven dimensions, which respects every identity among monomials, including those special to
eleven dimensions, at more kinematic points than the rank; the rank is unchanged when half of the points are dropped.
The unknowns are the coefficients of a maximal independent set of these Bose-symmetric contractions.

The rank computed at random points modulo a prime is a lower bound on the number of independent couplings of a class.
An upper bound is the number of independent operators of the class modulo field redefinitions, total derivatives and
all identities in eleven dimensions, which we compute exactly from the Hilbert series of on-shell operators
\cite{1706_08520}: the number of $SO(1,10)$ singlets in the symmetrized products of the on-shell field strengths and
their derivatives, with total derivatives removed by the Koszul complex of the total momentum. As in
\cite{1706_08520}, this count assumes that the Koszul complex of the total momentum has no higher homology for four or
more fields; its agreement with the exact ranks in the twelve classes where both are known supports this. The count
equals the rank in every class except $R^4$, where it is one larger because the quartic Euler-type density has a
vanishing four-point amplitude. For $\mathcal L_{(0,7,1)}$, where only 6333 of the 20\,250 contractions were
evaluated, both bounds are 260, which fixes the number of couplings of the class.

Once a class is fixed in this basis, it is written as a combination of covariant monomials of the Riemann tensor, $G_4$
and its covariant derivatives, in the scheme of Section~\ref{sec:sugra}. Each Bose-symmetric contraction of linearized
field strengths is the linearization of a covariant monomial, so that the change of basis is exact. The covariant form
is what enters the amplitudes with more particles, and we have verified that it reproduces the contact amplitudes from
which it was obtained at kinematics not used to construct it. The coefficients of the covariant monomials are those
printed in Appendix~\ref{app:action}.

In an amplitude with more particles a lower-point operator enters with legs off shell, through a multi-particle current
in one of its factors. As a result, every coupling of a class must be known before the amplitudes with more particles
can be used, including the combinations that vanish on all on-shell states of a restricted kind: at six points, for instance, combinations of $\mathcal L_{(1,4,2)}$ couplings that are invisible on five-point states
with one graviton and four NS--NS two-forms enter through their off-shell remainders. This is why every class is fixed
completely, with Ramond--Ramond states where necessary. Moreover, the symmetries of a monomial under the exchange of its
factors, which are used to reduce the sums over the assignments of the particles, must be those of the off-shell
expression. A factor that carries a current, for instance the two-particle current of a graviton and an NS--NS two-form, is not
on shell, and a symmetry that holds only on shell gives wrong exchange contributions. Such an error does not show up in
the amplitudes with as many particles as the operator has fields but only with one more, where a comparison with an independent
amplitude, such as the type IIA one-loop amplitude, detects it.

\subsection{Five points}\label{app:W1-five}

The five-point amplitudes without unknowns, described in Section~\ref{sec:det-exact}, use the Euler-type density in the form
$E=\delta^{M_1\cdots M_8}_{N_1\cdots N_8}R_{M_1M_2}{}^{N_1N_2}\cdots R_{M_7M_8}{}^{N_7N_8}=16\,L_4$, with $\frac14E=4L_4$.
On five gravitons the Ricci terms of $E$ do not contribute, since the classical solution is Ricci flat; in the presence of
three-form quanta they are part of the scheme, and the action keeps them, as stated in Section~\ref{sec:W1-schemes}. The
amplitude of $E$ vanishes on four gravitons and is non-zero and gauge invariant on five.

The thirty couplings of $\mathcal L_{(3,2,0)}$ are most easily compared with the literature in the basis of thirty Ricci-free
contractions $B_{21}[n]$ of three Riemann tensors and two four-forms defined in eq.~(15) of \cite{hepth0703154}, whose
conventions for the curvature, the four-form and its normalization coincide with ours. With the Lovelock density written
out in full and unit weight on $t_8t_8R^4$, the action contains $\sum_{n=1}^{30}\beta_n\,B_{21}[n]$ with
\begin{equation}\label{eq:W1-g2r3}
\begin{aligned}
(\beta_1,\dots,\beta_{15})&=(-24,-144,192,96,-12,96,-576,384,0,768,384,384,-24,0,-192)\,,\\
(\beta_{16},\dots,\beta_{30})&=\Big(-192,192,0,192,-256,256,-384,384,384,-384,0,0,0,\frac{20}9,-\frac{40}9\Big)\,.
\end{aligned}
\end{equation}
They satisfy the relation $\beta_{29}=-\frac12\beta_{30}$ that the Noether analysis of \cite{hepth0703154} implies. When the Ricci
terms are removed from the Lovelock density, a change of scheme in the sense of Section~\ref{sec:W1-schemes}, only the last
five coefficients change, to $(\beta_{26},\dots,\beta_{30})=(64,-256,128,8,-16)$, which satisfy the same relation. Since the thirty
contractions are independent and have independent five-point amplitudes, \eqref{eq:W1-g2r3} is the $\mathcal L_{(3,2,0)}$ term of the
action of Appendix~\ref{app:action} written in another basis.

\subsection{Momenta in three dimensions}\label{app:W1-threed}

With all momenta in a three-dimensional subspace any four of them are linearly dependent, and every contact amplitude
that is antisymmetric in four momenta vanishes. Whether this costs information is a question about each class, and we
have answered it by comparing the rank of the contact amplitudes at such kinematics with the rank at generic momenta
(Appendix~\ref{app:states}). At five points every class tested loses contact terms, and the full ranks
return with momenta in four dimensions, which are generic for five particles; we therefore never use three-dimensional
momenta at five points. At six points $\mathcal L_{(2,4,0)}$ loses nothing, and at seven and eight points no class does, so the
determination of $\mathcal L_{(1,6,0)}$, $\mathcal L_{(0,7,1)}$ and $\mathcal L_{(0,8,0)}$ with such momenta is complete. In this kinematics the two-derivative
amplitudes with an odd number of particles vanish, while those with an even number do not, and the Euler-type density
does not contribute.

\section{Tests of the action}\label{app:tests}

In this appendix we describe the tests of the action that do not involve holography; the holographic ones are the
subject of Section~\ref{sec:holo}. None of the quantities compared below was used to fix any coupling, and for
each test we say what is compared with what and to which couplings the comparison is sensitive. We begin with an independent computation of the action, then turn to tests internal to the supersymmetry
conditions, to string amplitudes, to compactifications and dualities, to selection rules on tori, and to BPS branes and
Calabi--Yau fourfolds, and we close with the question of how many eight-derivative superinvariants there are.

\subsection{An independent computation}\label{sec:W4-independent}

The action has been compared with an independent computation in floating-point arithmetic. That computation follows the
principle of Section~\ref{sec:det-principle}, but it shares no code with the one of Section~\ref{sec:determination} and
differs from it in the construction of the space of supersymmetric amplitudes, which it builds as a Fock-space
realization of the free module of Appendix~\ref{app:W1-space}, decomposed into blocks of the rotations that fix the
momenta, as well as in the gauge, in the bases of couplings and in the conventions for amplitudes. The independent
computation fixes all couplings with up to six fields, and 71 combinations of the 579 couplings with seven and eight fields.
It obtained the thirty couplings of $\mathcal L_{(3,2,0)}$ from the eleven-dimensional lift of the five-point type IIA one-loop amplitude \cite{1307_3534} on states of three gravitons and two Ramond--Ramond three-forms, which probe all thirty couplings.
The NS--NS amplitudes served as a check of eleven-dimensional covariance.
A subsequent computation using the five-point supersymmetry conditions and eleven-dimensional covariance reproduced the lifted couplings to $2\times10^{-8}$ without string amplitudes as input.
The agreement of the two determinations at five fields therefore tests $\mathcal L_{(3,2,0)}$ against string theory.
In the independent computation each six-field class was fixed on one set of states and tested on others.
The class $\mathcal L_{(0,6,2)}$ was fixed on states with four Ramond--Ramond legs and two NS--NS two-forms and reproduces
the conditions on states with two or no Ramond--Ramond legs, $\mathcal L_{(1,5,1)}$ was fixed on states with two Ramond--Ramond
legs and tested on NS--NS states, and the $\mathcal L_{(2,4,0)}$ couplings obtained with Ramond--Ramond legs reproduce the 78
combinations seen by NS--NS states.

The two computations are compared through a quantity that does not depend on the basis of couplings or on the
scheme: the full on-shell eight-derivative amplitude, exchange diagrams included, in units of $b_1T_{M2}$, at common
choices of momenta and polarizations, with momenta in ten dimensions and at generic momenta in eleven. With four
particles the comparison tests $t_8t_8R^4$, $\mathcal L_{(2,2,2)}$, $\mathcal L_{(0,4,4)}$ and the parity-odd
$\mathcal L_{(1,3,3)}$; with five,
on every field content of gravitons and three-forms, it tests the Euler-type density, $A_3\wedge X_8$, $\mathcal L_{(3,2,0)}$ and the
classes $\mathcal L_{(2,3,1)}$, $\mathcal L_{(1,4,2)}$ and $\mathcal L_{(0,5,3)}$; with six, on states of two gravitons and four three-forms, of one graviton
and five three-forms and of six three-forms, it tests $\mathcal L_{(2,4,0)}$, $\mathcal L_{(1,5,1)}$ and $\mathcal L_{(0,6,2)}$, together with all
lower classes through exchange diagrams. The two computations agree on all of these amplitudes, after the map between
their conventions for $\eps_{11}$ (Appendix~\ref{app:data}) and for the sign of the tree amplitude (Section~\ref{sec:det-perturbiner}), to the precision of the floating-point
computation, between $10^{-14}$ and $5\times10^{-11}$ relative to the largest contribution. Their
six-field operators differ by terms that vanish on shell, which in a seven-point amplitude induce a shift of the $\mathcal L_{(1,6,0)}$
contact terms; this shift has been determined, and it is included whenever seven-field couplings of the two
computations are compared.

\begin{table}[t]
\centering
\begin{tabular}{lccc}
\toprule
condition & $G^6R$ & $\eps_{11}G^6\nabla G$ & $G^8$\\
\midrule
seven-point supersymmetry, NS--NS states & 36 & -- & --\\
seven-point selection rules on $T^7$ & 20 & -- & --\\
Calabi--Yau fourfolds & 4 & -- & 2\\
selection rules on $T^3$, M2- and M5-branes & -- & -- & 1\\
intersecting M2-branes & -- & -- & 5\\
M2-branes dissolved in M5-branes & \multicolumn{3}{c}{3}\\
\midrule
total & 60 & \multicolumn{2}{c}{11}\\
\bottomrule
\end{tabular}
\caption{The 71 combinations of seven- and eight-field couplings fixed by the independent computation, by the
condition that fixes them. Each entry counts the combinations that the condition adds to those of the rows above it;
the combination of $\mathcal L_{(1,6,0)}$ couplings fixed by the selection rules on $T^3$ lies among the 36 of the first row and is not
counted again.
The intersecting M2-brane row follows from the absence of forces on the smeared family under the assumptions of Section~\ref{sec:W4-branes}.
The last row of conditions fixes three combinations that involve both $\mathcal L_{(0,7,1)}$ and
$\mathcal L_{(0,8,0)}$. The action satisfies every one of these conditions.}
\label{tab:W4-71}
\end{table}

At seven and eight fields the independent computation fixes the combinations listed in Table~\ref{tab:W4-71}, by the
seven-point supersymmetry condition on NS--NS states and by the conditions described in
Sections~\ref{sec:W4-torus} and~\ref{sec:W4-branes}. The first row is the supersymmetry condition that also enters our
determination, imposed by another code and at other momenta, while the other rows give additional conditions.
The action satisfies all the conditions in the table.
The table counts only combinations whose independence of the preceding rows we have established.
In particular, we have not included the eight-point tests on $T^7$ described in Section~\ref{sec:W4-torus}.
The supersymmetry conditions that determine all 579 couplings are themselves strongly overdetermined
(Section~\ref{sec:W4-internal}). The holographic tests of Section~\ref{sec:holo} mostly probe combinations
already among the 71.

\subsection{Tests within the supersymmetry conditions}\label{sec:W4-internal}

Every system of supersymmetry conditions that we solve has more conditions than unknowns
(Table~\ref{tab:W1-systems}), and its consistency is a test of the couplings with fewer fields that enter it through
exchange diagrams and covariant completions. At five points the systems for $\mathcal L_{(2,3,1)}$ and $\mathcal L_{(1,4,2)}$ have no solution
when the coefficient of $\mathcal L_{(2,2,2)}$ or of $\mathcal L_{(0,4,4)}$ is changed or when the parity-odd
$\mathcal L_{(1,3,3)}$ is reversed or left out. At six points the system for $\mathcal L_{(2,4,0)}$ has no solution when the
coefficient of any one of $t_8t_8R^4$, $\mathcal L_{(2,2,2)}$, $\mathcal L_{(0,4,4)}$, $\mathcal L_{(1,3,3)}$,
$\mathcal L_{(3,2,0)}$, $\mathcal L_{(2,3,1)}$ or $\mathcal L_{(1,4,2)}$ is changed, and the systems for $\mathcal L_{(0,6,2)}$ and $\mathcal L_{(1,5,1)}$ fail in the same way when any
of the four- or five-field terms that enter them is doubled. At seven points the systems for $\mathcal L_{(1,6,0)}$ and
$\mathcal L_{(0,7,1)}$ have no solution when the coefficient of $\mathcal L_{(2,2,2)}$ is changed, when $\mathcal L_{(0,6,2)}$ or
$\mathcal L_{(1,3,3)}$ is doubled, or when $\mathcal L_{(2,4,0)}$ or $\mathcal L_{(1,5,1)}$ is left out. The equations for $n$ particles
therefore test the couplings with fewer fields that enter them, at least in the directions changed by these controls.
Each class is moreover fixed by conditions imposed at more than one choice of momenta, and for every class with six or
more fields except $\mathcal L_{(0,6,2)}$ the conditions at a single choice already give the same couplings.

Field contents with at most three three-form legs receive no contact term from the six-field classes, each of which
contains at least four four-forms. On such states the six-point amplitude of the couplings with four and five fields
must be supersymmetric as it stands, with nothing left to adjust. We have verified that it is, on states with gravitons
and up to two three-form legs, NS--NS and Ramond--Ramond, and moreover that the action is the only supersymmetric
combination of $t_8t_8R^4$, the Euler-type density, the two Chern--Simons structures, $\mathcal L_{(2,2,2)}$ and
$\mathcal L_{(3,2,0)}$ on these states: leaving their weights free, the six-point conditions return the weights of the action. The
six-point comparison is thus a test of the pure-curvature terms, of $A_3\wedge X_8$ and of $\mathcal L_{(3,2,0)}$ by amplitudes that
were not used to fix them.

The couplings of $\mathcal L_{(2,4,0)}$ were fixed on states without the ten-dimensional dilaton. On six-point states with dilaton legs,
which were not used, the amplitude of the action is supersymmetric, and it ceases to be so when any one coefficient is
changed.

At seven points, field contents with fewer than six three-form legs receive no contact term from the seven-field
classes, and the supersymmetry condition tests the couplings through six fields with nothing left to fit. With momenta
in a three-dimensional subspace, on states of three gravitons and four NS--NS two-forms and on states of seven
gravitons, the seven-point amplitude of the action is supersymmetric. Leaving the weights of $\mathcal L_{(2,2,2)}$,
$\mathcal L_{(0,4,4)}$, $\mathcal L_{(3,2,0)}$, $\mathcal L_{(2,4,0)}$ and $\mathcal L_{(1,4,2)}$ free, with $t_8t_8R^4$ normalized to one, the conditions return
the weights of the action, and dropping or reversing any one contribution destroys the agreement. However, $\mathcal L_{(3,2,0)}$ is
only weakly probed by these states, and with momenta in three dimensions the Euler-type density does not contribute,
so that this test does not reach it.

\subsection{String amplitudes}\label{sec:W4-strings}

With momenta in ten dimensions the eleven-dimensional tree amplitude with one eight-derivative insertion must coincide
with the zero-winding part of the type IIA one-loop amplitude at order $\alpha'^3$. The one-loop amplitudes are known in
closed form, and we evaluate them on NS--NS states, so that they test the combinations of couplings seen by such
states (Table~\ref{tab:ranks}). The tree-level $\alpha'^3$ term, whose curvature part is $J_0$, does not survive in
eleven dimensions and plays no role here.

At four fields the agreement of $\mathcal L_{(2,2,2)}\sim(\nabla G)^2R^2$ and $\mathcal L_{(0,4,4)}\sim(\nabla G)^4$
with the one-loop superparticle amplitudes of \cite{hepth0507178} and with the trace form of
\cite{Aggarwal:2025lxf} was described in Section~\ref{sec:det-result}. At five fields the thirty $\mathcal L_{(3,2,0)}$ couplings
satisfy the relation of \cite{hepth0703154} given below \eqref{eq:W1-g2r3}, and the full five-point amplitude of the action agrees with that of the independent computation, whose $\mathcal L_{(3,2,0)}$
was obtained from the type IIA one-loop amplitude on states with two Ramond--Ramond three-forms, as described in Section~\ref{sec:W4-independent}.
The $\mathcal L_{(3,2,0)}$ couplings
that Liu and Minasian obtained by lifting type IIA one-loop couplings \cite{1304_3137}, taken together with the
$(\nabla G)^2R^2$ term of \cite{hepth0507178} that they name, are not supersymmetric at five points for any
normalization of their two structures and in either scheme for the Euler-type density, on states with NS--NS two-forms
as well as on Ramond--Ramond states.

At six points Mafra and Schlotterer obtained a compact formula for the one-loop amplitude in pure-spinor superspace
\cite{1603_04790}. Evaluated in components on states of two gravitons and four NS--NS two-forms, it agrees with the amplitude
of the action with no free parameter, the normalization being fixed at four points. Each term of their formula,
including one that they inferred from the S-duality of type IIB string theory, is tested separately and appears with
the coefficient that the action requires, and perturbing the $\mathcal L_{(2,4,0)}$ couplings or removing the class $\mathcal L_{(1,4,2)}$ destroys
the agreement. This comparison tests the combinations of $\mathcal L_{(2,4,0)}$ visible on these states, the couplings of $\mathcal L_{(1,4,2)}$
that enter through exchange diagrams, and with them the dictionary between the type IIA one-loop amplitude and the
eleven-dimensional action.

At seven points we evaluate the pure-spinor formula of \cite{1812_10969,1812_10971} on states of one graviton and six NS--NS two-forms with generic polarizations.
After subtracting the contributions of the couplings with up to six fields, we fit the remainder to the contact amplitudes of $\mathcal L_{(1,6,0)}$, with a residual of $3\times10^{-11}$ relative to the amplitude.
The fit probes all thirty-six combinations seen by NS--NS states and agrees with the supersymmetry determination to $9\times10^{-13}$.
Dropping any of the lower-point contributions spoils the fit.
Six combinations fixed by the selection rules on $T^7$ of Section~\ref{sec:W4-torus} lie among those probed by this fit, and their values also agree.

For the more restricted polarizations described below, the weighted Kawai--Lewellen--Tye construction reproduces the pure-spinor amplitude to $3\times10^{-12}$ after an overall normalization fit.
On the one-graviton, six-two-form states of this comparison it probes four combinations of $\mathcal L_{(1,6,0)}$ and reproduces unit weights for the seven lower-point contributions, with a residual of $1.35\times10^{-11}$ relative to the amplitude.
We also use this construction in the two seven-point field contents without seven-field couplings of Section~\ref{sec:W4-internal}, where the amplitude of the couplings through six fields agrees with the string amplitude without a free parameter.

The type IIB one-loop amplitude at order $\alpha'^3$ is obtained from the $\alpha'^3\zeta_3$ term of the Kawai--Lewellen--Tye double copy \cite{KLT86,1010_3933}, with two super-Yang--Mills trees and the correction in the kernel.
The $U(1)$ R-symmetry projection acts on the external states of the closed-string tree, rotating the NS--NS two-forms and dilatons into their Ramond--Ramond partners.
The charge sectors $0$ and $\pm2$ carry relative one-loop weights $1$ and $-\frac13$ \cite{1307_3534,1603_04790}.
If the coefficient of charge $\pm2w$ is the $w$-th modular covariant derivative of $E_{3/2}$, as suggested by S-duality \cite{1307_3534,1904_13394}, the relative weight is $1/(1-4w^2)$, giving $-\frac1{15}$ and $-\frac1{35}$ for $w=2,3$.
With these weights the construction reproduces the pure-spinor results at six and seven points on the states tested.
At $n$ points we use the type IIB construction for type IIA NS--NS amplitudes only when the momenta and polarizations span at most $13-n$ dimensions, where the amplitudes for the same states coincide.
For a type IIA Ramond--Ramond three-form leg, its T-dual image is a neutral type IIB four-form, and using this image in the construction fails to reproduce the eleven-dimensional rotations relating these amplitudes to the NS--NS ones.

\subsection{Compactifications and dualities}\label{sec:W4-dualities}

Compactifications on manifolds of special holonomy give lower-dimensional supergravities whose higher-derivative
terms are themselves constrained by supersymmetry, and by dualities with string theories. These tests involve
combinations of classes different from those probed by flat-space amplitudes. We carry them out pointwise, with random
curvature tensors of the appropriate holonomy, harmonic forms and their first derivatives at a point, so that no
explicit metric is needed.

On $\mathbb R^{11-2m}\times X$ with $X$ of $SU(m)$ holonomy, $\JM$ produces a term cubic in curvatures and proportional
to the Ricci tensor of the external space, with a coefficient that vanishes on K3 and is proportional to the Euler
density of $X$ for Calabi--Yau threefolds and fourfolds; this is the term removed by the frame redefinition of
\cite{1702_08404}.

M-theory on a Calabi--Yau threefold gives five-dimensional supergravity with eight supercharges and vector
multiplets.
After the Weyl rescaling of \cite{1702_08404} that removes the Euler-density coefficient of the Einstein term, very special geometry requires the correction to the five-dimensional gauge kinetic matrix to vanish.
We find that $\mathcal L_{(3,2,0)}$ cancels the shift induced by the Weyl rescaling pointwise for every pair of harmonic $(1,1)$-forms, with eleven structures cancelling in the mixed directions.
The class $\mathcal L_{(2,2,2)}$ gives no contribution to this test. The couplings of Liu and Minasian \cite{1304_3137} alone give three
times the required correction, while adding the term of \cite{1702_08404} restores agreement in the kinetic terms.
At four derivatives five-dimensional supersymmetry allows a unique invariant that completes the square of the
Weyl tensor, constructed by Hanaki, Ohashi and Tachikawa \cite{hepth0611329}, with a coefficient proportional to the
second Chern class. The four-derivative action that the eleven-dimensional action produces agrees with this invariant in
every component we have compared, with a single overall coefficient. In particular the ratio of the square of the Weyl
tensor to the term $A\wedge\Tr R\wedge R$ of the five-dimensional gauge fields is $96$, which requires the sign of
$A_3\wedge X_8$ relative to the Chern--Simons term of \eqref{eq:S2} to be that of the action; with the opposite sign the
ratio would be $-96$. Since that sign is an output of the five-point conditions, this is a test of it. The couplings of
the form $A\,F\,F$ have the required ratios.
The non-topological couplings found in \cite{1702_08404} cancel between $\mathcal L_{(3,2,0)}$ and $\mathcal L_{(2,2,2)}$.
The terms quartic in the graviphoton field strength also agree, one of them
only with the contribution of the parity-odd class $\mathcal L_{(2,3,1)}$, which this comparison therefore tests from outside the
amplitudes.\footnote{In this comparison we found an index misprint in the term
$\frac23F^{Iab}\eps_{abcde}v^{cd}\hat{\mathcal D}_fv^{ef}$ of eq.~(5.2) of \cite{hepth0702072}, which should read
$v^{cf}\hat{\mathcal D}_fv^{de}$ as in eq.~(3.7) of \cite{hepth0611329}.
In the intermediate Lagrangian in eq.~(51) of \cite{0812_3572}, the three $\eps F F\nabla F$ coefficients exceed by a factor $\frac43$ the values obtained by substituting eq.~(45) into eq.~(36) of that reference.
The coefficients in its final Lagrangian, eq.~(55), agree with \cite{hepth0611329}.}

Reducing further on a circle gives four-dimensional supergravity with eight supercharges, in which the four-derivative
F-term is controlled by the genus-one amplitude $F_1$ of the topological string. With the dictionary of
\cite{1112_5371}, the F-term quadratic in the Weyl tensor is the perturbative $F_1\propto c_{2I}X^I/X^0$, with the ratio
of its $\theta$-term to its Weyl-squared term equal to $\mathrm{Re}\,t/\mathrm{Im}\,t$ of the two-derivative
prepotential, and no other holomorphic four-derivative F-term appears. A non-holomorphic Gauss--Bonnet invariant of the
form $\mathbb T(\ln\bar X^0)$ appears as well, with a coefficient fixed by the same second Chern class; it is not an
F-term.

M-theory on K3 is dual to the heterotic string on $T^3$ \cite{Witten:1995ex}. The duality requires that the
two-derivative seven-dimensional action receive no correction, and that at four derivatives the Weyl tensor couple only
to the three self-dual two-forms, as in the heterotic $\mathrm{Riem}(\Omega_-)^2$ term. Both hold: the two-derivative
corrections cancel in every direction, between up to fifteen structures, and the couplings $WF^-F^-$ and $WF^+F^-$ of
the Weyl tensor to anti-self-dual two-forms vanish. At the next order the duality requires the couplings quartic in
the field strengths of the vector multiplets to cancel. We have tested this on the Eguchi--Hanson space, where the
cancellation holds on configurations dominated by the metric as well as by the three-form.
The contributions involve $\mathcal L_{(2,4,0)}$, $\mathcal L_{(1,4,2)}$, $\JM$, $\mathcal L_{(3,2,0)}$, $\mathcal L_{(2,2,2)}$ and, on the three-form configurations, $\mathcal L_{(2,3,1)}$ and $\mathcal L_{(1,3,3)}$. This is a test of $\mathcal L_{(2,4,0)}$ and $\mathcal L_{(1,4,2)}$ by a duality.

Reversing the sign of $\mathcal L_{(3,2,0)}$ or perturbing a coefficient that contributes to the K3 kinetic terms or to the Weyl coupling of the anti-self-dual forms spoils the corresponding K3 test.
The couplings of \cite{1304_3137} fail the threefold kinetic and Weyl-coupling tests and the four-derivative K3 tests.
Changing the weight of $\mathcal L_{(2,2,2)}$ spoils the threefold test with primitive forms at four derivatives and the K3 test of the quartic vector couplings.
The parity-odd class $\mathcal L_{(2,3,1)}$ contributes to the required quartic couplings on both the threefold and K3, and the sign of $A_3\wedge X_8$ fixes the sign of the ratio $96$.

\subsection{Selection rules on tori}\label{sec:W4-torus}

Supersymmetry implies selection rules on the charges of amplitudes that are much cheaper to impose than the full
supersymmetry conditions when there are many particles. The mechanism is clearest in four-dimensional $\mathcal
N$-extended supersymmetry. Collecting the states of a massless multiplet in an on-shell superfield, a state of helicity
$h$ in $\mathcal N=8$ supergravity carries Grassmann degree $4-2h$ \cite{1012_3401,1308_1697}. The supercharges that act
by multiplication force every superamplitude to contain the factor $\delta^{2\mathcal N}(Q)$, and the conjugate
argument bounds the degree from above, so that for $n\ge4$ every superamplitude has Grassmann degree $d$ in the window
\begin{equation}\label{eq:W4-window4d}
2\mathcal N\le d\le\mathcal N(n-2)\,,
\end{equation}
while at three points only the degrees $\mathcal N$ and $2\mathcal N$ occur. In components these are the supersymmetric
Ward identities $\mathcal A_n(+,+,\dots,+)=\mathcal A_n(-,+,\dots,+)=0$ \cite{GPvN77,GP77}, which hold at any order and for any local
interaction consistent with supersymmetry. The operators $\Tr F^3$ of Yang--Mills theory and
$R^{ab}{}_{cd}R^{cd}{}_{ef}R^{ef}{}_{ab}$ of gravity produce three-point amplitudes with all helicities positive, of
Grassmann degree zero, and therefore have no supersymmetric completion. The argument uses only the supersymmetry of the
S-matrix, not a symmetry of the action.

The same mechanism applies to eleven-dimensional supergravity on $T^3$. With coordinates $x^8$, $x^9$ and $y$ on the
torus, the eight-dimensional theory has a complex scalar $\tau=A_{89y}+\rmi\,\Vol(T^3)$, and at $\tau=\rmi$ the
rotations that fix the background contain a $U(1)$ that is part of the eight-dimensional R-symmetry. Its charges are
the Grassmann grading of the eight-dimensional on-shell superfield: $\tau$ and $\bar\tau$ have charge $q=\pm4$, the
vectors and self-dual three-forms $\pm2$, and the graviton $0$. Sixteen supercharges act multiplicatively and force a
factor $\delta^{16}(\mathcal Q)$ into every superamplitude, which gives the window
\begin{equation}\label{eq:W4-window}
|q|\le4(n-4)\,,\qquad q\equiv0\bmod4\,,
\end{equation}
and at the edge of the window, $|q|=4(n-4)$, the eight-derivative amplitude is $\delta^{16}(\mathcal Q)$ times a
constant. The counting is that of Boels for type IIB string theory \cite{1204_4208}. There the $U(1)$ is a symmetry of
the low-energy theory, whereas here it is not a symmetry of the action, which is why the window constrains the
eight-derivative terms. The same $U(1)$ charge structure on $T^3$ underlies Rajaraman's proposal for the complete
eight-derivative action as a superspace integral in eight dimensions \cite{hepth0512333}.

At four, five and six points the action satisfies \eqref{eq:W4-window} in sectors that were never used to fix it, and
the amplitudes of maximal charge have the $\delta^{16}(\mathcal Q)$ form. The rule is violated when $\JM$ is replaced
by $J_0$ or when the sign of any single class is reversed, so that it tests every class with up to six fields. At seven
and eight points, on states of the scalars of $T^3$, the contact amplitudes of $\mathcal L_{(1,6,0)}$ and of $\mathcal L_{(0,8,0)}$ each have rank one
and are proportional to the values that these classes take on Freund--Rubin backgrounds. The amplitudes forbidden by
\eqref{eq:W4-window}, with six scalars $\tau$ and one $\bar\tau$, with seven and one, and with eight scalars $\tau$,
therefore test the two combinations of $\mathcal L_{(1,6,0)}$ and $\mathcal L_{(0,8,0)}$ couplings that enter the constant $a_0$ of the four-dimensional
reduction on $\AdS_4\times X_7$ (Section~\ref{sec:holo-FR}), from the couplings with fewer fields alone. The
seven-point amplitude of seven scalars $\tau$ vanishes with no free parameter. The action satisfies all of these
conditions.

On $T^7$ any sixteen-dimensional isotropic subspace of the supercharges, for instance the eigenspace of eigenvalue
$\rmi$ of a complex structure built from the gamma matrices of the torus, gives a rule of the form
\eqref{eq:W4-window}; the complex structure need not be a symmetry of the background. The sectors of $T^7$ in which no
$\eps$ tensor contributes constrain 47 combinations of $\mathcal L_{(1,6,0)}$ couplings, of which 20 are not among those seen by
NS--NS states at seven points; on the other 27 the selection rules and the seven-point supersymmetry condition on
NS--NS states agree. The action satisfies all of them. The sectors in which an $\eps$ tensor contributes can reach
sixteen further combinations of $\mathcal L_{(1,6,0)}$, and have not been evaluated.

At eight points the window \eqref{eq:W4-window} ends at $|q|=16$.
The independent computation on $T^7$ tests thirteen amplitudes outside this window in sectors without
an $\eps$ tensor, one with $q=24$ and twelve with $q=20$.
The residuals range from $9.5\times10^{-13}$ to $1.8\times10^{-8}$ of the largest contribution to each
amplitude, consistent with the estimated roundoff errors.
Increasing the contribution of $\mathcal L_{(0,8,0)}$ by one per cent increases every residual by at least
five orders of magnitude. An allowed amplitude with $q=12$ is small but nonzero, at $2.4\times10^{-5}$
of its largest contribution, about $8\times10^3$ times the estimated numerical error.
These cancellations test the action, but counting additional constraints requires the rank of the contact
amplitudes together with the rows of Table~\ref{tab:W4-71}.
On $T^8$ a forbidden six-point amplitude vanishes within numerical precision at two kinematic points.
The eight-point test on $T^8$ is incomplete.

\subsection{BPS branes and Calabi--Yau fourfolds}\label{sec:W4-branes}

For a static multi-centre M2-brane or M5-brane solution with harmonic function $H$, the first-order change of the energy at fixed charge is minus the eight-derivative action evaluated on the uncorrected solution.
Assuming that the BPS family persists, its energy equals the central charge, which receives no correction from local eight-derivative terms.
It suffices that the eight-derivative density on every solution be a total derivative of a vector built locally from $H$ and its derivatives, with vanishing surface integrals at infinity and down the throats.
The coefficient of the non-divergence density with the scaling of a single brane must vanish, since it would otherwise shift the energy of that brane.
The pointwise condition is linear in the couplings and can be imposed on the harmonic function and its derivatives at a point, modulo divergences.

The parity-even part of the action satisfies this condition on M2-branes and on M5-branes, while each class alone fails
it; the parity-odd classes and $A_3\wedge X_8$ vanish identically on these backgrounds. On M2- and M5-branes the
$\mathcal L_{(1,6,0)}$ and $\mathcal L_{(0,8,0)}$ couplings contribute in proportion to their values on Freund--Rubin
backgrounds, with different weights on the two backgrounds, so that the no-force conditions give two equations for the
same two combinations that the selection rules on $T^3$ test, and the two tests agree.

For intersecting M2-branes we can ask whether the absence of forces alone implies the pointwise condition.
Consider two orthogonal stacks of M2-branes, each smeared over the two spatial directions of the other.
Their harmonic functions on the common transverse $\mathbb R^6$ are
\begin{equation}
 H_i(y)=1+\sum_a\frac{q_{ia}}{|y-y_{ia}|^4}\,,\qquad i=1,2\,.
\end{equation}
We assume that the smeared solutions admit first-order perturbation theory at fixed charges and that the
surface terms vanish at infinity and at the singular throats. These assumptions matter since the
curvature grows without bound near an isolated smeared centre.
At fixed $q_{ia}$ the energy must be independent of the positions $y_{ia}$.
Subtracting the energy at infinite separation thus gives a linear condition on the couplings for each
configuration, without requiring the correction to the energy of an isolated centre to vanish.

With the lower-field couplings fixed, the $G^6R$ and $G^8$ terms span a space of seventeen densities on
this family. Two independent combinations are total derivatives with vanishing surface integrals.
The interaction energies can therefore impose at most fifteen independent conditions.
We integrated the densities on 43 configurations with collinear centres, including isolated centres for
the subtraction, pairs at varying separations and configurations with three and four centres.
The interaction energies have rank fifteen. After normalizing the rows and columns, the last retained
singular value is $3.0\times10^{-10}$ and the next is $4\times10^{-29}$.
Since the pointwise condition implies the integrated one and both have rank fifteen, they constrain
the same combinations of couplings on this family.
On $G^8$ alone the rank is six. Parallel pairs probe only the single combination already tested on
$T^3$, leaving the five additional combinations in Table~\ref{tab:W4-71}.

The integrated energy condition on M2-branes dissolved in M5-branes fixes three combinations that are the first to involve the parity-odd class $\mathcal L_{(0,7,1)}$.
The action satisfies the conditions for both intersecting and dissolved branes. We have also tested the action on two configurations that
were not used in its determination, a two-centre configuration of M2-branes dissolved in M5-branes and M2-branes
intersecting M5-branes, and it satisfies the no-force condition on both.

Supersymmetric compactifications of M-theory on Calabi--Yau fourfolds with primitive flux of type $(2,2)$
\cite{hepth9605053,hepth0107044} do not acquire a potential at order $\lp^6$ from the curvature terms, and the
superpotential is not renormalized in perturbation theory \cite{1901_04758}; we assume that the same holds for the terms
with $G_4$, which \cite{1408_5136} notes enter at an order where not all couplings were known. We further assume that
the integrated condition holds pointwise for generic fourfolds, and treat the warp factor as in the M2-brane no-force
condition. On the fields and their derivatives at a point allowed by this setting, the relevant combination of densities
must then lie in the span of total derivatives and of terms proportional to $|G_4|^2$. The form of the condition without
the terms proportional to $|G_4|^2$ fails, while the form with them holds. The couplings of $\mathcal L_{(2,4,0)}$
together with $\mathcal L_{(1,4,2)}$, and the couplings of $\mathcal L_{(0,6,2)}$, satisfy it, while each class alone
fails. The condition constrains four combinations of $\mathcal L_{(1,6,0)}$ and two of $\mathcal L_{(0,8,0)}$, and the
action satisfies it; since it rests on the pointwise assumption, it is a weaker test than the others.

\subsection{One superinvariant or several}\label{sec:W4-superinvariants}

The question raised in Section~\ref{sec:W1-superinv}, whether eleven-dimensional supergravity has one eight-derivative
superinvariant or several, has a precise form in terms of amplitudes. A second invariant whose first non-vanishing
amplitude has $n$ particles would produce an $n$-point contact amplitude that is supersymmetric by itself: a
combination of contact terms with $n$ fields that satisfies the $n$-point supersymmetry conditions with all couplings
with fewer fields set to zero.

The supersymmetry conditions of Section~\ref{sec:det-exact} exclude such a combination for every $n$. At four
points the superamplitude is unique (Appendix~\ref{app:W1-space}), so that any invariant is a multiple of the M-theory one
plus an invariant without a four-point amplitude. At five points the states of gravitons and NS--NS two-forms leave the
one-parameter family \eqref{eq:W1-family}, which interpolates between $J_0$ and $\JM$ together with $A_3\wedge X_8$. Both are
supersymmetric on these states, as they must be, since both are terms of the type IIA effective action, at tree level
and at one loop. They differ in their dependence on the dilaton, which in eleven dimensions is a component of the
metric and is therefore dictated by covariance, and on states with a graviton polarized along the eleventh direction
only $\JM$ together with $A_3\wedge X_8$ is supersymmetric. This is the amplitude form of the statement that $J_0$
does not lift to eleven dimensions \cite{hepth0703154}. At six, seven and eight points every class has a unique
solution, so that no combination of contact terms is supersymmetric by itself.

These statements rest on two premises, which we state explicitly: the correction at order $\lp^6$ is a local action,
and its tree amplitudes with one insertion are supersymmetric for every choice of external states. Our conditions use bosonic external states only, and at
seven and eight points momenta in a three-dimensional subspace. A subset of the states and of the kinematics gives
necessary conditions, so that the absence of a supersymmetric combination of contact terms on the states we use implies
its absence on all states. At seven and eight points the ranks of the contact amplitudes are the same at
three-dimensional and at generic momenta, so that a combination supersymmetric at generic momenta would remain non-zero
and supersymmetric at three-dimensional ones. Within these premises the bosonic eight-derivative couplings are fixed up to a single overall normalization, which is
$b_1$, and their pure-curvature part is $\JM$.

Several tests of this appendix and of Section~\ref{sec:holo} would be sensitive to a second invariant with an
independent coefficient: the seven-point type IIA one-loop amplitude, the seven-point tests with no free parameter,
and the agreement of the constant $a_0$, which depends on $\mathcal L_{(1,6,0)}$ and $\mathcal L_{(0,8,0)}$, with the sphere free energy of ABJM theory (Section~\ref{sec:holo-mu}) and
with the anomalies of the $(2,0)$ theory (Section~\ref{sec:holo-ads7}). Each of them would generically fail if the action contained such an
invariant, unless that invariant vanished on every configuration tested.

These results agree with the expectation of a single local invariant from supervertices \cite{1505_05861,1502_03810} and
from the Noether procedure \cite{hepth0703154}. They are in tension with the superspace analysis of Sou\`eres and
Tsimpis \cite{1612_02021}, which finds at least two independent eight-derivative invariants, of which only the one
containing $A_3\wedge X_8$ is consistent with anomaly cancellation. Since our conditions leave no room for a second
invariant with a non-vanishing bosonic amplitude with up to eight particles, the second structure found there would have
to have no such amplitude, or be removable by a field redefinition. The comparison of ten and eleven dimensions above
suggests a further possibility, that the second structure is the lift of $J_0$ with a dependence on the component of the
metric along the eleventh direction that covariance does not allow. We leave this question for the future.

\section{Holographic computations}\label{app:holography}

This appendix collects the derivations behind Section~\ref{sec:holo}: the action on products of Einstein spaces with
parallel flux, the reduction to four dimensions on the uplift of minimal gauged supergravity, including the treatment of
the Chern--Simons coupling, the components of the $D$-term, the dependence on the internal geometry for
Sasaki--Einstein manifolds, the transgression terms of the deformed vacua of Section~\ref{sec:holo-def}, and the
details of the tests with M2-branes of Sections~\ref{sec:holo-mu} and~\ref{sec:holo-def}, with M5-branes on
AdS$_7\times S^4$ of Section~\ref{sec:holo-ads7}, and with wrapped M5-branes of Sections~\ref{sec:holo-M5}
and~\ref{sec:holo-M5cycles}.
Table~\ref{tab:W2-tests} lists the holographic tests, grouped by the branes of the dual theory, with the subsection in
which each is discussed.

\begingroup\footnotesize
\setlength{\tabcolsep}{3pt}
\renewcommand{\arraystretch}{1.2}
\setlength{\LTcapwidth}{\textwidth}
\begin{longtable}{@{}>{\raggedright\arraybackslash}p{4.2cm}>{\raggedright\arraybackslash}p{4.6cm}>{\raggedright\arraybackslash}p{1.6cm}>{\raggedright\arraybackslash}p{4.4cm}@{}}
\caption{Holographic tests of the eight-derivative action: the observable of the dual theory, the background on which the
action is evaluated, in eleven dimensions except for the rows marked ``reduction'', the subsection in which the
comparison is made, and the field theory results or constraints with which it is compared. These are established by
localization or from anomalies except where the text names them as conjectures.}\label{tab:W2-tests}\\
\toprule
observable & background & Section & compared with\\
\midrule
\endfirsthead
\toprule
observable & background & Section & compared with\\
\midrule
\endhead
\bottomrule
\endfoot
\multicolumn{4}{@{}l}{\emph{M2-branes}}\\
$S^3$ partition function & AdS$_4\times S^7/\mathbb Z_k$ & \ref{sec:holo-mu} & \cite{1106_4631,1110_4066}\\
$C_T$ at order $N^{1/2}$ & AdS$_4\times S^7/\mathbb Z_k$ & \ref{sec:holo-mu} & \cite{1711_07343,2102_05643}\\
$S^3$ partition function & AdS$_4\times X_7$, $X_7=V^{5,2}$, $Q^{1,1,1}$, $M^{1,1,1}$, $N^{0,1,0}$ & \ref{sec:holo-SE} & \cite{2405_00845,2502_04606,2603_19159}; Fermi gas of \cite{1110_4066}\\
Weyl-squared constant & AdS$_4\times X_7$, $X_7=V^{5,2}$, $Q^{1,1,1}$ & \ref{sec:holo-SE} & \cite{2304_01734,2407_13177}\\
$C_J$ and $\langle TJJ\rangle$, through \eqref{eq:W2-C1}, \eqref{eq:W2-C2}; $W^2F^2$ and $F^4$ terms & reduction on $S^7/\mathbb Z_k$ and on regular Sasaki--Einstein $X_7$ & \ref{sec:holo-4d} & \cite{1711_07343,1511_08025}; four-dimensional supersymmetry\\
parity-even $\langle TTT\rangle$ & AdS$_4\times S^7$ & \ref{sec:holo-FR} & \cite{1503_04961,1511_08025}\\
$R^4$ contact term of $\langle TTTT\rangle$ & AdS$_4\times S^7$ & \ref{sec:holo-mu} & \cite{1804_00949,1906_07195}\\
$S^3_b$ partition function, superconformal and twisted indices & supersymmetric saddles of minimal gauged supergravity & \ref{sec:holo-mu} & \cite{1102_4716,2210_09318,1601_02728,2411_07334,2210_15326,1504_03698}\\
BPS entropy & Kerr--Newman--AdS$_4$; static black hole of the universal twist & \ref{sec:holo-mu} & \cite{2106_04581,2210_15326,1707_04257,2210_09318}\\
$S^3$ partition function with real masses & Freedman--Pufu, $\mathcal N=4$ slice, $k=1$ & \ref{sec:holo-def} & \cite{1512_02862}\\
$S^3$ partition function and $C_T$ & CPW (mABJM) and GMPS ($p=3$) vacua, $k=1$ & \ref{sec:holo-def} & \cite{1503_07883,2210_09318,2502_04606}\\
protected Kaluza--Klein masses & AdS$_4\times S^7$ & \ref{sec:holo-def} & superconformal representation theory\\
\midrule
\multicolumn{4}{@{}l}{\emph{M5-branes}}\\
$a$, $c$ and the type-B relation & AdS$_7\times S^4$ & \ref{sec:holo-ads7} & \cite{1506_03807,1404_1079,1510_02685,Cordova:2019wns}\\
$C_J$ of the $SO(5)$ currents & AdS$_7\times S^4$ & \ref{sec:holo-ads7} & \cite{1404_1079}\\
protected Kaluza--Klein masses & AdS$_7\times S^4$ & \ref{sec:holo-ads7} & superconformal representation theory\\
BPS entropy & rotating charged black holes in AdS$_7$ & \ref{sec:holo-ads7} & \cite{1907_12582,2112_13445,2612_04211}\\
$c-a$ at order $N$ & AdS$_5\times M_6(z)$, $z=0,\frac13,\frac12,1,2$ & \ref{sec:holo-M5} & \cite{1203_0303,1408_2538}\\
$a$ at order $N$ & AdS$_5\times M_6(z)$, $z=0,1,2$ & \ref{sec:holo-M5} & \cite{1203_0303,1408_2538}\\
Weyl-squared and constant terms & AdS$_4\times H^3/\Gamma\ltimes S^4$ (class $\mathcal R$) & \ref{sec:holo-M5cycles} & \cite{2011_05971,1808_02797,1905_01559}\\
$\frac12(c_L+c_R)-6D$ & AdS$_3\times S^2\times\mathrm{CY}_3$ & \ref{sec:holo-M5cycles} & \cite{hepth9711053}\\
$c_R-c_L$ at order $N$ & AdS$_3\times\Sigma_1\times\Sigma_2\ltimes S^4$ & \ref{sec:holo-M5cycles} & \cite{1408_2538}\\
\end{longtable}
\endgroup

\subsection{Products of Einstein spaces with parallel flux}\label{app:W2-FR}

On a product $M_4\times M_7$ of Einstein spaces with $G_4=c\,\vol(M_4)$, the field equations fix the curvatures of the
two factors in terms of $\varrho=G_{MNPQ}G^{MNPQ}/864$, which equals $-c^2/36$ for electric flux on a Lorentzian $M_4$ and
$+c^2/36$ for magnetic flux on a Riemannian one: the Riemann tensors are $W_4+4\varrho\,I$ and $W_7-\varrho\,I$, so that AdS$_4$
of radius $L$ corresponds to $\varrho=-1/(4L^2)$ with an internal space of radius $2L$, and $S^4$ of radius $L$ to
$\varrho=1/(4L^2)$ with AdS$_7$ of radius $2L$. The four-form is parallel, so every class containing $\nabla G_4$ vanishes.
The terms with one alternating symbol vanish as well: each $\nabla G_4$ supplies at most one of the seven indices
transverse to $M_4$ that the symbol needs, each curvature at most two by the cyclic identity, and an undifferentiated
$G_4$ none.

The pure-curvature invariant $\JM$ is evaluated with the product rule for Lovelock densities: on a product, the
Euler-type density of \eqref{eq:JM} becomes a sum of products of the Lovelock densities of the two factors, and on the
four-dimensional factor only the densities of degree zero, one and two survive, the last being the Gauss--Bonnet
density, whose integral is topological. The $t_8t_8$ structure splits in the same way between the two factors. The
two together give the terms $t_8t_8W_4^4+t_8t_8W_7^4+48\,W_4^2W_7^2$ of \eqref{eq:W2-FRdensity}, each of the two
structures contributing $24\,W_4^2W_7^2$ to the mixed term. The terms proportional to $\varrho$ collect the contributions of
the classes with $G_4$ and those of $\JM$ through the parts $4\varrho\,I$ and $-\varrho\,I$ of the two curvatures. We have checked \eqref{eq:W2-FRdensity} by expanding in the two Weyl tensors. The pure quartics
can only come from $t_8t_8W^4$, since neither factor has eight dimensions. Below fourth order a trace-free curvature
allows only its square and the two cubic contractions in $L_3$, since each pair of curvatures in a fully contracted
cubic must share two indices and the cyclic identity reduces the possible orderings to two, and $L_3$ vanishes in fewer
than six dimensions. We evaluated the lower orders on diagonal curvature operators with vanishing Weyl traces, with
independent values of the two cubic contractions in seven dimensions, which also tests the absence of a cubic term of
the four-dimensional factor, invisible on the maximally symmetric solution.

For an Einstein manifold $X_7$ of radius $2L$ with Weyl tensor $W_7$, integrating
\eqref{eq:W2-FRdensity} at $\varrho=-1/(4L^2)$ gives
\begin{equation}\label{eq:W2-a0Einstein}
a_0=31104-864\,L^4\,W_7^2-288\,L^6L_3(W_7)+L^8\,t_8t_8W_7^4\,,\qquad a_2=3456+48\,L^4\,W_7^2\,,
\end{equation}
with the invariants averaged over $X_7$ where they are not constant. For a regular Sasaki--Einstein manifold the Weyl
tensor $W_7$ has no components along the Reeb vector and is proportional to the Bochner tensor of the K\"ahler--Einstein
base, so that in each pair of indices it is a two-form in $\mathfrak{su}(3)\subset\mathfrak{so}(6)$. An element $M$
of $\mathfrak{su}(3)$ has eigenvalues $\pm\rmi\lambda_j$ with $\lambda_1+\lambda_2+\lambda_3=0$, hence
$\Tr M^4=\frac14(\Tr M^2)^2$ and $t_8M^4=24\Tr M^4-6(\Tr M^2)^2=0$. Since $t_8$ is symmetric and multilinear in its
four arguments, it vanishes on any four elements of $\mathfrak{su}(3)$, so that $t_8t_8W_7^4=0$ and
\eqref{eq:W2-a0Einstein} reduces to \eqref{eq:W2-a0SE}. We have verified \eqref{eq:W2-a0SE} by evaluating the complete
action at a point of the uplift for each of the manifolds of Table~\ref{tab:W2-SE7}.

The cancellations among the classes found on the Freund--Rubin vacua (Table~\ref{tab:W2-FR}) are reduced, but not removed, in the shifted-curvature form of the action of Appendix~\ref{app:shifted}.
On AdS$_4\times S^7$ the pure-curvature part $J(\mathcal R)$, the part $Q(\mathcal R)$ and the terms $\widetilde{\mathcal L}_{(0,8,0)}$ without curvature contribute to $a_0$ about $-140$, $-490$ and $+630$ times the total, against the factor of about $3\times10^6$ between the contributions of $\mathcal L_{(1,6,0)}$ and $\mathcal L_{(0,8,0)}$ and the total in the basis of Appendix~\ref{app:action}.

The same method gives the action on a second family with parallel flux, which is not confined to a single four-plane.
On a product of three Riemannian surfaces with area forms $\omega_i$ and a Lorentzian Einstein five-manifold with Weyl
tensor $W$, take $G_4=x_1\,\omega_2\wedge\omega_3+x_2\,\omega_3\wedge\omega_1+x_3\,\omega_1\wedge\omega_2$ with constant
$x_i$, so that the flux is parallel and $G_4\wedge G_4=0$. With $X_i=x_i^2$, $q=\sum_iX_i$, $p=\sum_{i<j}X_iX_j$ and
$r=X_1X_2X_3$, the field equations fix the Gaussian curvatures to $\frac q3-\frac{X_i}2$ and the Riemann tensor of the
five-manifold to $W-\frac q{24}I$, and
\begin{equation}\label{eq:W2-three}
\mathcal L_8=t_8t_8W^4+\big(4q^2+72p\big)W^2+\frac{1423}{36}\,q^4-\frac{499}3\,q^2p+108\,p^2+180\,qr\,.
\end{equation}
There is again no cubic Weyl term, while the dependence on the distribution of the flux survives at fixed
$G_{MNPQ}G^{MNPQ}$. In the limit of a single non-vanishing flux the two surfaces that carry it form an Einstein
four-manifold, and \eqref{eq:W2-three} overlaps with \eqref{eq:W2-FRdensity}.

\subsection{Reduction on the uplift of minimal gauged supergravity}\label{app:W2-reduction}

We derive the action \eqref{eq:4daction} by comparing two calculations.
First we put the four-dimensional invariants on shell to determine which relations supersymmetry predicts among the couplings of $W$ and $F$.
We then evaluate the eleven-dimensional Lagrangian on the uplift and test these relations without imposing them in the reduction.
We use the following conventions throughout Appendices~\ref{app:W2-reduction} and~\ref{app:W2-Dterm}.
The local correction to the Euclidean action is $-K\int\rmd^4x\sqrt{g}\,\mathcal L_\text{red}$, with $K$ as in \eqref{eq:W2-4dred}.
We set $L=1$ except where we display it explicitly.
We write $W\!FF=W_{\mu\nu\rho\sigma}F^{\mu\nu}F^{\rho\sigma}$ and count powers of $W$ and $F$ in the four-dimensional density, including their covariant derivatives.
This counting is independent of the eleven-dimensional labels $\mathcal L_{(a,b,c)}$.
For example, four factors of $G_4$ in $\mathcal L_{(0,8,0)}$ can take their background value and the other four can supply the term linear in $F$ in \eqref{eq:W2-uplift}, giving a quartic coupling.

\paragraph{The four-dimensional prediction.}

The two- and four-derivative invariants are, in the Euclidean conventions of BCHR \cite{2106_04581},
\begin{equation}\label{eq:W2-4dcomponents}
\begin{split}
S_{2\partial}&=-\frac1{16\pi G_N}\int\rmd^4x\sqrt g\,\Big(R-\frac14F_{\mu\nu}F^{\mu\nu}+\frac6{L^2}\Big)\,,\\
S_{W^2}&=\int\rmd^4x\sqrt g\,\Big(W_{\mu\nu\rho\sigma}W^{\mu\nu\rho\sigma}-\frac1{L^2}F_{\mu\nu}F^{\mu\nu}
-\frac18\big(F_{\mu\nu}F^{\mu\nu}\big)^2+\frac12F_{\mu\nu}F^{\nu\rho}F_{\rho\sigma}F^{\sigma\mu}\\
&\qquad\qquad\qquad-2R_\mu{}^\nu F^{\mu\rho}F_{\nu\rho}+\frac12RF_{\mu\nu}F^{\mu\nu}
+2(\nabla^\mu F_{\mu\rho})(\nabla_\nu F^{\nu\rho})\Big)\,,\\
S_\text{GB}&=\int\rmd^4x\sqrt g\,\big(R_{\mu\nu\rho\sigma}R^{\mu\nu\rho\sigma}-4R_{\mu\nu}R^{\mu\nu}+R^2\big)\,,
\end{split}
\end{equation}
with $1/(16\pi G_N)$ shifted by $\delta n$ in $S_{2\partial}$ at order $\lp^6$.

At this order we may use the Einstein--Maxwell equations following from \eqref{eq:W2-S4two},
\[
 R_{\mu\nu}=-3g_{\mu\nu}+\tfrac12 T_{\mu\nu}\,,\qquad
 T_{\mu\nu}=F_{\mu\rho}F_\nu{}^\rho-\tfrac14g_{\mu\nu}F^2\,,\qquad
 \nabla_\mu F^{\mu\nu}=0\,.
\]
Since $T^\mu{}_\mu=0$, we have $R=-12$ and $R_{\mu\nu}R^{\mu\nu}=36+T_{\mu\nu}T^{\mu\nu}/4$.
The Gauss--Bonnet density is $W^2-2R_{\mu\nu}R^{\mu\nu}+2R^2/3$.
In $S_{W^2}$ the two Ricci terms cancel at quadratic order in $F$ and leave $-T_{\mu\nu}T^{\mu\nu}$ at quartic order.
Using $T_{\mu\nu}T^{\mu\nu}=\mathrm{tr}\,F^4-(F^2)^2/4$ we thus obtain the on-shell densities
\[
 \mathcal L_{\text{GB}}=W^2+24-\tfrac12 T_{\mu\nu}T^{\mu\nu}\,,\qquad
 \mathcal L_{W^2}=W^2-F^2-\tfrac12 T_{\mu\nu}T^{\mu\nu}\,.
\]
Their difference is $24+F^2$, four times the two-derivative density with its overall gravitational coupling stripped off.
This proves the degeneracy of $c_2$ and $\delta n$ in \eqref{eq:W2-4dcoeffs} even on charged solutions.
Adding the shift $\delta n(6+F^2/4)$ to $(c_1-c_2)\mathcal L_{W^2}+c_2\mathcal L_{\text{GB}}$ gives \cite{2006_09390}
\begin{equation}\label{eq:W2-BCHRos}
\delta\mathcal L_\text{os}=c_1W^2+v+\big(\tfrac{v}{24}-c_1\big)F^2+0\cdot W\!FF+O(F^4)\,,\qquad v\equiv6\,\delta n+24\,c_2\,,
\end{equation}
where we have displayed only terms of the two- and four-derivative invariants. Write the terms of $\mathcal L_\text{red}$ through cubic order as $a_0+a_2W^2+\alpha F^2+\gamma\,W\!FF$.
Since $c_1=-Ka_2$ and $v=-Ka_0$, the two remaining coefficients must satisfy
\begin{align}
\alpha&=\frac{a_0}{24}-a_2\,,\label{eq:W2-C1}\\
\gamma&=0\,.\label{eq:W2-C2}
\end{align}

\paragraph{The eleven-dimensional calculation.}
We determine the coefficients of $\mathcal L_\text{red}$ by evaluating the action on local solutions.
At a point in four dimensions we prescribe $W$, $F$ and $\nabla F$ in Riemann normal coordinates.
The Einstein equation fixes the Ricci tensor, and the Maxwell equation and Bianchi identity remove the trace and the totally antisymmetric part of $\nabla F$.
For the integrations by parts below we also need $\nabla W$ and $\nabla\nabla F$, subject to the differentiated equations and the commutator of covariant derivatives.
We build the metric and flux from \eqref{eq:W2-uplift} and verify the eleven-dimensional field equations.
In evaluating the parity-odd terms and $A_3\wedge X_8$ we use Lorentzian signature before continuing to Euclidean signature.

To extract a given coupling, scale $W$ by $\lambda$ and $(F,\nabla F)$ by $\varepsilon$, imposing the Einstein equation with the rescaled stress tensor $\varepsilon^2 T_{\mu\nu}$.
The resulting eleven-dimensional density is polynomial in $\lambda$ and $\varepsilon$.
For example, the coefficient of $\lambda\varepsilon^2$ contains both $W\!FF$ and $W_{\mu\nu\rho\sigma}\nabla_\lambda F^{\mu\nu}\nabla^\lambda F^{\rho\sigma}$.
We interpolate the polynomial in exact arithmetic and fit each coefficient to the independent contractions of the four-dimensional tensors, using more configurations than unknowns.
We keep the relations from total derivatives until we have included the terms of higher degree that they generate.

\paragraph{The graviphoton kinetic term.} Consider first the part of $\JM$ quadratic in the graviphoton. On the uplift,
with $L=1$ and in the normalization of \eqref{eq:W2-4dred},
\begin{equation}\label{eq:W2-JMF2}
\JM\supset-\tfrac{387}{2}\,F^2-\tfrac{3483}{4}\,W_{\mu\nu\rho\sigma}F^{\mu\nu}F^{\rho\sigma}+\tfrac{297}{2}\,(\nabla_\mu F_{\nu\rho})^2\,.
\end{equation}
The last term is not independent: by the Bianchi identity, the Maxwell and Einstein equations and an integration by
parts,
\begin{equation}\label{eq:W2-dFident}
(\nabla_\mu F_{\nu\rho})^2\cong W_{\mu\nu\rho\sigma}F^{\mu\nu}F^{\rho\sigma}+4F^2\,,
\end{equation}
modulo total derivatives and terms of higher order in $F$. On shell $\JM$ therefore contributes $\alpha=\frac{801}2$ to
the coefficient of $F^2$ and $\gamma=-\frac{2889}4$ to that of $W\!FF$, besides its contributions $\frac{131841}4$ and
$2538$ to $a_0$ and $a_2$; since $\frac{a_0}{24}-a_2=-\frac{37269}{32}$ for these values, \eqref{eq:W2-C1} fails by $\frac{50085}{32}$, and \eqref{eq:W2-C2} by $\gamma$ itself (Section~\ref{sec:holo-4d}).

We can perform the same calculation for the sum of all classes on $S^7/\mathbb Z_k$.
Denote the coefficients of $F^2$, $(\nabla F)^2$ and $W\!FF$ before integration by parts by $u$, $v_F$ and $w$, respectively.
In the basis of Appendix~\ref{app:action} the reduction gives
\[
 (u,v_F,w)=\frac1{640}\big(4\cdot220913481519,-220913827119,220910301999\big)\,.
\]
Equation~\eqref{eq:W2-dFident} then gives
\[
 \alpha=u+4v_F=-2160=\frac{31104}{24}-3456\,,\qquad
 w+v_F=-5508\,.
\]
The first equality verifies \eqref{eq:W2-C1}.
The second number would contradict \eqref{eq:W2-C2} if we identified it with $\gamma$.
We still have to reduce the terms with two additional derivatives.

\paragraph{The coupling of the Weyl tensor to two graviphotons.} The identity \eqref{eq:W2-dFident} relates terms with different numbers
of derivatives. This is general on AdS$_4$: in the divergence of a current such as $W\,F\,\nabla F$ the commutator of
two covariant derivatives acting on $F$ brings the constant curvature of the background, so that integration by parts
does not preserve the number of derivatives and, where the field equations are used, produces terms with more fields.
At each degree in $W$ and $F$ we construct the currents with one free index built from these tensors and their derivatives on solutions of the two-derivative equations.
We keep the
combinations whose divergence involves only the fields and derivatives that appear in the densities. With two
graviphotons the only relation is \eqref{eq:W2-dFident}. With one Weyl tensor and two graviphotons there are two
invariants with two additional derivatives, $W_{\mu\nu\rho\sigma}\nabla_\lambda F^{\mu\nu}\nabla^\lambda F^{\rho\sigma}$
and its dual, and the currents of the form $W\,F\,\nabla F$ and $F\,F\,\nabla W$ give, with $L=1$, the relation
\begin{equation}\label{eq:W2-WdFdF}
W_{\mu\nu\rho\sigma}\nabla_\lambda F^{\mu\nu}\nabla^\lambda F^{\rho\sigma}\cong W_{\mu\nu\rho\sigma}F^{\mu\nu}F^{\rho\sigma}
-\tfrac12\,T^{\mu\nu}\nabla_\mu F_{\rho\sigma}\nabla_\nu F^{\rho\sigma}\,,
\end{equation}
modulo total derivatives and the two-derivative equations of motion, its dual, obtained by dualizing the Weyl tensor, and no other.
The last term arises because the divergence of the Weyl tensor contains the derivative of the Maxwell stress tensor.
In our basis only $\mathcal L_{(1,4,2)}$ contributes to the left-hand side of \eqref{eq:W2-WdFdF}, with coefficient $5508$.
The two consequences of this identity are
\[
 \gamma=w+v_F+5508=0\,,\qquad
 \Delta\mathcal L_\text{red}^{(4)}=-2754\,T^{\mu\nu}\nabla_\mu F_{\rho\sigma}\nabla_\nu F^{\rho\sigma}\,.
\]
The first verifies \eqref{eq:W2-C2}.
The second must be added to the terms obtained directly at $W=0$ and order $\varepsilon^4$.
There we find the same contraction with coefficient $+2754$, so the two contributions cancel.
This cancellation is necessary since the contraction is independent modulo total derivatives and is absent from the supersymmetric invariants in \eqref{eq:4daction}.

\paragraph{The four-photon basis.} With four graviphotons there are ten invariants built from $F$ and $\nabla F$, and the
quotient by total derivatives has dimension eight. The same invariants produce two independent flat-space four-photon
contact amplitudes with four derivatives, three with six and three with eight. Since a missing relation would reduce in
the flat limit to a total derivative of flat space, the relations among the currents with four graviphotons are
complete.

Before matching the remaining coefficients to supersymmetric invariants we must include the Chern--Simons coupling.
On the round quotient this first affects the local graviphoton couplings at quartic order.
For $W_7\neq0$ it enters already in \eqref{eq:W2-C1} and \eqref{eq:W2-C2}, as we show in Appendix~\ref{app:W2-SE}.

\paragraph{The Chern--Simons coupling.} Up to boundary terms $A_3\wedge X_8$ equals $G_4\wedge Y_7$ with $\rmd
Y_7=X_8$. On the uplift, with $L=1$, we split the four-form into a part fixed by its cohomology class and an exact part,
\begin{equation}\label{eq:W2-Gsplit}
G_4=G_\text{coh}+\rmd A_\text{ex}\,,\qquad G_\text{coh}=3\,\vol_4+\tfrac14\,{\star_4}F\wedge F\,,\qquad
A_\text{ex}=-{\star_4}F\wedge\eta'\,,\qquad\eta'=\rmd\psi+\sigma+\tfrac14A\,,
\end{equation}
using $J=\frac12\rmd\eta'-\frac18F$ and the Maxwell equation; the potential $A_\text{ex}$ is local and gauge invariant.
The component of $X_8$ with one leg along the four-dimensional space integrates over the fibre to $\rmd\Phi$, where $\Phi$ is the graviphoton-dependent part of $\int_{X_7}Y_7=-\delta N+\Phi$ and $\Phi|_{F=0}=0$.
Writing $\rmd\Omega_3=G_\text{coh}$, the field-dependent pairing satisfies
\[
\Omega_3\wedge\rmd\Phi=\Phi\,G_\text{coh}-\rmd(\Phi\,\Omega_3)\,.
\]
The surface term vanishes at the conformal boundary, since $\Phi=O(r^{-8})$ and $\Omega_3=O(r^3)$ on the round quotient.
In the field-strength representation the pairing with $G_\text{coh}$ gives the vacuum shift $\delta N$ and the density $-T_{M2}\Phi\,G_\text{coh}$.
The exact part gives the separate coupling $-T_{M2}\int A_\text{ex}\wedge X_8$.

Away from sources, \eqref{eq:W4-formeq} with the local eight-derivative terms included makes the Page form closed,
\[
\mathcal J_7=\mathcal D_7+\tfrac12 A_3\wedge G_4+(2\pi\lp)^6Y_7\,,\qquad
\mathcal D_7=\star G_4+\star\mathcal P_8\,,
\]
where $\mathcal P_8$ is the local variational term defined below \eqref{eq:W4-formeq}.
Since the pullback of $G_4$ to $X_7$ vanishes, the Page charge $N=-(2\pi\lp)^{-6}\int_{X_7}\mathcal J_7$ and the normalized electric displacement satisfy
\begin{equation}\label{eq:W2-Ndisp}
N_\text{disp}(r)=-(2\pi\lp)^{-6}\int_{X_7}\mathcal D_7=N-\delta N+\Phi(r)\,.
\end{equation}
Thus $\Phi$ measures the dependence of the electric displacement on the graviphoton at fixed Page charge.
On $S^7/\mathbb Z_k$, integration of $\int_{X_7}X_8$ from $F=0$ gives
\begin{equation}\label{eq:W2-Phi}
\Phi=\frac1{12288\,k}\Big[\big(F^2\big)^2+\big(F\cdot\tilde F\big)^2\Big]\,.
\end{equation}
Around the round vacuum the curvature blocks have constant curvature, so $X_8$ has no term linear in the perturbation to pair with $A_\text{ex}=O(F)$.
At quartic order, the $\Phi$ density contributes $-27/4$ and the exact part contributes $+27/2$ to each of $(F^2)^2$ and $(F\cdot\tilde F)^2$ in the units of the local density in \eqref{eq:W2-4dred}.
The sum $27/4$ is the Chern--Simons contribution used in the four-field fit in Section~\ref{sec:holo-4d}.
The geometric two-form $Z_2=\int_{X_7}\eta'\wedge X_8$ gives the exact part.
In the local-density units used above its quartic contribution is $F_{\mu\nu}\widehat Z_2^{\mu\nu}$ with
\[
\widehat Z_2=\tfrac{27}{2}\Big[F\,F^2+\tilde F\,\big(F\cdot\tilde F\big)\Big]\,,
\]
where the hat indicates that the normalization of the exact coupling has been included.
At order $F^4$, the evaluation using a dual photon agrees with this exact part on the round sphere.
On the other Sasaki--Einstein manifolds $Z_2$ has a closed but non-exact part proportional to $F$ and to the internal Weyl tensor, and the boundary terms of the dual-photon representation can affect observables (Appendix~\ref{app:W2-SE}).
On self-dual configurations with $W=0$ the exact part vanishes at orders $F^2$, $F^4$ and $F^6$.

\paragraph{Conversion to the grand potential.}
In \cite{2607_06493} the constants $\mathfrak b_{1,2}$ are defined by $c_{1,2}=\mathfrak b_{1,2}(L/\lp)^3/(32\pi^2)$ in the fixed-$\mu$ ensemble.
There are two conversions to make when comparing with our coefficients.
First, at the leading saddle $-I_\mu=\mu N-I=I/2$.
Thus the convention $\pi\mathcal F/(2G_N)$ for the leading grand potential at $L=1$ in \cite{2607_06493} uses a Newton constant twice that of \eqref{eq:W2-S4two}.
Second, at first order the variation of the saddle drops out.
The correction to $\mathcal Z_\text{M2}(\mu)=-I_\mu$ is therefore minus the correction to the fixed-$N$ free energy at the corresponding saddle \cite{1901_11535}.
Consequently the $c_{1,2}$ of \cite{2607_06493} have the opposite sign to those in \eqref{eq:W2-4dcoeffs} at the same $L/\lp$.
In particular, \eqref{eq:W2-4dcoeffs} and \eqref{eq:W2-xib} give $\mathfrak b_1=-32\pi^2 c_1(\lp/L)^3=\tfrac83 N\xi_2$ in terms of our $c_1$.

\subsection{The \texorpdfstring{$D$}{D}-term}\label{app:W2-Dterm}

The coefficient of the $D$-term follows from the gravitational part of the reduction.
In units of $-K$ the only quartic Weyl term is $96\,(W^+)^2(W^-)^2$, entirely from $\JM$.
It contains two Weyl tensors of each chirality.
This fixes the normalization of the mixed-chirality invariant, and we can now compare its graviphoton components with the direct reduction.

The components of the $D$-term $\int\rmd^8\theta\,|\mathbb W^2/X^2|^2$ follow from the superconformal tensor calculus
\cite{1010_2150} once the two-derivative solution for the auxiliary fields is imposed \cite{2106_04581}. In Lorentzian
signature, with $L=1$, $X^\pm$ the self-dual and anti-self-dual parts of a two-form or of the Weyl tensor,
$|X^+|^2\equiv X^+X^-$, $(W^+F^+)_{\mu\nu}\equiv W^+_{\mu\nu\rho\sigma}F^{+\rho\sigma}$,
$F^+W^+F^+\equiv F^{+\mu\nu}(W^+F^+)_{\mu\nu}$ and $T_{\mu\nu}$ the Maxwell stress tensor, the complete bosonic Lagrangian on two-derivative solutions is
\begin{equation}\label{eq:W2-LD}
\begin{split}
\mathcal L_D={}&96\,\big|W^+\!\cdot W^+-6F^+\!\cdot F^+\big|^2+768\,\big|\nabla^\mu(W^+F^+)_{\mu\nu}\big|^2
+24\,\big|\Box(F^+\!\cdot F^+)\big|^2\\
&+1536\,|F^+\!\cdot F^+|^2-816\,\partial(F^+\!\cdot F^+)\cdot\partial(F^-\!\cdot F^-)
+24\,T^{\mu\nu}\,\partial_\mu(F^+\!\cdot F^+)\,\partial_\nu(F^-\!\cdot F^-)\\
&+384\big[(F^-\!\cdot F^-)(F^+W^+F^+)+\text{c.c.}\big]+192\,(F^-W^-F^-)(F^+W^+F^+)\\
&-192\,(W^-F^-)^{\mu\rho}(W^+F^+)_{\nu\rho}\,T_\mu{}^\nu
-96\big[\nabla^\mu F^+_{\nu\rho}(W^+F^+)^{\nu\rho}\,\partial_\mu(F^-\!\cdot F^-)+\text{c.c.}\big]\\
&-384\big[F^{+\mu\nu}\,\partial_\mu(F^-\!\cdot F^-)\,\nabla^\rho(W^+F^+)_{\rho\nu}+\text{c.c.}\big]\,.
\end{split}
\end{equation}
The expression $\text{c.c.}$ denotes the corresponding term with the labels $+$ and $-$ exchanged.
With this convention the density is a holomorphic polynomial on the complexified fields, and $X^+$ and $X^-$ become independent self-dual and anti-self-dual parts on Euclidean saddles.
\paragraph{Two gravitons and two graviphotons.}
The cross term in the first square of \eqref{eq:W2-LD} and the second square give
\[
 -576\big[(W^+\!\cdot W^+)(F^-\!\cdot F^-)+\text{c.c.}\big]
 +768\,\big|\nabla^\mu(W^+F^+)_{\mu\nu}\big|^2\,.
\]
The first coefficient is $-6\cdot96$ for each mixed product.
The $\lambda^2\varepsilon^2$ terms enter the comparison below, which reproduces both coefficients in the parity-even sector.
In particular, the coefficient of $\int\rmd^4\theta\,(\mathbb W^2)^2/X^2$ vanishes.
The result is independent of $W_7$ and receives no contribution from $\mathcal L_{(1,6,0)}$, $\mathcal L_{(0,7,1)}$ or $\mathcal L_{(0,8,0)}$.
The relative coefficients $96:768:24$ in the first line of \eqref{eq:W2-LD} also agree with the flat-space four-point amplitudes.

\paragraph{Four graviphotons.}

At quartic order in the graviphoton and for $W=0$, \eqref{eq:W2-LD} reduces to
$(96\cdot36+1536)\,\mathsf A\bar{\mathsf A}-816\,\partial_\mu\mathsf A\,\partial^\mu\bar{\mathsf A}
+24\,\Box\mathsf A\,\Box\bar{\mathsf A}$, with $\mathsf A\equiv F^+\!\cdot F^+$ and $\bar{\mathsf A}=F^-\!\cdot F^-$ built from the self-dual and anti-self-dual parts of $F$. The terms quartic in $F$ of the Weyl-squared invariant and of the Gauss--Bonnet invariant
are both $-\frac12\mathsf A\bar{\mathsf A}$ in the same conventions, so that with $c_1=-a_2K$ the two four-derivative invariants together contribute $-\frac12a_2\,\mathsf A\bar{\mathsf A}$ whatever the value of $c_2$.
With $\mathsf A\bar{\mathsf A}=\frac14\big[(F^2)^2+(F\cdot\tilde F)^2\big]$ the sum,
$\big(4992-\frac12a_2\big)\mathsf A\bar{\mathsf A}-816\,\partial_\mu\mathsf A\,\partial^\mu\bar{\mathsf A}
+24\,\Box\mathsf A\,\Box\bar{\mathsf A}$, is
\begin{equation}\label{eq:W2-F4}
\Big(1248-\frac{a_2}8\Big)\Big[\big(F^2\big)^2+\big(F\cdot\tilde F\big)^2\Big]
-816\,\partial_\mu\mathsf A\,\partial^\mu\bar{\mathsf A}+24\,\Box\mathsf A\,\Box\bar{\mathsf A}\,.
\end{equation}
This agrees with the direct reduction of $\mathcal L_\text{red}$ at order $\varepsilon^4$ and $W=0$ modulo total derivatives and the two-derivative equations of motion, with $L=1$ and in Lorentzian signature.
The first coefficient is $816-6\,L^4W_7^2$, while the terms with derivatives do not depend on $W_7$.
For $W_7\neq0$ the agreement requires the contribution of $A_3\wedge X_8$, without which the coefficients of $(F^2)^2$ and $(F\cdot\tilde F)^2$ would not be equal (Appendix~\ref{app:W2-SE}).
The relative sign and normalization of the $D$-term and of \eqref{eq:W2-4dred} are fixed by the quartic Weyl term,
$t_8t_8W^4=96\,|W^+\!\cdot W^+|^2$; with the opposite sign the coefficients of \eqref{eq:W2-F4} would not be those of
the invariants.

For example, on the round quotient the coefficient of each algebraic structure in \eqref{eq:W2-F4} is $1248-3456/8=816$.
The direct calculation gives $3237/4$ from the local terms and $27/4$ from $A_3\wedge X_8$, which sum to $816$.
The derivative terms give $-816$ and $24$ once the $+2754$ contribution has cancelled the remainder of \eqref{eq:W2-WdFdF}.
\paragraph{The nonlinear graviphoton couplings.}
We now compare the reduction with the entire density \eqref{eq:W2-LD}.
It is useful first to write the expected answer in terms of ordinary tensors.
In the units of \eqref{eq:W2-4dred}, with $L=1$ and
$T_{\mu\nu}=F_{\mu\rho}F_\nu{}^\rho-\tfrac14g_{\mu\nu}F^2$, it is
\[
 P=a_0+a_2 W^2+\Big(\frac{a_0}{24}-a_2\Big)F^2
 -\frac{a_2}{2}T_{\mu\nu}T^{\mu\nu}+\mathcal L_D\,.
\]
Indeed the Einstein equation gives $R_{\mu\nu}=-3g_{\mu\nu}+\tfrac12T_{\mu\nu}$.
Substitution in the Euler density gives $L_2=24+W^2-\tfrac12T_{\mu\nu}T^{\mu\nu}$, which explains the relative coefficient of the two terms proportional to $a_2$ involving the curvature and the stress tensor.
On the round quotient $a_0=31104$ and $a_2=3456$.

After the uplift, the local density including the contribution of $A_3\wedge X_8$ is a polynomial in $W$, $F$ and $\nabla F$.
We expand it and $P$ separately in contractions of these tensors, imposing the algebraic symmetries and the Maxwell equations at a point.
There are 67 independent parity-even contractions besides the constant.
For example, the number at degree four is nineteen, of which two contain only the Weyl tensor, seven contain two Weyl tensors and ten contain only the graviphoton and its derivatives.
Evaluating the uplift for independent choices of the tensors gives a linear system of rank 67.
The coefficients of $P$ are fixed in advance by \eqref{eq:W2-LD}.

The difference of the two polynomials need not vanish at a point.
To identify a divergence we form vectors from the same tensors, now also allowing $\nabla W$ and $\nabla^2 F$, with at most seven derivatives in all.
When taking their divergences we impose the differentiated field equations, in particular
\[
 \nabla^\mu W_{\mu\nu\rho\sigma}
 =\tfrac14\big(\nabla_\rho T_{\nu\sigma}-\nabla_\sigma T_{\nu\rho}\big)\,.
\]
Setting the right hand side to zero would already spoil the four-photon comparison.
We retain combinations in which the undetermined higher derivatives cancel.
Their divergences span eleven independent relations among the 67 contractions.
The difference between the reduction and $P$ lies in this span.
Thus we can construct a current whose divergence accounts for the whole difference, without assuming that we have found every possible relation.

We performed this comparison modulo three primes and checked the divergence on twelve further choices of the tensors and their derivatives at each prime.
Changing any one of the eleven coefficients in \eqref{eq:W2-LD} spoils the equality, in some cases first at degree six.
At three other primes the available evaluations test only a subset of the coefficients and pass those tests.
These are modular checks of the identity, without a rational reconstruction of all the coefficients.

\paragraph{Parity.}
If we include the 58 independent pseudoscalars, the rank of the system increases from 67 to 105.
The scalar and pseudoscalar contractions separately have full rank on our data, but together they leave twenty combinations of the 125 coefficients undetermined.
These mix the two parities in $W^2(\nabla F)^2$, $WF^2(\nabla F)^2$, $W^3F^2$ and $W^2F^4$.

To see how parity fixes these combinations, let $p$ reflect one external coordinate and write $\hat p=p\times\mathrm{id}_{X_7}$ in a local trivialization of the fibration.
Keeping the orientations fixed, we have
\[
 \vol_{p^*g_4}=-p^*\vol_{g_4}\,,\qquad
 \star_{p^*g_4}(p^*F)=-p^*({\star_4}F)\,.
\]
The uplift \eqref{eq:W2-uplift} of $(p^*g_4,p^*A)$ is therefore $(\hat p^*g_{11},-\hat p^*G_4)$.
Each factor of $G_4$ or $\nabla G_4$ contributes a minus sign, as does each eleven-dimensional alternating tensor.
For a term in $\mathcal L_{(a,b,c)}$ with $e$ such tensors the sign is $(-1)^{b+e}=1$ by Section~\ref{sec:W1-classes}.
Thus at each internal point the local density takes the same value on $(W,F,\nabla F)$ and on its reflection.
The leading field equations preserve this symmetry, so all 58 pseudoscalar coefficients vanish on shell without any integration by parts.
This leaves the 67 scalar coefficients uniquely determined at each of the three primes.

For $A_3\wedge X_8$ the sign of $A_3$ compensates the reversal of orientation.
In the split \eqref{eq:W2-Gsplit}, $G_\text{coh}$ and $A_\text{ex}$ both acquire a minus sign relative to their pullbacks, while $\Phi$ and the two-form $Z_2$ transform by pullback alone.
In particular, $F\cdot\tilde F$ enters \eqref{eq:W2-Phi} only through its square.
The Page form transforms by pullback, so its integral over the internal space is unchanged.
The chemical potential $\mu$ is also invariant since the sign of $A_3$ compensates the reversal of the boundary orientation.
The argument therefore applies in both ensembles.
It does not constrain contributions from flat three-form data such as a torsion class, which parity sends to its negative.

\paragraph{Surface terms.}
For the standard asymptotically AdS boundary conditions the current gives no surface term at infinity.
Each monomial contains at least two factors which fall off at least as $z^2$ in an orthonormal frame, whereas the induced volume grows as $z^{-3}$.
A separate inner boundary, when present, requires its own analysis.

\paragraph{The restriction to one chirality.}
On the round quotient we can extend the test by taking $W$, $F$ and $\nabla F$ all of the same chirality, dualizing the antisymmetric pair of indices of $F$ in $\nabla F$.
Then $T_{\mu\nu}=0$, the metric remains Einstein and the density \eqref{eq:W2-LD} vanishes identically.
We repeat the interpolation for each chirality separately, with and without Weyl curvature.
In eliminating total derivatives we keep the curvature terms generated by commuting covariant derivatives.
For instance, a current of order $WF^3\nabla F$ can generate $W^2F^4$ through the Weyl part of the commutator.
The result modulo total derivatives is
\[
 \mathcal L_\text{red}\big|_{\text{one chirality}}\cong 31104+3456\,W^2-2160\,F^2
 \qquad\text{through degree seven}\,.
\]
Adding $(F_{\mu\nu}F^{\mu\nu})^3$ spoils this agreement even after integration by parts.

On anti-self-dual configurations this test is sensitive to the $(F^-\!\cdot F^-)^3$ and $W^2F^4$ terms of the chiral invariant
\[
 S_{(\mathbb W^2)^3}=\int\rmd^4\theta\,\frac{(\mathbb W^2)^3}{X^4}\,.
\]
The projection need not isolate the coefficient $f_3$ of this invariant.
Suppose the compensators admit a chiral composite $\mathcal U$ of Weyl weight two whose vacuum value as a multiplet is $\kappa X^2$, with $\kappa\neq0$.
Since $(\mathbb W^2)^3$ already contains six fields, we would have
\[
 \int\rmd^4\theta\,\frac{(\mathbb W^2)^3}{X^6}\,\mathcal U
 =\kappa\,S_{(\mathbb W^2)^3}+O\big((W,F)^7\big)\,.
\]
If this were the only other independent invariant with the same projection, the six-field result would give $f_3+\kappa c_{\mathcal U}=0$, where $c_{\mathcal U}$ is its coefficient.
The two invariants could first differ at seven fields, and even there the difference need not survive the restriction to one chirality.
We conclude that the projected coefficient vanishes, with $f_3=0$ following only if we can exclude such a degeneracy.
The comparison with both chiralities above leaves the same ambiguity in the choice of off-shell invariants.

\paragraph{Extension to the STU truncation.}
With the three vector multiplets of the STU truncation \cite{1606_06954}, the $D$-term becomes
\begin{equation}\label{eq:W2-STU}
\int\rmd^4\theta\,\rmd^4\bar\theta\;h(X,\bar X)\,\mathbb W^2\bar{\mathbb W}^2\,,
\end{equation}
with $h$ a function of the vector-multiplet scalars. Evaluating $\JM$ on the STU uplift with constant scalars gives
$h=h_0\,\rme^{2\mathcal K}\,G_E(X,\bar X)$, where $\mathcal K$ is the K\"ahler potential and $G_E$ is the average over
$S^7$ of the inverse of a quadratic form in the scalars; terms with $G_4$ cannot modify it. The function is homogeneous
of degree $(-2,-2)$, as required, and invariant under permutations of the four sections and under the
electric--magnetic map $X^I\leftrightarrow F_I$, but not under the continuous $U(1)^3$ isotropy group. The other terms
of the STU action at this order are not derived here.

\subsection{Sasaki--Einstein manifolds}\label{app:W2-SE}

The manifolds of Table~\ref{tab:W2-SE7} are homogeneous, $S^7=SU(4)/SU(3)$, $V^{5,2}=SO(5)/SO(3)$,
$Q^{1,1,1}=SU(2)^3/U(1)^2$, $M^{1,1,1}=SU(3)\times SU(2)/SU(2)\times U(1)$ and $N^{0,1,0}=SU(3)/U(1)$, and the
curvature of their Sasaki--Einstein metrics follows algebraically from the structure constants. The
K\"ahler--Einstein bases are $\mathbb{CP}^3$, the quadric in $\mathbb{CP}^4$, $(\mathbb{CP}^1)^3$,
$\mathbb{CP}^2\times\mathbb{CP}^1$ and the flag manifold $SU(3)/U(1)^2$, with $c_1^3=64$, $54$, $48$, $54$, $48$ and
$c_1c_2=24$, and the volume ratio is $\mathcal V=I\,c_1^3/256$ with $I$ the Fano index of the base. The invariants
$W_7^2$ and $L_3(W_7)$ are constant.
For a regular $X_7$ the integral of $W_7^2$ is a Chern number of the K\"ahler--Einstein base: with $\mathsf B=4L^2W_7$ its Bochner tensor in the metric $\rmd s^2(\mathrm{KE}_6)$, $\int_{\mathrm{KE}_6}|\mathsf B|^2=8\pi^3\big(c_1c_2-\tfrac38c_1^3\big)$ \cite{Chen:1975ogiue}, which holds on all five bases.
only the Riemann tensor at a point enters $a_0$ and $a_2$, and the fact that the Bochner tensor of the flag manifold
is not parallel plays no role.

For a smooth Calabi--Yau manifold $Y$ asymptotic to the cone over $X_7$ the Page charge exceeds the flux of $\star G_4$
through $X_7$ by $\delta N=-\int_YX_8-\frac12\int_YG_4\wedge G_4/(2\pi\lp)^6$ \cite{0902_1743}, and for holonomy
$SU(4)$ the eight-form \eqref{eq:X8} is $-\frac1{24}$ times the Euler form, as shown at the end of this paragraph.
The boundary term $\chi_\text{bnd}$ of \eqref{eq:W2-chibnd} is the difference between the Euler characteristic of a
manifold with a conical end and the integral of its Euler form. It depends only on the cross-section $X_7$ of the cone
and can be obtained from any manifold with this end. We take $[0,1]\times X_7$ with the metric
$\rmd r^2+f(r)^2\rmd s^2(X_7)$, where $f'(0)=0$, so that the boundary at $r=0$ is totally geodesic and carries no
boundary term, and $f(1)=f'(1)=1$, so that the boundary at $r=1$ is that of the cone. The curvature along $X_7$ is
$f^{-2}\big[W+(1-f'^2)I\big]$, with $W$ the Weyl tensor of the unit-radius Einstein metric on $X_7$, and the mixed
components are $-f''/f$. The integral of the Euler form is then
$-(2\pi)^{-4}\int_{X_7}\int_0^1P(1-f'^2)\,f''\,\rmd r$, where $P(u)$ is the sum over the seven directions of $X_7$ of the
six-dimensional Euler density of $W+uI$ restricted to the orthogonal complement, normalized to $15$ on $I$. We find
\begin{equation}\label{eq:W2-Pu}
P(u)=105\,u^3+\tfrac38\,W^2\,u+\tfrac1{48}\,L_3(W)\,,\qquad
\chi_\text{bnd}=\frac1{(2\pi)^4}\int_{X_7}\int_0^1P(1-x^2)\,\rmd x\,,
\end{equation}
where the second relation follows from the vanishing of the Euler characteristic of $[0,1]\times X_7$, with $x=f'$.
It gives \eqref{eq:W2-chibnd} since $(2\pi)^4=48\Vol(S^7)$. On $S^7/\mathbb Z_k$ it gives $\chi_\text{bnd}=1/k$, as in
\cite{0902_1743}. On a manifold of holonomy $SU(4)$ one has $p_1=-2c_2$ and $p_2=c_2^2+2c_4$, so that \eqref{eq:X8}
is $X_8=-c_4/24$ as a form, which gives the first relation of \eqref{eq:W2-chibnd}.

The Calabi--Yau manifolds $Y$ of Section~\ref{sec:holo-SE} are $\mathbb C^4$ for $S^7$, the smoothing $T^*S^4$ of the cone over $V^{5,2}$, the total space of $\mathcal O(-1,-1)^{\oplus2}$ over $\mathbb{CP}^1\times\mathbb{CP}^1$ for $Q^{1,1,1}$, the canonical bundle of $\mathbb{CP}^2\times\mathbb{CP}^1$ for $M^{1,1,1}$, and $T^*\mathbb{CP}^2$ for $N^{0,1,0}$.
They retract onto $S^4$ for $T^*S^4$ and onto the base for the
three bundles, which gives $\chi(Y)=2$, $4$, $6$ and $3$. The cone over $V^{5,2}$ has no crepant resolution and is
smoothed instead, with the metric of \cite{Stenzel:1993}. With $G_4=0$ on $Y$ the quantization condition of
\cite{hepth9609122} requires $p_1/2=-c_2$ to be an even class. This holds for $\mathbb C^4$ and $T^*S^4$, where
$c_2=0$, for the bundle over $\mathbb{CP}^1\times\mathbb{CP}^1$, where $c_2=-2h_1h_2$, and for the canonical bundle of
$\mathbb{CP}^2\times\mathbb{CP}^1$, where $c_2=-6H^2-6Hh$, with $H$, $h$, $h_1$, $h_2$ the hyperplane classes of the
factors. It fails for $T^*\mathbb{CP}^2$, where $c_2=-3H^2$ and $p_1=6H^2$, so that $p_1/4$ is not integral and the
quantization condition requires the normalizable flux $G_4/(2\pi\lp)^3=x\,\mathrm{PD}[\mathbb{CP}^2]$ with
$x\in\frac16+\frac13\mathbb Z$, for which $x=\pm\frac16$ gives the charge $\frac1{24}$. Since the zero section has self-intersection $+3$, this flux carries M2-brane charge
$\frac32x^2$, with the sign of the M2-branes and opposite to that of the curvature, as in the tadpole condition below
\eqref{eq:X8}, and it contributes $-\frac32x^2$ to $\delta N$ through the last term of \eqref{eq:W2-chibnd}, as
used in Section~\ref{sec:holo-SE}.
For the identification of the flux sector we use the type IIB brane realization \cite{0906_2390}.
Write $r_1=1$ if the flavour is on the positive-level node and $r_1=0$ otherwise.
In a standard ordering of the five-branes the linking numbers give the invariant
$\ell=r_1-2(N_1-N_2)$ modulo three under Hanany--Witten moves.
Parity exchanges the two nodes, taking $\ell$ to $1-\ell$.
If a fractional brane induces a nonzero additive shift of the boundary class in $H^4(N^{0,1,0},\mathbb Z)=\mathbb Z_3$, the map is affine.
Parity negates the class and hence fixes the map to $\alpha(\ell+1)$ modulo three, with $\alpha=\pm1$.
The two equal-rank theories have $\ell=0,1$ and therefore occupy the two nontrivial classes.
Their minimal flux representatives are $x=\pm1/6$.
This conditional identification uses no sphere free energy.

We have not shown that $\delta N$ is the same for different
manifolds $Y$ with the same conical end, where several exist. For $Q^{1,1,1}$, $M^{1,1,1}$ and $N^{0,1,0}$ we have also
evaluated the formula $\frac1{24}\big(c_2-2c_3+\chi\big)$ of \cite{2603_19159}, with $c_2$ and $c_3$ the equivariant
Chern numbers of $Y$ for the Reeb vector, by localization on the zero section, and for $Q^{1,1,1}$ and $M^{1,1,1}$ it
agrees with the entries $\mathcal B$ of Table~\ref{tab:W2-SE7}. For $N^{0,1,0}$, whose filling requires flux, the
formula as we evaluated it does not contain the flux and does not apply.

For the reduction with the graviphoton we build the K\"ahler--Einstein base near a point $p$ from a K\"ahler potential
\begin{equation}\label{eq:W2-Kpot}
\mathcal K_\text{KE}=|z|^2-\tfrac12|z|^4+\sum T_{ik\bar\jmath\bar l}\,z^iz^k\bar z^{\jmath}\bar z^{l}+\dots\,,
\end{equation}
where $T$ ranges over the $\mathbf{27}$ of $SU(3)$ and the corresponding Bochner tensor gives the Weyl tensor $W_7$ of
$X_7$. For $T=0$ this is the Fubini--Study metric, and $V^{5,2}$, $Q^{1,1,1}$ and $M^{1,1,1}$, whose bases are
Hermitian symmetric spaces, are realized exactly with $\nabla W_7=0$; the reduction with the graviphoton has been
carried out for these three manifolds. Since at a point of the uplift $G_4$ and $\nabla G_4$ do not depend on
$W_7$ and the Riemann tensor differs from that of the round sphere by $W_7$ on the base, we have also
repeated the reduction by adding $W_7$ to the curvature at that point, where the eleven-dimensional field
equations still hold, for these three manifolds, for $N^{0,1,0}$ and for a generic Bochner tensor.
Of the classes $\mathcal L_{(1,6,0)}$, $\mathcal L_{(0,7,1)}$ and $\mathcal L_{(0,8,0)}$, only the first contains a curvature.
Its dependence on $W_7$ would have to be an $SU(3)$-invariant linear contraction of the Bochner tensor, which vanishes.
We have checked that all three contributions are unchanged when we vary the Bochner tensor, whereas a generic deformation away from K\"ahler geometry changes them.

\paragraph{The graviphoton couplings.}
Substituting \eqref{eq:W2-a0SE} into \eqref{eq:W2-C1} and using \eqref{eq:W2-C2} gives
\[
 \alpha=-2160-84\,L^4W_7^2-12\,L^6L_3(W_7)\,,\qquad \gamma=0\,.
\]
We have restored $L$ in the internal invariants.
The coefficient $-84$ is the sum $-864/24-48$ from $a_0$ and $a_2$.
The direct reduction separates the two sources of these couplings,
\[
\begin{array}{c|cc}
 & \alpha & \gamma\\ \hline
 \text{local classes} & -2160-84\,L^4W_7^2 & 12\,L^4W_7^2\\
 A_3\wedge X_8 & -12\,L^6L_3(W_7) & -12\,L^4W_7^2
\end{array}
\]
so that both conditions hold only after adding the second row for generic $W_7$.

To test the relative normalization of the two contributions to $A_3\wedge X_8$, first add only the density proportional to $\Phi\,G_\text{coh}$ to the local classes.
It shifts $\alpha$ by $-18\,L^4W_7^2$ and leaves $\gamma$ unchanged.
Subtracting the predicted values from this partial sum gives
\begin{equation}\label{eq:W2-defects}
d_1=-18\,L^4W_7^2-\tfrac1{24}\,a_0^{(3)}\,,\qquad d_2=12\,L^4W_7^2\,,
\end{equation}
with $a_0^{(3)}=-288\,L^6L_3(W_7)$ the cubic term of $a_0$ in \eqref{eq:W2-a0SE}.
The exact part $\int A_\text{ex}\wedge X_8$ contributes $\alpha_\text{ex}$ and $\gamma_\text{ex}$, which cancel both
defects on every manifold (Table~\ref{tab:W2-defects}), so that \eqref{eq:W2-C1} and \eqref{eq:W2-C2} hold. The cubic
terms of \eqref{eq:W2-C1} in $W_7$ are thus supplied by $A_3\wedge X_8$, which is quartic in the
curvature, and not by $\JM$ or $\mathcal L_{(3,2,0)}$; the exact part is fixed by the Chern--Simons coupling and does not
depend on the local classes. A total derivative in eleven dimensions, including one built with $W_7$, reduced in
the same way gives $\Delta\alpha=0$, and on the round sphere the exact part vanishes at this order, so that the
round-sphere results are unchanged.

\begin{table}[t]
\centering\small
\renewcommand{\arraystretch}{1.2}
\begin{tabular}{@{}lrrrrr@{}}
\toprule
$X_7$ & $a_0^{(3)}$ & $d_1$ & $\alpha_\text{ex}$ & $d_2$ & $\gamma_\text{ex}$\\
\midrule
$V^{5,2}$ & $15360$ & $-880$ & $880$ & $160$ & $-160$\\
$Q^{1,1,1}$ & $-27648$ & $720$ & $-720$ & $288$ & $-288$\\
$M^{1,1,1}$ & $-9216$ & $144$ & $-144$ & $160$ & $-160$\\
\bottomrule
\end{tabular}
\caption{Defects of the supersymmetry conditions \eqref{eq:W2-C1} and \eqref{eq:W2-C2} produced by the local classes
and the density $\Phi$ on Sasaki--Einstein manifolds, and the contributions of the exact part of $A_3\wedge X_8$
that cancel them, with $L=1$ and in the normalization of \eqref{eq:W2-4dred}. The values of $W_7^2$ are given
in Table~\ref{tab:W2-SE7}.}
\label{tab:W2-defects}
\end{table}

If the Weyl-squared invariant and the $D$-term are the only invariants that contribute to them, supersymmetry predicts
that on $X_7$ the coefficients of both $(F^2)^2$ and $(F\cdot\tilde F)^2$ shift by $\sigma=-\frac18\Delta a_2$, with $\Delta a_2=48\,L^4W_7^2$ the shift of $a_2$ in
\eqref{eq:W2-a0SE}, so that only
$F^{+2}F^{-2}$ appears, with no same-chirality term and no shift of $|\Box(F^+\!\cdot F^+)|^2$. With the complete
reduction of $A_3\wedge X_8$ we find $\sigma=-80$, $-144$, $-80$ on $V^{5,2}$, $Q^{1,1,1}$, $M^{1,1,1}$, equal to the
prediction, and the other two coefficients vanish.
The local classes alone shift the coefficient of $(F^2)^2$ by $-\frac92L^4W_7^2$ and that of $(F\cdot\tilde F)^2$ by $-\frac{27}8L^4W_7^2$, and $A_3\wedge X_8$ supplies the remaining $-\frac32L^4W_7^2$ and $-\frac{21}8L^4W_7^2$, so that without it the two coefficients would differ.
Two pieces of the Chern--Simons term are needed: the exact part, and
the term $\frac14{\star_4}F\wedge F$ of $G_\text{coh}$ paired with $Y_7$, which on these manifolds contributes at order
$F^4$ through $\Phi$ but does not on the round sphere. The dual-photon reduction gives instead $-60$, $-108$, $-60$, a
defect of $\frac32L^4W_7^2$ per structure. For the local classes the complete action was used.

\subsection{Transgression terms}\label{app:W2-transgression}

On a vacuum whose internal space is a deformation of the round $S^7$, $A_3\wedge X_8$ contributes beyond the charge
shift through the integral of $X_8$ along a path of metrics from the round to the deformed one.
The vacua of Section~\ref{sec:holo-def} belong to the GMPS family \cite{1207_3082}, dual to the infrared fixed points of the ABJM theory at $k=1$ deformed by the superpotential $\lambda\mathcal O^p$, with $\mathcal O$ the chiral primary dual to the coordinate of the $\mathbb C$ factor in $\mathbb C^3\times\mathbb C$, and the member $p=2$ is the CPW vacuum.
For the CPW vacuum and the GMPS cubic point, respectively, we obtain
\begin{align}
p=2:\qquad &\delta\mathcal B_{X_8}=4.216269\times10^{-4}\,,\label{eq:W2-To}\\
p=3:\qquad &\delta\mathcal B_{X_8}=-2.0075109\times10^{-5}\,.\label{eq:W2-To3}
\end{align}
Two independent evaluations of \eqref{eq:W2-To} agree to $2\times10^{-7}$.
For the GMPS cubic point we computed it in a smooth chart common to the round and the GMPS metrics, which are both cohomogeneity-one metrics on $S^7$, invariant under $SU(3)\times U(1)^2$ and with the same group diagram.
Two methods, the transgression form on $S^7$ and the direct integral of $X_8$ over a cylinder $S^7\times[0,1]$ interpolating between the two metrics, agree to $7\times10^{-10}$, and changing the identification of the two charts changes the result by less than $10^{-10}$.
The same construction at $p=2$ reproduces the value \eqref{eq:W2-To} for mABJM, which was computed in a different chart, to $1.5\times10^{-7}$.

The local terms are evaluated by quadrature over the internal space, for $p=3$ on the numerical metric.
On both vacua the four-form has internal legs that vary over the internal space, so that the evaluation involves the classes with $\nabla G_4$ and those with seven and eight fields, and the individual contributions exceed their sum by a factor of about $10^7$.
For mABJM the local terms reproduce $\mathcal B-\delta\mathcal B_{X_8}$ to a relative accuracy of $2\times10^{-6}$, and the Weyl-squared coupling gives $\tfrac83 N\xi_2=\tfrac32$ to $2\times10^{-9}$.
For the GMPS cubic point the local terms reproduce the remainder to $2\times10^{-5}$ and give $\tfrac83 N\xi_2=\tfrac{135}{128}$ to $4\times10^{-9}$.
For the GMPS cubic point the quadrature uncertainty of the local terms, estimated from the last refinement of the grid, is about $10^{-5}$ in $\mathcal B$, comparable with the transgression term \eqref{eq:W2-To3}.
The value of the transgression term required by the local terms, $\delta\mathcal B_{X_8}=(-2.0\pm1.1)\times10^{-5}$, was recorded before \eqref{eq:W2-To3} was computed, and agrees with it.

\subsection{Details of the tests with M2-branes}\label{app:W2-tests}

We collect here the details of the tests of Sections~\ref{sec:holo-mu} and~\ref{sec:holo-def} that are not given
there.

The same argument explains why the higher powers of the graviphoton in \eqref{eq:4daction} are universal.
The internal Bochner tensor enters the local terms only through the Riemann tensor.
A single insertion vanishes since all its traces with the metric and the K\"ahler form vanish.
Two insertions use four of the eight derivatives, leaving at most four powers of $F$, or fewer if $W$ or $\nabla F$ occurs.
The changes in the Chern--Simons densities above likewise have derivative order at most four in the external fields.
Thus the internal geometry changes the coefficients already determined in this appendix, while the higher interactions are those of the round quotient.

\paragraph{Kaluza--Klein masses.}
We extract the first-order shift of the zero of the full quadratic form, including both the eight-derivative terms quadratic in the fluctuation and the change of the two-derivative quadratic form due to the shifts of the radii and flux.
We compute the corrected vacuum at fixed coordinate flux, since the change to fixed Page charge amounts at first order to a displacement along the two-derivative family, on which the leading AdS-unit masses are constant.
The normalization of the mode cancels from the shift of the zero.
As a check, corrections proportional to the two-derivative field equations give zero shifts within numerical precision, including controls involving the three-form equation for the $\mathbf{35}_c$.
On AdS$_4\times S^7$ the first-order mass shifts vanish within numerical precision for the spin-two modes at $\ell=0,\ldots,4$ and the scalars in the $\mathbf{35}_v$ ($\Delta=1$) and $\mathbf{35}_c$ ($\Delta=2$).
In the $\mathbf{35}_c$ this cancellation includes parity-odd contributions.
The corresponding computation on AdS$_7\times S^4$ is described in Appendix~\ref{app:W2-ads7}.

For the $R^4$ contact term of the stress-tensor four-point function of the ABJM theory we recall that for
$\mathcal N=8$ the Mellin amplitude at this order is unique, and that the second structure allowed for $\mathcal N=6$
is set to zero by localization \cite{1906_07195}.

\paragraph{Supersymmetric saddles and real masses.} At $b^2=2,3$ the action on the uplift of Euclidean AdS$_4$ with an anti-self-dual graviphoton \cite{1110_6400} agrees with \eqref{eq:W2-BCsaddles} to $10^{-4}$, which tests the local terms alone (Section~\ref{sec:holo-mu}).
For the complex saddle of the superconformal index the angular potential in \eqref{eq:W2-BCsaddles} is $\omega=\beta(\Omega-1)/(2\pi\rmi)$, and we used $\omega\simeq0.494015-0.305110\rmi$ and $0.408764-0.207416\rmi$.
The evaluation procedure was fixed before the second comparison and both relative differences are of order $10^{-4}$ or less.
For the twisted index the Romans solutions with $Q=3,5$ give the same result to $2\times10^{-6}$ once the full $A_3\wedge X_8$ term is included, in agreement with \eqref{eq:W2-BCsaddles} to $10^{-5}$, while retaining only the Page charge gives different answers for the two members.

For the one-scalar solution of \cite{1302_7310} we use the uplift of \cite{hepth9910252,2304_12340}, with $c$ defined by $\Delta_1-\tfrac12=c/2$.
The metric is a warped product of three round three-spheres over a two-dimensional base.
A curvature trace is invariant under independent reflections of the spheres, so it cannot contain any of their volume forms.
The base supports neither a four-form nor an eight-form, which implies $X_8=0$.

In ball coordinates $r$ on Euclidean AdS$_4$ and polar angle $\theta$ on $S^7$, set $u=1-r^2$ and $x=\cos^2\theta$.
We expand the density including the volume element before integrating.
The coefficients at order $c^j$ behave as $u^{j-4}$ at the boundary, so we restrict the bulk comparison to $j\geq4$.
Using Gauss--Legendre quadrature in $u,x$ with six and seven points in each variable, we find
\[
 [c^j]\frac{\delta F_{S^3}}{\sqrt{N/2}}
 =-2.09441(13)\,,\quad -2.094397(28)\,,\quad -2.094395(15)
 \qquad (j=4,6,8)\,.
\]
All three agree with $-2\pi/3$.
The parentheses estimate numerical uncertainty from the change of quadrature and rounding in the separate classes, whose contributions can exceed the sum by a factor of $10^7$.
The convergence of these bulk terms alone does not exclude finite boundary contributions.

On the line with two equal parameters $(c,c,0)$ the uplift \cite{1606_06954} has less symmetry.
Two quadratures give $-4.256$ and $-4.157$ at sixth order, bracketing the prediction $-4\pi/3$.
At eighth order the local contribution is $-4.17893$ and the Chern--Simons contribution is $+0.01388$.
The sum differs from $-4\pi/3$ by $0.57\%$.
Only one quadrature is available at this order, so this difference gives no estimate of convergence.

\paragraph{Extremal black holes.} For extremal black holes the first-order entropy correction at fixed charges is $\delta S=-2\pi\delta f$, where $\delta f$ is the correction to the Lagrangian integrated over the horizon section on the leading near-horizon solution \cite{hepth0506177,hepth0606244}.
In eleven dimensions the integral runs over the nine-dimensional section with the fibred internal space.
For the static horizons, the density $-T_{M2}\Phi G_\text{coh}$ expresses the remaining Chern--Simons contribution through field strengths, as required by the entropy function \cite{hepth0506177,Suryanarayana:2007rk}.
One treats $G_\text{coh}$ as an independent top form until the Legendre transform, with its momentum $T_{M2}(N_\text{disp}+\delta N-\Phi)=T_{M2}N$ fixed by \eqref{eq:W2-Ndisp}.
In the $\Omega_3\wedge\rmd\Phi$ representation the naive momentum instead varies with radius, even though $\rmd\Phi$ vanishes on a homogeneous horizon.
At first order the density gives $\Phi_h\,\partial S_0/\partial N$ at fixed conserved graviphoton charges, by the Legendre relation for the leading entropy $S_0$.
Equivalently, one can use $S_0$ at $N-\delta N+\Phi_h$ and omit this density while retaining the other first-order densities.
At a dyonic horizon the graviphoton momentum already includes the derivative of the density with respect to its electric field.
Adding the $\Phi$-induced shift of the graviphoton charge as well would multiply this contribution by $1+4E^2/(E^2+B^2)$, where $E$ and $B$ are its frame fields.
On the near-horizon geometry of the black hole of the universal twist there are three contributions besides the charge shift $\delta N$ of the vacuum.
In the units of $\mathcal B$ in \eqref{eq:W2-BCsaddles}, the local terms give $\frac{65}{48k}$, the exact part of $A_3\wedge X_8$ gives $+\frac5{192k}$, and the $\Phi$ density gives $-\frac1{192k}$.
Their sum $\frac{11}{8k}$ equals the density of the BCHR terms on this geometry exactly.
The $\Phi$ density is counted once at fixed $N$. Its equivalent displacement shift is $+\Phi_h=1/(192k)$ by \eqref{eq:W2-Phi}, since $F^2=8$ and $F\cdot\tilde F=0$ at the horizon.
For the Euclidean Romans saddles the transgression beyond the Page charge can be written as $\int K\wedge\omega_1$, where $\rmd K=G_\text{coh}$ and $\omega_1=\pi_*X_8$ is the integral over the internal fibre.
We choose $K$ to vanish at the bolt, so there is no surface term there, and the surface term at infinity vanishes by the falloff of the transgression potential.
The agreement of the two Romans-type saddles tests this prescription, since their $A_3\wedge X_8$ contributions depend on $Q$ and are two to three orders of magnitude larger than the final deviations.
The near-horizon geometry of the supersymmetric Kerr--Newman--AdS$_4$ black holes \cite{hepth9808097} is AdS$_2$ with a
squashed $S^2$ fibred over it, and at $a=1/5,9/20,7/10$ the ratios of the eleven-dimensional entropy shift at fixed $(J,Q)$ to the BCHR prediction are $0.999990$, $0.999994$ and $0.999993$, respectively.
The universal twist embeds the
static magnetically charged BPS black hole with near-horizon geometry AdS$_2\times\Sigma_{\mathfrak g}$ in every
AdS$_4\times X_7$ compactification \cite{1707_04257}; on $S^7$ it is a solution of the STU model with equal charges,
and the complete action reproduces the field theory value to $5\times10^{-11}$ of the largest contribution of a single
class.

For the unequal fluxes of Section~\ref{sec:W3-ads4} put $p_a=-\mathfrak n_a/2$.
Extremizing $\sqrt{\prod_a\Delta_a}\sum_a p_a/\Delta_a$ at $\sum_a\Delta_a=2$ gives $p_a\propto\Delta_a(1-\Delta_a)$.
We choose the branch
\[
 (\Delta_1,\Delta_2,\Delta_3,\Delta_4)
 =\tfrac12(1,1,1,1)+\frac{1}{2\sqrt{193}}(9,-1,-7,-1)\,.
\]
The index \cite{2210_09318} then predicts
$N\delta S/S_0=-63601/24192+77495\sqrt{193}/4669056$.
On the uplift \cite{hepth9903214} the equality of the second and fourth fluxes allows us to integrate over the corresponding direction cosines at fixed sum of their squares.
The remaining integral is two-dimensional.
In units of $N\delta S/S_0$ the local terms give $-2.37468126$, the shift $\tfrac32\Phi_h$ gives $+0.00675307$ and the exact part gives $-0.03050032$.
We include the shift only once.
The unrounded sum differs from the index by $+2.2\times10^{-7}$.
The estimated rounding uncertainty is about $2\times10^{-6}$, since individual contributions of order $10^6$ cancel.
This tests the combined fixed-charge prescription at one unequal-flux horizon.

\subsection{Details of the tests on AdS\texorpdfstring{$_7\times S^4$}{7 x S4}}\label{app:W2-ads7}

\paragraph{Anomalies.}
On AdS$_7\times S^4$ the reduced action \eqref{eq:W3-reduced} has $N^2\xi_0=\frac{27}4$ and $N^2\xi_2=-\frac3{256}$
(Table~\ref{tab:W3-reduced}), and the two-derivative normalization is $1/(16\pi G_N^{(7)})=N^3/(3\pi^3)$ with AdS radius
one.
The constant gives $\delta a/a=\delta c/c=-\xi_0/12=-\frac9{16}N^{-2}$, and with $a^{(0)}=\frac{16}7N^3$ and
$c^{(0)}=4N^3$ this is $-\frac97N$ and $-\frac94N$.
The anomaly $c$, fixed by $C_T$, receives in addition the relative correction $16\,\xi_2=-\frac3{16}N^{-2}$ from the
Weyl-squared term, which is $-\frac34N$, so that $\delta c/c=-\frac34N^{-2}$ and $\delta c=-3N$, in agreement with
\eqref{eq:W2-ac20}.
The coefficient $16$ follows from the holographic Weyl anomaly, eqs.~(6.13)--(6.15) of \cite{1510_02685}, on inserting the Weyl-squared term with coefficients $\big(1,-\frac45,\frac1{15}\big)\xi_2$ in their quadratic curvature basis.
It also follows from Gauss--Bonnet gravity \cite{0911_4257}, where the term $\frac{\lambda}{12}(R_{\mu\nu\rho\sigma}^2-4R_{\mu\nu}^2+R^2)$ restricts to $\xi_0=70\lambda$, $\xi_2=\lambda/12$.
The resulting relative shift $-\xi_0/12+16\xi_2=-9\lambda/2$ agrees with the first-order expansion of $C_T\propto f_\infty^{-5/2}(1-2\lambda f_\infty)$ at $f_\infty=1+\lambda+O(\lambda^2)$.

To relate the three type-B coefficients, \cite{Cordova:2019wns} exchanges the $SU(2)_R$ and $SU(2)_F$ subgroups by a Weyl reflection of $Sp(4)_R$.
The $(1,0)$ flavor-current Ward identity then gives $\tau_2^R=\tau_2^F=0$, which by eqs.~(1.5) and (1.9) of that reference makes the three coefficients equal in their normalization.
They normalize each coefficient to unity for a free $(2,0)$ tensor multiplet, which has $(c_1,c_2,c_3)=(-\frac13,-\frac1{12},\frac1{36})$ in \cite{1510_02685}.
Their equality therefore gives $c_1=4c_2=-12c_3$ in the latter basis.

At first order the on-shell action correction is evaluated on the unperturbed Einstein solution at fixed boundary metric.
The Weyl tensor in an orthonormal frame is $O(z^2)$ near the conformal boundary at radial coordinate $z=0$, so a quartic term is too suppressed to contribute to the anomaly logarithm.
On this solution $W^2=R_{\mu\nu\rho\sigma}^2-84$ at unit AdS radius, and replacing $W$ by the Riemann tensor plus the unit-curvature tensor in \eqref{eq:W3-L3} gives
\begin{equation}
\tfrac14 L_3(W)=\tfrac12 I_{3,1}+2I_{3,2}+9R_{\mu\nu\rho\sigma}^2-1008\,,
\end{equation}
where $I_{3,1},I_{3,2}$ are the cubic Riemann invariants of eq.~(6.4) of \cite{1510_02685}.
In their notation this gives $(u_{3,1},u_{3,2})=(\frac12,2)\xi_3$, $\bar u_{2,1}=\xi_2+9\xi_3$ and $252\bar u_{2,2}=\xi_0-84\xi_2-1008\xi_3$.
Equation~(6.18) of that reference, $u_{3,2}=4u_{3,1}$, is automatic and imposes $c_1-2c_2+6c_3=0$.
Their remaining $(2,0)$ condition is $\bar u_{2,1}=12u_{3,1}$, giving \eqref{eq:W2-xi3}.
Equivalently, eq.~(6.17) gives $(c_1-4c_2)/c_1=\frac{32}3(\xi_2+3\xi_3)$ to first order.
With the coefficients of Table~\ref{tab:W3-reduced}, $u_{3,1}=1/(512N^2)$ and $\bar u_{2,2}=27/(1792N^2)$, reproducing the values inferred from the anomalies in eq.~(6.30).

\paragraph{R-symmetry current.}
We extract the two-point coefficient $C_J$ of the $SO(5)$ currents by switching on the gauge field of a single Cartan generator, the rotation in one plane.
The two-derivative reduction fixes its kinetic normalization, and the eight-derivative correction follows from the terms quadratic in the gauge field on AdS$_7$.
As for $C_T$, this comparison uses the bulk kinetic coefficient modulo total derivatives and the two-derivative field equations, with the effect of boundary terms left to be checked.
The correction involves the seven- and eight-field classes, and $\delta C_J/C_J^{(0)}$ agrees with $\delta c/c^{(0)}=-3/(4N^2)$ to a relative difference of $3\times10^{-9}$, as required by $C_J\propto c$ \cite{1404_1079}.

\paragraph{Kaluza--Klein masses.}
We find vanishing first-order mass shifts within numerical precision on AdS$_7\times S^4$ for the spin-two modes at $\ell=0,\ldots,4$ and the half-BPS scalars in the representations $[n,0]$ of $SO(5)$, of dimension $\Delta=2n$, for $n=2,3,4$.
The calculation includes the shift of the vacuum at fixed magnetic flux and uses the same quadratic form and field-redefinition checks as on AdS$_4\times S^7$ (Appendix~\ref{app:W2-tests}).
The scalars are the superconformal primaries of the half-BPS multiplets, with $n=2$ giving the stress-tensor multiplet.

\paragraph{Supersymmetric black holes.}
For the comparison at fixed $(J,Q)$ in Section~\ref{sec:holo-ads7} we uplift the near-horizon geometry of the equal-rotation, equal-charge black holes \cite{2307_06364} on $S^4$ using \cite{hepth9903214}.
The reduction of $A_3\wedge X_8$ gives seven-dimensional Chern--Simons terms.
The associated charges in Sen's entropy function \cite{hepth0506177,hepth0606244} are defined in the Kaluza--Klein frame.
For equal rotations let $\xi=\partial_\psi=\sum_{i=1}^3\partial_{\phi_i}$ be the Hopf generator with period $2\pi$.
We hold the round boundary metric fixed and take vanishing $SO(5)$ sources with trivial holonomy along the fibre.
The physical charge is normalized to vanish on global AdS$_7$.
To relate the two charges, write the gravitational Chern--Simons action as a transgression between the spin connection and a reference connection.
In the circle reduction the latter is the direct sum of the connections on the two-dimensional orbit space and on $\mathbb{CP}^2$, with trivial connection on the fibre.
Replacing this reference by the connection of global AdS changes the action by a fixed background term and an exact form.
The latter shifts the symplectic potential and the Noether charge by terms which cancel in the Hamiltonian variation for fixed $\xi$.
Thus $\delta J_\xi^{\rm phys}=\delta J_\xi^{\rm KK}$, and the integration constant is $-J_\xi^{\rm KK}(\AdS_7)$.
This argument uses the same generator throughout the family and does not extend directly to unequal rotations.

At the origin of global AdS the Hopf action rotates three orthogonal planes with weights $w=(1,1,1)$.
The fixed-point contribution has $p_1=\sum_i w_i^2=3$, $p_2=\sum_{i<j}w_i^2w_j^2=3$ and Euler class $e=\prod_i w_i=1$.
Thus
\[
 J_\xi^{\rm KK}(\AdS_7)=s_oN\,\frac{X_8(w)}{e(w)}
 =\frac{s_oN}{48}\left(\frac{3^2}{4}-3\right)=-s_o\frac N{64}\,.
\]
Here $s_o=+1$ for time followed by the complex orientation in which $\xi$ rotates the three planes positively.
Writing $J_\psi=\sigma J_\xi$ in the entropy function, we use $\sigma s_o=+1$.
The vacuum calculation fixes the magnitude independently of the black-hole data.
The relative orientation in the comparison is an assumption.
Since $\partial S/\partial J_\psi=-\mathrm{Re}\,\omega^*$ at the leading saddle, the shift at fixed physical charge adds $\mathrm{Re}\,\omega^*/64$ to $\delta S/N$.

The absolute residuals in $\delta S/N$ are $3\times10^{-6}$ and $8\times10^{-6}$ at $\delta=0.4$ and $0.9$, respectively.
At $\delta=0.9$ the transgression integral changes by $10^{-4}$ between the two highest numerical resolutions used, leaving its truncation error unquantified, and at $\delta=0.3$ cancellations limit the comparison.
The comparison tests the eight-derivative action together with the vacuum subtraction and the equivariant formula beyond the leading Cardy terms.

\subsection{Details of the tests with wrapped M5-branes}\label{app:W2-M5}

\paragraph{The BBBW family.}
The central charges follow from integrating the anomaly polynomial of the $(2,0)$ theory over $\mathcal C_{\mathfrak g}$, with the Chern roots of the normal bundle shifted by the background field of a trial R-symmetry, which gives $\Tr R^3$ and $\Tr R$ and with them the trial central charges $a=\frac3{32}\big(3\Tr R^3-\Tr R\big)$ and $c=\frac1{32}\big(9\Tr R^3-5\Tr R\big)$, and from maximizing $a$ \cite{1203_0303}.
The coefficients of their large $N$ expansion \eqref{eq:W2-acN} are
\begin{equation}\label{eq:W2-bbbwcoeffs}
\begin{gathered}
a^{(3)}=\frac{9z^2-1+(1+3z^2)^{3/2}}{48\,z^2}\,,\qquad
a^{(1)}=-\frac{(1+z^2)\big(\sqrt{1+3z^2}-1\big)}{16\,z^2}\,,\\
c^{(1)}-a^{(1)}=\frac{\sqrt{1+3z^2}-4}{48}\,,
\end{gathered}
\end{equation}
which is eqs.~(2.10) and (2.11) of \cite{1408_2538} for a hyperbolic surface.
At $|z|=1$ the exact central charges are $a=\frac1{24}(\mathfrak g-1)(8N^3-3N-5)$ and $c=\frac16(\mathfrak g-1)(2N^3-N-1)$, those of the $\mathcal N=2$ theory \cite{0904_4466}, and in the limit $z\to0$ the coefficients \eqref{eq:W2-bbbwcoeffs} become $a^{(3)}=\frac9{32}$, $a^{(1)}=-\frac3{32}$ and $c^{(1)}=-\frac5{32}$.
The order-$N$ term of $c-a$ is negative for $|z|<\sqrt5$, and in particular for all the twists in Table~\ref{tab:W3-bbbw-full}.
Table~\ref{tab:W3-bbbw-full} gives the coefficients at the five twists at which the
eleven-dimensional action has been evaluated, and states for each which of the two comparisons has been made.
The exact central charges, eq.~(2.20) of \cite{1203_0303}, have no term of order $N^2$, and their terms of order
$N^3$ and $N$ are those of \eqref{eq:W2-bbbwcoeffs}, which we have confirmed by expanding them at $N=10^6$ and
$N=10^8$ for each twist in the table.
For $z=0$ the coefficients are the limits $z\to0$ of \eqref{eq:W2-bbbwcoeffs}, in agreement with the central charges
of the $\mathcal N=1$ theory of Maldacena and N\'u\~nez computed directly in \cite{1203_0303}.

\begin{table}[ht]
\centering
\renewcommand{\arraystretch}{1.45}
\begin{tabular}{ccccc}
\toprule
$z$ & $a^{(3)}$ & $a^{(1)}$ & $c^{(1)}$ & compared with eleven dimensions\\
\midrule
$0$ & $\frac{9}{32}$ & $-\frac{3}{32}$ & $-\frac{5}{32}$ & $c-a$ and $a$\\
$\frac13$ & $\frac{\sqrt3}{6}$ & $\frac58-\frac{5\sqrt3}{12}$ & $\frac{13}{24}-\frac{29\sqrt3}{72}$ & $c-a$ only\\
$\frac12$ & $\frac5{48}+\frac{7\sqrt7}{96}$ & $\frac5{16}-\frac{5\sqrt7}{32}$ & $\frac{11}{48}-\frac{7\sqrt7}{48}$ & $c-a$ only\\
$1$ & $\frac13$ & $-\frac18$ & $-\frac16$ & $c-a$ and $a$\\
$2$ & $\frac{35}{192}+\frac{13\sqrt{13}}{192}$ & $\frac5{64}-\frac{5\sqrt{13}}{64}$ & $-\frac{1}{192}-\frac{11\sqrt{13}}{192}$ & $c-a$ and $a$\\
\bottomrule
\end{tabular}
\caption{Large $N$ coefficients of the central charges of the four-dimensional $\mathcal N=1$ theories dual to
AdS$_5\times M_6(z)$, per unit $\mathfrak g-1$, in $a=(\mathfrak g-1)(a^{(3)}N^3+a^{(1)}N)$ and
$c=(\mathfrak g-1)(a^{(3)}N^3+c^{(1)}N)$ \cite{1203_0303,1408_2538}. These are exact field theory values. The last
column states which order-$N$ combinations have been compared with a direct evaluation of the eleven-dimensional action
on AdS$_5\times M_6(z)$; at $z=\frac13$ and $z=\frac12$ the anomaly $a$ has not been evaluated.}
\label{tab:W3-bbbw-full}
\end{table}

On AdS$_5\times M_6(z)$ the eleven-dimensional density is constant along $\mathcal C_{\mathfrak g}$, which has
constant curvature and on which the field strengths of the two gauge fields are proportional to the volume form, and it is integrated over the
squashed four-sphere by quadrature.
For $c-a$, which only the classes with at most six fields reach, the results agree with
\eqref{eq:W2-bbbwcoeffs} at the five twists to between $5\times10^{-7}$ and $1.2\times10^{-6}$ with the coarser
quadrature, and to $9\times10^{-9}$ at $z=1$ and $1.5\times10^{-7}$ at $z=2$ with the finer one.
For $a$, whose evaluation includes the classes with seven and eight fields, the deviations at $z=0$, $1$ and $2$ are $2.5\times10^{-6}$, $5.4\times10^{-6}$
and $7.5\times10^{-6}$, while individual classes contribute up to about $10^7$ times the total.
The evaluations of $c-a$ and of $a$ at the twists of the table are the only direct comparisons; at other twists the
targets \eqref{eq:W2-bbbwcoeffs} are known but the action has not been evaluated.

\paragraph{Class $\mathcal R$.}
On AdS$_4\times H^3/\Gamma\ltimes S^4$ \cite{PerniciSezgin85,hepth0012195} the reduced action has
$N^2\xi_2=-\frac1{16}$, which agrees with the proposal of \cite{2011_05971} to $1.2\times10^{-12}$ and involves only
the classes with at most six fields, and $N^2\xi_0=\frac92$, whose evaluation includes the classes with seven and eight fields and agrees to $2\times10^{-7}$.
The values of order $N$ that these coefficients reproduce are conjectured in \cite{2011_05971} on the basis of the
3d-3d correspondence \cite{1808_02797,1905_01559}, so that the comparison is with a conjecture.
The thermodynamics of the neutral black holes on this background is given in Appendix~\ref{app:W3-vacua}.

\paragraph{M5-branes on a divisor.}
For M5-branes on a very ample divisor $P$ of a Calabi--Yau threefold \cite{hepth9711053} the near-horizon geometry is
AdS$_3\times S^2\times\mathrm{CY}_3$.
The difference $c_L-c_R=\frac12c_2\cdot P$ is reproduced by $A_3\wedge X_8$, which on this background gives the
gravitational Chern--Simons term in AdS$_3$, while $X_8$ itself vanishes pointwise.
The local terms give $\frac12(c_L+c_R)-6D=\frac34c_2\cdot P$; the coefficient of $c_2\cdot P$ comes from the classes
with at most six fields and is reproduced exactly, the term proportional to the volume of the threefold, which is sensitive to
the classes with seven and eight fields, vanishes to $3\times10^{-13}$ of the individual contributions, and the term proportional to
the Euler density vanishes pointwise.

\paragraph{Two Riemann surfaces.}
For M5-branes on $\Sigma_1\times\Sigma_2$ the AdS$_3$ solutions of \cite{1302_4451} uplift through the same truncation
as the BBBW solutions, and $c_R-c_L$ at order $N$ is eq.~(2.21) of \cite{1408_2538},
$c_R-c_L=\frac14\eta_1\eta_2(\kappa_1\kappa_2+z_1z_2)N$, with $\eta_i=2|\mathfrak g_i-1|$ for $\mathfrak g_i\neq1$,
$\eta_i=1$ for a torus, and $\kappa_i=1,0,-1$ for a sphere, a torus and a hyperbolic surface.
It comes from $A_3\wedge X_8$ alone, and we reproduce it to $6\times10^{-11}$, which tests the normalization of
$A_3\wedge X_8$ independently of the charge shift of M2-branes.

\providecommand{\cG}{\mathcal G}
\providecommand{\cF}{\mathcal F}

\section{Details on black holes and branes}\label{app:blackholes}

In this appendix we collect the definitions, intermediate results and tables behind Section~\ref{sec:bh}: the structure
of the reduced action and its consequences at high temperature and for the phase structure, further results for charged
black holes in AdS$_4$ and their extremality bound, the corrections on two other AdS$_4$ vacua, the decomposition of
the high-temperature free energy on the BBBW family and the rotating black holes in AdS$_7$, and the brane backgrounds
with their eight-derivative densities. The anomaly coefficients of the BBBW theories, which enter as inputs, are given
with the holographic tests in Appendix~\ref{app:W2-M5}.

\subsection{The reduced action}\label{app:W3-reduced}

The cubic term of \eqref{eq:W3-reduced} is written with the cubic Lovelock scalar of \eqref{eq:W2-FRdensity}, which in
terms of the two independent cubic contractions of a Weyl tensor is
\begin{equation}\label{eq:W3-L3}
\tfrac14\,L_3(W)=W_{ab}{}^{mn}W_{mn}{}^{pq}W_{pq}{}^{ab}+2\,W_{amnb}W^{mpqn}W_p{}^{ab}{}_q\,.
\end{equation}
The density of the eleven-dimensional action on the uplift of an Einstein metric is a polynomial of degree four in
$W$ because the action contains at most four Riemann tensors, in $\JM$, and because $G_4$ and $\nabla G_4$ do not depend on
$W$ when the graviphoton is switched off. The classes with $n_R$ Riemann tensors contribute to the coefficients
$\xi_m$ with $m\le n_R$ only, so that $\xi_4$ comes entirely from $\JM$, $\xi_3$ from $\JM$ and $\mathcal L_{(3,2,0)}$, and $\xi_2$ from
the classes with at least two Riemann tensors, all of which have at most six fields.

The high-temperature limit of each black hole is the planar black brane, and there the corrections take a universal
form. With unit radius, the planar black brane of AdS$_d$ has
$\rmd s^2=r^2\big(h\,\rmd\tau^2+\rmd\vec x^{\,2}_{d-2}\big)+\rmd r^2/(r^2h)$ with $h=1-(r_0/r)^{d-1}$. Its Weyl tensor
satisfies $W^2=(d-1)(d-2)^2(d-3)\,r_0^{2(d-1)}/r^{2(d-1)}$, so that per unit Euclidean time and boundary
volume $\int\rmd r\sqrt{g}\,W^2=(d-2)^2(d-3)\,r_0^{d-1}$, while the holographically renormalized
volume is $-r_0^{d-1}/(2(d-1))$, and the two-derivative on-shell action is $2(d-1)/(16\pi G_N^{(d)})$ times the renormalized
volume. The relative correction to the free-energy density is therefore
\begin{equation}\label{eq:W3-highT}
\frac{\delta f}{f_0}=-\frac{\xi_0}{2(d-1)}+(d-2)^2(d-3)\,\xi_2+k_3^{(d)}\xi_3+k_4^{(d)}\xi_4\,,
\end{equation}
with $k_4^{(4)}=384$, $k_4^{(5)}=11520$, $k_3^{(7)}=330$ and $k_4^{(7)}=560640$. The first term is the rescaling of the
whole action by the constant term, and it reproduces $\delta a/a=-\xi_0/(2(d-1))$ for the anomaly coefficient. With the
coefficients of Table~\ref{tab:W3-reduced}, \eqref{eq:W3-highT} reproduces the bracket of \eqref{eq:W3-fT} without the
charge shift, the value $-0.99615/N^2$ for class $\mathcal R$ (Appendix~\ref{app:W3-vacua}), the column
$N^2(f/f_0-1)$ of Table~\ref{tab:W3-bbbw} and the split of \eqref{eq:W3-f7}.

The shifts of the Hawking--Page temperature $T_\text{HP}$ and of the minimal temperature $T_\text{min}$ of the
black-hole branch quoted in Section~\ref{sec:W3-phases} are measured relative to thermal AdS, which simplifies them.
First, the Casimir energy of the boundary theory appears on both saddles and cancels. Second, the terms that rescale
the whole action, the correction to the cosmological constant and the $A_3\wedge X_8$ charge shift, give
$\delta\cG\propto\cG_0$, which vanishes at $T_\text{HP}$ and does not shift $T_\text{min}$, where the derivative of
$\cG_0$ along the two-derivative family vanishes. Third, the Weyl, Gauss--Bonnet and $D$-term contributions vanish on thermal
AdS, which is conformally flat with zero Euler characteristic. The shift of the transition then follows from
$\delta\cG(T_\text{HP})+\cG_0'(T_\text{HP})\,\delta T_\text{HP}=0$, and since $T_\text{min}$ is the inflection point of
the entropy at fixed energy, $S(E)=S_0(E)-\delta\cG/T_0$ \cite{1901_11535,1909_05254}, its shift is
$\delta T_\text{min}/T_\text{min}=\delta\cG'/E_0'$, the derivatives being taken along the two-derivative family. For
Schwarzschild--AdS$_4$ this gives
\begin{equation}\label{eq:W3-THP4}
\frac{\delta T_\text{HP}}{T_\text{HP}}=-4\,\xi_2-1536\,\xi_4\,,
\end{equation}
which is $-\frac5{3kN}$ for ABJM theory and $+0.2345968/N^2$ for class $\mathcal R$.

On a four-dimensional Einstein manifold the Weyl-squared integral and the renormalized volume are related to the Euler
characteristic $\chi$ and to the normalized two-derivative on-shell action $\cF$ of \eqref{eq:W2-calF} by
$\int\rmd^4x\sqrt g\,W^2=32\pi^2(\chi-\cF)$, and this is how the Weyl-squared term in \eqref{eq:W3-reduced}
becomes the combination of $\cF$ and $\chi$ in \eqref{eq:W3-IBH}. We have verified the boundary prescription of
Section~\ref{sec:W3-method} against this identity.

\subsection{Black holes in AdS\texorpdfstring{$_4$}{4}}\label{app:W3-ads4}

For Schwarzschild--AdS$_4$ with $L=1$ and $x=r_+^2$, the two-derivative on-shell action is $\cF=2x(1-x)/(1+3x)$ in the
units of \eqref{eq:W3-IBH}, and the free energy, entropy and mass are $\cG_0=\frac{kN}3\sqrt{N/(2k)}\sqrt x(1-x)$,
$S_0=\frac{4\pi kN}3\sqrt{N/(2k)}\,x$ and $M_0=\frac{2kN}3\sqrt{N/(2k)}\sqrt x(1+x)$. With $\chi=2$, \eqref{eq:W3-IBH} gives the correction to
the free energy term by term,
\begin{equation}\label{eq:W3-G4terms}
\pi k\Big(\frac{\lp}{L}\Big)^3\delta\cG=\frac{(k^2-16)\sqrt x\,(x-1)}{48}-\frac{1+3x}{2\sqrt x}-\frac{(1+x)^4}{72\,x^{5/2}}\,,
\end{equation}
where the first term rescales the leading free energy, the second is the Gauss--Bonnet term $-2T(L/\lp)^3/k$, and the third is the
quartic Weyl term. The free energy at fixed temperature is regular, but its temperature derivatives, the corrections
to the entropy and the energy at fixed temperature, are singular at the minimal temperature $x=\frac13$, where
$\rmd T/\rmd x$ vanishes and first-order perturbation theory at fixed temperature breaks down, while the entropy at
fixed energy, $\delta S|_E=-\delta\cG/T$, is regular there.

For charged black holes, \eqref{eq:W3-GqRN} gives the free energy of the planar black brane at chemical potential $\mu_R$
for the R-charge, at high temperature,
\begin{equation}\label{eq:W3-fmu}
f(T,\mu_R)=f_0(T,\mu_R)\Big[1-\frac{k^2-16}{16kN}+\frac{(1+\hat q^2/4)^3}{24kN}+O(N^{-3/2}\log N)\Big]\,,\qquad
\frac{\mu_R}{T}=\frac{16\pi\hat q}{12-\hat q^2}\,,
\end{equation}
where $f_0(T,\mu_R)$ is the two-derivative free-energy density and $\hat q$ is defined by the second relation; the bracket
reduces to that of \eqref{eq:W3-fT} at $\mu_R=0$.
At fixed charges and fixed effective Newton constant, the entropy of the extremal dyonic Reissner--Nordstr\"om--AdS$_4$ black hole is shifted by \eqref{eq:W3-Sext}, in which the first term of the bracket comes from the Gauss--Bonnet term and the second from the $D$-term.
We have also
evaluated the corrections for Kerr--Newman--AdS$_4$ black holes numerically, with the four-dimensional action
\eqref{eq:4daction}; they satisfy the first law and reduce to the static and uncharged results in the respective limits.

\subsection{The extremality bound}\label{app:W3-ext}

The mild form of the weak gravity conjecture requires that higher-derivative corrections allow extremal black holes
with a charge-to-mass ratio larger than the two-derivative bound \cite{hepth0601001}. In flat space this has been
related to the sign of four-derivative couplings \cite{hepth0606100} and of the entropy shift \cite{1801_08546}, and the
AdS version is discussed in \cite{1912_11161}.
The extremal entropy \eqref{eq:W3-Sext} depends only on the horizon, whereas the mass depends on the entire exterior.
For fixed electric and magnetic charges $(Q,P)$ let $\mu_R^{(0)}(T,Q,P)$ be the electric potential of the two-derivative solution.
By stationarity of the Legendre transform, the first-order mass shift is \cite{1901_11535,1909_05254}
\begin{equation}\label{eq:W3-Mext-def}
\delta M_\text{ext}(Q,P)=\lim_{T\to0}\delta\cG\big(T,\mu_R^{(0)}(T,Q,P),P\big)\,.
\end{equation}
The BCHR term proportional to $\cF$ and the charge shift rescale the action and are absorbed in the effective Newton constant measured by $C_T$.
The Gauss--Bonnet contribution $-2T(L/\lp)^3/k$ vanishes as $T\to0$.
At fixed $L$ and effective Newton constant only the $D$-term remains.
The extremal dyonic Reissner--Nordstr\"om--AdS$_4$ black holes have $q^2+p^2=4r_+^2(1+3r_+^2)$ and
$m=r_+(1+2r_+^2)$, with mass $M_0=\frac{4kN}3\,\sqrt{N/(2k)}\,m$, and with $\tan\theta=p/q$, \eqref{eq:W3-GqRN} gives
\begin{equation}\label{eq:W3-dMext}
\pi k\Big(\frac{\lp}{L}\Big)^3\delta M_\text{ext}=\frac{2}{63\,r_+^3}\Big[(54r_+^6+9r_+^4+1)\sin^2\theta-112r_+^6-56r_+^4-7r_+^2\Big]\,,
\end{equation}
which reduces to \eqref{eq:W3-dMext-em} for electric and for magnetic black holes. For large black holes the relative
shifts approach $kN\,\delta M_\text{ext}/M_0\to-\frac43$ and $-\frac{29}{42}$ respectively.
At fixed $N$ and $k$ the electric limit becomes $(3k^2-176)/96$ (Section~\ref{sec:W3-phases}).
The shift
\eqref{eq:W3-dMext} is negative if and only if
\begin{equation}\label{eq:W3-cos}
\cos^2\theta>-\frac{(1+2r_+^2)(29r_+^4+9r_+^2-1)}{1+9r_+^4+54r_+^6}\,,
\end{equation}
and the right-hand side is negative for $r_+>r_*$, where $r_*^2=(\sqrt{197}-9)/58$ and $r_*\simeq0.2947$. Every extremal
black hole larger than $r_*$ thus has $\delta M_\text{ext}<0$, whatever its charges, and equivalently a larger entropy at fixed mass and charges near extremality \cite{1801_08546}.
The region with the opposite sign, magnetic black holes with $r_+<r_*$, consists of black
holes smaller than the internal space, whose uplifts may be unstable to localization on $S^7$ \cite{hepth0202189}, so
it should not be read as a violation of the conjecture, and for the same reason the result says nothing about the
conjecture in flat space. In AdS a shift of this sign does not by itself imply a decay channel \cite{1912_11161}.

For a dyonic black hole \eqref{eq:W3-dMext} gives the full local contribution by the parity argument of Appendix~\ref{app:W2-Dterm}.
Indeed, at fixed $r_+$ the shift depends on $\theta$ only through $\sin^2\theta$, as expected since parity reverses the magnetic charge and leaves the electric charge unchanged.
We obtain the extremal value by taking the zero-temperature limit of the free energy on the smooth Euclidean branch.
This avoids introducing an independent surface term at the end of the extremal throat.
The surface term relating the two representations of the $\Phi$ coupling vanishes at the conformal boundary (Appendix~\ref{app:W2-reduction}), so the choice of representation in the entropy function leaves this mass shift unchanged.

\subsection{Other AdS\texorpdfstring{$_4$}{4} vacua}\label{app:W3-vacua}

For the theories of class $\mathcal R$, dual to AdS$_4\times H^3/\Gamma\ltimes S^4$, minimal gauged supergravity is again
a consistent truncation, and the four-derivative coefficients that follow from the action agree with those proposed in
\cite{2011_05971}, partly on the basis of conjectures for the terms of order $N$ (Section~\ref{sec:holo-M5cycles}). With the coefficients of Table~\ref{tab:W3-reduced} the reduced action gives $\delta
T_\text{HP}/T_\text{HP}=+0.2345968/N^2$ and, at high temperature, $\delta f_T/f_T=-0.99615/N^2$, of which $-1$ is the
four-derivative part and $+0.00385$ the quartic term. In contrast with ABJM theory, the transition is raised and $|f_T|$
reduced, and the quartic term is a much smaller fraction of the correction. These results are for neutral black holes;
we have not considered charged black holes on this background.

The Weyl-squared coefficient $\xi_2$ can also be computed on AdS$_4$ vacua with less supersymmetry, which
localization, requiring $\mathcal N\ge2$ in three dimensions, cannot reach. It receives contributions only from the
classes with at least two Riemann tensors, which have at most six fields. For the $\mathcal N=1$ vacuum with $G_2$
symmetry \cite{2503_21116,2611_37641} we find, at $k=1$, $N\xi_2^{G_2}=0.4374599778$, against $N\xi_2=\frac38$ for ABJM
theory, so that the coefficient of the stress-tensor two-point function is
\begin{equation}\label{eq:W3-CTG2}
C_T=\frac{64}{\pi^2}\,F_{S^3}\Big[1+\frac{1.7498399}{N}+O(N^{-3/2}\log N)\Big]\,,
\end{equation}
with $F_{S^3}$ the sphere free energy including its term of order $N^{1/2}$. There are no field-theory data for this
theory. Using \eqref{eq:W2-xib} in the squashed-sphere calculation of Section~\ref{sec:holo-mu} gives
\[
 \frac{C_T}{F_{S^3}}=\frac{64}{\pi^2}\Big[1+4\xi_2+O(N^{-3/2}\log N)\Big]\,.
\]
For ABJM we recover $4\xi_2=3/(2kN)$ from \eqref{eq:W2-BCsaddles}.
The ratio $C_T/F_{S^3}$ depends on $\xi_2$ only; we have not computed
the term of order $N^{1/2}$ in $F_{S^3}$ itself on this background.

\subsection{Black holes in AdS\texorpdfstring{$_5$}{5} and AdS\texorpdfstring{$_7$}{7}}\label{app:W3-kerr7}

The anomaly coefficients of the BBBW theories that enter \eqref{eq:W3-G5} and Table~\ref{tab:W3-bbbw} are listed in
Table~\ref{tab:W3-bbbw-full} of Appendix~\ref{app:W2-M5}. At $z=1$ the high-temperature entry $-0.6059527$ of Table~\ref{tab:W3-bbbw} decomposes
as $-\frac38-\frac9{32}$ plus approximately $0.05030$, the three terms coming from $\xi_0$, $\xi_2$ and $\xi_4$, so that the quartic term
offsets about eight per cent of the contribution of the anomalies.

For the Kerr--AdS$_7$ black holes with three equal rotations we used the metric of \cite{hepth0404008}, with the charges
of \cite{hepth0408217}. Table~\ref{tab:W3-kerr7} gives the corrections from the Weyl terms at four points of the
two-parameter family.

\begin{table}[ht]
\centering
\begin{tabular}{cccccccc}
\toprule
$(r_+,a)$ & $T$ & $\Omega$ & $\delta\cG/N$ & $\delta S|_{T,\Omega}/N$ & $\delta J_\text{tot}/N$ & $\delta S|_{E,J}/N$ &
$S_0/N^3$\\
\midrule
$(1.0,0.2)$ & 0.759047 & 0.384615 & $-4.96042$ & $+71.3782$ & $+17.5895$ & $+6.53506$ & 5.32568\\
$(1.1,0.3)$ & 0.748173 & 0.510000 & $-7.14627$ & $+83.9916$ & $+33.0149$ & $+9.55163$ & 11.1020\\
$(1.5,0.5)$ & 0.824953 & 0.650000 & $-30.3350$ & $+238.139$ & $+198.800$ & $+36.7718$ & 103.427\\
$(0.9,0.5)$ & 0.556926 & 0.853774 & $-8.87784$ & $+1141.46$ & $+918.853$ & $+15.9408$ & 13.1395\\
\bottomrule
\end{tabular}
\caption{Kerr--AdS$_7$ with three equal rotations: corrections at relative order $N^{-2}$ from the Weyl terms ($\xi_2$,
$\xi_3$ and $\xi_4$) of \eqref{eq:W3-reduced}, in units of the AdS radius, with $1/(16\pi G_N^{(7)})=N^3/(3\pi^3)$. Each row
is labelled by the horizon radius $r_+$ and the common rotation parameter $a$ of the metric of \cite{hepth0404008}; $T$
and $\Omega$ are the temperature and the common angular velocity. The corrections $\delta\cG$, $\delta S|_{T,\Omega}$
and $\delta J_\text{tot}=3\,\delta J$ to the total angular momentum are at fixed $(T,\Omega)$; $\delta S|_{E,J}$ is the
correction to the entropy at fixed energy and angular momenta, and $S_0$ the two-derivative entropy. Corrections are
divided by $N$ and $S_0$ by $N^3$. To include $\xi_0$, add $-\frac9{16N^2}$ times the two-derivative values
of $\cG$, $S$ and $J_\text{tot}$, with $\cG$ measured relative to the vacuum, to the columns at fixed $(T,\Omega)$, and
$+\frac9{16N^2}\,\cG_0/T$ to $\delta S|_{E,J}$.}
\label{tab:W3-kerr7}
\end{table}

\subsection{Branes}\label{app:W3-branes}

The non-rotating black D0-brane lifts to $\mathbb R$ times the ten-dimensional Euclidean Schwarzschild solution,
rescaled by a constant $c^2\propto N^{2/3}$, and with the coefficients of \eqref{eq:W3-d0exp} the free energy is
\begin{equation}\label{eq:W3-FD0}
\frac{\cG}{N^2}=-\frac59e_0(0)\,T^{14/5}-\frac5{18}e_1(0)\,T^{23/5}+\frac53\frac{\tilde e_0(0)}{N^2}\,T^{2/5}\,,\qquad
e_0(0)=7.40717\,,\quad e_1(0)=-12.37538\,.
\end{equation}
We have recomputed the genus-zero coefficient $e_1(0)$ of \cite{2611_25022} from their winding action, whose terms
involving the gradient of the Killing vector of the circle are essential, since the part that depends only on the
curvature has the wrong sign. Since $\tilde e_0(0)<0$, the specific heat becomes negative for
$T<\big(-\tilde e_0(0)/(7e_0(0)N^2)\big)^{5/12}$, which
is Hyakutake's instability at low temperature, related to the evaporation of the black hole in \cite{1311_5607}. This
temperature scales as $N^{-5/6}$, below the window of the IIA description, and it is where the genus-one term becomes
comparable to the leading one.

The genus-zero coefficient can be compared with simulations. Continuum, large-$N$ fits with two terms give
$e_1(0)=-10.0\pm0.4$ \cite{1606_04951} and $-9.90\pm0.31$ \cite{2210_04881}, the latter for the model with a small mass
deformation that stabilizes the flat directions without affecting the energy appreciably. Both differ by twenty per cent
from $-12.375$, a tension noted in \cite{2611_25022}. A fit of the published continuum data of \cite{1606_04951} for
$0.4\le T\le1$ with two further powers of $T$ gives $e_1(0)=-11.5\pm1.5$ ($\chi^2=5.0$ for four degrees of freedom),
compatible with $-12.375$, although the coefficients of the added powers are large and of opposite sign. The data at
order $1/N^2$ are consistent with $\tilde e_0(0)$ only within large uncertainties \cite{1311_5607}, and a precise
lattice determination of the genus-one coefficient, now known in closed form, would test the $\eps_{11}\eps_{11}R^4$
term and its relative sign directly.

The rotating black D0-branes were studied at two derivatives by Harmark and Obers \cite{hepth9910036,hepth0002250}. For
the singly spinning D0-brane, every frame component of the curvature of the uplifted
Myers--Perry black hole is homogeneous of degree $-9$ in $(r,a\cos\theta)$, so that every quartic invariant is $r^{-36}$
times a rational function of $a\cos\theta/r$, and the integral reduces to one variable. With $\hat a=a/r_+$,
\begin{equation}\label{eq:W3-d0rot}
\frac{\tilde e_0(w)}{\tilde e_0(0)}=\Big(\frac{7}{7+5\hat a^2}\Big)^{2/5}(1+\hat a^2)^{21/5}\,\frac{\mathcal J(\hat a)}{\mathcal J(0)}\,,
\qquad
\mathcal J(\hat a)=\int_0^1\!\rmd t\,(1-t^{20})\,t^6\,\frac{Q(\hat a t)}{(1+\hat a^2t^2)^7}\,,
\end{equation}
with $Q(y)=2681y^8+17214y^6+45801y^4+59004y^2+30744$. The integral $\mathcal J$ is elementary, a rational function of
$\hat a$ plus a rational function times $\arctan\hat a$. The values on the stable branch are given in
Table~\ref{tab:W3-d0rot}, where the genus-zero coefficient $e_1$ is obtained, as a one-dimensional integral of the same
kind, from the winding action of \cite{2611_25022}.

\begin{table}[ht]
\centering
\begin{tabular}{ccccc}
\toprule
$\hat a$ & $w$ & $e_0$ & $e_1$ & $\tilde e_0$\\
\midrule
0 & 0 & 7.40717 & $-12.3754$ & $-5.76709$\\
0.4 & 0.6444 & 7.8120 & $-12.9732$ & $-6.00446$\\
0.8 & 0.9856 & 8.4620 & $-13.7972$ & $-6.86693$\\
$\hat a_c=0.991384$ & 1.0457 & 8.6384 & $-13.9265$ & $-7.55214$\\
\bottomrule
\end{tabular}
\caption{Coefficients of the energy \eqref{eq:W3-d0exp} of rotating D0-branes, in units of $\lambda^{1/3}$, on the stable
branch. Rows are labelled by $\hat a=a/r_+$, the rotation parameter of the uplifted Myers--Perry black hole in units of
the horizon radius, and by $w=\Omega/T=4\pi\hat a/(7+5\hat a^2)$; the last row is the onset $\hat a_c$ of the
quadrupolar instability \cite{2611_13122}. The coefficient $e_0$ is the two-derivative value, $e_1$ the genus-zero
$\zeta(3)\alpha'^3$ term from the winding action of \cite{2611_25022}, and $\tilde e_0$ the genus-one term from $\JM$.}
\label{tab:W3-d0rot}
\end{table}

\paragraph{The BMN mass.}
To derive \eqref{eq:W3-bmn} we use the $SO(3)\times SO(6)$ invariant thermal solution of \cite{1411_5541,2610_02305}.
In units in which the horizon is at $r=1$, let $w=1/r$ and $s=7\mu/(16\pi T)$.
The scalar sourcing the four-form has the expansion $\phi=swP(w)+O(s^3)$, where
\[
 w(1-w^7)P''-(1+6w^7)P'-4w^6P=0\,,\qquad P(0)=1\,.
\]
Regularity at the horizon fixes the coefficient $a_2$ in $P=1+a_2w^2+\cdots$ to
\[
 a_2=-\frac{\Gamma(5/7)\Gamma(3/7)\Gamma(6/7)}
 {\Gamma(1/7)\Gamma(4/7)\Gamma(9/7)}\,.
\]
The metric and dilaton respond at order $s^2$.
We include this response in the curvature terms and in the integration measure at fixed temperature.
The squashing mode in the $\mathbf{44}$ enters linearly at this order and integrates to zero on the undeformed $S^8$.
In the basis of Section~\ref{sec:sugra}, $\JM$, $\mathcal L_{(3,2,0)}$ and the term quadratic in $\nabla G_4$ and in curvature contribute $0.385037$, $-0.108825$ and $-0.066321$ to $f_2$, respectively.
Only the sum is invariant under field redefinitions.

Writing $M_j=\int_1^\infty\rmd r\,r^{-j}[wP(w)]^2$, the proposed relation is
\[
 \frac{f_2}{f_0}\left(\frac{16\pi}{7}\right)^2
 =-\frac{16}{105}a_2-\frac{28992796129}{1085220500}M_3
 +\frac{263537219077}{4340882000}M_{10}\,.
\]
The two evaluations use different radial gauges and the same eleven-dimensional action.
They agree to more than thirty decimal places, but we have no analytic derivation of the rational coefficients.

The thermal D2-brane lifts to the non-extremal M2-brane smeared on the M-theory circle, with coordinate $y$,
\begin{equation}\label{eq:W3-M2}
\rmd s^2=H^{-2/3}\big(-h\,\rmd t^2+\rmd x_1^2+\rmd x_2^2\big)+H^{1/3}\Big(\frac{\rmd r^2}{h}+r^2\rmd\Omega_6^2+\rmd y^2\Big)\,,
\qquad A_3=H^{-1}\,\rmd t\w\rmd x_1\w\rmd x_2\,,
\end{equation}
with $H=Q/r^5$ and $h=1-r_0^5/r^5$. The eight-derivative density on this background is
$\rho=\frac{r^3}Q\sum_{n=0}^4p_n\,v^n$ with $v=r_0^5/r^5$. The term $p_0$ is the density of the extremal throat, and its
integral diverges. Subtracting the extremal brane with the same $N$ leaves $\frac{r_0^4}Q\,\sigma$ with
$\sigma=\frac15\sum_np_n/(n-\frac45)$. The subtraction is large compared with the result, so we have tested it
directly: on the asymptotically flat extremal M2-brane the full radial integral is a sum of Beta functions, which
supersymmetry requires to vanish, and it vanishes for the action, while it does not for the action without $\mathcal L_{(1,6,0)}$ and
$\mathcal L_{(0,8,0)}$ (Appendix~\ref{app:tests}). We find $\sigma=\frac{1435545}4$, which gives \eqref{eq:W3-b0D2}. As on the
Freund--Rubin backgrounds (Section~\ref{sec:holo-FR}), the split of $\sigma$ among the classes depends on the basis and
only the total is meaningful.

The thermal D4-brane lifts to the non-extremal M5-brane wrapped on the M-theory circle,
\begin{equation}\label{eq:W3-M5}
\rmd s^2=H^{-1/3}\big(-h\,\rmd t^2+\rmd\vec x_4^{\,2}+\rmd y^2\big)+H^{2/3}\Big(\frac{\rmd r^2}{h}+r^2\rmd\Omega_4^2\Big)\,,
\qquad G_4=3Q\,\vol(S^4)\,,
\end{equation}
with $H=Q/r^3$ and $h=1-r_0^3/r^3$. The density is $\rho=Q^{-2}r^2\sum_np_n\,v^n$ with $v=r_0^3/r^3$, and its
coefficients are given class by class in Table~\ref{tab:W3-d4}. The coefficient $p_1$ vanishes for every class, so that
no logarithm appears. The split of the constant term $p_0$ among the classes depends on the basis, while $p_2$, $p_3$,
$p_4$ and all the totals do not.

\begin{table}[ht]
\centering
\renewcommand{\arraystretch}{1.3}
\begin{tabular}{lrrrr}
\toprule
class & $p_0$ & $p_2$ & $p_3$ & $p_4$\\
\midrule
$t_8t_8R^4$ & $\frac{71361}4$ & 24975 & $-5940$ & 39420\\
$4L_4$ & 15120 & $-10800$ & 47520 & 0\\
$G^2R^3$ & $-1020654$ & $-234900$ & 29700 & 0\\
$G^4R^2$ & $-\frac{29286117}2$ & 188325 & 0 & 0\\
$G^6R$ and $G^8$ & $\frac{62647425}4$ & 0 & 0 & 0\\
\midrule
total & 31104 & $-32400$ & 71280 & 39420\\
\bottomrule
\end{tabular}
\caption{Coefficients $p_n$ of the eight-derivative density $\rho=Q^{-2}r^2\sum_np_nv^n$, $v=r_0^3/r^3$, on the black
M5-brane, class by class, in the basis of Appendix~\ref{app:action}. The coefficient $p_1$ vanishes for every class,
and the classes not listed vanish on this background. The split of $p_0$ among the classes depends on the basis; $p_2$,
$p_3$, $p_4$ and the totals do not.}
\label{tab:W3-d4}
\end{table}

The radial integral of the density, normalized as for the D2-brane, is
\begin{equation}\label{eq:W3-sigmaD4def}
\sigma=c_\text{vac}\,p_0+\sum_{n\ge2}\frac{p_n}{3(n-1)}\,.
\end{equation}
In the near-horizon geometry the eight-derivative density scales like the two-derivative one, so that counterterms at a
cutoff could produce a finite term proportional to $r_0^3$, and the coefficient $c_\text{vac}$ of the constant term is
ambiguous: a naive continuation gives $-\frac13$ and the holographically renormalized volume $-\frac16$. We have
determined it by embedding the brane in flat space, where the density falls off as $r^{-16}$ and no boundary terms are
needed. The extremal part then integrates to zero, which is the no-force condition of the M5-brane (Appendix~\ref{app:tests}),
and the far region contributes $p_0/6$, so that $c_\text{vac}=-\frac16$, in agreement with holographic renormalization.
This holds only for the complete action, not class by class. We thus find
\begin{equation}\label{eq:W3-sigmaD4}
\sigma=-5184-10800+11880+4380=276\,,
\end{equation}
where the four terms come from $p_0$, $p_2$, $p_3$ and $p_4$, and this gives the coefficient $\frac{23}{768}$ of
\eqref{eq:W3-f6}. By itself the quartic Weyl term $p_4$ would give $\frac{365}{768}$.

\section{The full eight-derivative action}\label{app:action}

In this appendix we write out the complete eight-derivative action, every coupling with its coefficient, in the
basis of monomials in which it was determined in Section~\ref{sec:determination}. The expressions below are
generated directly from the machine-readable files in the GitHub repository (Appendix~\ref{app:data}), and nothing in them has been simplified or rearranged. The terms without derivatives
of the four-form, which are the only ones that survive on backgrounds with parallel flux, are rewritten in a much
shorter form in Appendix~\ref{app:shifted}, which uses the symbols defined here.

\subsection{Notation}

The monomials are products of the Riemann tensor $R_{abcd}$, the four-form $G_{abcd}$, that is $G_4$, its
covariant derivative $\nabla_{\!a}G_{bcde}$, the three-form $A_{abc}$ and the alternating tensor
$\epsilon^{a_1\cdots a_{11}}$. To keep them compact we use lower-case Latin letters in this appendix and in
Appendix~\ref{app:shifted} for eleven-dimensional coordinate indices, and all indices are written down except
those of $\epsilon$. Each letter appears exactly twice in a monomial. A letter carried by two tensors is
contracted with the inverse metric, $X_{\cdots a\cdots}Y_{\cdots a\cdots}\equiv
g^{ab}X_{\cdots a\cdots}Y_{\cdots b\cdots}$, so that a time-like contraction carries a minus sign, while a letter
carried by $\epsilon$ contracts its upper index with the lower index of the other factor. The tensor
$\epsilon^{a_1\cdots a_{11}}$ is the one of Section~\ref{sec:W1-twoder} with its indices raised, so that
$\epsilon_{01\cdots10}=+\sqrt{-g}$ and $\epsilon^{01\cdots10}=-1/\sqrt{-g}$, and every monomial, with or without it,
enters the action with the factor $\sqrt{-g}$. The signature is mostly plus,
the Ricci tensor is $R_{ab}=R^c{}_{acb}$ with positive curvature on spheres, and $G_{abcd}=4\partial_{[a}A_{bcd]}$,
with the normalization of the two-derivative action \eqref{eq:S2}.

\subsection{The action}

With $b_1$ and $T_{M2}$ as in \eqref{eq:S8} and the eight-form $X_8$ of \eqref{eq:X8}, the eight-derivative
action is
\begin{equation}\label{eq:W5-S8}
S_8=b_1T_{M2}\int\rmd^{11}x\,\sqrt{-g}\,\mathcal L_8-T_{M2}\int A_3\wedge X_8\,,
\end{equation}
where the local part is a sum over the classes,
\begin{equation}\label{eq:W5-L8}
\begin{split}
\mathcal L_8={}&J(R)+\mathcal L_{(2,2,2)}+\mathcal L_{(1,3,3)}+\mathcal L_{(0,4,4)}
+\mathcal L_{(3,2,0)}+\mathcal L_{(2,3,1)}+\mathcal L_{(1,4,2)}+\mathcal L_{(0,5,3)}\\
&+\mathcal L_{(2,4,0)}+\mathcal L_{(1,5,1)}+\mathcal L_{(0,6,2)}+\mathcal L_{(1,6,0)}+\mathcal L_{(0,7,1)}
+\mathcal L_{(0,8,0)}\,,
\end{split}
\end{equation}
ordered by the number of fields. Each $\mathcal L_{(n_R,n_G,n_\nabla)}$ collects the terms of the class
$(n_R,n_G,n_\nabla)$, with $n_R$ Riemann tensors and $n_G$ four-forms, $n_\nabla$ of which carry a derivative.
The classes with an odd number of four-forms are odd under parity, and every one of their monomials contains
$\epsilon$. The four-field terms are
\begin{equation}\label{eq:W5-J}
J(R)=t_8t_8R^4+\frac14\,E\,,
\end{equation}
together with $\mathcal L_{(2,2,2)}$ and $\mathcal L_{(0,4,4)}$ of \eqref{eq:W5-L222} and \eqref{eq:W5-L044} and the
single parity-odd monomial $\mathcal L_{(1,3,3)}$ of \eqref{eq:W5-L133}. Here $t_8t_8R^4$ is
written out in \eqref{eq:W5-t8}, and
\begin{equation}\label{eq:W5-Edef}
E=\sum_{\sigma\in S_8}\operatorname{sgn}\sigma\;
R^{a_{\sigma(1)}a_{\sigma(2)}}{}_{a_1a_2}\,R^{a_{\sigma(3)}a_{\sigma(4)}}{}_{a_3a_4}\,
R^{a_{\sigma(5)}a_{\sigma(6)}}{}_{a_5a_6}\,R^{a_{\sigma(7)}a_{\sigma(8)}}{}_{a_7a_8}=16\,L_4
\end{equation}
is the alternating product of four curvatures, written out in \eqref{eq:W5-E} including its terms with traces of
the curvature, so that $\tfrac14E=4L_4=-\tfrac1{4!}\epsilon_{11}\epsilon_{11}R^4$ and $J(R)$ is the combination
$\JM$ of \eqref{eq:JM}. The terms $\mathcal L_{(2,2,2)}$ and $\mathcal L_{(0,4,4)}$, of the form
$R^2(\nabla G_4)^2$ and $(\nabla G_4)^4$, are $16$ and $\tfrac83$ times the tensor structures of eqs.~(3.2)
and~(3.3) of Peeters, Plefka and Stern~\cite{hepth0507178}. For any tensor $X_{abcd}$ that is
antisymmetric within and symmetric between its two pairs of indices, $J(X)$ denotes \eqref{eq:W5-J} with $R$
replaced by $X$ in every monomial of \eqref{eq:W5-t8} and \eqref{eq:W5-E} as written there. For the curvature this
is immaterial, but for a tensor that does not obey the cyclic identity the monomials have to be used as they
stand; this is how $J$ enters Appendix~\ref{app:shifted}.

The Chern--Simons term is, in the same notation,
\begin{equation}\label{eq:W5-CS}
\begin{split}
-T_{M2}\int A_3\wedge X_8=b_1T_{M2}\int\rmd^{11}x\,\sqrt{-g}\,\Big(
&4\,\epsilon^{abcdefghijk}A_{abc}\,R_{delm}\,R_{fgmn}\,R_{hino}\,R_{jkol}\\
&-\epsilon^{abcdefghijk}A_{abc}\,R_{delm}\,R_{fgml}\,R_{hino}\,R_{jkon}\Big)\,,
\end{split}
\end{equation}
where the two monomials are $\epsilon A\Tr R^4$ and $\epsilon A(\Tr R^2)^2$, with the curvature two-form
$\tfrac12R_{ab\,cd}\,\rmd x^c\wedge\rmd x^d$ as a matrix in its first pair of indices. The relation follows from
\begin{equation*}
A_3\wedge\Tr R^4=-\frac1{96}\,\sqrt{-g}\;\epsilon A\Tr R^4\,\rmd^{11}x\,,\qquad (2\pi)^4\cdot192\cdot96\,b_1=\frac14\,.
\end{equation*}
The
sign of this term, which is the same as that of the Chern--Simons term of \eqref{eq:S2}, and the relative weight
of the two traces in $X_8$ are both fixed by the five-point amplitudes (Section~\ref{sec:det-result}).

The terms of the action are listed in Table~\ref{tab:W5-terms}. At four fields they are the terms of
\eqref{eq:W5-J} and the three classes with derivatives of $G_4$, each written out in monomials. For every class from five fields on, the monomials
are chosen such that their contact amplitudes are linearly independent and span those of all terms of the class;
their number is the number of couplings of the class given in Table~\ref{tab:classes}, and the monomials whose
coefficient vanishes are omitted. All coefficients are exact rational numbers. A different choice of basis gives
an action that differs from \eqref{eq:W5-L8} by field redefinitions and total derivatives.

\begin{table}[t]
\centering
\begin{tabular}{@{}c c c c r@{}}
\toprule
fields & class & term & weight & monomials\\
\midrule
4 & $(4,0,0)$ & $t_8t_8R^4$ & $1$ & 36 \\
4 & $(4,0,0)$ & $E$ & $\tfrac{1}{4}$ & 25 \\
4 & $(2,2,2)$ & $\mathcal L_{(2,2,2)}$ & $1$ & 11 \\
4 & $(0,4,4)$ & $\mathcal L_{(0,4,4)}$ & $1$ & 10 \\
4 & $(1,3,3)$ & $\mathcal L_{(1,3,3)}$ & $1$ & 1 \\
5 & $A_3\wedge X_8$ & $\epsilon A\Tr R^4$, $\epsilon A(\Tr R^2)^2$ & $4$, $-1$ & 2 \\
5 & $(3,2,0)$ & $\mathcal L_{(3,2,0)}$ & $1$ & 24 \\
5 & $(2,3,1)$ & $\mathcal L_{(2,3,1)}$ & $1$ & 41 \\
5 & $(1,4,2)$ & $\mathcal L_{(1,4,2)}$ & $1$ & 138 \\
5 & $(0,5,3)$ & $\mathcal L_{(0,5,3)}$ & $1$ & 69 \\
6 & $(2,4,0)$ & $\mathcal L_{(2,4,0)}$ & $1$ & 118 \\
6 & $(1,5,1)$ & $\mathcal L_{(1,5,1)}$ & $1$ & 237 \\
6 & $(0,6,2)$ & $\mathcal L_{(0,6,2)}$ & $1$ & 346 \\
7 & $(1,6,0)$ & $\mathcal L_{(1,6,0)}$ & $1$ & 172 \\
7 & $(0,7,1)$ & $\mathcal L_{(0,7,1)}$ & $1$ & 260 \\
8 & $(0,8,0)$ & $\mathcal L_{(0,8,0)}$ & $1$ & 147 \\
\midrule
& & & total & 1637\\
\bottomrule
\end{tabular}
\caption{The terms of the action \eqref{eq:W5-L8} and \eqref{eq:W5-CS}. The weight multiplies the sum of
monomials printed below, and the last column gives the number of monomials with non-zero coefficient. The number
of couplings of each class is given in Table~\ref{tab:classes}.}
\label{tab:W5-terms}
\end{table}

\begingroup\allowdisplaybreaks

\subsection{Terms with four fields}

The quartic curvature invariant of \eqref{eq:W5-J} is
\begin{align}
t_8t_8R^4&=64\,R_{abef}\,R_{bcfg}\,R_{cdgh}\,R_{dahe} +64\,R_{abef}\,R_{bcgh}\,R_{cdfg}\,R_{dahe}\label{eq:W5-t8}\\
&\quad{}+64\,R_{abef}\,R_{bche}\,R_{cdfg}\,R_{dagh} -16\,R_{abef}\,R_{bcfe}\,R_{cdgh}\,R_{dahg}\notag\\
&\quad{}-16\,R_{abef}\,R_{bcgh}\,R_{cdfe}\,R_{dahg} -16\,R_{abef}\,R_{bcgh}\,R_{cdhg}\,R_{dafe}\notag\\
&\quad{}+64\,R_{abef}\,R_{cdfg}\,R_{bcgh}\,R_{dahe} +64\,R_{abef}\,R_{cdgh}\,R_{bcfg}\,R_{dahe}\notag\\
&\quad{}+64\,R_{abef}\,R_{cdhe}\,R_{bcfg}\,R_{dagh} -16\,R_{abef}\,R_{cdfe}\,R_{bcgh}\,R_{dahg}\notag\\
&\quad{}-16\,R_{abef}\,R_{cdgh}\,R_{bcfe}\,R_{dahg} -16\,R_{abef}\,R_{cdgh}\,R_{bchg}\,R_{dafe}\notag\\
&\quad{}+64\,R_{abef}\,R_{dafg}\,R_{bcgh}\,R_{cdhe} +64\,R_{abef}\,R_{dagh}\,R_{bcfg}\,R_{cdhe}\notag\\
&\quad{}+64\,R_{abef}\,R_{dahe}\,R_{bcfg}\,R_{cdgh} -16\,R_{abef}\,R_{dafe}\,R_{bcgh}\,R_{cdhg}\notag\\
&\quad{}-16\,R_{abef}\,R_{dagh}\,R_{bcfe}\,R_{cdhg} -16\,R_{abef}\,R_{dagh}\,R_{bchg}\,R_{cdfe}\notag\\
&\quad{}-16\,R_{abef}\,R_{bafg}\,R_{cdgh}\,R_{dche} -16\,R_{abef}\,R_{bagh}\,R_{cdfg}\,R_{dche}\notag\\
&\quad{}-16\,R_{abef}\,R_{bahe}\,R_{cdfg}\,R_{dcgh} +4\,R_{abef}\,R_{bafe}\,R_{cdgh}\,R_{dchg}\notag\\
&\quad{}+4\,R_{abef}\,R_{bagh}\,R_{cdfe}\,R_{dchg} +4\,R_{abef}\,R_{bagh}\,R_{cdhg}\,R_{dcfe}\notag\\
&\quad{}-16\,R_{abef}\,R_{cdfg}\,R_{bagh}\,R_{dche} -16\,R_{abef}\,R_{cdgh}\,R_{bafg}\,R_{dche}\notag\\
&\quad{}-16\,R_{abef}\,R_{cdhe}\,R_{bafg}\,R_{dcgh} +4\,R_{abef}\,R_{cdfe}\,R_{bagh}\,R_{dchg}\notag\\
&\quad{}+4\,R_{abef}\,R_{cdgh}\,R_{bafe}\,R_{dchg} +4\,R_{abef}\,R_{cdgh}\,R_{bahg}\,R_{dcfe}\notag\\
&\quad{}-16\,R_{abef}\,R_{cdfg}\,R_{dcgh}\,R_{bahe} -16\,R_{abef}\,R_{cdgh}\,R_{dcfg}\,R_{bahe}\notag\\
&\quad{}-16\,R_{abef}\,R_{cdhe}\,R_{dcfg}\,R_{bagh} +4\,R_{abef}\,R_{cdfe}\,R_{dcgh}\,R_{bahg}\notag\\
&\quad{}+4\,R_{abef}\,R_{cdgh}\,R_{dcfe}\,R_{bahg} +4\,R_{abef}\,R_{cdgh}\,R_{dchg}\,R_{bafe}\,,\notag
\end{align}
and the alternating product \eqref{eq:W5-Edef}, written out, is
\begin{align}
E&=16\,R_{abab}\,R_{cdcd}\,R_{efef}\,R_{ghgh} -384\,R_{abab}\,R_{cdcd}\,R_{efeg}\,R_{fhgh}\label{eq:W5-E}\\
&\quad{}+96\,R_{abab}\,R_{cdcd}\,R_{efgh}\,R_{efgh} +1536\,R_{abab}\,R_{cdce}\,R_{dfeg}\,R_{fhgh}\notag\\
&\quad{}-1024\,R_{abab}\,R_{cdce}\,R_{dffg}\,R_{ehgh} -1536\,R_{abab}\,R_{cdce}\,R_{dfgh}\,R_{efgh}\notag\\
&\quad{}+128\,R_{abab}\,R_{cdef}\,R_{cdgh}\,R_{efgh} -512\,R_{abab}\,R_{cdef}\,R_{cgeh}\,R_{dhfg}\notag\\
&\quad{}+768\,R_{abac}\,R_{bdcd}\,R_{efeg}\,R_{fhgh} -384\,R_{abac}\,R_{bdcd}\,R_{efgh}\,R_{efgh}\notag\\
&\quad{}-3072\,R_{abac}\,R_{bdce}\,R_{dfeg}\,R_{fhgh} +6144\,R_{abac}\,R_{bdce}\,R_{dffg}\,R_{ehgh}\notag\\
&\quad{}+3072\,R_{abac}\,R_{bdce}\,R_{dfgh}\,R_{efgh} -1536\,R_{abac}\,R_{bdde}\,R_{cffg}\,R_{ehgh}\notag\\
&\quad{}-3072\,R_{abac}\,R_{bdde}\,R_{cfgh}\,R_{efgh} +3072\,R_{abac}\,R_{bdef}\,R_{cdeg}\,R_{fhgh}\notag\\
&\quad{}-1536\,R_{abac}\,R_{bdef}\,R_{cdgh}\,R_{efgh} +1536\,R_{abac}\,R_{bdef}\,R_{cgef}\,R_{dhgh}\notag\\
&\quad{}+6144\,R_{abac}\,R_{bdef}\,R_{cgeh}\,R_{dhfg} +48\,R_{abcd}\,R_{abcd}\,R_{efgh}\,R_{efgh}\notag\\
&\quad{}-768\,R_{abcd}\,R_{abce}\,R_{dfgh}\,R_{efgh} +96\,R_{abcd}\,R_{abef}\,R_{cdgh}\,R_{efgh}\notag\\
&\quad{}-1536\,R_{abcd}\,R_{abef}\,R_{cgeh}\,R_{dhfg} +768\,R_{abcd}\,R_{aecf}\,R_{bgdh}\,R_{egfh}\notag\\
&\quad{}-1536\,R_{abcd}\,R_{aecf}\,R_{bgeh}\,R_{dgfh}\,.\notag
\end{align}

The terms of class $(2,2,2)$, sixteen times the structure of eq.~(3.2) of~\cite{hepth0507178}, are
\begin{align}
\mathcal L_{(2,2,2)}&=-384\,R_{abcd}\,R_{efgd}\,\nabla_{\!a}G_{bchi}\,\nabla_{\!e}G_{fghi}\label{eq:W5-L222}\\
&\quad{}+128\,R_{abcd}\,R_{eafc}\,\nabla_{\!b}G_{dghi}\,\nabla_{\!e}G_{fghi} -64\,R_{abcd}\,R_{efcd}\,\nabla_{\!a}G_{eghi}\,\nabla_{\!b}G_{fghi}\notag\\
&\quad{}-96\,R_{abcd}\,R_{efgd}\,\nabla_{\!c}G_{efhi}\,\nabla_{\!g}G_{bahi} +16\,R_{abcd}\,R_{abcd}\,\nabla_{\!e}G_{fghi}\,\nabla_{\!f}G_{eghi}\notag\\
&\quad{}-768\,R_{abcd}\,R_{efgd}\,\nabla_{\!a}G_{cehi}\,\nabla_{\!b}G_{fghi} +64\,R_{abcd}\,R_{eacd}\,\nabla_{\!i}G_{bfgh}\,\nabla_{\!i}G_{efgh}\notag\\
&\quad{}+16\,R_{abcd}\,R_{eacd}\,\nabla_{\!b}G_{fghi}\,\nabla_{\!e}G_{fghi} -192\,R_{abcd}\,R_{eafc}\,\nabla_{\!i}G_{bfgh}\,\nabla_{\!i}G_{degh}\notag\\
&\quad{}-384\,R_{abcd}\,R_{efgd}\,\nabla_{\!i}G_{cegh}\,\nabla_{\!i}G_{abfh} +192\,R_{abcd}\,R_{eafc}\,\nabla_{\!i}G_{bdgh}\,\nabla_{\!i}G_{efgh}\,,\notag
\end{align}
the terms of class $(0,4,4)$, $\tfrac83$ times the structure of eq.~(3.3) of~\cite{hepth0507178}, are
{\setlength{\jot}{4.5pt}%
\begin{align}
\mathcal L_{(0,4,4)}&=8\,\nabla_{\!a}G_{bcde}\,\nabla_{\!a}G_{bfgh}\,\nabla_{\!i}G_{cdej}\,\nabla_{\!f}G_{ghij}\label{eq:W5-L044}\\
&\quad{}-\frac{8}{3}\,\nabla_{\!a}G_{bcde}\,\nabla_{\!b}G_{fghi}\,\nabla_{\!f}G_{cdej}\,\nabla_{\!j}G_{aghi}\notag\\
&\quad{}+\frac{8}{3}\,\nabla_{\!a}G_{bcde}\,\nabla_{\!a}G_{bfgh}\,\nabla_{\!i}G_{cdej}\,\nabla_{\!j}G_{fghi}\notag\\
&\quad{}-24\,\nabla_{\!a}G_{bcde}\,\nabla_{\!b}G_{afgh}\,\nabla_{\!i}G_{cdfj}\,\nabla_{\!j}G_{eghi}\notag\\
&\quad{}+\frac{8}{3}\,\nabla_{\!a}G_{bcde}\,\nabla_{\!b}G_{fghi}\,\nabla_{\!f}G_{ghij}\,\nabla_{\!j}G_{acde}\notag\\
&\quad{}-192\,\nabla_{\!a}G_{bcde}\,\nabla_{\!a}G_{bfgh}\,\nabla_{\!c}G_{dfij}\,\nabla_{\!i}G_{eghj}\notag\\
&\quad{}-24\,\nabla_{\!a}G_{bcde}\,\nabla_{\!b}G_{acfg}\,\nabla_{\!h}G_{deij}\,\nabla_{\!i}G_{fghj}\notag\\
&\quad{}+24\,\nabla_{\!a}G_{bcde}\,\nabla_{\!a}G_{bfgh}\,\nabla_{\!i}G_{cdfj}\,\nabla_{\!i}G_{eghj}\notag\\
&\quad{}+48\,\nabla_{\!a}G_{bcde}\,\nabla_{\!b}G_{acfg}\,\nabla_{\!h}G_{dfij}\,\nabla_{\!i}G_{eghj}\notag\\
&\quad{}-192\,\nabla_{\!a}G_{bcde}\,\nabla_{\!b}G_{cfgh}\,\nabla_{\!f}G_{dgij}\,\nabla_{\!i}G_{aehj}\,,\notag
\end{align}
}%
and the parity-odd term of class $(1,3,3)$ is the single monomial
\begin{align}
\mathcal L_{(1,3,3)}&=16\,\epsilon^{abcdefghijk}\,R_{abml}\,\nabla_{\!c}G_{deno}\,\nabla_{\!f}G_{ghnl}\,\nabla_{\!m}G_{ijko}\label{eq:W5-L133}\,.
\end{align}

\subsection{Terms with five fields}

Besides the Chern--Simons term \eqref{eq:W5-CS}, the five-field terms form four classes. The twenty-four terms of $G_4^2R^3$, the class $(3,2,0)$, are
{\setlength{\jot}{4.5pt}%
\begin{align}
\mathcal L_{(3,2,0)}&=96\,R_{cdab}\,R_{faeb}\,R_{dhcg}\,G_{ifej}\,G_{gjih} -384\,R_{cbda}\,R_{efag}\,R_{hieb}\,G_{cfdj}\,G_{ghij}\label{eq:W5-L320}\\
&\quad{}-48\,R_{bacd}\,R_{efab}\,R_{jhig}\,G_{fegh}\,G_{idjc} -384\,R_{bcad}\,R_{fegh}\,R_{fige}\,G_{hbja}\,G_{dcji}\notag\\
&\quad{}+768\,R_{dabc}\,R_{afeg}\,R_{bdch}\,G_{jife}\,G_{jhig} -768\,R_{cdab}\,R_{agfe}\,R_{hbei}\,G_{ijch}\,G_{jgfd}\notag\\
&\quad{}-384\,R_{bdca}\,R_{geaf}\,R_{ehbc}\,G_{fjhi}\,G_{idgj} -192\,R_{dbac}\,R_{gfea}\,R_{echb}\,G_{fjig}\,G_{jdih}\notag\\
&\quad{}-768\,R_{bcda}\,R_{bafe}\,R_{hgei}\,G_{hgcj}\,G_{jfdi} -384\,R_{cdba}\,R_{egfa}\,R_{jibh}\,G_{ehcf}\,G_{gdij}\notag\\
&\quad{}+1536\,R_{cabd}\,R_{fehg}\,R_{jaie}\,G_{igbf}\,G_{dhjc} -1536\,R_{bdac}\,R_{ebfa}\,R_{ehig}\,G_{jgcf}\,G_{dhji}\notag\\
&\quad{}+384\,R_{abcd}\,R_{bfae}\,R_{cehg}\,G_{igdj}\,G_{jhfi} +768\,R_{cbad}\,R_{faeg}\,R_{ibch}\,G_{ejfd}\,G_{higj}\notag\\
&\quad{}-384\,R_{bcda}\,R_{gaef}\,R_{hjei}\,G_{hicb}\,G_{dfjg} +48\,R_{dabc}\,R_{ehfg}\,R_{dbac}\,G_{feij}\,G_{hijg}\notag\\
&\quad{}-384\,R_{cabd}\,R_{ehfg}\,R_{jaib}\,G_{cife}\,G_{djgh} -96\,R_{adcb}\,R_{efab}\,R_{ghdc}\,G_{eigj}\,G_{jhfi}\notag\\
&\quad{}+192\,R_{dbac}\,R_{ebfa}\,R_{egfh}\,G_{gjci}\,G_{ihdj} +\frac{20}{9}\,R_{abdc}\,R_{efba}\,R_{dfce}\,G_{jhig}\,G_{gihj}\notag\\
&\quad{}+192\,R_{bdca}\,R_{aegf}\,R_{ehcb}\,G_{hjid}\,G_{fgij} -192\,R_{abdc}\,R_{ebaf}\,R_{jghi}\,G_{cgeh}\,G_{jdif}\notag\\
&\quad{}-\frac{40}{9}\,R_{dbca}\,R_{eafb}\,R_{fced}\,G_{jgih}\,G_{jihg} -256\,R_{cbad}\,R_{faeg}\,R_{heib}\,G_{cjhf}\,G_{igjd}\,.\notag
\end{align}
}%

The forty-one terms of the class $(2,3,1)$, each containing $\epsilon$, are
{\setlength{\jot}{4.5pt}%
\begin{align}
\mathcal L_{(2,3,1)}&=16\,\epsilon^{abcdefghijk}\,R_{mblk}\,R_{aonf}\,G_{cjdp}\,G_{ghom}\,\nabla_{\!l}G_{npie}\label{eq:W5-L231}\\
&\quad{}+\frac{8}{3}\,\epsilon^{abcdefghijk}\,R_{pnmg}\,R_{lbmc}\,G_{kdoi}\,G_{alje}\,\nabla_{\!p}G_{nfho}\notag\\
&\quad{}-76\,\epsilon^{abcdefghijk}\,R_{dpim}\,R_{pkfn}\,G_{jlco}\,G_{olhm}\,\nabla_{\!g}G_{ebna}\notag\\
&\quad{}+56\,\epsilon^{abcdefghijk}\,R_{npjc}\,R_{lfog}\,G_{deoi}\,G_{pamb}\,\nabla_{\!k}G_{lhnm}\notag\\
&\quad{}-2\,\epsilon^{abcdefghijk}\,R_{jodm}\,R_{clnp}\,G_{ipnm}\,G_{gbfh}\,\nabla_{\!l}G_{oaek}\notag\\
&\quad{}+\frac{56}{3}\,\epsilon^{abcdefghijk}\,R_{plod}\,R_{bmap}\,G_{lnof}\,G_{inkh}\,\nabla_{\!j}G_{ecmg}\notag\\
&\quad{}+\frac{4}{3}\,\epsilon^{abcdefghijk}\,R_{opfl}\,R_{bomg}\,G_{canp}\,G_{nhke}\,\nabla_{\!l}G_{idjm}\notag\\
&\quad{}+2\,\epsilon^{abcdefghijk}\,R_{mfla}\,R_{jnod}\,G_{igbc}\,G_{pknm}\,\nabla_{\!l}G_{oehp}\notag\\
&\quad{}+86\,\epsilon^{abcdefghijk}\,R_{pkog}\,R_{ablo}\,G_{hmec}\,G_{dpjn}\,\nabla_{\!f}G_{ilnm}\notag\\
&\quad{}+96\,\epsilon^{abcdefghijk}\,R_{peni}\,R_{cpjo}\,G_{glnm}\,G_{kdom}\,\nabla_{\!f}G_{blha}\notag\\
&\quad{}+\frac{43}{2}\,\epsilon^{abcdefghijk}\,R_{pojd}\,R_{kcol}\,G_{amil}\,G_{ngbf}\,\nabla_{\!p}G_{henm}\notag\\
&\quad{}+\frac{9}{2}\,\epsilon^{abcdefghijk}\,R_{lpni}\,R_{gnep}\,G_{kfdb}\,G_{omah}\,\nabla_{\!o}G_{lmjc}\notag\\
&\quad{}-36\,\epsilon^{abcdefghijk}\,R_{ocfl}\,R_{nbgl}\,G_{apjm}\,G_{pioe}\,\nabla_{\!k}G_{hndm}\notag\\
&\quad{}+14\,\epsilon^{abcdefghijk}\,R_{omhb}\,R_{anlc}\,G_{ldpj}\,G_{poef}\,\nabla_{\!n}G_{kmig}\notag\\
&\quad{}+6\,\epsilon^{abcdefghijk}\,R_{inoh}\,R_{loep}\,G_{fcml}\,G_{jkgd}\,\nabla_{\!b}G_{pamn}\notag\\
&\quad{}-6\,\epsilon^{abcdefghijk}\,R_{lneo}\,R_{dmjp}\,G_{kgac}\,G_{mopl}\,\nabla_{\!b}G_{fihn}\notag\\
&\quad{}+\frac{8}{3}\,\epsilon^{abcdefghijk}\,R_{nokf}\,R_{lbon}\,G_{jepd}\,G_{mpai}\,\nabla_{\!m}G_{hlgc}\notag\\
&\quad{}-5\,\epsilon^{abcdefghijk}\,R_{ople}\,R_{mgnd}\,G_{bpmk}\,G_{ahfi}\,\nabla_{\!l}G_{jnco}\notag\\
&\quad{}+\frac{2}{9}\,\epsilon^{abcdefghijk}\,R_{lpom}\,R_{pnmh}\,G_{dafc}\,G_{kjbl}\,\nabla_{\!o}G_{gnie}\notag\\
&\quad{}-24\,\epsilon^{abcdefghijk}\,R_{hlme}\,R_{odnj}\,G_{mcpl}\,G_{kpgn}\,\nabla_{\!f}G_{boia}\notag\\
&\quad{}-8\,\epsilon^{abcdefghijk}\,R_{joam}\,R_{bdlp}\,G_{egfm}\,G_{lpnk}\,\nabla_{\!c}G_{ohni}\notag\\
&\quad{}+6\,\epsilon^{abcdefghijk}\,R_{hjlm}\,R_{ilne}\,G_{fpmb}\,G_{coak}\,\nabla_{\!p}G_{gndo}\notag\\
&\quad{}-17\,\epsilon^{abcdefghijk}\,R_{dpjm}\,R_{mlha}\,G_{ibon}\,G_{pkec}\,\nabla_{\!l}G_{ogfn}\notag\\
&\quad{}-\epsilon^{abcdefghijk}\,R_{pnka}\,R_{pnfe}\,G_{mdol}\,G_{oblj}\,\nabla_{\!i}G_{mgch}\notag\\
&\quad{}+\frac{44}{3}\,\epsilon^{abcdefghijk}\,R_{plod}\,R_{flpn}\,G_{ehmn}\,G_{mkai}\,\nabla_{\!g}G_{bojc}\notag\\
&\quad{}-6\,\epsilon^{abcdefghijk}\,R_{lhon}\,R_{gkpm}\,G_{efln}\,G_{mibj}\,\nabla_{\!o}G_{cpda}\notag\\
&\quad{}-12\,\epsilon^{abcdefghijk}\,R_{fola}\,R_{mcpl}\,G_{kbem}\,G_{jpnh}\,\nabla_{\!g}G_{noid}\notag\\
&\quad{}+24\,\epsilon^{abcdefghijk}\,R_{dolb}\,R_{nplh}\,G_{pmic}\,G_{nokg}\,\nabla_{\!j}G_{mfae}\notag\\
&\quad{}-2\,\epsilon^{abcdefghijk}\,R_{mjpn}\,R_{bnop}\,G_{egda}\,G_{lmoh}\,\nabla_{\!c}G_{filk}\notag\\
&\quad{}-\frac{16}{3}\,\epsilon^{abcdefghijk}\,R_{pcml}\,R_{hdpo}\,G_{bnko}\,G_{jign}\,\nabla_{\!m}G_{elfa}\notag\\
&\quad{}+12\,\epsilon^{abcdefghijk}\,R_{hplm}\,R_{npjo}\,G_{fceo}\,G_{badl}\,\nabla_{\!i}G_{kmng}\notag\\
&\quad{}+12\,\epsilon^{abcdefghijk}\,R_{kndo}\,R_{cjpl}\,G_{heam}\,G_{ilfg}\,\nabla_{\!o}G_{bpnm}\notag\\
&\quad{}-4\,\epsilon^{abcdefghijk}\,R_{pofj}\,R_{lhnk}\,G_{lonm}\,G_{ibdg}\,\nabla_{\!p}G_{emac}\notag\\
&\quad{}-2\,\epsilon^{abcdefghijk}\,R_{lnom}\,R_{anjp}\,G_{pdbm}\,G_{hiof}\,\nabla_{\!l}G_{gcke}\notag\\
&\quad{}-10\,\epsilon^{abcdefghijk}\,R_{noab}\,R_{jple}\,G_{hmpn}\,G_{ilok}\,\nabla_{\!c}G_{mdgf}\notag\\
&\quad{}-30\,\epsilon^{abcdefghijk}\,R_{kmlo}\,R_{fanp}\,G_{meoj}\,G_{cnhi}\,\nabla_{\!b}G_{dgpl}\notag\\
&\quad{}+2\,\epsilon^{abcdefghijk}\,R_{loji}\,R_{mnop}\,G_{kcfm}\,G_{dhla}\,\nabla_{\!g}G_{penb}\notag\\
&\quad{}+4\,\epsilon^{abcdefghijk}\,R_{pmal}\,R_{cmgn}\,G_{kieh}\,G_{fbol}\,\nabla_{\!j}G_{dopn}\notag\\
&\quad{}+\frac{4}{3}\,\epsilon^{abcdefghijk}\,R_{npom}\,R_{cplo}\,G_{fjli}\,G_{dngk}\,\nabla_{\!a}G_{mebh}\notag\\
&\quad{}+\frac{1}{2}\,\epsilon^{abcdefghijk}\,R_{ogjp}\,R_{kpml}\,G_{foen}\,G_{hdbc}\,\nabla_{\!n}G_{almi}\notag\\
&\quad{}+2\,\epsilon^{abcdefghijk}\,R_{olhp}\,R_{dfom}\,G_{gnjp}\,G_{amkc}\,\nabla_{\!n}G_{eibl}\,.\notag
\end{align}
}%

The one hundred and thirty-eight terms of the class $(1,4,2)$ are
{\setlength{\jot}{4.5pt}%
\begin{align}
\mathcal L_{(1,4,2)}&=-96\,R_{ijed}\,G_{cdbf}\,G_{gfij}\,\nabla_{\!g}G_{ekah}\,\nabla_{\!a}G_{bkhc}\label{eq:W5-L142}\\
&\quad{}-864\,R_{iedg}\,G_{cefb}\,G_{kbah}\,\nabla_{\!j}G_{icdh}\,\nabla_{\!k}G_{fgja}\notag\\
&\quad{}+512\,R_{gjef}\,G_{cgfi}\,G_{khab}\,\nabla_{\!b}G_{hjdi}\,\nabla_{\!e}G_{akdc}\notag\\
&\quad{}-480\,R_{fjad}\,G_{acdk}\,G_{begf}\,\nabla_{\!c}G_{gihb}\,\nabla_{\!h}G_{iejk}\notag\\
&\quad{}-256\,R_{dfhk}\,G_{fcbd}\,G_{beji}\,\nabla_{\!e}G_{hagj}\,\nabla_{\!k}G_{cgia}\notag\\
&\quad{}+112\,R_{ehbi}\,G_{ikja}\,G_{hgec}\,\nabla_{\!j}G_{kdbf}\,\nabla_{\!g}G_{facd}\notag\\
&\quad{}+96\,R_{kafi}\,G_{gjac}\,G_{djgb}\,\nabla_{\!i}G_{dkhe}\,\nabla_{\!f}G_{echb}\notag\\
&\quad{}-336\,R_{cjia}\,G_{gbie}\,G_{fkgb}\,\nabla_{\!f}G_{cjdh}\,\nabla_{\!e}G_{akdh}\notag\\
&\quad{}+16\,R_{jgcb}\,G_{edch}\,G_{ikfa}\,\nabla_{\!b}G_{ikjf}\,\nabla_{\!a}G_{hdeg}\notag\\
&\quad{}+192\,R_{idcf}\,G_{kicj}\,G_{kjae}\,\nabla_{\!a}G_{fgbh}\,\nabla_{\!e}G_{gbhd}\notag\\
&\quad{}-784\,R_{bhjk}\,G_{fdab}\,G_{ifke}\,\nabla_{\!d}G_{cagh}\,\nabla_{\!j}G_{gice}\notag\\
&\quad{}-48\,R_{fhbi}\,G_{ecdk}\,G_{edca}\,\nabla_{\!i}G_{jgbk}\,\nabla_{\!f}G_{ahgj}\notag\\
&\quad{}-48\,R_{eiac}\,G_{kfbc}\,G_{dkjg}\,\nabla_{\!j}G_{bhfe}\,\nabla_{\!a}G_{gihd}\notag\\
&\quad{}-1952\,R_{dkhe}\,G_{cjib}\,G_{idgf}\,\nabla_{\!c}G_{ebka}\,\nabla_{\!a}G_{jhgf}\notag\\
&\quad{}+96\,R_{cibk}\,G_{agfe}\,G_{haje}\,\nabla_{\!i}G_{fdhk}\,\nabla_{\!g}G_{jdbc}\notag\\
&\quad{}+1472\,R_{fbdh}\,G_{dkac}\,G_{fjeg}\,\nabla_{\!g}G_{jahi}\,\nabla_{\!e}G_{bkci}\notag\\
&\quad{}+96\,R_{chkj}\,G_{dgkb}\,G_{ecba}\,\nabla_{\!i}G_{jafh}\,\nabla_{\!d}G_{iegf}\notag\\
&\quad{}+1728\,R_{ibhd}\,G_{hcej}\,G_{fdek}\,\nabla_{\!k}G_{bajg}\,\nabla_{\!a}G_{ifcg}\notag\\
&\quad{}-1472\,R_{gcka}\,G_{bjeh}\,G_{fdgi}\,\nabla_{\!h}G_{fekc}\,\nabla_{\!d}G_{abij}\notag\\
&\quad{}-1888\,R_{bick}\,G_{gkde}\,G_{dijf}\,\nabla_{\!a}G_{cjeh}\,\nabla_{\!g}G_{ahbf}\notag\\
&\quad{}-768\,R_{jdgc}\,G_{ikjf}\,G_{abck}\,\nabla_{\!d}G_{fhbe}\,\nabla_{\!i}G_{egah}\notag\\
&\quad{}+32\,R_{ajbk}\,G_{ekhf}\,G_{idfc}\,\nabla_{\!c}G_{ajig}\,\nabla_{\!d}G_{begh}\notag\\
&\quad{}+672\,R_{jdba}\,G_{echf}\,G_{hkgb}\,\nabla_{\!f}G_{gdai}\,\nabla_{\!e}G_{kjci}\notag\\
&\quad{}-48\,R_{dhef}\,G_{icgk}\,G_{hbea}\,\nabla_{\!a}G_{gkbj}\,\nabla_{\!f}G_{cidj}\notag\\
&\quad{}+960\,R_{dgik}\,G_{ghaj}\,G_{debc}\,\nabla_{\!a}G_{fbkh}\,\nabla_{\!f}G_{icje}\notag\\
&\quad{}-192\,R_{kbij}\,G_{begf}\,G_{dcak}\,\nabla_{\!e}G_{icdh}\,\nabla_{\!a}G_{hjgf}\notag\\
&\quad{}-288\,R_{jeca}\,G_{kgjd}\,G_{hkdf}\,\nabla_{\!f}G_{gbie}\,\nabla_{\!a}G_{cibh}\notag\\
&\quad{}-288\,R_{bjhk}\,G_{fdjh}\,G_{fike}\,\nabla_{\!e}G_{gaic}\,\nabla_{\!a}G_{bcgd}\notag\\
&\quad{}-616\,R_{fjag}\,G_{cgad}\,G_{iehk}\,\nabla_{\!j}G_{dkbe}\,\nabla_{\!c}G_{ifhb}\notag\\
&\quad{}-112\,R_{kfic}\,G_{gief}\,G_{ajbg}\,\nabla_{\!d}G_{jchb}\,\nabla_{\!d}G_{keha}\notag\\
&\quad{}-352\,R_{fjkh}\,G_{daje}\,G_{dcba}\,\nabla_{\!b}G_{fgie}\,\nabla_{\!i}G_{khgc}\notag\\
&\quad{}+768\,R_{khcf}\,G_{baei}\,G_{cdij}\,\nabla_{\!g}G_{abfj}\,\nabla_{\!e}G_{dkhg}\notag\\
&\quad{}-1440\,R_{feki}\,G_{dijc}\,G_{hjgb}\,\nabla_{\!a}G_{cehk}\,\nabla_{\!d}G_{gafb}\notag\\
&\quad{}-544\,R_{jikb}\,G_{aefh}\,G_{cakd}\,\nabla_{\!d}G_{jfig}\,\nabla_{\!c}G_{eghb}\notag\\
&\quad{}+48\,R_{aceg}\,G_{khfb}\,G_{bafi}\,\nabla_{\!g}G_{dekj}\,\nabla_{\!i}G_{jcdh}\notag\\
&\quad{}-224\,R_{fdig}\,G_{dekb}\,G_{hgja}\,\nabla_{\!j}G_{abic}\,\nabla_{\!c}G_{ekfh}\notag\\
&\quad{}+1376\,R_{aidk}\,G_{idbg}\,G_{ckhf}\,\nabla_{\!j}G_{becf}\,\nabla_{\!a}G_{gjeh}\notag\\
&\quad{}+720\,R_{aifd}\,G_{gcje}\,G_{geib}\,\nabla_{\!h}G_{ckdj}\,\nabla_{\!f}G_{bkha}\notag\\
&\quad{}-832\,R_{ficd}\,G_{bcji}\,G_{fhag}\,\nabla_{\!e}G_{kghb}\,\nabla_{\!e}G_{jdka}\notag\\
&\quad{}+816\,R_{gkch}\,G_{gdbe}\,G_{afej}\,\nabla_{\!c}G_{fhai}\,\nabla_{\!d}G_{ibkj}\notag\\
&\quad{}+88\,R_{ahgj}\,G_{fagc}\,G_{iedk}\,\nabla_{\!b}G_{jhke}\,\nabla_{\!f}G_{idbc}\notag\\
&\quad{}-1344\,R_{hage}\,G_{ibde}\,G_{gcif}\,\nabla_{\!a}G_{kbjh}\,\nabla_{\!f}G_{kdcj}\notag\\
&\quad{}-96\,R_{eihf}\,G_{kjgc}\,G_{jbih}\,\nabla_{\!g}G_{adbc}\,\nabla_{\!e}G_{afkd}\notag\\
&\quad{}+352\,R_{gbhd}\,G_{idcb}\,G_{jfke}\,\nabla_{\!e}G_{fgja}\,\nabla_{\!c}G_{akih}\notag\\
&\quad{}+\frac{544}{3}\,R_{ghaj}\,G_{ckdf}\,G_{gcei}\,\nabla_{\!a}G_{bihj}\,\nabla_{\!e}G_{bfkd}\notag\\
&\quad{}+992\,R_{begh}\,G_{dfga}\,G_{eckj}\,\nabla_{\!f}G_{ijac}\,\nabla_{\!i}G_{bdhk}\notag\\
&\quad{}-88\,R_{edcb}\,G_{icah}\,G_{jgkb}\,\nabla_{\!k}G_{ifha}\,\nabla_{\!f}G_{gjde}\notag\\
&\quad{}+320\,R_{jbig}\,G_{eiaj}\,G_{gfhc}\,\nabla_{\!d}G_{kbch}\,\nabla_{\!e}G_{dfak}\notag\\
&\quad{}+416\,R_{hgik}\,G_{kabe}\,G_{ajfd}\,\nabla_{\!e}G_{fhci}\,\nabla_{\!c}G_{jdgb}\notag\\
&\quad{}-\frac{224}{3}\,R_{hgda}\,G_{akeb}\,G_{ijcf}\,\nabla_{\!e}G_{jhic}\,\nabla_{\!b}G_{kgfd}\notag\\
&\quad{}-16\,R_{dhjf}\,G_{kjfb}\,G_{edbi}\,\nabla_{\!g}G_{caik}\,\nabla_{\!c}G_{egha}\notag\\
&\quad{}+512\,R_{adeb}\,G_{khig}\,G_{djfc}\,\nabla_{\!c}G_{kaif}\,\nabla_{\!e}G_{gjhb}\notag\\
&\quad{}-48\,R_{jief}\,G_{hikd}\,G_{ajcb}\,\nabla_{\!a}G_{efgc}\,\nabla_{\!d}G_{hgkb}\notag\\
&\quad{}-32\,R_{dbgj}\,G_{ahje}\,G_{hfcg}\,\nabla_{\!c}G_{difk}\,\nabla_{\!i}G_{aekb}\notag\\
&\quad{}+352\,R_{ecfj}\,G_{kbih}\,G_{dhia}\,\nabla_{\!e}G_{gdak}\,\nabla_{\!f}G_{bgjc}\notag\\
&\quad{}+24\,R_{fkai}\,G_{kbge}\,G_{chgj}\,\nabla_{\!d}G_{hjai}\,\nabla_{\!e}G_{cbdf}\notag\\
&\quad{}-144\,R_{gkjd}\,G_{bfhc}\,G_{fjhe}\,\nabla_{\!k}G_{ieba}\,\nabla_{\!c}G_{iagd}\notag\\
&\quad{}+288\,R_{kaei}\,G_{khge}\,G_{bhgj}\,\nabla_{\!a}G_{dfbc}\,\nabla_{\!j}G_{ifdc}\notag\\
&\quad{}-\frac{544}{3}\,R_{cjkd}\,G_{hgae}\,G_{bijf}\,\nabla_{\!f}G_{heia}\,\nabla_{\!k}G_{bcdg}\notag\\
&\quad{}+240\,R_{ihkb}\,G_{egjd}\,G_{efdc}\,\nabla_{\!i}G_{fakg}\,\nabla_{\!h}G_{cbaj}\notag\\
&\quad{}-48\,R_{bhjf}\,G_{kdia}\,G_{dfgc}\,\nabla_{\!c}G_{ghbe}\,\nabla_{\!e}G_{iajk}\notag\\
&\quad{}+144\,R_{cega}\,G_{bgfj}\,G_{dhik}\,\nabla_{\!e}G_{jcbd}\,\nabla_{\!f}G_{haik}\notag\\
&\quad{}-1568\,R_{bajh}\,G_{jief}\,G_{ckif}\,\nabla_{\!c}G_{akdg}\,\nabla_{\!g}G_{hebd}\notag\\
&\quad{}+48\,R_{cjde}\,G_{ghad}\,G_{bikj}\,\nabla_{\!b}G_{facg}\,\nabla_{\!h}G_{ifek}\notag\\
&\quad{}+912\,R_{cfid}\,G_{kbig}\,G_{khej}\,\nabla_{\!a}G_{gdbf}\,\nabla_{\!j}G_{ahce}\notag\\
&\quad{}+48\,R_{bgik}\,G_{fked}\,G_{acje}\,\nabla_{\!a}G_{fgdh}\,\nabla_{\!h}G_{jcib}\notag\\
&\quad{}+624\,R_{dekb}\,G_{ikgb}\,G_{hdjc}\,\nabla_{\!c}G_{afhi}\,\nabla_{\!e}G_{gajf}\notag\\
&\quad{}-108\,R_{ejak}\,G_{hbdg}\,G_{hikb}\,\nabla_{\!a}G_{ecjf}\,\nabla_{\!i}G_{cgfd}\notag\\
&\quad{}-672\,R_{dgfh}\,G_{kgea}\,G_{jedb}\,\nabla_{\!c}G_{hkfi}\,\nabla_{\!a}G_{jbci}\notag\\
&\quad{}-448\,R_{cihb}\,G_{deih}\,G_{fcaj}\,\nabla_{\!g}G_{kefj}\,\nabla_{\!a}G_{dbkg}\notag\\
&\quad{}-240\,R_{fche}\,G_{aijc}\,G_{jgah}\,\nabla_{\!k}G_{bgdf}\,\nabla_{\!e}G_{dkbi}\notag\\
&\quad{}-48\,R_{ikhg}\,G_{jcki}\,G_{fdja}\,\nabla_{\!f}G_{ebhc}\,\nabla_{\!g}G_{deab}\notag\\
&\quad{}-128\,R_{aebk}\,G_{kfch}\,G_{dcgj}\,\nabla_{\!b}G_{gida}\,\nabla_{\!f}G_{jhei}\notag\\
&\quad{}+1024\,R_{fhgk}\,G_{iacj}\,G_{jdhb}\,\nabla_{\!f}G_{geba}\,\nabla_{\!d}G_{ikec}\notag\\
&\quad{}-96\,R_{kgch}\,G_{hbij}\,G_{afje}\,\nabla_{\!b}G_{aied}\,\nabla_{\!g}G_{kdcf}\notag\\
&\quad{}-528\,R_{bhga}\,G_{fieh}\,G_{kejg}\,\nabla_{\!b}G_{jcda}\,\nabla_{\!k}G_{dcfi}\notag\\
&\quad{}+240\,R_{ghca}\,G_{bihd}\,G_{kgdi}\,\nabla_{\!k}G_{jefa}\,\nabla_{\!j}G_{bcfe}\notag\\
&\quad{}+\frac{896}{3}\,R_{becg}\,G_{iakd}\,G_{kgjf}\,\nabla_{\!j}G_{fehc}\,\nabla_{\!b}G_{aihd}\notag\\
&\quad{}-112\,R_{begd}\,G_{aefg}\,G_{afki}\,\nabla_{\!h}G_{jdcb}\,\nabla_{\!c}G_{hjik}\notag\\
&\quad{}-24\,R_{bgfa}\,G_{fcai}\,G_{jhkc}\,\nabla_{\!b}G_{dehj}\,\nabla_{\!d}G_{gkei}\notag\\
&\quad{}+576\,R_{ajdh}\,G_{bfjk}\,G_{ikec}\,\nabla_{\!g}G_{biah}\,\nabla_{\!g}G_{dfec}\notag\\
&\quad{}+144\,R_{fabg}\,G_{jfke}\,G_{bhdc}\,\nabla_{\!i}G_{ajkg}\,\nabla_{\!i}G_{echd}\notag\\
&\quad{}-352\,R_{fdcg}\,G_{iehk}\,G_{dfkj}\,\nabla_{\!c}G_{bhia}\,\nabla_{\!g}G_{baej}\notag\\
&\quad{}-816\,R_{cbfa}\,G_{idea}\,G_{ckfg}\,\nabla_{\!h}G_{dijb}\,\nabla_{\!h}G_{egjk}\notag\\
&\quad{}+\frac{544}{3}\,R_{ehkg}\,G_{dfbc}\,G_{hbcf}\,\nabla_{\!i}G_{agej}\,\nabla_{\!a}G_{dijk}\notag\\
&\quad{}-272\,R_{jhkf}\,G_{kfcg}\,G_{bcde}\,\nabla_{\!a}G_{ghij}\,\nabla_{\!e}G_{diab}\notag\\
&\quad{}+256\,R_{fdec}\,G_{kdga}\,G_{jkbe}\,\nabla_{\!a}G_{higj}\,\nabla_{\!c}G_{ihbf}\notag\\
&\quad{}+12\,R_{dbij}\,G_{cahe}\,G_{jfgi}\,\nabla_{\!k}G_{gfeh}\,\nabla_{\!c}G_{kdba}\notag\\
&\quad{}-704\,R_{jakd}\,G_{hkcf}\,G_{cefg}\,\nabla_{\!j}G_{aeib}\,\nabla_{\!i}G_{bghd}\notag\\
&\quad{}-336\,R_{gfdj}\,G_{biaj}\,G_{hkib}\,\nabla_{\!a}G_{cedg}\,\nabla_{\!h}G_{cfek}\notag\\
&\quad{}-\frac{224}{3}\,R_{djec}\,G_{cdba}\,G_{hjae}\,\nabla_{\!f}G_{bikg}\,\nabla_{\!f}G_{igkh}\notag\\
&\quad{}-1376\,R_{gjbi}\,G_{ekjd}\,G_{ahcf}\,\nabla_{\!f}G_{dbcg}\,\nabla_{\!h}G_{aeik}\notag\\
&\quad{}-608\,R_{dcge}\,G_{hibk}\,G_{hgjk}\,\nabla_{\!c}G_{ajdf}\,\nabla_{\!f}G_{baie}\notag\\
&\quad{}+1504\,R_{kidb}\,G_{dhef}\,G_{kgbf}\,\nabla_{\!j}G_{heac}\,\nabla_{\!c}G_{aigj}\notag\\
&\quad{}-176\,R_{dhje}\,G_{acgb}\,G_{adef}\,\nabla_{\!i}G_{jfkb}\,\nabla_{\!k}G_{ghic}\notag\\
&\quad{}-864\,R_{kfhi}\,G_{deah}\,G_{ajbg}\,\nabla_{\!k}G_{dgci}\,\nabla_{\!j}G_{cfbe}\notag\\
&\quad{}-\frac{16}{3}\,R_{jhfc}\,G_{hgjk}\,G_{deab}\,\nabla_{\!i}G_{dbfe}\,\nabla_{\!g}G_{kica}\notag\\
&\quad{}+\frac{448}{3}\,R_{gkij}\,G_{fkdh}\,G_{fgci}\,\nabla_{\!c}G_{eabd}\,\nabla_{\!j}G_{bahe}\notag\\
&\quad{}-352\,R_{fakd}\,G_{kecg}\,G_{fceh}\,\nabla_{\!j}G_{gbai}\,\nabla_{\!i}G_{jdhb}\notag\\
&\quad{}-384\,R_{kfhe}\,G_{kjbc}\,G_{hbgj}\,\nabla_{\!i}G_{agcd}\,\nabla_{\!f}G_{eaid}\notag\\
&\quad{}-8\,R_{dfgc}\,G_{abki}\,G_{abfi}\,\nabla_{\!j}G_{cgeh}\,\nabla_{\!d}G_{jhke}\notag\\
&\quad{}+1632\,R_{fgad}\,G_{ihjc}\,G_{kjge}\,\nabla_{\!k}G_{ibhd}\,\nabla_{\!c}G_{aefb}\notag\\
&\quad{}-192\,R_{ahkd}\,G_{fiea}\,G_{gdcb}\,\nabla_{\!j}G_{hgie}\,\nabla_{\!f}G_{cjkb}\notag\\
&\quad{}-656\,R_{ehai}\,G_{fcgb}\,G_{kadj}\,\nabla_{\!g}G_{ibcd}\,\nabla_{\!k}G_{fehj}\notag\\
&\quad{}+144\,R_{jfdg}\,G_{aehj}\,G_{iecf}\,\nabla_{\!g}G_{hbka}\,\nabla_{\!b}G_{cdki}\notag\\
&\quad{}-\frac{272}{3}\,R_{fjha}\,G_{bkhi}\,G_{cekd}\,\nabla_{\!a}G_{gjbf}\,\nabla_{\!g}G_{ceid}\notag\\
&\quad{}+96\,R_{bekc}\,G_{dica}\,G_{iefg}\,\nabla_{\!j}G_{dhfk}\,\nabla_{\!j}G_{hgba}\notag\\
&\quad{}-432\,R_{gdef}\,G_{jdhf}\,G_{ieck}\,\nabla_{\!i}G_{ajhb}\,\nabla_{\!b}G_{ckga}\notag\\
&\quad{}+96\,R_{jeaf}\,G_{hdbk}\,G_{digf}\,\nabla_{\!c}G_{igjb}\,\nabla_{\!c}G_{khea}\notag\\
&\quad{}+208\,R_{hcef}\,G_{ibdj}\,G_{hgka}\,\nabla_{\!c}G_{abjd}\,\nabla_{\!e}G_{kgif}\notag\\
&\quad{}-240\,R_{fcae}\,G_{bcid}\,G_{aijb}\,\nabla_{\!h}G_{fgjk}\,\nabla_{\!h}G_{gedk}\notag\\
&\quad{}-48\,R_{kgbi}\,G_{fdjk}\,G_{cbjh}\,\nabla_{\!e}G_{gafd}\,\nabla_{\!i}G_{aceh}\notag\\
&\quad{}-408\,R_{egkb}\,G_{gidh}\,G_{jcfa}\,\nabla_{\!e}G_{bdja}\,\nabla_{\!k}G_{hfic}\notag\\
&\quad{}+144\,R_{cfah}\,G_{hcik}\,G_{kgie}\,\nabla_{\!e}G_{jdgb}\,\nabla_{\!a}G_{dfbj}\notag\\
&\quad{}-288\,R_{fgbi}\,G_{edkb}\,G_{idka}\,\nabla_{\!g}G_{cjeh}\,\nabla_{\!c}G_{hafj}\notag\\
&\quad{}-48\,R_{fkce}\,G_{iegb}\,G_{ahjf}\,\nabla_{\!g}G_{ikbd}\,\nabla_{\!c}G_{djah}\notag\\
&\quad{}-96\,R_{fhba}\,G_{igjh}\,G_{kced}\,\nabla_{\!i}G_{bdck}\,\nabla_{\!a}G_{jfeg}\notag\\
&\quad{}-84\,R_{akgf}\,G_{dech}\,G_{iceb}\,\nabla_{\!j}G_{akhd}\,\nabla_{\!g}G_{ijfb}\notag\\
&\quad{}-48\,R_{dahf}\,G_{jbcg}\,G_{ejbk}\,\nabla_{\!e}G_{gfid}\,\nabla_{\!c}G_{ahik}\notag\\
&\quad{}+336\,R_{bchg}\,G_{ehba}\,G_{fkjd}\,\nabla_{\!k}G_{ijfc}\,\nabla_{\!g}G_{aide}\notag\\
&\quad{}-672\,R_{fdib}\,G_{facj}\,G_{gekh}\,\nabla_{\!i}G_{hdga}\,\nabla_{\!e}G_{kcjb}\notag\\
&\quad{}+176\,R_{kgji}\,G_{kiab}\,G_{gjeh}\,\nabla_{\!e}G_{bdcf}\,\nabla_{\!f}G_{cdah}\notag\\
&\quad{}+96\,R_{jfah}\,G_{cadi}\,G_{bgje}\,\nabla_{\!d}G_{cifk}\,\nabla_{\!b}G_{kegh}\notag\\
&\quad{}-48\,R_{fgib}\,G_{cahd}\,G_{achk}\,\nabla_{\!i}G_{jgek}\,\nabla_{\!f}G_{bdej}\notag\\
&\quad{}+32\,R_{feag}\,G_{cbij}\,G_{ghdf}\,\nabla_{\!a}G_{hbkd}\,\nabla_{\!k}G_{jiec}\notag\\
&\quad{}+432\,R_{egdk}\,G_{hbdf}\,G_{hija}\,\nabla_{\!j}G_{aigc}\,\nabla_{\!k}G_{cbfe}\notag\\
&\quad{}+192\,R_{cjhb}\,G_{jaif}\,G_{cige}\,\nabla_{\!d}G_{hkaf}\,\nabla_{\!d}G_{kbeg}\notag\\
&\quad{}+\frac{224}{3}\,R_{fegk}\,G_{gdjk}\,G_{cabi}\,\nabla_{\!c}G_{hdef}\,\nabla_{\!j}G_{abih}\notag\\
&\quad{}+88\,R_{agid}\,G_{hgkf}\,G_{bjce}\,\nabla_{\!j}G_{dcei}\,\nabla_{\!a}G_{bkhf}\notag\\
&\quad{}+\frac{112}{3}\,R_{cjde}\,G_{hacj}\,G_{kbfi}\,\nabla_{\!d}G_{gahe}\,\nabla_{\!b}G_{kgfi}\notag\\
&\quad{}-32\,R_{gjbh}\,G_{dack}\,G_{eich}\,\nabla_{\!f}G_{iebj}\,\nabla_{\!f}G_{kadg}\notag\\
&\quad{}-\frac{128}{3}\,R_{idha}\,G_{gfej}\,G_{cbkd}\,\nabla_{\!g}G_{cfej}\,\nabla_{\!h}G_{baik}\notag\\
&\quad{}+32\,R_{keda}\,G_{fcga}\,G_{fech}\,\nabla_{\!h}G_{bidj}\,\nabla_{\!k}G_{bijg}\notag\\
&\quad{}+16\,R_{hdib}\,G_{egkf}\,G_{egfb}\,\nabla_{\!a}G_{ijch}\,\nabla_{\!a}G_{djck}\notag\\
&\quad{}+\frac{32}{3}\,R_{ehga}\,G_{hjfd}\,G_{kgbc}\,\nabla_{\!i}G_{kabc}\,\nabla_{\!e}G_{djfi}\notag\\
&\quad{}+24\,R_{dabc}\,G_{hegf}\,G_{ijka}\,\nabla_{\!j}G_{kbic}\,\nabla_{\!h}G_{fedg}\notag\\
&\quad{}-\frac{16}{3}\,R_{abcd}\,G_{ghfe}\,G_{afeg}\,\nabla_{\!c}G_{kibj}\,\nabla_{\!h}G_{kjdi}\notag\\
&\quad{}-\frac{320}{9}\,R_{dacb}\,G_{feag}\,G_{khji}\,\nabla_{\!i}G_{bkjh}\,\nabla_{\!d}G_{fegc}\,.\notag
\end{align}
}%

The sixty-nine terms of the class $(0,5,3)$, each containing $\epsilon$, are
{\setlength{\jot}{4.5pt}%
\begin{align}
\mathcal L_{(0,5,3)}&=\frac{5609}{32}\,\epsilon^{abcdefghijk}\,G_{fmqn}\,G_{pkha}\,\nabla_{\!q}G_{pocg}\,\nabla_{\!n}G_{ojbl}\,\nabla_{\!e}G_{dmli}\label{eq:W5-L053}\\
&\quad{}+\frac{3}{8}\,\epsilon^{abcdefghijk}\,G_{nmdl}\,G_{nqac}\,\nabla_{\!o}G_{pbgm}\,\nabla_{\!i}G_{okhe}\,\nabla_{\!p}G_{qlfj}\notag\\
&\quad{}-\frac{3691}{24}\,\epsilon^{abcdefghijk}\,G_{omnk}\,G_{pgaq}\,\nabla_{\!q}G_{ldmj}\,\nabla_{\!f}G_{eblo}\,\nabla_{\!p}G_{inch}\notag\\
&\quad{}-\frac{16257}{128}\,\epsilon^{abcdefghijk}\,G_{qgma}\,G_{hnlb}\,\nabla_{\!l}G_{cmfq}\,\nabla_{\!n}G_{kope}\,\nabla_{\!i}G_{dojp}\notag\\
&\quad{}-\frac{271}{32}\,\epsilon^{abcdefghijk}\,G_{lhao}\,G_{knbm}\,\nabla_{\!i}G_{dlqe}\,\nabla_{\!m}G_{fgpq}\,\nabla_{\!p}G_{ojcn}\notag\\
&\quad{}+\frac{4887}{32}\,\epsilon^{abcdefghijk}\,G_{copa}\,G_{npqf}\,\nabla_{\!g}G_{bmoh}\,\nabla_{\!q}G_{milj}\,\nabla_{\!d}G_{knel}\notag\\
&\quad{}+20\,\epsilon^{abcdefghijk}\,G_{mjop}\,G_{lnid}\,\nabla_{\!l}G_{qgfe}\,\nabla_{\!n}G_{okhm}\,\nabla_{\!a}G_{pqcb}\notag\\
&\quad{}-30\,\epsilon^{abcdefghijk}\,G_{aqoi}\,G_{gcel}\,\nabla_{\!p}G_{fnoj}\,\nabla_{\!n}G_{klpm}\,\nabla_{\!b}G_{qmdh}\notag\\
&\quad{}+\frac{12543}{32}\,\epsilon^{abcdefghijk}\,G_{goel}\,G_{cqdj}\,\nabla_{\!o}G_{nmpi}\,\nabla_{\!b}G_{palk}\,\nabla_{\!m}G_{fqhn}\notag\\
&\quad{}-\frac{9217}{96}\,\epsilon^{abcdefghijk}\,G_{aocp}\,G_{qimh}\,\nabla_{\!o}G_{kdgn}\,\nabla_{\!q}G_{lenj}\,\nabla_{\!p}G_{lbfm}\notag\\
&\quad{}+\frac{3241}{8}\,\epsilon^{abcdefghijk}\,G_{badp}\,G_{qfni}\,\nabla_{\!n}G_{eolm}\,\nabla_{\!m}G_{pqhg}\,\nabla_{\!j}G_{okcl}\notag\\
&\quad{}-\frac{527}{6}\,\epsilon^{abcdefghijk}\,G_{dnop}\,G_{hlma}\,\nabla_{\!p}G_{ikoq}\,\nabla_{\!m}G_{bgqf}\,\nabla_{\!j}G_{elnc}\notag\\
&\quad{}-\frac{13441}{96}\,\epsilon^{abcdefghijk}\,G_{qogp}\,G_{bmnh}\,\nabla_{\!m}G_{ildc}\,\nabla_{\!a}G_{qfep}\,\nabla_{\!n}G_{lokj}\notag\\
&\quad{}+\frac{425}{2}\,\epsilon^{abcdefghijk}\,G_{cmok}\,G_{qgpn}\,\nabla_{\!n}G_{hdep}\,\nabla_{\!j}G_{blmi}\,\nabla_{\!q}G_{lafo}\notag\\
&\quad{}-\frac{5881}{32}\,\epsilon^{abcdefghijk}\,G_{geoj}\,G_{oldm}\,\nabla_{\!m}G_{nqpf}\,\nabla_{\!a}G_{lhkn}\,\nabla_{\!c}G_{bpiq}\notag\\
&\quad{}+\frac{5627}{32}\,\epsilon^{abcdefghijk}\,G_{nlji}\,G_{mdeq}\,\nabla_{\!q}G_{fpno}\,\nabla_{\!m}G_{abko}\,\nabla_{\!h}G_{gcpl}\notag\\
&\quad{}+\frac{575}{96}\,\epsilon^{abcdefghijk}\,G_{bjdn}\,G_{amqk}\,\nabla_{\!i}G_{fglo}\,\nabla_{\!m}G_{phlo}\,\nabla_{\!q}G_{pecn}\notag\\
&\quad{}-\frac{14381}{48}\,\epsilon^{abcdefghijk}\,G_{bdoj}\,G_{makl}\,\nabla_{\!m}G_{fpqe}\,\nabla_{\!p}G_{ilon}\,\nabla_{\!h}G_{qngc}\notag\\
&\quad{}+\frac{1241}{6}\,\epsilon^{abcdefghijk}\,G_{pfdj}\,G_{anlk}\,\nabla_{\!q}G_{gmio}\,\nabla_{\!b}G_{leoc}\,\nabla_{\!m}G_{hpqn}\notag\\
&\quad{}+\frac{59}{3}\,\epsilon^{abcdefghijk}\,G_{ldjn}\,G_{pcfo}\,\nabla_{\!l}G_{geim}\,\nabla_{\!b}G_{aqmo}\,\nabla_{\!n}G_{pqhk}\notag\\
&\quad{}+\frac{1}{6}\,\epsilon^{abcdefghijk}\,G_{domj}\,G_{liqn}\,\nabla_{\!m}G_{pneh}\,\nabla_{\!f}G_{bkoa}\,\nabla_{\!l}G_{cqgp}\notag\\
&\quad{}+\frac{14635}{96}\,\epsilon^{abcdefghijk}\,G_{dnlm}\,G_{hoil}\,\nabla_{\!m}G_{fqkc}\,\nabla_{\!o}G_{apeq}\,\nabla_{\!g}G_{jbnp}\notag\\
&\quad{}+\frac{1253}{6}\,\epsilon^{abcdefghijk}\,G_{clmp}\,G_{glfi}\,\nabla_{\!q}G_{hjom}\,\nabla_{\!d}G_{aonb}\,\nabla_{\!p}G_{kenq}\notag\\
&\quad{}+\epsilon^{abcdefghijk}\,G_{mcil}\,G_{qgdk}\,\nabla_{\!n}G_{loma}\,\nabla_{\!o}G_{pqfn}\,\nabla_{\!h}G_{pbej}\notag\\
&\quad{}-\frac{217}{36}\,\epsilon^{abcdefghijk}\,G_{dblj}\,G_{ngpq}\,\nabla_{\!f}G_{poim}\,\nabla_{\!n}G_{kalh}\,\nabla_{\!o}G_{mcqe}\notag\\
&\quad{}+\frac{1439}{12}\,\epsilon^{abcdefghijk}\,G_{mnal}\,G_{poqc}\,\nabla_{\!j}G_{oepf}\,\nabla_{\!q}G_{kdhm}\,\nabla_{\!n}G_{ligb}\notag\\
&\quad{}+\frac{9371}{144}\,\epsilon^{abcdefghijk}\,G_{kcfn}\,G_{mgqh}\,\nabla_{\!o}G_{ipbe}\,\nabla_{\!m}G_{alon}\,\nabla_{\!q}G_{djpl}\notag\\
&\quad{}+\frac{277}{8}\,\epsilon^{abcdefghijk}\,G_{mlnd}\,G_{jghl}\,\nabla_{\!p}G_{koqc}\,\nabla_{\!o}G_{mibp}\,\nabla_{\!q}G_{fnae}\notag\\
&\quad{}+\frac{1}{6}\,\epsilon^{abcdefghijk}\,G_{eqmg}\,G_{ponf}\,\nabla_{\!o}G_{ajbl}\,\nabla_{\!i}G_{kcqh}\,\nabla_{\!n}G_{dlmp}\notag\\
&\quad{}-\frac{757}{12}\,\epsilon^{abcdefghijk}\,G_{gopl}\,G_{lhnm}\,\nabla_{\!i}G_{odfp}\,\nabla_{\!b}G_{jeqa}\,\nabla_{\!m}G_{qcnk}\notag\\
&\quad{}-\frac{311}{12}\,\epsilon^{abcdefghijk}\,G_{olqc}\,G_{jqoh}\,\nabla_{\!i}G_{mgfp}\,\nabla_{\!k}G_{bnmp}\,\nabla_{\!n}G_{dale}\notag\\
&\quad{}+\frac{331}{4}\,\epsilon^{abcdefghijk}\,G_{ipnq}\,G_{oame}\,\nabla_{\!k}G_{njlh}\,\nabla_{\!m}G_{ldfq}\,\nabla_{\!c}G_{bpog}\notag\\
&\quad{}-\frac{179}{6}\,\epsilon^{abcdefghijk}\,G_{onkp}\,G_{qemo}\,\nabla_{\!f}G_{blda}\,\nabla_{\!m}G_{njil}\,\nabla_{\!c}G_{pgqh}\notag\\
&\quad{}+\frac{44}{3}\,\epsilon^{abcdefghijk}\,G_{pbdo}\,G_{jimn}\,\nabla_{\!o}G_{gqcl}\,\nabla_{\!k}G_{faqe}\,\nabla_{\!m}G_{lnph}\notag\\
&\quad{}+\frac{7}{6}\,\epsilon^{abcdefghijk}\,G_{ojlm}\,G_{paoc}\,\nabla_{\!n}G_{blep}\,\nabla_{\!d}G_{qnih}\,\nabla_{\!q}G_{gkfm}\notag\\
&\quad{}+\frac{3}{4}\,\epsilon^{abcdefghijk}\,G_{jlop}\,G_{bcan}\,\nabla_{\!o}G_{giqf}\,\nabla_{\!p}G_{mhld}\,\nabla_{\!n}G_{eqmk}\notag\\
&\quad{}-\frac{20}{3}\,\epsilon^{abcdefghijk}\,G_{fgcl}\,G_{ejao}\,\nabla_{\!p}G_{qkbn}\,\nabla_{\!d}G_{miol}\,\nabla_{\!n}G_{pqhm}\notag\\
&\quad{}-\frac{257}{24}\,\epsilon^{abcdefghijk}\,G_{pfml}\,G_{ojpk}\,\nabla_{\!c}G_{binq}\,\nabla_{\!l}G_{qonh}\,\nabla_{\!g}G_{maed}\notag\\
&\quad{}-\frac{7}{18}\,\epsilon^{abcdefghijk}\,G_{hbfm}\,G_{ailj}\,\nabla_{\!m}G_{okdq}\,\nabla_{\!p}G_{eogn}\,\nabla_{\!l}G_{cpqn}\notag\\
&\quad{}-\frac{110}{9}\,\epsilon^{abcdefghijk}\,G_{fpqo}\,G_{mdnl}\,\nabla_{\!e}G_{holm}\,\nabla_{\!k}G_{aqgb}\,\nabla_{\!n}G_{jcip}\notag\\
&\quad{}+\frac{95}{48}\,\epsilon^{abcdefghijk}\,G_{jqim}\,G_{onlp}\,\nabla_{\!p}G_{qbal}\,\nabla_{\!h}G_{cdmf}\,\nabla_{\!k}G_{nego}\notag\\
&\quad{}+\frac{1}{8}\,\epsilon^{abcdefghijk}\,G_{khcg}\,G_{jmoq}\,\nabla_{\!p}G_{nbli}\,\nabla_{\!n}G_{aeoq}\,\nabla_{\!l}G_{pfdm}\notag\\
&\quad{}-\frac{19}{24}\,\epsilon^{abcdefghijk}\,G_{alco}\,G_{ipgb}\,\nabla_{\!q}G_{neph}\,\nabla_{\!m}G_{konf}\,\nabla_{\!d}G_{lqjm}\notag\\
&\quad{}-\frac{200}{9}\,\epsilon^{abcdefghijk}\,G_{mnlp}\,G_{demg}\,\nabla_{\!a}G_{ophq}\,\nabla_{\!o}G_{qlci}\,\nabla_{\!f}G_{kjnb}\notag\\
&\quad{}+\frac{8}{3}\,\epsilon^{abcdefghijk}\,G_{qnkj}\,G_{onpq}\,\nabla_{\!f}G_{mico}\,\nabla_{\!d}G_{laeb}\,\nabla_{\!p}G_{gmlh}\notag\\
&\quad{}+\frac{863}{24}\,\epsilon^{abcdefghijk}\,G_{onpl}\,G_{kdom}\,\nabla_{\!c}G_{mafl}\,\nabla_{\!n}G_{epqh}\,\nabla_{\!b}G_{qjig}\notag\\
&\quad{}+\frac{239}{24}\,\epsilon^{abcdefghijk}\,G_{dopk}\,G_{gnmo}\,\nabla_{\!p}G_{bhqn}\,\nabla_{\!m}G_{lefi}\,\nabla_{\!j}G_{claq}\notag\\
&\quad{}-\frac{11}{36}\,\epsilon^{abcdefghijk}\,G_{paom}\,G_{omlq}\,\nabla_{\!n}G_{kchb}\,\nabla_{\!n}G_{igpj}\,\nabla_{\!e}G_{fqdl}\notag\\
&\quad{}-\frac{33}{4}\,\epsilon^{abcdefghijk}\,G_{qgpo}\,G_{hpok}\,\nabla_{\!n}G_{iclm}\,\nabla_{\!q}G_{emjd}\,\nabla_{\!l}G_{bnfa}\notag\\
&\quad{}-\frac{2}{3}\,\epsilon^{abcdefghijk}\,G_{jmiq}\,G_{npod}\,\nabla_{\!h}G_{eakm}\,\nabla_{\!c}G_{flgq}\,\nabla_{\!n}G_{olpb}\notag\\
&\quad{}-4\,\epsilon^{abcdefghijk}\,G_{ebnj}\,G_{okiq}\,\nabla_{\!a}G_{lcdo}\,\nabla_{\!h}G_{mfpl}\,\nabla_{\!p}G_{qmng}\notag\\
&\quad{}-\frac{44}{9}\,\epsilon^{abcdefghijk}\,G_{oelq}\,G_{aqnm}\,\nabla_{\!i}G_{ljgd}\,\nabla_{\!h}G_{bfcp}\,\nabla_{\!m}G_{opnk}\notag\\
&\quad{}-\frac{19}{24}\,\epsilon^{abcdefghijk}\,G_{bmln}\,G_{gfdh}\,\nabla_{\!j}G_{mckq}\,\nabla_{\!n}G_{oapq}\,\nabla_{\!i}G_{eolp}\notag\\
&\quad{}+\frac{40}{3}\,\epsilon^{abcdefghijk}\,G_{pqmg}\,G_{heoj}\,\nabla_{\!l}G_{incd}\,\nabla_{\!b}G_{okfn}\,\nabla_{\!p}G_{mqla}\notag\\
&\quad{}+\frac{293}{18}\,\epsilon^{abcdefghijk}\,G_{jdhm}\,G_{pcqo}\,\nabla_{\!a}G_{nebk}\,\nabla_{\!i}G_{oqnl}\,\nabla_{\!l}G_{mpgf}\notag\\
&\quad{}-\frac{45}{2}\,\epsilon^{abcdefghijk}\,G_{pomc}\,G_{qdlb}\,\nabla_{\!l}G_{qnfi}\,\nabla_{\!o}G_{aphm}\,\nabla_{\!j}G_{kegn}\notag\\
&\quad{}-\frac{7}{6}\,\epsilon^{abcdefghijk}\,G_{nlho}\,G_{podq}\,\nabla_{\!b}G_{mleq}\,\nabla_{\!c}G_{kjin}\,\nabla_{\!a}G_{gmpf}\notag\\
&\quad{}-\frac{1}{2}\,\epsilon^{abcdefghijk}\,G_{ojgp}\,G_{acfn}\,\nabla_{\!e}G_{kmbq}\,\nabla_{\!o}G_{lmnp}\,\nabla_{\!h}G_{qdil}\notag\\
&\quad{}+\frac{35}{18}\,\epsilon^{abcdefghijk}\,G_{obng}\,G_{ehfl}\,\nabla_{\!l}G_{mqpn}\,\nabla_{\!q}G_{kpod}\,\nabla_{\!j}G_{iamc}\notag\\
&\quad{}-\frac{5}{2}\,\epsilon^{abcdefghijk}\,G_{fmpe}\,G_{nopq}\,\nabla_{\!c}G_{ghiq}\,\nabla_{\!m}G_{lban}\,\nabla_{\!j}G_{lodk}\notag\\
&\quad{}-7\,\epsilon^{abcdefghijk}\,G_{genq}\,G_{ohpm}\,\nabla_{\!f}G_{iblc}\,\nabla_{\!o}G_{dnkm}\,\nabla_{\!j}G_{alpq}\notag\\
&\quad{}+2\,\epsilon^{abcdefghijk}\,G_{admb}\,G_{lnjm}\,\nabla_{\!l}G_{pcoe}\,\nabla_{\!i}G_{pfqh}\,\nabla_{\!g}G_{qkno}\notag\\
&\quad{}-\frac{47}{6}\,\epsilon^{abcdefghijk}\,G_{bmdl}\,G_{pcqo}\,\nabla_{\!k}G_{ejon}\,\nabla_{\!p}G_{mgah}\,\nabla_{\!i}G_{flnq}\notag\\
&\quad{}+\frac{9}{2}\,\epsilon^{abcdefghijk}\,G_{qmlh}\,G_{mfqi}\,\nabla_{\!p}G_{cgoa}\,\nabla_{\!j}G_{knpe}\,\nabla_{\!d}G_{bonl}\notag\\
&\quad{}-\frac{21}{4}\,\epsilon^{abcdefghijk}\,G_{oelf}\,G_{qljn}\,\nabla_{\!d}G_{hkbm}\,\nabla_{\!a}G_{ngpi}\,\nabla_{\!m}G_{coqp}\notag\\
&\quad{}+\frac{10}{3}\,\epsilon^{abcdefghijk}\,G_{ipol}\,G_{moqj}\,\nabla_{\!e}G_{lqdp}\,\nabla_{\!h}G_{anbc}\,\nabla_{\!f}G_{kmgn}\notag\\
&\quad{}+3\,\epsilon^{abcdefghijk}\,G_{fkne}\,G_{ipbm}\,\nabla_{\!g}G_{hnmo}\,\nabla_{\!o}G_{qdlc}\,\nabla_{\!a}G_{lqjp}\notag\\
&\quad{}+19\,\epsilon^{abcdefghijk}\,G_{laep}\,G_{pqio}\,\nabla_{\!b}G_{qmdn}\,\nabla_{\!j}G_{mofg}\,\nabla_{\!c}G_{hkln}\notag\\
&\quad{}+\frac{1}{4}\,\epsilon^{abcdefghijk}\,G_{khag}\,G_{jnli}\,\nabla_{\!b}G_{cmqo}\,\nabla_{\!e}G_{pmdf}\,\nabla_{\!q}G_{plon}\,.\notag
\end{align}
}%

\subsection{Terms with six fields}

The one hundred and eighteen terms of $G_4^4R^2$, the class $(2,4,0)$, are
{\setlength{\jot}{4.5pt}%
\begin{align}
\mathcal L_{(2,4,0)}&=-\frac{7}{6}\,R_{abcd}\,R_{efgh}\,G_{ijkl}\,G_{ijkl}\,G_{cdgh}\,G_{abef}\label{eq:W5-L240}\\
&\quad{}+40\,R_{abcd}\,R_{efgh}\,G_{ijkl}\,G_{gijk}\,G_{cdhl}\,G_{abef}\notag\\
&\quad{}-23\,R_{abcd}\,R_{efgh}\,G_{ijkl}\,G_{ghij}\,G_{cdkl}\,G_{abef}\notag\\
&\quad{}-52\,R_{abcd}\,R_{efgh}\,G_{gijk}\,G_{hijl}\,G_{cdkl}\,G_{abef}\notag\\
&\quad{}-8\,R_{abcd}\,R_{efgh}\,G_{ijkl}\,G_{ghij}\,G_{cdek}\,G_{abfl}\notag\\
&\quad{}-128\,R_{abcd}\,R_{efgh}\,G_{gijk}\,G_{hijl}\,G_{cdel}\,G_{abfk}\notag\\
&\quad{}+384\,R_{abcd}\,R_{efgh}\,G_{gijk}\,G_{eijl}\,G_{cdhl}\,G_{abfk}\notag\\
&\quad{}-96\,R_{abcd}\,R_{efgh}\,G_{gijk}\,G_{eijk}\,G_{cdhl}\,G_{abfl}\notag\\
&\quad{}+272\,R_{abcd}\,R_{efgh}\,G_{gijk}\,G_{ehil}\,G_{cdjl}\,G_{abfk}\notag\\
&\quad{}+216\,R_{abcd}\,R_{efgh}\,G_{gijk}\,G_{ehil}\,G_{cdjk}\,G_{abfl}\notag\\
&\quad{}+864\,R_{abcd}\,R_{efgh}\,G_{gijk}\,G_{ehij}\,G_{cdkl}\,G_{abfl}\notag\\
&\quad{}-39\,R_{abcd}\,R_{efgh}\,G_{ghij}\,G_{efkl}\,G_{cdkl}\,G_{abij}\notag\\
&\quad{}-14\,R_{abcd}\,R_{efgh}\,G_{ghij}\,G_{efkl}\,G_{cdik}\,G_{abjl}\notag\\
&\quad{}+60\,R_{abcd}\,R_{efgh}\,G_{ghij}\,G_{efik}\,G_{cdkl}\,G_{abjl}\notag\\
&\quad{}-\frac{83}{2}\,R_{abcd}\,R_{efgh}\,G_{ghij}\,G_{efij}\,G_{cdkl}\,G_{abkl}\notag\\
&\quad{}+\frac{153}{2}\,R_{abcd}\,R_{efgh}\,G_{ijkl}\,G_{cgij}\,G_{dhkl}\,G_{abef}\notag\\
&\quad{}+456\,R_{abcd}\,R_{efgh}\,G_{gijk}\,G_{cijl}\,G_{dhkl}\,G_{abef}\notag\\
&\quad{}-64\,R_{abcd}\,R_{efgh}\,G_{ijkl}\,G_{cgij}\,G_{dehk}\,G_{abfl}\notag\\
&\quad{}-320\,R_{abcd}\,R_{efgh}\,G_{gijk}\,G_{cijl}\,G_{dehl}\,G_{abfk}\notag\\
&\quad{}+608\,R_{abcd}\,R_{efgh}\,G_{gijk}\,G_{cijl}\,G_{dehk}\,G_{abfl}\notag\\
&\quad{}-192\,R_{abcd}\,R_{efgh}\,G_{gijk}\,G_{cijk}\,G_{dehl}\,G_{abfl}\notag\\
&\quad{}+1280\,R_{abcd}\,R_{efgh}\,G_{gijk}\,G_{chil}\,G_{dejl}\,G_{abfk}\notag\\
&\quad{}+1064\,R_{abcd}\,R_{efgh}\,G_{gijk}\,G_{chil}\,G_{dejk}\,G_{abfl}\notag\\
&\quad{}+312\,R_{abcd}\,R_{efgh}\,G_{gijk}\,G_{chij}\,G_{dekl}\,G_{abfl}\notag\\
&\quad{}-1016\,R_{abcd}\,R_{efgh}\,G_{ghij}\,G_{cikl}\,G_{dekl}\,G_{abfj}\notag\\
&\quad{}+688\,R_{abcd}\,R_{efgh}\,G_{ghij}\,G_{cikl}\,G_{dejk}\,G_{abfl}\notag\\
&\quad{}+584\,R_{abcd}\,R_{efgh}\,G_{ghij}\,G_{cijk}\,G_{dekl}\,G_{abfl}\notag\\
&\quad{}-58\,R_{abcd}\,R_{efgh}\,G_{ghij}\,G_{cekl}\,G_{dfkl}\,G_{abij}\notag\\
&\quad{}-464\,R_{abcd}\,R_{efgh}\,G_{ghij}\,G_{cekl}\,G_{dfik}\,G_{abjl}\notag\\
&\quad{}+245\,R_{abcd}\,R_{efgh}\,G_{ghij}\,G_{cekl}\,G_{dfij}\,G_{abkl}\notag\\
&\quad{}+254\,R_{abcd}\,R_{efgh}\,G_{ghij}\,G_{ceik}\,G_{dfjl}\,G_{abkl}\notag\\
&\quad{}-214\,R_{abcd}\,R_{efcg}\,G_{hijk}\,G_{ghil}\,G_{djkl}\,G_{abef}\notag\\
&\quad{}-\frac{128}{3}\,R_{abcd}\,R_{efcg}\,G_{hijk}\,G_{hijl}\,G_{degl}\,G_{abfk}\notag\\
&\quad{}-4\,R_{abcd}\,R_{efcg}\,G_{hijk}\,G_{hijk}\,G_{degl}\,G_{abfl}\notag\\
&\quad{}+320\,R_{abcd}\,R_{efcg}\,G_{hijk}\,G_{ghil}\,G_{dejl}\,G_{abfk}\notag\\
&\quad{}+12\,R_{abcd}\,R_{efcg}\,G_{hijk}\,G_{ghil}\,G_{dejk}\,G_{abfl}\notag\\
&\quad{}+40\,R_{abcd}\,R_{efcg}\,G_{hijk}\,G_{ghij}\,G_{dekl}\,G_{abfl}\notag\\
&\quad{}+324\,R_{abcd}\,R_{efcg}\,G_{hijk}\,G_{ghil}\,G_{defl}\,G_{abjk}\notag\\
&\quad{}-104\,R_{abcd}\,R_{efcg}\,G_{hijk}\,G_{ghil}\,G_{defj}\,G_{abkl}\notag\\
&\quad{}+96\,R_{abcd}\,R_{efcg}\,G_{hijk}\,G_{ghij}\,G_{defl}\,G_{abkl}\notag\\
&\quad{}-112\,R_{abcd}\,R_{efcg}\,G_{hijk}\,G_{ehil}\,G_{dgjl}\,G_{abfk}\notag\\
&\quad{}-84\,R_{abcd}\,R_{efcg}\,G_{hijk}\,G_{ehil}\,G_{dgjk}\,G_{abfl}\notag\\
&\quad{}-\frac{152}{3}\,R_{abcd}\,R_{efcg}\,G_{hijk}\,G_{ehij}\,G_{dgkl}\,G_{abfl}\notag\\
&\quad{}-512\,R_{abcd}\,R_{efcg}\,G_{ghij}\,G_{ehkl}\,G_{dikl}\,G_{abfj}\notag\\
&\quad{}-128\,R_{abcd}\,R_{efcg}\,G_{ghij}\,G_{ehkl}\,G_{dijk}\,G_{abfl}\notag\\
&\quad{}+224\,R_{abcd}\,R_{efcg}\,G_{ghij}\,G_{ehik}\,G_{djkl}\,G_{abfl}\notag\\
&\quad{}+32\,R_{abcd}\,R_{efcg}\,G_{hijk}\,G_{eghl}\,G_{dfil}\,G_{abjk}\notag\\
&\quad{}+288\,R_{abcd}\,R_{efcg}\,G_{hijk}\,G_{eghl}\,G_{dfij}\,G_{abkl}\notag\\
&\quad{}-64\,R_{abcd}\,R_{efcg}\,G_{ghij}\,G_{ehkl}\,G_{dfkl}\,G_{abij}\notag\\
&\quad{}-160\,R_{abcd}\,R_{efcg}\,G_{ghij}\,G_{ehkl}\,G_{dfik}\,G_{abjl}\notag\\
&\quad{}-548\,R_{abcd}\,R_{efcg}\,G_{ghij}\,G_{ehkl}\,G_{dfij}\,G_{abkl}\notag\\
&\quad{}+192\,R_{abcd}\,R_{efcg}\,G_{ghij}\,G_{ehik}\,G_{dfkl}\,G_{abjl}\notag\\
&\quad{}+808\,R_{abcd}\,R_{efcg}\,G_{ghij}\,G_{ehik}\,G_{dfjl}\,G_{abkl}\notag\\
&\quad{}-\frac{548}{3}\,R_{abcd}\,R_{efcg}\,G_{ghij}\,G_{ehij}\,G_{dfkl}\,G_{abkl}\notag\\
&\quad{}-194\,R_{abcd}\,R_{efcg}\,G_{ghij}\,G_{efkl}\,G_{dhkl}\,G_{abij}\notag\\
&\quad{}-120\,R_{abcd}\,R_{efcg}\,G_{ghij}\,G_{efkl}\,G_{dhik}\,G_{abjl}\notag\\
&\quad{}+\frac{200}{3}\,R_{abcd}\,R_{efcg}\,G_{ghij}\,G_{efkl}\,G_{dhij}\,G_{abkl}\notag\\
&\quad{}+176\,R_{abcd}\,R_{efcg}\,G_{ghij}\,G_{efhk}\,G_{dikl}\,G_{abjl}\notag\\
&\quad{}+344\,R_{abcd}\,R_{efcg}\,G_{ghij}\,G_{efhk}\,G_{dijl}\,G_{abkl}\notag\\
&\quad{}+194\,R_{abcd}\,R_{efcg}\,G_{ghij}\,G_{efhi}\,G_{djkl}\,G_{abkl}\notag\\
&\quad{}-124\,R_{abcd}\,R_{efcd}\,G_{ghij}\,G_{ghkl}\,G_{eikl}\,G_{abfj}\notag\\
&\quad{}+\frac{21}{2}\,R_{abcd}\,R_{efcd}\,G_{ghij}\,G_{ghkl}\,G_{efkl}\,G_{abij}\notag\\
&\quad{}+2\,R_{abcd}\,R_{efcd}\,G_{ghij}\,G_{ghkl}\,G_{efik}\,G_{abjl}\notag\\
&\quad{}+\frac{38}{3}\,R_{abcd}\,R_{efcd}\,G_{ghij}\,G_{ghik}\,G_{efkl}\,G_{abjl}\notag\\
&\quad{}-\frac{3}{4}\,R_{abcd}\,R_{efcd}\,G_{ghij}\,G_{ghij}\,G_{efkl}\,G_{abkl}\notag\\
&\quad{}-32\,R_{abcd}\,R_{efcd}\,G_{ghij}\,G_{egkl}\,G_{fhkl}\,G_{abij}\notag\\
&\quad{}+264\,R_{abcd}\,R_{efcd}\,G_{ghij}\,G_{egkl}\,G_{fhik}\,G_{abjl}\notag\\
&\quad{}+\frac{64}{3}\,R_{abcd}\,R_{efcd}\,G_{ghij}\,G_{egkl}\,G_{fhij}\,G_{abkl}\notag\\
&\quad{}+142\,R_{abcd}\,R_{efcd}\,G_{ghij}\,G_{eghk}\,G_{fijl}\,G_{abkl}\notag\\
&\quad{}-158\,R_{abcd}\,R_{efgh}\,G_{cgij}\,G_{dhkl}\,G_{aekl}\,G_{bfij}\notag\\
&\quad{}-644\,R_{abcd}\,R_{efgh}\,G_{cgij}\,G_{dhkl}\,G_{aeik}\,G_{bfjl}\notag\\
&\quad{}+336\,R_{abcd}\,R_{efgh}\,G_{cgij}\,G_{dhik}\,G_{aekl}\,G_{bfjl}\notag\\
&\quad{}+10\,R_{abcd}\,R_{efgh}\,G_{cgij}\,G_{dhij}\,G_{aekl}\,G_{bfkl}\notag\\
&\quad{}-248\,R_{abcd}\,R_{efcg}\,G_{ghij}\,G_{dhkl}\,G_{aekl}\,G_{bfij}\notag\\
&\quad{}+896\,R_{abcd}\,R_{efcg}\,G_{ghij}\,G_{dhkl}\,G_{aeik}\,G_{bfjl}\notag\\
&\quad{}+1248\,R_{abcd}\,R_{efcg}\,G_{ghij}\,G_{dhik}\,G_{aekl}\,G_{bfjl}\notag\\
&\quad{}+\frac{148}{3}\,R_{abcd}\,R_{efcg}\,G_{ghij}\,G_{dhij}\,G_{aekl}\,G_{bfkl}\notag\\
&\quad{}+448\,R_{abcd}\,R_{efcg}\,G_{hijk}\,G_{dehl}\,G_{agil}\,G_{bfjk}\notag\\
&\quad{}+664\,R_{abcd}\,R_{efcg}\,G_{ghij}\,G_{dekl}\,G_{ahkl}\,G_{bfij}\notag\\
&\quad{}-1680\,R_{abcd}\,R_{efcg}\,G_{ghij}\,G_{dekl}\,G_{ahik}\,G_{bfjl}\notag\\
&\quad{}-168\,R_{abcd}\,R_{efcg}\,G_{ehij}\,G_{dgkl}\,G_{ahkl}\,G_{bfij}\notag\\
&\quad{}+368\,R_{abcd}\,R_{efcg}\,G_{ehij}\,G_{dgkl}\,G_{ahik}\,G_{bfjl}\notag\\
&\quad{}-\frac{488}{3}\,R_{abcd}\,R_{efcg}\,G_{ehij}\,G_{dgkl}\,G_{ahij}\,G_{bfkl}\notag\\
&\quad{}+1248\,R_{abcd}\,R_{efcg}\,G_{ehij}\,G_{dghk}\,G_{aikl}\,G_{bfjl}\notag\\
&\quad{}-27\,R_{abcd}\,R_{efcd}\,G_{ghij}\,G_{ghkl}\,G_{aekl}\,G_{bfij}\notag\\
&\quad{}+108\,R_{abcd}\,R_{efcd}\,G_{ghij}\,G_{ghkl}\,G_{aeik}\,G_{bfjl}\notag\\
&\quad{}-60\,R_{abcd}\,R_{efcd}\,G_{ghij}\,G_{ghik}\,G_{aekl}\,G_{bfjl}\notag\\
&\quad{}+\frac{13}{6}\,R_{abcd}\,R_{efcd}\,G_{ghij}\,G_{ghij}\,G_{aekl}\,G_{bfkl}\notag\\
&\quad{}-120\,R_{abcd}\,R_{efcd}\,G_{ghij}\,G_{egkl}\,G_{ahkl}\,G_{bfij}\notag\\
&\quad{}-80\,R_{abcd}\,R_{efcd}\,G_{ghij}\,G_{egkl}\,G_{ahik}\,G_{bfjl}\notag\\
&\quad{}-16\,R_{abcd}\,R_{efcd}\,G_{ghij}\,G_{egkl}\,G_{ahij}\,G_{bfkl}\notag\\
&\quad{}-196\,R_{abcd}\,R_{efcd}\,G_{ghij}\,G_{eghk}\,G_{aijl}\,G_{bfkl}\notag\\
&\quad{}+\frac{20}{9}\,R_{abcd}\,R_{efcd}\,G_{eghi}\,G_{fjkl}\,G_{ajkl}\,G_{bghi}\notag\\
&\quad{}-102\,R_{abcd}\,R_{efcd}\,G_{eghi}\,G_{fjkl}\,G_{agjk}\,G_{bhil}\notag\\
&\quad{}-14\,R_{abcd}\,R_{efcd}\,G_{eghi}\,G_{fgjk}\,G_{ajkl}\,G_{bhil}\notag\\
&\quad{}-122\,R_{abcd}\,R_{efcd}\,G_{eghi}\,G_{fghj}\,G_{ajkl}\,G_{bikl}\notag\\
&\quad{}-108\,R_{abcd}\,R_{ceaf}\,G_{ghij}\,G_{ghkl}\,G_{dfkl}\,G_{beij}\notag\\
&\quad{}+16\,R_{abcd}\,R_{ceaf}\,G_{ghij}\,G_{ghkl}\,G_{dfik}\,G_{bejl}\notag\\
&\quad{}+\frac{64}{3}\,R_{abcd}\,R_{ceaf}\,G_{ghij}\,G_{ghik}\,G_{dfkl}\,G_{bejl}\notag\\
&\quad{}-\frac{22}{3}\,R_{abcd}\,R_{ceaf}\,G_{ghij}\,G_{ghij}\,G_{dfkl}\,G_{bekl}\notag\\
&\quad{}+16\,R_{abcd}\,R_{ceaf}\,G_{ghij}\,G_{fgkl}\,G_{dhkl}\,G_{beij}\notag\\
&\quad{}-576\,R_{abcd}\,R_{ceaf}\,G_{ghij}\,G_{fgkl}\,G_{dhik}\,G_{bejl}\notag\\
&\quad{}-\frac{32}{3}\,R_{abcd}\,R_{ceaf}\,G_{ghij}\,G_{fgkl}\,G_{dhij}\,G_{bekl}\notag\\
&\quad{}+400\,R_{abcd}\,R_{ceaf}\,G_{ghij}\,G_{fghk}\,G_{dijl}\,G_{bekl}\notag\\
&\quad{}-\frac{40}{9}\,R_{abcd}\,R_{ceaf}\,G_{fghi}\,G_{ejkl}\,G_{djkl}\,G_{bghi}\notag\\
&\quad{}-32\,R_{abcd}\,R_{ceaf}\,G_{fghi}\,G_{ejkl}\,G_{dgjk}\,G_{bhil}\notag\\
&\quad{}+144\,R_{abcd}\,R_{ceaf}\,G_{fghi}\,G_{egjk}\,G_{djkl}\,G_{bhil}\notag\\
&\quad{}+32\,R_{abcd}\,R_{ceaf}\,G_{fghi}\,G_{egjk}\,G_{dhjl}\,G_{bikl}\notag\\
&\quad{}-112\,R_{abcd}\,R_{ceaf}\,G_{fghi}\,G_{eghj}\,G_{djkl}\,G_{bikl}\notag\\
&\quad{}+\frac{40}{9}\,R_{abcd}\,R_{ceaf}\,G_{fghi}\,G_{eghi}\,G_{djkl}\,G_{bjkl}\notag\\
&\quad{}+\frac{16}{9}\,R_{abcd}\,R_{cead}\,G_{fghi}\,G_{fjkl}\,G_{ejkl}\,G_{bghi}\notag\\
&\quad{}-16\,R_{abcd}\,R_{cead}\,G_{fghi}\,G_{fjkl}\,G_{egjk}\,G_{bhil}\notag\\
&\quad{}-256\,R_{abcd}\,R_{cead}\,G_{fghi}\,G_{fgjk}\,G_{ehjl}\,G_{bikl}\notag\\
&\quad{}+\frac{160}{3}\,R_{abcd}\,R_{cead}\,G_{fghi}\,G_{fghj}\,G_{ejkl}\,G_{bikl}\notag\\
&\quad{}-\frac{44}{9}\,R_{abcd}\,R_{cead}\,G_{fghi}\,G_{fghi}\,G_{ejkl}\,G_{bjkl}\notag\\
&\quad{}+\frac{3}{32}\,R_{abcd}\,R_{cdab}\,G_{efgh}\,G_{ijkl}\,G_{ijkl}\,G_{efgh}\notag\\
&\quad{}-\frac{1}{9}\,R_{abcd}\,R_{cdab}\,G_{efgh}\,G_{ijkl}\,G_{eijk}\,G_{fghl}\notag\\
&\quad{}+\frac{1}{2}\,R_{abcd}\,R_{cdab}\,G_{efgh}\,G_{eijk}\,G_{fijl}\,G_{ghkl}\,.\notag
\end{align}
}%

The two hundred and thirty-seven terms of the class $(1,5,1)$, each containing $\epsilon$, are
{\setlength{\jot}{4.5pt}%

}%

The three hundred and forty-six terms of the class $(0,6,2)$ are
{\setlength{\jot}{4.5pt}%
%
}%

\subsection{Terms with seven fields}

The one hundred and seventy-two terms of $G_4^6R$, the class $(1,6,0)$, are
{\setlength{\jot}{4.5pt}%
\begin{align}
\mathcal L_{(1,6,0)}&=-\frac{11011507489}{960}\,R_{abcd}\,G_{aefg}\,G_{bhij}\,G_{cekl}\,G_{dhmn}\,G_{fikm}\,G_{gjln}\label{eq:W5-L160}\\
&\quad{}-\frac{11128242721}{1440}\,R_{abcd}\,G_{aefg}\,G_{bhij}\,G_{cekl}\,G_{dhmn}\,G_{fgmn}\,G_{ijkl}\notag\\
&\quad{}+\frac{122592307519}{5760}\,R_{abcd}\,G_{aefg}\,G_{bhij}\,G_{cekl}\,G_{dhmn}\,G_{fgkm}\,G_{ijln}\notag\\
&\quad{}-\frac{15331680337}{5760}\,R_{abcd}\,G_{aefg}\,G_{bhij}\,G_{cekl}\,G_{dhmn}\,G_{fgkl}\,G_{ijmn}\notag\\
&\quad{}+\frac{3588118441}{576}\,R_{abcd}\,G_{aefg}\,G_{bhij}\,G_{cekl}\,G_{dhmn}\,G_{fgim}\,G_{jkln}\notag\\
&\quad{}-\frac{5415554063}{1440}\,R_{abcd}\,G_{aefg}\,G_{bhij}\,G_{cekl}\,G_{dhmn}\,G_{fgik}\,G_{jlmn}\notag\\
&\quad{}+\frac{79066572571}{11520}\,R_{abcd}\,G_{aefg}\,G_{bhij}\,G_{cekl}\,G_{dhmn}\,G_{fgij}\,G_{klmn}\notag\\
&\quad{}-\frac{1381324433}{720}\,R_{abcd}\,G_{aefg}\,G_{bhij}\,G_{cekl}\,G_{dfmn}\,G_{gklm}\,G_{hijn}\notag\\
&\quad{}+\frac{9062978201}{320}\,R_{abcd}\,G_{aefg}\,G_{bhij}\,G_{cekl}\,G_{dfmn}\,G_{ghkm}\,G_{ijln}\notag\\
&\quad{}-\frac{97120098733}{5760}\,R_{abcd}\,G_{aefg}\,G_{bhij}\,G_{cekl}\,G_{dfmn}\,G_{ghkl}\,G_{ijmn}\notag\\
&\quad{}+\frac{17239091393}{1440}\,R_{abcd}\,G_{aefg}\,G_{bhij}\,G_{cekl}\,G_{dfmn}\,G_{ghik}\,G_{jlmn}\notag\\
&\quad{}-\frac{122679065}{1152}\,R_{abcd}\,G_{aefg}\,G_{bhij}\,G_{cekl}\,G_{dfmn}\,G_{ghij}\,G_{klmn}\notag\\
&\quad{}-\frac{193542036281}{5760}\,R_{abcd}\,G_{aefg}\,G_{bhij}\,G_{cehk}\,G_{dflm}\,G_{glmn}\,G_{ijkn}\notag\\
&\quad{}-\frac{10391076391}{288}\,R_{abcd}\,G_{aefg}\,G_{bhij}\,G_{cehk}\,G_{dflm}\,G_{giln}\,G_{jkmn}\notag\\
&\quad{}-\frac{2126083619}{240}\,R_{abcd}\,G_{aefg}\,G_{bhij}\,G_{cehk}\,G_{dflm}\,G_{gikn}\,G_{jlmn}\notag\\
&\quad{}-\frac{73603334291}{5760}\,R_{abcd}\,G_{aefg}\,G_{bhij}\,G_{cehk}\,G_{dflm}\,G_{gijn}\,G_{klmn}\notag\\
&\quad{}-\frac{1941176351}{320}\,R_{abcd}\,G_{aefg}\,G_{bhij}\,G_{cehk}\,G_{dfil}\,G_{gkmn}\,G_{jlmn}\notag\\
&\quad{}+\frac{4975580813}{640}\,R_{abcd}\,G_{aefg}\,G_{bhij}\,G_{cehk}\,G_{dfil}\,G_{gjmn}\,G_{klmn}\notag\\
&\quad{}+\frac{15918014569}{34560}\,R_{abcd}\,G_{aefg}\,G_{bhij}\,G_{cefk}\,G_{dlmn}\,G_{glmn}\,G_{hijk}\notag\\
&\quad{}-\frac{64683440423}{2304}\,R_{abcd}\,G_{aefg}\,G_{bhij}\,G_{cefk}\,G_{dlmn}\,G_{ghlm}\,G_{ijkn}\notag\\
&\quad{}-\frac{7642071013}{640}\,R_{abcd}\,G_{aefg}\,G_{bhij}\,G_{cefk}\,G_{dlmn}\,G_{ghkl}\,G_{ijmn}\notag\\
&\quad{}-\frac{316974544487}{11520}\,R_{abcd}\,G_{aefg}\,G_{bhij}\,G_{cefk}\,G_{dlmn}\,G_{ghil}\,G_{jkmn}\notag\\
&\quad{}+\frac{681950083}{1920}\,R_{abcd}\,G_{aefg}\,G_{bhij}\,G_{cefk}\,G_{dlmn}\,G_{ghik}\,G_{jlmn}\notag\\
&\quad{}+\frac{3943567499}{11520}\,R_{abcd}\,G_{aefg}\,G_{bhij}\,G_{cefk}\,G_{dlmn}\,G_{ghij}\,G_{klmn}\notag\\
&\quad{}+\frac{185398265699}{5760}\,R_{abcd}\,G_{aefg}\,G_{bhij}\,G_{cefk}\,G_{dhlm}\,G_{glmn}\,G_{ijkn}\notag\\
&\quad{}-\frac{229146799}{360}\,R_{abcd}\,G_{aefg}\,G_{bhij}\,G_{cefk}\,G_{dhlm}\,G_{giln}\,G_{jkmn}\notag\\
&\quad{}+\frac{18958681183}{480}\,R_{abcd}\,G_{aefg}\,G_{bhij}\,G_{cefk}\,G_{dhlm}\,G_{gikn}\,G_{jlmn}\notag\\
&\quad{}-\frac{34000920143}{1152}\,R_{abcd}\,G_{aefg}\,G_{bhij}\,G_{cefk}\,G_{dhlm}\,G_{gijn}\,G_{klmn}\notag\\
&\quad{}+\frac{61202797523}{3840}\,R_{abcd}\,G_{aefg}\,G_{bhij}\,G_{cefk}\,G_{dhil}\,G_{glmn}\,G_{jkmn}\notag\\
&\quad{}-\frac{23141968399}{3840}\,R_{abcd}\,G_{aefg}\,G_{bhij}\,G_{cefk}\,G_{dhil}\,G_{gkmn}\,G_{jlmn}\notag\\
&\quad{}+\frac{56335340837}{3840}\,R_{abcd}\,G_{aefg}\,G_{bhij}\,G_{cefk}\,G_{dhil}\,G_{gjmn}\,G_{klmn}\notag\\
&\quad{}-\frac{54324325423}{1440}\,R_{abcd}\,G_{aefg}\,G_{bhij}\,G_{cefk}\,G_{dglm}\,G_{hiln}\,G_{jkmn}\notag\\
&\quad{}-\frac{25090121591}{720}\,R_{abcd}\,G_{aefg}\,G_{bhij}\,G_{cefk}\,G_{dglm}\,G_{hikn}\,G_{jlmn}\notag\\
&\quad{}-\frac{1817023777}{1440}\,R_{abcd}\,G_{aefg}\,G_{bhij}\,G_{cefk}\,G_{dglm}\,G_{hijn}\,G_{klmn}\notag\\
&\quad{}-\frac{83787822473}{2880}\,R_{abcd}\,G_{aefg}\,G_{bhij}\,G_{cefk}\,G_{dghl}\,G_{ikmn}\,G_{jlmn}\notag\\
&\quad{}+\frac{95755787831}{5760}\,R_{abcd}\,G_{aefg}\,G_{bhij}\,G_{cefk}\,G_{dghl}\,G_{ijmn}\,G_{klmn}\notag\\
&\quad{}+\frac{8132402077}{2880}\,R_{abcd}\,G_{aefg}\,G_{bhij}\,G_{cefk}\,G_{dghi}\,G_{jlmn}\,G_{klmn}\notag\\
&\quad{}-\frac{26480988167}{5760}\,R_{abcd}\,G_{aefg}\,G_{bhij}\,G_{cefh}\,G_{dgkl}\,G_{ikmn}\,G_{jlmn}\notag\\
&\quad{}+\frac{66705371381}{11520}\,R_{abcd}\,G_{aefg}\,G_{bhij}\,G_{cefh}\,G_{dgkl}\,G_{ijmn}\,G_{klmn}\notag\\
&\quad{}-\frac{14459275471}{2880}\,R_{abcd}\,G_{aefg}\,G_{bhij}\,G_{cefh}\,G_{dgik}\,G_{jlmn}\,G_{klmn}\notag\\
&\quad{}+\frac{738214049}{11520}\,R_{abcd}\,G_{aefg}\,G_{bhij}\,G_{cefh}\,G_{dgij}\,G_{klmn}\,G_{klmn}\notag\\
&\quad{}+\frac{819697039}{4320}\,R_{abcd}\,G_{aefg}\,G_{bhij}\,G_{cefg}\,G_{dklm}\,G_{hikn}\,G_{jlmn}\notag\\
&\quad{}+\frac{26961389}{810}\,R_{abcd}\,G_{aefg}\,G_{bhij}\,G_{cefg}\,G_{dklm}\,G_{hijn}\,G_{klmn}\notag\\
&\quad{}-\frac{38625553}{2160}\,R_{abcd}\,G_{aefg}\,G_{bhij}\,G_{cefg}\,G_{dhkl}\,G_{ikmn}\,G_{jlmn}\notag\\
&\quad{}-\frac{2458367401}{8640}\,R_{abcd}\,G_{aefg}\,G_{bhij}\,G_{cefg}\,G_{dhkl}\,G_{ijmn}\,G_{klmn}\notag\\
&\quad{}+\frac{209091701}{1440}\,R_{abcd}\,G_{aefg}\,G_{bhij}\,G_{cefg}\,G_{dhik}\,G_{jlmn}\,G_{klmn}\notag\\
&\quad{}-\frac{203329223}{34560}\,R_{abcd}\,G_{aefg}\,G_{bhij}\,G_{cefg}\,G_{dhij}\,G_{klmn}\,G_{klmn}\notag\\
&\quad{}+\frac{141589646293}{2880}\,R_{abcd}\,G_{aefg}\,G_{behi}\,G_{cfjk}\,G_{dlmn}\,G_{gjlm}\,G_{hikn}\notag\\
&\quad{}+\frac{77164236533}{2880}\,R_{abcd}\,G_{aefg}\,G_{behi}\,G_{cfjk}\,G_{dlmn}\,G_{gjkl}\,G_{himn}\notag\\
&\quad{}-\frac{199826368837}{5760}\,R_{abcd}\,G_{aefg}\,G_{behi}\,G_{cfjk}\,G_{djlm}\,G_{glmn}\,G_{hikn}\notag\\
&\quad{}-\frac{10241225513}{2880}\,R_{abcd}\,G_{aefg}\,G_{behi}\,G_{cfjk}\,G_{dlmn}\,G_{ghjk}\,G_{ilmn}\notag\\
&\quad{}-\frac{111335321713}{1440}\,R_{abcd}\,G_{aefg}\,G_{behi}\,G_{cfjk}\,G_{djlm}\,G_{ghln}\,G_{ikmn}\notag\\
&\quad{}-\frac{9583350553}{240}\,R_{abcd}\,G_{aefg}\,G_{behi}\,G_{cfjk}\,G_{djlm}\,G_{ghkn}\,G_{ilmn}\notag\\
&\quad{}-\frac{140551625359}{5760}\,R_{abcd}\,G_{aefg}\,G_{behi}\,G_{cfjk}\,G_{djlm}\,G_{ghin}\,G_{klmn}\notag\\
&\quad{}-\frac{9575581609}{480}\,R_{abcd}\,G_{aefg}\,G_{behi}\,G_{cfjk}\,G_{dhjl}\,G_{gkmn}\,G_{ilmn}\notag\\
&\quad{}+\frac{19443350465}{288}\,R_{abcd}\,G_{aefg}\,G_{behi}\,G_{cfhj}\,G_{dklm}\,G_{gjkn}\,G_{ilmn}\notag\\
&\quad{}-\frac{81894299929}{2880}\,R_{abcd}\,G_{aefg}\,G_{behi}\,G_{cfjk}\,G_{dglm}\,G_{hijn}\,G_{klmn}\notag\\
&\quad{}+\frac{5610093227}{720}\,R_{abcd}\,G_{aefg}\,G_{behi}\,G_{cfhj}\,G_{dgkl}\,G_{ikmn}\,G_{jlmn}\notag\\
&\quad{}-\frac{1706333813}{90}\,R_{abcd}\,G_{aefg}\,G_{behi}\,G_{cfhj}\,G_{dgkl}\,G_{ijmn}\,G_{klmn}\notag\\
&\quad{}-\frac{9575608273}{1440}\,R_{abcd}\,G_{aefg}\,G_{behi}\,G_{cfhj}\,G_{dgjk}\,G_{ilmn}\,G_{klmn}\notag\\
&\quad{}+\frac{141617324209}{2880}\,R_{abcd}\,G_{aefg}\,G_{behi}\,G_{cfgj}\,G_{dklm}\,G_{hjkn}\,G_{ilmn}\notag\\
&\quad{}+\frac{84338261941}{5760}\,R_{abcd}\,G_{aefg}\,G_{behi}\,G_{cfgj}\,G_{djkl}\,G_{hkmn}\,G_{ilmn}\notag\\
&\quad{}+\frac{15802612313}{360}\,R_{abcd}\,G_{aefg}\,G_{behi}\,G_{cfgj}\,G_{dklm}\,G_{hikn}\,G_{jlmn}\notag\\
&\quad{}+\frac{242839957}{960}\,R_{abcd}\,G_{aefg}\,G_{behi}\,G_{cfgj}\,G_{dklm}\,G_{hijn}\,G_{klmn}\notag\\
&\quad{}-\frac{115407495163}{11520}\,R_{abcd}\,G_{aefg}\,G_{behi}\,G_{cfgj}\,G_{djkl}\,G_{himn}\,G_{klmn}\notag\\
&\quad{}-\frac{56084496143}{1440}\,R_{abcd}\,G_{aefg}\,G_{behi}\,G_{cfgj}\,G_{dhkl}\,G_{ikmn}\,G_{jlmn}\notag\\
&\quad{}+\frac{19382886551}{720}\,R_{abcd}\,G_{aefg}\,G_{behi}\,G_{cfgj}\,G_{dhkl}\,G_{ijmn}\,G_{klmn}\notag\\
&\quad{}-\frac{9889671193}{2880}\,R_{abcd}\,G_{aefg}\,G_{behi}\,G_{cfgj}\,G_{dhjk}\,G_{ilmn}\,G_{klmn}\notag\\
&\quad{}-\frac{1871645981}{576}\,R_{abcd}\,G_{aefg}\,G_{behi}\,G_{cfgj}\,G_{dhik}\,G_{jlmn}\,G_{klmn}\notag\\
&\quad{}-\frac{26169491}{1920}\,R_{abcd}\,G_{aefg}\,G_{behi}\,G_{cfgj}\,G_{dhij}\,G_{klmn}\,G_{klmn}\notag\\
&\quad{}-\frac{6033037801}{192}\,R_{abcd}\,G_{aefg}\,G_{behi}\,G_{cfgh}\,G_{djkl}\,G_{ijmn}\,G_{klmn}\notag\\
&\quad{}+\frac{406133301}{320}\,R_{abcd}\,G_{acef}\,G_{bghi}\,G_{djkl}\,G_{egmn}\,G_{fjmn}\,G_{hikl}\notag\\
&\quad{}+\frac{9776264957}{2880}\,R_{abcd}\,G_{acef}\,G_{bghi}\,G_{djkl}\,G_{egmn}\,G_{fhmn}\,G_{ijkl}\notag\\
&\quad{}+\frac{11038128517}{480}\,R_{abcd}\,G_{acef}\,G_{bghi}\,G_{djkl}\,G_{egjm}\,G_{fhmn}\,G_{ikln}\notag\\
&\quad{}+\frac{3917527415}{192}\,R_{abcd}\,G_{acef}\,G_{bghi}\,G_{djkl}\,G_{egjm}\,G_{fhkn}\,G_{ilmn}\notag\\
&\quad{}-\frac{2739696829}{240}\,R_{abcd}\,G_{acef}\,G_{bghi}\,G_{djkl}\,G_{eghm}\,G_{fjmn}\,G_{ikln}\notag\\
&\quad{}-\frac{4062628553}{384}\,R_{abcd}\,G_{acef}\,G_{bghi}\,G_{djkl}\,G_{eghm}\,G_{fjkn}\,G_{ilmn}\notag\\
&\quad{}-\frac{961777777}{480}\,R_{abcd}\,G_{acef}\,G_{bghi}\,G_{djkl}\,G_{eghj}\,G_{fkmn}\,G_{ilmn}\notag\\
&\quad{}+\frac{172577009}{240}\,R_{abcd}\,G_{acef}\,G_{bghi}\,G_{djkl}\,G_{eghm}\,G_{fimn}\,G_{jkln}\notag\\
&\quad{}-\frac{10012597151}{240}\,R_{abcd}\,G_{acef}\,G_{bghi}\,G_{djkl}\,G_{eghm}\,G_{fijn}\,G_{klmn}\notag\\
&\quad{}+\frac{2986356699}{160}\,R_{abcd}\,G_{acef}\,G_{bghi}\,G_{djkl}\,G_{eghj}\,G_{fimn}\,G_{klmn}\notag\\
&\quad{}-\frac{3994843807}{1920}\,R_{abcd}\,G_{acef}\,G_{bghi}\,G_{djkl}\,G_{eghi}\,G_{fjmn}\,G_{klmn}\notag\\
&\quad{}-\frac{1218061}{64}\,R_{abcd}\,G_{acef}\,G_{bghi}\,G_{dgjk}\,G_{ehlm}\,G_{flmn}\,G_{ijkn}\notag\\
&\quad{}+\frac{1578755007}{40}\,R_{abcd}\,G_{acef}\,G_{bghi}\,G_{dgjk}\,G_{ehlm}\,G_{fjln}\,G_{ikmn}\notag\\
&\quad{}-\frac{3339119729}{80}\,R_{abcd}\,G_{acef}\,G_{bghi}\,G_{dgjk}\,G_{ehjl}\,G_{fimn}\,G_{klmn}\notag\\
&\quad{}-\frac{3934812153}{320}\,R_{abcd}\,G_{acef}\,G_{bghi}\,G_{dgjk}\,G_{ehil}\,G_{flmn}\,G_{jkmn}\notag\\
&\quad{}-\frac{304328065}{32}\,R_{abcd}\,G_{acef}\,G_{bghi}\,G_{dgjk}\,G_{ehil}\,G_{fjmn}\,G_{klmn}\notag\\
&\quad{}-\frac{3168569907}{320}\,R_{abcd}\,G_{acef}\,G_{bghi}\,G_{dgjk}\,G_{ehij}\,G_{flmn}\,G_{klmn}\notag\\
&\quad{}-\frac{674474797}{128}\,R_{abcd}\,G_{acef}\,G_{bghi}\,G_{dghj}\,G_{eklm}\,G_{fkln}\,G_{ijmn}\notag\\
&\quad{}-\frac{2431590257}{80}\,R_{abcd}\,G_{acef}\,G_{bghi}\,G_{dghj}\,G_{eikl}\,G_{fkmn}\,G_{jlmn}\notag\\
&\quad{}+\frac{11234257831}{1920}\,R_{abcd}\,G_{acef}\,G_{bghi}\,G_{dghj}\,G_{eikl}\,G_{fjmn}\,G_{klmn}\notag\\
&\quad{}-\frac{11125027889}{2880}\,R_{abcd}\,G_{acef}\,G_{bghi}\,G_{dghj}\,G_{eijk}\,G_{flmn}\,G_{klmn}\notag\\
&\quad{}-\frac{20081503593}{1280}\,R_{abcd}\,G_{acef}\,G_{bghi}\,G_{djkl}\,G_{efmn}\,G_{ghjm}\,G_{ikln}\notag\\
&\quad{}-\frac{12801131143}{1920}\,R_{abcd}\,G_{acef}\,G_{bghi}\,G_{djkl}\,G_{efmn}\,G_{ghjk}\,G_{ilmn}\notag\\
&\quad{}-\frac{2827908329}{6912}\,R_{abcd}\,G_{acef}\,G_{bghi}\,G_{djkl}\,G_{efmn}\,G_{ghim}\,G_{jkln}\notag\\
&\quad{}-\frac{1992448129}{1440}\,R_{abcd}\,G_{acef}\,G_{bghi}\,G_{djkl}\,G_{efmn}\,G_{ghij}\,G_{klmn}\notag\\
&\quad{}-\frac{8750359363}{960}\,R_{abcd}\,G_{acef}\,G_{bghi}\,G_{djkl}\,G_{efgm}\,G_{hjkn}\,G_{ilmn}\notag\\
&\quad{}-\frac{901807881}{128}\,R_{abcd}\,G_{acef}\,G_{bghi}\,G_{djkl}\,G_{efgj}\,G_{hkmn}\,G_{ilmn}\notag\\
&\quad{}+\frac{16333254569}{5760}\,R_{abcd}\,G_{acef}\,G_{bghi}\,G_{djkl}\,G_{efgm}\,G_{himn}\,G_{jkln}\notag\\
&\quad{}-\frac{48568458821}{1920}\,R_{abcd}\,G_{acef}\,G_{bghi}\,G_{djkl}\,G_{efgm}\,G_{hijn}\,G_{klmn}\notag\\
&\quad{}+\frac{25579332103}{3840}\,R_{abcd}\,G_{acef}\,G_{bghi}\,G_{djkl}\,G_{efgj}\,G_{himn}\,G_{klmn}\notag\\
&\quad{}+\frac{49091889757}{3840}\,R_{abcd}\,G_{acef}\,G_{bghi}\,G_{djkl}\,G_{efgh}\,G_{ijmn}\,G_{klmn}\notag\\
&\quad{}+\frac{42041919521}{1920}\,R_{abcd}\,G_{acef}\,G_{bghi}\,G_{dgjk}\,G_{eflm}\,G_{hiln}\,G_{jkmn}\notag\\
&\quad{}+\frac{34834009903}{1920}\,R_{abcd}\,G_{acef}\,G_{bghi}\,G_{dgjk}\,G_{eflm}\,G_{hijn}\,G_{klmn}\notag\\
&\quad{}+\frac{10200974867}{640}\,R_{abcd}\,G_{acef}\,G_{bghi}\,G_{dgjk}\,G_{efhl}\,G_{ilmn}\,G_{jkmn}\notag\\
&\quad{}+\frac{7926777515}{192}\,R_{abcd}\,G_{acef}\,G_{bghi}\,G_{dgjk}\,G_{efhl}\,G_{ijmn}\,G_{klmn}\notag\\
&\quad{}-\frac{11637649061}{2880}\,R_{abcd}\,G_{acef}\,G_{bghi}\,G_{dgjk}\,G_{efhj}\,G_{ilmn}\,G_{klmn}\notag\\
&\quad{}-\frac{42402957773}{1920}\,R_{abcd}\,G_{acef}\,G_{bghi}\,G_{dghj}\,G_{efkl}\,G_{ikmn}\,G_{jlmn}\notag\\
&\quad{}+\frac{714156551}{128}\,R_{abcd}\,G_{acef}\,G_{bghi}\,G_{dghj}\,G_{efkl}\,G_{ijmn}\,G_{klmn}\notag\\
&\quad{}+\frac{3512924461}{1440}\,R_{abcd}\,G_{acef}\,G_{bghi}\,G_{dghj}\,G_{efik}\,G_{jlmn}\,G_{klmn}\notag\\
&\quad{}+\frac{15882283}{144}\,R_{abcd}\,G_{acef}\,G_{bghi}\,G_{dghj}\,G_{efij}\,G_{klmn}\,G_{klmn}\notag\\
&\quad{}+\frac{1397577773}{240}\,R_{abcd}\,G_{acef}\,G_{begh}\,G_{dijk}\,G_{flmn}\,G_{gijl}\,G_{hkmn}\notag\\
&\quad{}+\frac{591020047}{2160}\,R_{abcd}\,G_{acef}\,G_{begh}\,G_{dijk}\,G_{flmn}\,G_{gijk}\,G_{hlmn}\notag\\
&\quad{}-\frac{250109163}{16}\,R_{abcd}\,G_{acef}\,G_{begh}\,G_{dijk}\,G_{film}\,G_{gjkn}\,G_{hlmn}\notag\\
&\quad{}+\frac{2646526501}{160}\,R_{abcd}\,G_{acef}\,G_{begh}\,G_{dijk}\,G_{fijl}\,G_{gkmn}\,G_{hlmn}\notag\\
&\quad{}-\frac{14473931303}{5760}\,R_{abcd}\,G_{acef}\,G_{begh}\,G_{dijk}\,G_{flmn}\,G_{ghlm}\,G_{ijkn}\notag\\
&\quad{}+\frac{13967686619}{1920}\,R_{abcd}\,G_{acef}\,G_{begh}\,G_{dijk}\,G_{flmn}\,G_{ghil}\,G_{jkmn}\notag\\
&\quad{}+\frac{26757711221}{5760}\,R_{abcd}\,G_{acef}\,G_{begh}\,G_{dijk}\,G_{flmn}\,G_{ghij}\,G_{klmn}\notag\\
&\quad{}+\frac{18488152201}{960}\,R_{abcd}\,G_{acef}\,G_{begh}\,G_{dijk}\,G_{film}\,G_{ghln}\,G_{jkmn}\notag\\
&\quad{}-\frac{679266979}{160}\,R_{abcd}\,G_{acef}\,G_{begh}\,G_{dijk}\,G_{film}\,G_{ghjn}\,G_{klmn}\notag\\
&\quad{}-\frac{288323831}{96}\,R_{abcd}\,G_{acef}\,G_{begh}\,G_{dijk}\,G_{fijl}\,G_{ghmn}\,G_{klmn}\notag\\
&\quad{}-\frac{13572440257}{2880}\,R_{abcd}\,G_{acef}\,G_{begh}\,G_{dijk}\,G_{fglm}\,G_{hlmn}\,G_{ijkn}\notag\\
&\quad{}-\frac{1553385643}{160}\,R_{abcd}\,G_{acef}\,G_{begh}\,G_{dijk}\,G_{fglm}\,G_{hiln}\,G_{jkmn}\notag\\
&\quad{}+\frac{928391469}{160}\,R_{abcd}\,G_{acef}\,G_{begh}\,G_{dijk}\,G_{fglm}\,G_{hijn}\,G_{klmn}\notag\\
&\quad{}+\frac{162010589}{24}\,R_{abcd}\,G_{acef}\,G_{begh}\,G_{dijk}\,G_{fgil}\,G_{hlmn}\,G_{jkmn}\notag\\
&\quad{}+\frac{1553271181}{80}\,R_{abcd}\,G_{acef}\,G_{begh}\,G_{dijk}\,G_{fgil}\,G_{hjmn}\,G_{klmn}\notag\\
&\quad{}+\frac{10824567989}{2880}\,R_{abcd}\,G_{acef}\,G_{begh}\,G_{dijk}\,G_{fgij}\,G_{hlmn}\,G_{klmn}\notag\\
&\quad{}+\frac{9519936763}{240}\,R_{abcd}\,G_{acef}\,G_{begh}\,G_{dgij}\,G_{fklm}\,G_{hkln}\,G_{ijmn}\notag\\
&\quad{}-\frac{1591192399}{160}\,R_{abcd}\,G_{acef}\,G_{begh}\,G_{dgij}\,G_{fklm}\,G_{hikn}\,G_{jlmn}\notag\\
&\quad{}-\frac{10546989737}{2880}\,R_{abcd}\,G_{acef}\,G_{begh}\,G_{dgij}\,G_{fklm}\,G_{hijn}\,G_{klmn}\notag\\
&\quad{}+\frac{4690837337}{96}\,R_{abcd}\,G_{acef}\,G_{begh}\,G_{dgij}\,G_{fikl}\,G_{hkmn}\,G_{jlmn}\notag\\
&\quad{}-\frac{1158632303}{960}\,R_{abcd}\,G_{acef}\,G_{begh}\,G_{dgij}\,G_{fikl}\,G_{hjmn}\,G_{klmn}\notag\\
&\quad{}+\frac{1752883903}{576}\,R_{abcd}\,G_{acef}\,G_{begh}\,G_{dgij}\,G_{fijk}\,G_{hlmn}\,G_{klmn}\notag\\
&\quad{}+\frac{9336224511}{320}\,R_{abcd}\,G_{acef}\,G_{begh}\,G_{dgij}\,G_{fhkl}\,G_{ikmn}\,G_{jlmn}\notag\\
&\quad{}-\frac{1361560567}{96}\,R_{abcd}\,G_{acef}\,G_{begh}\,G_{dgij}\,G_{fhkl}\,G_{ijmn}\,G_{klmn}\notag\\
&\quad{}+\frac{7851764429}{1440}\,R_{abcd}\,G_{acef}\,G_{begh}\,G_{dgij}\,G_{fhik}\,G_{jlmn}\,G_{klmn}\notag\\
&\quad{}+\frac{384728803}{5760}\,R_{abcd}\,G_{acef}\,G_{begh}\,G_{dgij}\,G_{fhij}\,G_{klmn}\,G_{klmn}\notag\\
&\quad{}-\frac{4425558913}{192}\,R_{abcd}\,G_{acef}\,G_{begh}\,G_{dghi}\,G_{fjkl}\,G_{ijmn}\,G_{klmn}\notag\\
&\quad{}+\frac{2671191661}{480}\,R_{abcd}\,G_{acef}\,G_{begh}\,G_{dfij}\,G_{gikl}\,G_{hkmn}\,G_{jlmn}\notag\\
&\quad{}-\frac{18545162809}{1920}\,R_{abcd}\,G_{acef}\,G_{begh}\,G_{dfij}\,G_{gikl}\,G_{hjmn}\,G_{klmn}\notag\\
&\quad{}+\frac{7127459}{960}\,R_{abcd}\,G_{acef}\,G_{begh}\,G_{dfij}\,G_{ghkl}\,G_{ikmn}\,G_{jlmn}\notag\\
&\quad{}+\frac{14170963}{96}\,R_{abcd}\,G_{acef}\,G_{begh}\,G_{dfij}\,G_{ghkl}\,G_{ijmn}\,G_{klmn}\notag\\
&\quad{}-\frac{4435839341}{960}\,R_{abcd}\,G_{acef}\,G_{begh}\,G_{dfij}\,G_{ghik}\,G_{jlmn}\,G_{klmn}\notag\\
&\quad{}-\frac{90060143}{20}\,R_{abcd}\,G_{acef}\,G_{begh}\,G_{dfgi}\,G_{hjkl}\,G_{ijmn}\,G_{klmn}\notag\\
&\quad{}-\frac{398802997}{960}\,R_{abcd}\,G_{acef}\,G_{befg}\,G_{dhij}\,G_{gklm}\,G_{hikn}\,G_{jlmn}\notag\\
&\quad{}+\frac{53841899}{4320}\,R_{abcd}\,G_{acef}\,G_{befg}\,G_{dhij}\,G_{gklm}\,G_{hijn}\,G_{klmn}\notag\\
&\quad{}-\frac{10012079}{15}\,R_{abcd}\,G_{acef}\,G_{befg}\,G_{dhij}\,G_{ghkl}\,G_{ikmn}\,G_{jlmn}\notag\\
&\quad{}+\frac{24779971}{16}\,R_{abcd}\,G_{acef}\,G_{befg}\,G_{dhij}\,G_{ghkl}\,G_{ijmn}\,G_{klmn}\notag\\
&\quad{}-\frac{571944491}{720}\,R_{abcd}\,G_{acef}\,G_{befg}\,G_{dhij}\,G_{ghik}\,G_{jlmn}\,G_{klmn}\notag\\
&\quad{}+\frac{3076147133}{480}\,R_{abcd}\,G_{acef}\,G_{bdgh}\,G_{eijk}\,G_{flmn}\,G_{gijl}\,G_{hkmn}\notag\\
&\quad{}-\frac{175958567}{2880}\,R_{abcd}\,G_{acef}\,G_{bdgh}\,G_{eijk}\,G_{flmn}\,G_{gijk}\,G_{hlmn}\notag\\
&\quad{}-\frac{11248641197}{1920}\,R_{abcd}\,G_{acef}\,G_{bdgh}\,G_{eijk}\,G_{film}\,G_{gjkn}\,G_{hlmn}\notag\\
&\quad{}+\frac{2248464241}{384}\,R_{abcd}\,G_{acef}\,G_{bdgh}\,G_{eijk}\,G_{fijl}\,G_{gkmn}\,G_{hlmn}\notag\\
&\quad{}+\frac{771948293}{240}\,R_{abcd}\,G_{acef}\,G_{bdgh}\,G_{egij}\,G_{fklm}\,G_{hkln}\,G_{ijmn}\notag\\
&\quad{}+\frac{2070189547}{480}\,R_{abcd}\,G_{acef}\,G_{bdgh}\,G_{egij}\,G_{fikl}\,G_{hkmn}\,G_{jlmn}\notag\\
&\quad{}-\frac{2474747273}{480}\,R_{abcd}\,G_{acef}\,G_{bdgh}\,G_{egij}\,G_{fikl}\,G_{hjmn}\,G_{klmn}\notag\\
&\quad{}-\frac{7735472621}{2880}\,R_{abcd}\,G_{acef}\,G_{bdgh}\,G_{egij}\,G_{fijk}\,G_{hlmn}\,G_{klmn}\notag\\
&\quad{}-\frac{2026672689}{640}\,R_{abcd}\,G_{acef}\,G_{bdgh}\,G_{egij}\,G_{fhkl}\,G_{ikmn}\,G_{jlmn}\notag\\
&\quad{}+\frac{1301252711}{1920}\,R_{abcd}\,G_{acef}\,G_{bdgh}\,G_{egij}\,G_{fhkl}\,G_{ijmn}\,G_{klmn}\notag\\
&\quad{}+\frac{135085573}{240}\,R_{abcd}\,G_{acef}\,G_{bdgh}\,G_{egij}\,G_{fhik}\,G_{jlmn}\,G_{klmn}\notag\\
&\quad{}-\frac{106341313}{5760}\,R_{abcd}\,G_{acef}\,G_{bdgh}\,G_{egij}\,G_{fhij}\,G_{klmn}\,G_{klmn}\notag\\
&\quad{}-\frac{919394911}{384}\,R_{abcd}\,G_{acef}\,G_{bdgh}\,G_{efij}\,G_{gklm}\,G_{hkln}\,G_{ijmn}\notag\\
&\quad{}-\frac{5090222737}{960}\,R_{abcd}\,G_{acef}\,G_{bdgh}\,G_{efij}\,G_{gikl}\,G_{hkmn}\,G_{jlmn}\notag\\
&\quad{}+\frac{14324182901}{3840}\,R_{abcd}\,G_{acef}\,G_{bdgh}\,G_{efij}\,G_{gikl}\,G_{hjmn}\,G_{klmn}\notag\\
&\quad{}+\frac{9216465911}{5760}\,R_{abcd}\,G_{acef}\,G_{bdgh}\,G_{efij}\,G_{gijk}\,G_{hlmn}\,G_{klmn}\notag\\
&\quad{}-\frac{21441677}{3840}\,R_{abcd}\,G_{acef}\,G_{bdgh}\,G_{efij}\,G_{ghkl}\,G_{ijmn}\,G_{klmn}\notag\\
&\quad{}-\frac{168121843}{960}\,R_{abcd}\,G_{acef}\,G_{bdgh}\,G_{efij}\,G_{ghik}\,G_{jlmn}\,G_{klmn}\notag\\
&\quad{}-\frac{1427647}{192}\,R_{abcd}\,G_{acef}\,G_{bdeg}\,G_{fhij}\,G_{gklm}\,G_{hikn}\,G_{jlmn}\notag\\
&\quad{}-\frac{14237}{1440}\,R_{abcd}\,G_{acef}\,G_{bdeg}\,G_{fhij}\,G_{gklm}\,G_{hijn}\,G_{klmn}\notag\\
&\quad{}-\frac{1131323}{6}\,R_{abcd}\,G_{acef}\,G_{bdeg}\,G_{fhij}\,G_{ghkl}\,G_{ikmn}\,G_{jlmn}\notag\\
&\quad{}+\frac{5804159}{480}\,R_{abcd}\,G_{acef}\,G_{bdeg}\,G_{fhij}\,G_{ghkl}\,G_{ijmn}\,G_{klmn}\notag\\
&\quad{}+\frac{2121173}{1920}\,R_{abcd}\,G_{acef}\,G_{bdef}\,G_{ghij}\,G_{ghkl}\,G_{ikmn}\,G_{jlmn}\,.\notag
\end{align}
}%

The two hundred and sixty terms of the class $(0,7,1)$, each containing $\epsilon$, are
{\setlength{\jot}{4.5pt}%

}%

\subsection{Terms with eight fields}

The one hundred and forty-seven terms of $G_4^8$, the class $(0,8,0)$, are
{\setlength{\jot}{4.5pt}%
\begin{align}
\mathcal L_{(0,8,0)}&=\frac{2774366223079879}{940584960}\,G_{abcd}\,G_{aefg}\,G_{bhij}\,G_{cklm}\,G_{dnop}\,G_{ehkn}\,G_{filo}\,G_{gjmp}\label{eq:W5-L080}\\
&\quad{}-\frac{7880132466042587}{235146240}\,G_{abcd}\,G_{aefg}\,G_{behi}\,G_{cfjk}\,G_{dlmn}\,G_{glop}\,G_{hjmo}\,G_{iknp}\notag\\
&\quad{}-\frac{48294352896283}{2099520}\,G_{abcd}\,G_{aefg}\,G_{behi}\,G_{cfjk}\,G_{dhlm}\,G_{glno}\,G_{ijnp}\,G_{kmop}\notag\\
&\quad{}+\frac{25625108516227}{8709120}\,G_{abcd}\,G_{aefg}\,G_{behi}\,G_{cfjk}\,G_{dhlm}\,G_{gjno}\,G_{ilnp}\,G_{kmop}\notag\\
&\quad{}-\frac{25625104410499}{8709120}\,G_{abcd}\,G_{aefg}\,G_{behi}\,G_{cfhj}\,G_{dklm}\,G_{gkno}\,G_{ilnp}\,G_{jmop}\notag\\
&\quad{}+\frac{11022782274271}{4898880}\,G_{abcd}\,G_{abef}\,G_{cghi}\,G_{djkl}\,G_{egmn}\,G_{fjop}\,G_{hkmo}\,G_{ilnp}\notag\\
&\quad{}-\frac{4415270805515207}{235146240}\,G_{abcd}\,G_{abef}\,G_{cghi}\,G_{djkl}\,G_{egmn}\,G_{fhop}\,G_{ijmo}\,G_{klnp}\notag\\
&\quad{}-\frac{10773112071084427}{117573120}\,G_{abcd}\,G_{abef}\,G_{cghi}\,G_{djkl}\,G_{egjm}\,G_{fhno}\,G_{iknp}\,G_{lmop}\notag\\
&\quad{}-\frac{64446735475583}{22394880}\,G_{abcd}\,G_{abef}\,G_{cghi}\,G_{djkl}\,G_{egjm}\,G_{fhno}\,G_{iklp}\,G_{mnop}\notag\\
&\quad{}-\frac{2047745288648747}{134369280}\,G_{abcd}\,G_{abef}\,G_{cghi}\,G_{djkl}\,G_{egjm}\,G_{fhkn}\,G_{ilop}\,G_{mnop}\notag\\
&\quad{}+\frac{12883226461405859}{1881169920}\,G_{abcd}\,G_{abef}\,G_{cghi}\,G_{djkl}\,G_{eghm}\,G_{fnop}\,G_{ijno}\,G_{klmp}\notag\\
&\quad{}-\frac{150738721647287}{9797760}\,G_{abcd}\,G_{abef}\,G_{cghi}\,G_{djkl}\,G_{eghm}\,G_{fjno}\,G_{inop}\,G_{klmp}\notag\\
&\quad{}-\frac{23082573243883}{8709120}\,G_{abcd}\,G_{abef}\,G_{cghi}\,G_{djkl}\,G_{eghm}\,G_{fjno}\,G_{iknp}\,G_{lmop}\notag\\
&\quad{}+\frac{2118691080552937}{235146240}\,G_{abcd}\,G_{abef}\,G_{cghi}\,G_{djkl}\,G_{eghm}\,G_{fjno}\,G_{iklp}\,G_{mnop}\notag\\
&\quad{}-\frac{3998608613175941}{940584960}\,G_{abcd}\,G_{abef}\,G_{cghi}\,G_{djkl}\,G_{eghm}\,G_{fjkn}\,G_{inop}\,G_{lmop}\notag\\
&\quad{}-\frac{860270979022613}{179159040}\,G_{abcd}\,G_{abef}\,G_{cghi}\,G_{djkl}\,G_{eghm}\,G_{fjkn}\,G_{ilop}\,G_{mnop}\notag\\
&\quad{}+\frac{279441923506721}{39191040}\,G_{abcd}\,G_{abef}\,G_{cghi}\,G_{dgjk}\,G_{ehlm}\,G_{fnop}\,G_{ijno}\,G_{klmp}\notag\\
&\quad{}-\frac{542444103402931}{14696640}\,G_{abcd}\,G_{abef}\,G_{cghi}\,G_{dgjk}\,G_{ehlm}\,G_{fnop}\,G_{ijln}\,G_{kmop}\notag\\
&\quad{}-\frac{3204420092344129}{117573120}\,G_{abcd}\,G_{abef}\,G_{cghi}\,G_{dgjk}\,G_{ehlm}\,G_{flno}\,G_{ijnp}\,G_{kmop}\notag\\
&\quad{}-\frac{184586762703179}{8398080}\,G_{abcd}\,G_{abef}\,G_{cghi}\,G_{dgjk}\,G_{ehlm}\,G_{flno}\,G_{ijmp}\,G_{knop}\notag\\
&\quad{}-\frac{871900716000617}{52254720}\,G_{abcd}\,G_{abef}\,G_{cghi}\,G_{dgjk}\,G_{ehlm}\,G_{fjno}\,G_{inop}\,G_{klmp}\notag\\
&\quad{}+\frac{1412936305956037}{39191040}\,G_{abcd}\,G_{abef}\,G_{cghi}\,G_{dgjk}\,G_{ehlm}\,G_{fjno}\,G_{ilnp}\,G_{kmop}\notag\\
&\quad{}-\frac{6363441332861}{5598720}\,G_{abcd}\,G_{abef}\,G_{cghi}\,G_{dgjk}\,G_{ehlm}\,G_{fjln}\,G_{inop}\,G_{kmop}\notag\\
&\quad{}-\frac{2852002711463747}{235146240}\,G_{abcd}\,G_{abef}\,G_{cghi}\,G_{dgjk}\,G_{ehlm}\,G_{fjln}\,G_{imop}\,G_{knop}\notag\\
&\quad{}+\frac{235755875610743}{4354560}\,G_{abcd}\,G_{abef}\,G_{cghi}\,G_{dgjk}\,G_{ehlm}\,G_{fjno}\,G_{iklp}\,G_{mnop}\notag\\
&\quad{}+\frac{649790026420673}{26127360}\,G_{abcd}\,G_{abef}\,G_{cghi}\,G_{dgjk}\,G_{ehlm}\,G_{fjln}\,G_{ikop}\,G_{mnop}\notag\\
&\quad{}+\frac{205562069524453}{31352832}\,G_{abcd}\,G_{abef}\,G_{cghi}\,G_{dgjk}\,G_{ehlm}\,G_{fino}\,G_{jklp}\,G_{mnop}\notag\\
&\quad{}+\frac{33801643337267}{3265920}\,G_{abcd}\,G_{abef}\,G_{cegh}\,G_{dijk}\,G_{flmn}\,G_{gilo}\,G_{hjop}\,G_{kmnp}\notag\\
&\quad{}+\frac{97617650739233}{47029248}\,G_{abcd}\,G_{abef}\,G_{cegh}\,G_{dijk}\,G_{flmn}\,G_{gilo}\,G_{hjmp}\,G_{knop}\notag\\
&\quad{}-\frac{1013734879285871}{94058496}\,G_{abcd}\,G_{abef}\,G_{cegh}\,G_{dijk}\,G_{flmn}\,G_{gijo}\,G_{hlop}\,G_{kmnp}\notag\\
&\quad{}-\frac{2026420403222359}{156764160}\,G_{abcd}\,G_{abef}\,G_{cegh}\,G_{dijk}\,G_{flmn}\,G_{gijl}\,G_{hmop}\,G_{knop}\notag\\
&\quad{}-\frac{1057250258571071}{470292480}\,G_{abcd}\,G_{abef}\,G_{cegh}\,G_{dijk}\,G_{flmn}\,G_{gijo}\,G_{hklp}\,G_{mnop}\notag\\
&\quad{}+\frac{1468824884518081}{470292480}\,G_{abcd}\,G_{abef}\,G_{cegh}\,G_{dijk}\,G_{film}\,G_{gjno}\,G_{hnop}\,G_{klmp}\notag\\
&\quad{}+\frac{18011544095623}{1469664}\,G_{abcd}\,G_{abef}\,G_{cegh}\,G_{dijk}\,G_{film}\,G_{gjno}\,G_{hlnp}\,G_{kmop}\notag\\
&\quad{}+\frac{1044603294766963}{13063680}\,G_{abcd}\,G_{abef}\,G_{cegh}\,G_{dijk}\,G_{film}\,G_{gjln}\,G_{hkop}\,G_{mnop}\notag\\
&\quad{}-\frac{10159291693414133}{470292480}\,G_{abcd}\,G_{abef}\,G_{cegh}\,G_{dijk}\,G_{film}\,G_{gjkn}\,G_{hlop}\,G_{mnop}\notag\\
&\quad{}+\frac{69785353627417}{8709120}\,G_{abcd}\,G_{abef}\,G_{cegh}\,G_{dijk}\,G_{flmn}\,G_{ghop}\,G_{ijlo}\,G_{kmnp}\notag\\
&\quad{}+\frac{57855944255269}{26127360}\,G_{abcd}\,G_{abef}\,G_{cegh}\,G_{dijk}\,G_{flmn}\,G_{ghio}\,G_{jklp}\,G_{mnop}\notag\\
&\quad{}-\frac{1017111865567951}{58786560}\,G_{abcd}\,G_{abef}\,G_{cegh}\,G_{dijk}\,G_{film}\,G_{ghno}\,G_{jknp}\,G_{lmop}\notag\\
&\quad{}+\frac{1147738657283063}{94058496}\,G_{abcd}\,G_{abef}\,G_{cegh}\,G_{dijk}\,G_{fijl}\,G_{ghmn}\,G_{kmop}\,G_{lnop}\notag\\
&\quad{}+\frac{6037452711255823}{235146240}\,G_{abcd}\,G_{abef}\,G_{cegh}\,G_{dgij}\,G_{fklm}\,G_{hnop}\,G_{ikln}\,G_{jmop}\notag\\
&\quad{}-\frac{14680789457225}{367416}\,G_{abcd}\,G_{abef}\,G_{cegh}\,G_{dgij}\,G_{fklm}\,G_{hkno}\,G_{ilmp}\,G_{jnop}\notag\\
&\quad{}+\frac{11825391465011461}{235146240}\,G_{abcd}\,G_{abef}\,G_{cegh}\,G_{dgij}\,G_{fklm}\,G_{hkln}\,G_{imop}\,G_{jnop}\notag\\
&\quad{}+\frac{2799599804318231}{156764160}\,G_{abcd}\,G_{abef}\,G_{cegh}\,G_{dgij}\,G_{fklm}\,G_{hkno}\,G_{ijnp}\,G_{lmop}\notag\\
&\quad{}-\frac{7601808586776253}{470292480}\,G_{abcd}\,G_{abef}\,G_{cegh}\,G_{dgij}\,G_{fklm}\,G_{hkno}\,G_{ijlp}\,G_{mnop}\notag\\
&\quad{}-\frac{205017699688589}{117573120}\,G_{abcd}\,G_{abef}\,G_{cegh}\,G_{dgij}\,G_{fklm}\,G_{hino}\,G_{jknp}\,G_{lmop}\notag\\
&\quad{}-\frac{104693049831673}{4199040}\,G_{abcd}\,G_{abef}\,G_{cegh}\,G_{dgij}\,G_{fklm}\,G_{hino}\,G_{jklp}\,G_{mnop}\notag\\
&\quad{}+\frac{68230822226939}{29393280}\,G_{abcd}\,G_{abef}\,G_{cegh}\,G_{dgij}\,G_{fikl}\,G_{hmno}\,G_{jmnp}\,G_{klop}\notag\\
&\quad{}-\frac{1447294948983547}{39191040}\,G_{abcd}\,G_{abef}\,G_{cegh}\,G_{dgij}\,G_{fikl}\,G_{hmno}\,G_{jkmp}\,G_{lnop}\notag\\
&\quad{}+\frac{476925924176887}{14696640}\,G_{abcd}\,G_{abef}\,G_{cegh}\,G_{dgij}\,G_{fikl}\,G_{hkmn}\,G_{jmop}\,G_{lnop}\notag\\
&\quad{}-\frac{61802856688513}{15676416}\,G_{abcd}\,G_{abef}\,G_{cegh}\,G_{dgij}\,G_{fhkl}\,G_{ikmn}\,G_{jmop}\,G_{lnop}\notag\\
&\quad{}-\frac{32632347983}{653184}\,G_{abcd}\,G_{abef}\,G_{cegh}\,G_{dghi}\,G_{fjkl}\,G_{imno}\,G_{jkmp}\,G_{lnop}\notag\\
&\quad{}-\frac{419640125652833}{39191040}\,G_{abcd}\,G_{abef}\,G_{cegh}\,G_{dfij}\,G_{gklm}\,G_{hnop}\,G_{ikln}\,G_{jmop}\notag\\
&\quad{}+\frac{177565654317613}{235146240}\,G_{abcd}\,G_{abef}\,G_{cegh}\,G_{dfij}\,G_{gklm}\,G_{hkno}\,G_{ilmp}\,G_{jnop}\notag\\
&\quad{}+\frac{210512519252801}{52254720}\,G_{abcd}\,G_{abef}\,G_{cegh}\,G_{dfij}\,G_{gklm}\,G_{hkln}\,G_{imop}\,G_{jnop}\notag\\
&\quad{}-\frac{417823630358101}{47029248}\,G_{abcd}\,G_{abef}\,G_{cegh}\,G_{dfij}\,G_{gikl}\,G_{hmno}\,G_{jmnp}\,G_{klop}\notag\\
&\quad{}+\frac{102455331894593}{5878656}\,G_{abcd}\,G_{abef}\,G_{cegh}\,G_{dfij}\,G_{gikl}\,G_{hkmn}\,G_{jmop}\,G_{lnop}\notag\\
&\quad{}-\frac{496643401674373}{470292480}\,G_{abcd}\,G_{abef}\,G_{cegh}\,G_{dfij}\,G_{gikl}\,G_{hjmn}\,G_{kmop}\,G_{lnop}\notag\\
&\quad{}-\frac{60801812937401}{3674160}\,G_{abcd}\,G_{abef}\,G_{cegh}\,G_{dfij}\,G_{ghkl}\,G_{ikmn}\,G_{jmop}\,G_{lnop}\notag\\
&\quad{}-\frac{113253310799359}{52254720}\,G_{abcd}\,G_{abef}\,G_{cegh}\,G_{dfij}\,G_{ghkl}\,G_{ijmn}\,G_{kmop}\,G_{lnop}\notag\\
&\quad{}-\frac{218192683057}{725760}\,G_{abcd}\,G_{abef}\,G_{cegh}\,G_{dfgi}\,G_{hjkl}\,G_{imno}\,G_{jkmp}\,G_{lnop}\notag\\
&\quad{}+\frac{1166850821137}{1451520}\,G_{abcd}\,G_{abef}\,G_{cegh}\,G_{dfgi}\,G_{hjkl}\,G_{ijmn}\,G_{kmop}\,G_{lnop}\notag\\
&\quad{}-\frac{339902251907}{19906560}\,G_{abcd}\,G_{abef}\,G_{cegh}\,G_{dfgh}\,G_{ijkl}\,G_{ijmn}\,G_{kmop}\,G_{lnop}\notag\\
&\quad{}-\frac{568975743221597}{47029248}\,G_{abcd}\,G_{abef}\,G_{cdgh}\,G_{eijk}\,G_{flmn}\,G_{gilo}\,G_{hjmp}\,G_{knop}\notag\\
&\quad{}+\frac{550820735268479}{235146240}\,G_{abcd}\,G_{abef}\,G_{cdgh}\,G_{eijk}\,G_{flmn}\,G_{gijo}\,G_{hlmp}\,G_{knop}\notag\\
&\quad{}+\frac{1264506110773939}{58786560}\,G_{abcd}\,G_{abef}\,G_{cdgh}\,G_{eijk}\,G_{flmn}\,G_{gijo}\,G_{hklp}\,G_{mnop}\notag\\
&\quad{}-\frac{98877949921397}{26873856}\,G_{abcd}\,G_{abef}\,G_{cdgh}\,G_{eijk}\,G_{flmn}\,G_{gijl}\,G_{hkop}\,G_{mnop}\notag\\
&\quad{}-\frac{108931386225313}{13063680}\,G_{abcd}\,G_{abef}\,G_{cdgh}\,G_{eijk}\,G_{film}\,G_{gjno}\,G_{hlnp}\,G_{kmop}\notag\\
&\quad{}-\frac{26684480663611}{2239488}\,G_{abcd}\,G_{abef}\,G_{cdgh}\,G_{eijk}\,G_{film}\,G_{gjln}\,G_{hkop}\,G_{mnop}\notag\\
&\quad{}+\frac{16204677298861}{6967296}\,G_{abcd}\,G_{abef}\,G_{cdgh}\,G_{eijk}\,G_{film}\,G_{gjkn}\,G_{hnop}\,G_{lmop}\notag\\
&\quad{}+\frac{889702033659149}{78382080}\,G_{abcd}\,G_{abef}\,G_{cdgh}\,G_{eijk}\,G_{film}\,G_{gjkn}\,G_{hlop}\,G_{mnop}\notag\\
&\quad{}-\frac{237127686908101}{235146240}\,G_{abcd}\,G_{abef}\,G_{cdgh}\,G_{eijk}\,G_{fijl}\,G_{gmno}\,G_{hmnp}\,G_{klop}\notag\\
&\quad{}-\frac{1841712820929313}{235146240}\,G_{abcd}\,G_{abef}\,G_{cdgh}\,G_{eijk}\,G_{fijl}\,G_{gkmn}\,G_{hmop}\,G_{lnop}\notag\\
&\quad{}-\frac{424484415311693}{58786560}\,G_{abcd}\,G_{abef}\,G_{cdgh}\,G_{egij}\,G_{fklm}\,G_{hnop}\,G_{ikln}\,G_{jmop}\notag\\
&\quad{}+\frac{2253248443213217}{235146240}\,G_{abcd}\,G_{abef}\,G_{cdgh}\,G_{egij}\,G_{fklm}\,G_{hkno}\,G_{ilmp}\,G_{jnop}\notag\\
&\quad{}-\frac{231610862073859}{19595520}\,G_{abcd}\,G_{abef}\,G_{cdgh}\,G_{egij}\,G_{fklm}\,G_{hkln}\,G_{imop}\,G_{jnop}\notag\\
&\quad{}-\frac{280549991760709}{62705664}\,G_{abcd}\,G_{abef}\,G_{cdgh}\,G_{egij}\,G_{fklm}\,G_{hnop}\,G_{ijkn}\,G_{lmop}\notag\\
&\quad{}+\frac{802426326405743}{33592320}\,G_{abcd}\,G_{abef}\,G_{cdgh}\,G_{egij}\,G_{fklm}\,G_{hkno}\,G_{ijlp}\,G_{mnop}\notag\\
&\quad{}+\frac{360846529391737}{188116992}\,G_{abcd}\,G_{abef}\,G_{cdgh}\,G_{egij}\,G_{fklm}\,G_{hkln}\,G_{ijop}\,G_{mnop}\notag\\
&\quad{}-\frac{1530709098222287}{117573120}\,G_{abcd}\,G_{abef}\,G_{cdgh}\,G_{egij}\,G_{fikl}\,G_{hmno}\,G_{jmnp}\,G_{klop}\notag\\
&\quad{}+\frac{729886490960579}{235146240}\,G_{abcd}\,G_{abef}\,G_{cdgh}\,G_{egij}\,G_{fikl}\,G_{hmno}\,G_{jkmp}\,G_{lnop}\notag\\
&\quad{}-\frac{8622020347994071}{235146240}\,G_{abcd}\,G_{abef}\,G_{cdgh}\,G_{egij}\,G_{fikl}\,G_{hkmn}\,G_{jmop}\,G_{lnop}\notag\\
&\quad{}+\frac{172083245599793}{39191040}\,G_{abcd}\,G_{abef}\,G_{cdgh}\,G_{egij}\,G_{fikl}\,G_{hkmn}\,G_{jlop}\,G_{mnop}\notag\\
&\quad{}-\frac{3649269920677327}{470292480}\,G_{abcd}\,G_{abef}\,G_{cdgh}\,G_{egij}\,G_{fikl}\,G_{hjmn}\,G_{kmop}\,G_{lnop}\notag\\
&\quad{}-\frac{555967078106383}{94058496}\,G_{abcd}\,G_{abef}\,G_{cdgh}\,G_{egij}\,G_{fhkl}\,G_{ikmn}\,G_{jmop}\,G_{lnop}\notag\\
&\quad{}+\frac{265090819715489}{125411328}\,G_{abcd}\,G_{abef}\,G_{cdgh}\,G_{egij}\,G_{fhkl}\,G_{ikmn}\,G_{jlop}\,G_{mnop}\notag\\
&\quad{}+\frac{716575502690597}{470292480}\,G_{abcd}\,G_{abef}\,G_{cdgh}\,G_{egij}\,G_{fhkl}\,G_{ijmn}\,G_{kmop}\,G_{lnop}\notag\\
&\quad{}+\frac{889340717156267}{313528320}\,G_{abcd}\,G_{abef}\,G_{cdgh}\,G_{efij}\,G_{gklm}\,G_{hnop}\,G_{ikln}\,G_{jmop}\notag\\
&\quad{}-\frac{640484487957527}{940584960}\,G_{abcd}\,G_{abef}\,G_{cdgh}\,G_{efij}\,G_{gklm}\,G_{hkno}\,G_{ilmp}\,G_{jnop}\notag\\
&\quad{}-\frac{2071748649031}{1492992}\,G_{abcd}\,G_{abef}\,G_{cdgh}\,G_{efij}\,G_{gklm}\,G_{hkln}\,G_{imop}\,G_{jnop}\notag\\
&\quad{}+\frac{785786214295183}{117573120}\,G_{abcd}\,G_{abef}\,G_{cdgh}\,G_{efij}\,G_{gikl}\,G_{hmno}\,G_{jmnp}\,G_{klop}\notag\\
&\quad{}+\frac{887323599184529}{78382080}\,G_{abcd}\,G_{abef}\,G_{cdgh}\,G_{efij}\,G_{gikl}\,G_{hkmn}\,G_{jmop}\,G_{lnop}\notag\\
&\quad{}+\frac{635927468838211}{470292480}\,G_{abcd}\,G_{abef}\,G_{cdgh}\,G_{efij}\,G_{gikl}\,G_{hkmn}\,G_{jlop}\,G_{mnop}\notag\\
&\quad{}+\frac{5998030303406417}{940584960}\,G_{abcd}\,G_{abef}\,G_{cdgh}\,G_{efij}\,G_{gikl}\,G_{hjmn}\,G_{kmop}\,G_{lnop}\notag\\
&\quad{}-\frac{402465055857611}{268738560}\,G_{abcd}\,G_{abef}\,G_{cdgh}\,G_{efij}\,G_{gikl}\,G_{hjmn}\,G_{klop}\,G_{mnop}\notag\\
&\quad{}-\frac{79746805139077}{156764160}\,G_{abcd}\,G_{abef}\,G_{cdgh}\,G_{efij}\,G_{ghkl}\,G_{ikmn}\,G_{jmop}\,G_{lnop}\notag\\
&\quad{}-\frac{38315595438199}{235146240}\,G_{abcd}\,G_{abef}\,G_{cdgh}\,G_{efij}\,G_{ghkl}\,G_{ikmn}\,G_{jlop}\,G_{mnop}\notag\\
&\quad{}-\frac{258045603755551}{940584960}\,G_{abcd}\,G_{abef}\,G_{cdgh}\,G_{efij}\,G_{ghkl}\,G_{ijmn}\,G_{kmop}\,G_{lnop}\notag\\
&\quad{}+\frac{33687655}{145152}\,G_{abcd}\,G_{abef}\,G_{cdgh}\,G_{efij}\,G_{ghkl}\,G_{ijmn}\,G_{klop}\,G_{mnop}\notag\\
&\quad{}+\frac{47138040589}{129024}\,G_{abcd}\,G_{abef}\,G_{cdgh}\,G_{efgi}\,G_{hjkl}\,G_{imno}\,G_{jkmp}\,G_{lnop}\notag\\
&\quad{}-\frac{1781450762291}{3483648}\,G_{abcd}\,G_{abef}\,G_{cdgh}\,G_{efgi}\,G_{hjkl}\,G_{ijmn}\,G_{kmop}\,G_{lnop}\notag\\
&\quad{}+\frac{85874563357}{6635520}\,G_{abcd}\,G_{abef}\,G_{cdgh}\,G_{efgh}\,G_{ijkl}\,G_{ijmn}\,G_{kmop}\,G_{lnop}\notag\\
&\quad{}-\frac{24449512157579}{3919104}\,G_{abcd}\,G_{abef}\,G_{cdeg}\,G_{fhij}\,G_{gklm}\,G_{hino}\,G_{jknp}\,G_{lmop}\notag\\
&\quad{}+\frac{123499190973629}{17418240}\,G_{abcd}\,G_{abef}\,G_{cdeg}\,G_{fhij}\,G_{gklm}\,G_{hikn}\,G_{jnop}\,G_{lmop}\notag\\
&\quad{}-\frac{5489960679571}{4898880}\,G_{abcd}\,G_{abef}\,G_{cdeg}\,G_{fhij}\,G_{gklm}\,G_{hikn}\,G_{jlop}\,G_{mnop}\notag\\
&\quad{}-\frac{321406036666117}{39191040}\,G_{abcd}\,G_{abef}\,G_{cdeg}\,G_{fhij}\,G_{ghkl}\,G_{ikmn}\,G_{jmop}\,G_{lnop}\notag\\
&\quad{}-\frac{307698079804063}{78382080}\,G_{abcd}\,G_{abef}\,G_{cdeg}\,G_{fhij}\,G_{ghkl}\,G_{ijmn}\,G_{klop}\,G_{mnop}\notag\\
&\quad{}+\frac{5131190873161}{979776}\,G_{abcd}\,G_{abce}\,G_{dfgh}\,G_{eijk}\,G_{film}\,G_{gjno}\,G_{hlnp}\,G_{kmop}\notag\\
&\quad{}+\frac{10233134579393}{5598720}\,G_{abcd}\,G_{abce}\,G_{dfgh}\,G_{eijk}\,G_{film}\,G_{gjno}\,G_{hlmp}\,G_{knop}\notag\\
&\quad{}-\frac{99616085332591}{19595520}\,G_{abcd}\,G_{abce}\,G_{dfgh}\,G_{eijk}\,G_{film}\,G_{gjln}\,G_{hmop}\,G_{knop}\notag\\
&\quad{}+\frac{5769813190297}{33592320}\,G_{abcd}\,G_{abce}\,G_{dfgh}\,G_{eijk}\,G_{film}\,G_{gjlm}\,G_{hnop}\,G_{knop}\notag\\
&\quad{}+\frac{3400705433939}{6531840}\,G_{abcd}\,G_{abce}\,G_{dfgh}\,G_{eijk}\,G_{fglm}\,G_{hnop}\,G_{ijno}\,G_{klmp}\notag\\
&\quad{}+\frac{14551246257731}{78382080}\,G_{abcd}\,G_{abce}\,G_{dfgh}\,G_{eijk}\,G_{fglm}\,G_{hnop}\,G_{ijln}\,G_{kmop}\notag\\
&\quad{}+\frac{94338155550379}{470292480}\,G_{abcd}\,G_{abce}\,G_{dfgh}\,G_{eijk}\,G_{fglm}\,G_{hnop}\,G_{ijlm}\,G_{knop}\notag\\
&\quad{}+\frac{13445921411705}{3919104}\,G_{abcd}\,G_{abce}\,G_{dfgh}\,G_{eijk}\,G_{fglm}\,G_{hlno}\,G_{ijnp}\,G_{kmop}\notag\\
&\quad{}+\frac{158454123403291}{78382080}\,G_{abcd}\,G_{abce}\,G_{dfgh}\,G_{eijk}\,G_{fglm}\,G_{hlno}\,G_{ijmp}\,G_{knop}\notag\\
&\quad{}+\frac{13014073286071}{13063680}\,G_{abcd}\,G_{abce}\,G_{dfgh}\,G_{eijk}\,G_{fglm}\,G_{hlmn}\,G_{ijop}\,G_{knop}\notag\\
&\quad{}+\frac{7938554521159}{39191040}\,G_{abcd}\,G_{abce}\,G_{dfgh}\,G_{eijk}\,G_{fglm}\,G_{hino}\,G_{jlmp}\,G_{knop}\notag\\
&\quad{}-\frac{99966994804583}{39191040}\,G_{abcd}\,G_{abce}\,G_{dfgh}\,G_{eijk}\,G_{fglm}\,G_{hiln}\,G_{jmop}\,G_{knop}\notag\\
&\quad{}+\frac{4866314754793}{7838208}\,G_{abcd}\,G_{abce}\,G_{dfgh}\,G_{eijk}\,G_{fglm}\,G_{hino}\,G_{jklp}\,G_{mnop}\notag\\
&\quad{}+\frac{42964391953703}{39191040}\,G_{abcd}\,G_{abce}\,G_{dfgh}\,G_{eijk}\,G_{fglm}\,G_{hiln}\,G_{jkop}\,G_{mnop}\notag\\
&\quad{}-\frac{30210275593711}{9797760}\,G_{abcd}\,G_{abce}\,G_{dfgh}\,G_{eijk}\,G_{fgil}\,G_{hmno}\,G_{jlmp}\,G_{knop}\notag\\
&\quad{}-\frac{11053869580751}{4898880}\,G_{abcd}\,G_{abce}\,G_{dfgh}\,G_{eijk}\,G_{fgil}\,G_{hlmn}\,G_{jmop}\,G_{knop}\notag\\
&\quad{}-\frac{23968198655297}{13063680}\,G_{abcd}\,G_{abce}\,G_{dfgh}\,G_{eijk}\,G_{fgil}\,G_{hmno}\,G_{jkmp}\,G_{lnop}\notag\\
&\quad{}-\frac{3809543225309}{14696640}\,G_{abcd}\,G_{abce}\,G_{dfgh}\,G_{eijk}\,G_{fgil}\,G_{hmno}\,G_{jklp}\,G_{mnop}\notag\\
&\quad{}+\frac{80931296621657}{78382080}\,G_{abcd}\,G_{abce}\,G_{dfgh}\,G_{eijk}\,G_{fgil}\,G_{hlmn}\,G_{jkop}\,G_{mnop}\notag\\
&\quad{}+\frac{3200109352403}{4354560}\,G_{abcd}\,G_{abce}\,G_{dfgh}\,G_{eijk}\,G_{fgil}\,G_{hjmn}\,G_{kmop}\,G_{lnop}\notag\\
&\quad{}-\frac{54115702723}{19595520}\,G_{abcd}\,G_{abce}\,G_{dfgh}\,G_{eijk}\,G_{fgil}\,G_{hjkm}\,G_{lnop}\,G_{mnop}\notag\\
&\quad{}+\frac{124115624587}{26127360}\,G_{abcd}\,G_{abce}\,G_{dfgh}\,G_{eijk}\,G_{fghl}\,G_{ilmn}\,G_{jmop}\,G_{knop}\notag\\
&\quad{}-\frac{58389792839}{11197440}\,G_{abcd}\,G_{abce}\,G_{dfgh}\,G_{eijk}\,G_{fghl}\,G_{ijmn}\,G_{kmop}\,G_{lnop}\notag\\
&\quad{}-\frac{8850046057}{933120}\,G_{abcd}\,G_{abce}\,G_{dfgh}\,G_{eijk}\,G_{fghl}\,G_{ijmn}\,G_{klop}\,G_{mnop}\notag\\
&\quad{}-\frac{1293573919}{58786560}\,G_{abcd}\,G_{abce}\,G_{dfgh}\,G_{eijk}\,G_{fghl}\,G_{ijkm}\,G_{lnop}\,G_{mnop}\notag\\
&\quad{}+\frac{974589970289}{311040}\,G_{abcd}\,G_{abce}\,G_{dfgh}\,G_{efij}\,G_{gklm}\,G_{hnop}\,G_{ikln}\,G_{jmop}\notag\\
&\quad{}-\frac{4541660854333}{100776960}\,G_{abcd}\,G_{abce}\,G_{dfgh}\,G_{efij}\,G_{gklm}\,G_{hnop}\,G_{iklm}\,G_{jnop}\notag\\
&\quad{}-\frac{320685494383}{248832}\,G_{abcd}\,G_{abce}\,G_{dfgh}\,G_{efij}\,G_{gklm}\,G_{hkno}\,G_{ilmp}\,G_{jnop}\notag\\
&\quad{}+\frac{1074710603203}{1244160}\,G_{abcd}\,G_{abce}\,G_{dfgh}\,G_{efij}\,G_{gklm}\,G_{hkln}\,G_{imop}\,G_{jnop}\notag\\
&\quad{}+\frac{138602191549}{93312}\,G_{abcd}\,G_{abce}\,G_{dfgh}\,G_{efij}\,G_{gikl}\,G_{hmno}\,G_{jmnp}\,G_{klop}\notag\\
&\quad{}+\frac{40945735499}{622080}\,G_{abcd}\,G_{abce}\,G_{dfgh}\,G_{efij}\,G_{gikl}\,G_{hjmn}\,G_{kmop}\,G_{lnop}\notag\\
&\quad{}-\frac{106634863633}{207360}\,G_{abcd}\,G_{abce}\,G_{dfgh}\,G_{efij}\,G_{ghkl}\,G_{imno}\,G_{jmnp}\,G_{klop}\notag\\
&\quad{}-\frac{30156220081}{622080}\,G_{abcd}\,G_{abce}\,G_{dfgh}\,G_{efgi}\,G_{hjkl}\,G_{imno}\,G_{jkmp}\,G_{lnop}\notag\\
&\quad{}-\frac{20427312793}{7464960}\,G_{abcd}\,G_{abce}\,G_{dfgh}\,G_{efgh}\,G_{ijkl}\,G_{ijmn}\,G_{kmop}\,G_{lnop}\notag\\
&\quad{}-\frac{1098998979983}{11197440}\,G_{abcd}\,G_{abcd}\,G_{efgh}\,G_{eijk}\,G_{film}\,G_{gjno}\,G_{hlnp}\,G_{kmop}\notag\\
&\quad{}-\frac{130141159351}{1866240}\,G_{abcd}\,G_{abcd}\,G_{efgh}\,G_{efij}\,G_{gklm}\,G_{hnop}\,G_{ikln}\,G_{jmop}\notag\\
&\quad{}+\frac{275777674129}{11197440}\,G_{abcd}\,G_{abcd}\,G_{efgh}\,G_{efij}\,G_{gklm}\,G_{hkno}\,G_{ilmp}\,G_{jnop}\notag\\
&\quad{}+\frac{196702231}{10240}\,G_{abcd}\,G_{abcd}\,G_{efgh}\,G_{efij}\,G_{gikl}\,G_{hmno}\,G_{jmnp}\,G_{klop}\notag\\
&\quad{}+\frac{278075499097}{3732480}\,G_{abcd}\,G_{abcd}\,G_{efgh}\,G_{efij}\,G_{gikl}\,G_{hkmn}\,G_{jmop}\,G_{lnop}\notag\\
&\quad{}+\frac{29141902859}{3732480}\,G_{abcd}\,G_{abcd}\,G_{efgh}\,G_{efgi}\,G_{hjkl}\,G_{imno}\,G_{jkmp}\,G_{lnop}\,.\notag
\end{align}
}%
\endgroup

\section{Rewriting the action in a shifted curvature}\label{app:shifted}

On a solution of the two-derivative equations with parallel four-form, $\nabla G_4=0$, which includes the
Freund--Rubin backgrounds $\AdS_4\times X_7$ and $\AdS_7\times S^4$, every term of the action that contains a
derivative of the four-form vanishes, and only the terms without derivatives of $G_4$ survive, together with the
Chern--Simons term. In the basis of Appendix~\ref{app:action} these are $J(R)$ and the four hundred and sixty-one monomials of the classes
$(3,2,0)$, $(2,4,0)$, $(1,6,0)$ and $(0,8,0)$. In this appendix we show that they are organized by a single
tensor, the curvature shifted by bilinears in the flux, in terms of which they take a much more compact form,
$J$ of the shifted curvature together with seventy-four further contractions.

\subsection{The shifted curvature}

We use the notation of Appendix~\ref{app:action}, with every pair of repeated indices contracted with the inverse
metric, and the bilinears
\begin{equation}\label{eq:W5-bilinears}
\begin{split}
&S=G_{abcd}G_{abcd}\,,\qquad M_{ab}=G_{aijk}G_{bijk}\,,\\
&H_{ab,cd}=G_{abij}G_{cdij}\,,\qquad N_{abc,def}=G_{abci}G_{defi}\,,
\end{split}
\end{equation}
together with $I_{abcd}=g_{ac}g_{bd}-g_{ad}g_{bc}$ and
$\mathcal K(M)_{abcd}=g_{ac}M_{bd}-g_{ad}M_{bc}-g_{bc}M_{ad}+g_{bd}M_{ac}$. The shifted curvature is
\begin{equation}\label{eq:W5-shift}
\mathcal R_{abcd}=R_{abcd}-\frac16\,H_{ab,cd}-\frac1{24}\big(H_{ac,bd}-H_{ad,bc}\big)
+\frac1{24}\,\mathcal K(M)_{abcd}-\frac{S}{288}\,I_{abcd}\,.
\end{equation}
It is antisymmetric within and symmetric between its two pairs of indices, but it does not obey the cyclic
identity, and its trace is shifted as well,
\begin{equation}\label{eq:W5-shift-traces}
\mathcal R_{[abcd]}=-\frac1{12}\,H_{[ab,cd]}\,,\qquad
\mathcal R_{abad}=P_{bd}+\frac14\,M_{bd}\,,\qquad
P_{ab}=R_{ab}-\frac1{12}\,M_{ab}+\frac1{144}\,g_{ab}S\,,
\end{equation}
where $P_{ab}$ vanishes on solutions of the two-derivative Einstein equation, on which the Ricci tensor of
$\mathcal R$ is therefore $\tfrac14M_{ab}$. Both relations follow from \eqref{eq:W5-shift} by antisymmetrizing and
by taking the trace. Since $\mathcal R$ does not obey the cyclic identity, $J(\mathcal R)$ is defined by the
monomials of \eqref{eq:W5-t8} and \eqref{eq:W5-E} as written, with $R$ replaced by $\mathcal R$, as explained
below \eqref{eq:W5-J}.

\subsection{The algebraic terms}

The terms of $\mathcal L_8$ without derivatives of the four-form satisfy
\begin{equation}\label{eq:W5-recast}
J(R)+\mathcal L_{(3,2,0)}+\mathcal L_{(2,4,0)}+\mathcal L_{(1,6,0)}+\mathcal L_{(0,8,0)}
=J(\mathcal R)+Q(\mathcal R)+\widetilde{\mathcal L}_{(0,8,0)}+\Delta\mathcal L\,.
\end{equation}
Here $Q(\mathcal R)$, given in \eqref{eq:W5-A2}, collects the remaining terms that contain the shifted curvature,
fourteen contractions quadratic in it and one linear in it; the latter is
\begin{equation}\label{eq:W5-T}
-\frac{464}{45}\,T(\mathcal R)\,,\qquad T(\mathcal R)=\mathcal R_{elgm}\,H_{cd,ef}\,H_{cg,fn}\,H_{dl,mn}\,,
\end{equation}
and $\widetilde{\mathcal L}_{(0,8,0)}$, given in \eqref{eq:W5-L080t}, consists of fifty-nine contractions of the flux
bilinears alone. These are the terms of the shifted form without curvature; they differ from the terms
$\mathcal L_{(0,8,0)}$ of eight four-forms in Appendix~\ref{app:action}, since $J(\mathcal R)$ and $Q(\mathcal R)$
contain terms of that kind as well. The last
term, $\Delta\mathcal L$, is linear in $P_{ab}$, in the eight-form $G_4\wedge G_4$, or in the four-form obtained by
letting the curvature act on all four indices of $G_{abcd}$, which equals the commutator
$[\nabla_a,\nabla_b]G_{cdef}$. We have verified \eqref{eq:W5-recast} as an identity between contractions of the
curvature and the four-form, without using the equations of motion.

On a solution of the two-derivative equations with $\nabla G_4=0$ all three quantities vanish: $P_{ab}=0$ is the
Einstein equation, the commutator of covariant derivatives of a parallel form vanishes, and the four-form equation
of motion then sets $G_4\wedge G_4=0$. Since every other term of $\mathcal L_8$ contains $\nabla G_4$, on such a
solution the action \eqref{eq:W5-S8} becomes
\begin{equation}\label{eq:W5-S8-parallel}
S_8=b_1T_{M2}\int\rmd^{11}x\,\sqrt{-g}\,\Big(J(\mathcal R)+Q(\mathcal R)+\widetilde{\mathcal L}_{(0,8,0)}\Big)
-T_{M2}\int A_3\wedge X_8\,,
\end{equation}
with the Chern--Simons term \eqref{eq:W5-CS}. The terms that contain the shifted curvature are

{\setlength{\jot}{4.5pt}%
\begin{align}
Q(\mathcal R)&=-48\,\mathcal{R}_{djek}\,\mathcal{R}_{gjkl}\,H_{cd,ef}\,H_{cg,fl} +\frac{38}{3}\,\mathcal{R}_{egkl}\,\mathcal{R}_{fkhl}\,H_{cd,ef}\,H_{gh,cd}\label{eq:W5-A2}\\
&\quad{}+\frac{74}{3}\,\mathcal{R}_{ejkl}\,\mathcal{R}_{gjkl}\,H_{cd,ef}\,H_{cg,df} -\frac{215}{3}\,\mathcal{R}_{ghkl}\,\mathcal{R}_{ikjl}\,H_{ab,gh}\,H_{ab,ij}\notag\\
&\quad{}-\frac{2}{3}\,\mathcal{R}_{hijk}\,\mathcal{R}_{hijk}\,H_{ab,gl}\,H_{ag,bl} +\frac{16}{9}\,\mathcal{R}_{ehkl}\,\mathcal{R}_{ijkl}\,M_{de}\,H_{dh,ij}\notag\\
&\quad{}-\frac{146}{9}\,\mathcal{R}_{gjkl}\,\mathcal{R}_{hjkl}\,M_{ai}\,H_{ag,hi} +56\,\mathcal{R}_{ehik}\,\mathcal{R}_{ijhk}\,H_{ad,fl}\,N_{aef,djl}\notag\\
&\quad{}-20\,\mathcal{R}_{ghkl}\,\mathcal{R}_{ijkl}\,H_{ab,eg}\,N_{abe,hij} +\frac{5}{6}\,\mathcal{R}_{ghkl}\,\mathcal{R}_{ikjl}\,S\,H_{gh,ij}\notag\\
&\quad{}-\frac{152}{27}\,\mathcal{R}_{ejkl}\,\mathcal{R}_{fjkl}\,M_{de}\,M_{fd} -\frac{2}{3}\,\mathcal{R}_{ijkl}\,\mathcal{R}_{ijkl}\,M_{de}\,M_{de} -\frac{133}{27}\,\mathcal{R}_{eijl}\,\mathcal{R}_{jkil}\,S\,M_{ek}\notag\\
&\quad{}-\frac{17}{54}\,\mathcal{R}_{ijkl}\,\mathcal{R}_{ijkl}\,S^2 -\frac{464}{45}\,\mathcal{R}_{elgm}\,H_{cd,ef}\,H_{cg,fn}\,H_{dl,mn}\,,\notag
\end{align}
}%
and the terms of the flux alone are
\begingroup\allowdisplaybreaks
{\setlength{\jot}{4.5pt}%
\begin{align}
\widetilde{\mathcal L}_{(0,8,0)}&=\frac{6679}{6048}\,H_{ab,gh}\,H_{ab,ij}\,H_{gk,hp}\,H_{ij,kp} -\frac{1}{756}\,H_{ab,gp}\,H_{ag,bp}\,H_{hi,no}\,H_{hn,io}\label{eq:W5-L080t}\\
&\quad{}-\frac{481}{6048}\,H_{ad,hi}\,H_{ae,do}\,H_{hj,ip}\,H_{eo,jp} -\frac{4427}{6048}\,H_{cd,ef}\,H_{cd,il}\,H_{ei,mn}\,H_{fm,ln}\notag\\
&\quad{}+\frac{19919}{30240}\,H_{cd,ef}\,H_{cd,lm}\,H_{ek,ln}\,H_{fk,mn} -\frac{169}{2160}\,H_{cd,ef}\,H_{cd,mn}\,H_{ek,fl}\,H_{km,ln}\notag\\
&\quad{}-\frac{937}{15120}\,H_{cd,ef}\,H_{ce,fl}\,H_{dk,mn}\,H_{km,ln} -\frac{1133}{2160}\,H_{cd,ef}\,H_{ce,il}\,H_{di,mn}\,H_{fm,ln}\notag\\
&\quad{}+\frac{5029}{15120}\,H_{cd,ef}\,H_{ce,lm}\,H_{dk,ln}\,H_{fk,mn} +\frac{2945}{3024}\,H_{cd,ef}\,H_{ce,mn}\,H_{dk,fl}\,H_{km,ln}\notag\\
&\quad{}-\frac{1237}{15120}\,H_{cd,ef}\,H_{cg,em}\,H_{gl,fn}\,H_{dl,mn} -\frac{545}{504}\,H_{cd,ef}\,H_{cg,fn}\,H_{dl,mn}\,H_{eg,lm}\notag\\
&\quad{}+\frac{17489}{15120}\,H_{cd,ef}\,H_{ci,em}\,H_{dl,in}\,H_{fl,mn} +\frac{29879}{60480}\,H_{cd,ef}\,H_{ef,mn}\,H_{ij,cd}\,H_{ij,mn}\notag\\
&\quad{}+\frac{27103}{15120}\,H_{cd,ef}\,H_{ei,dm}\,H_{cl,in}\,H_{fl,mn} +\frac{3103}{6720}\,H_{cd,ef}\,H_{gh,cd}\,H_{eg,op}\,H_{fh,op}\notag\\
&\quad{}-\frac{6145}{3024}\,M_{de}\,H_{df,kl}\,H_{ef,mn}\,H_{kl,mn} -\frac{3631}{630}\,M_{de}\,H_{df,mn}\,H_{ek,fl}\,H_{km,ln}\notag\\
&\quad{}+\frac{5281}{5670}\,M_{de}\,H_{dh,ei}\,H_{hl,mn}\,H_{im,ln} +\frac{5533}{30240}\,M_{de}\,H_{dh,ij}\,H_{ei,op}\,H_{hj,op}\notag\\
&\quad{}-\frac{2761}{12960}\,M_{de}\,H_{dh,ij}\,H_{ik,jp}\,H_{eh,kp} -\frac{81}{280}\,H_{cd,ef}\,H_{cd,kl}\,N_{efj,kmn}\,H_{jm,ln}\notag\\
&\quad{}+\frac{2857}{2520}\,H_{cd,ef}\,H_{ce,di}\,N_{fjl,imp}\,H_{jm,lp} -\frac{111}{280}\,H_{cd,ef}\,H_{ci,jl}\,N_{dej,lop}\,H_{fo,ip}\notag\\
&\quad{}+\frac{3907}{10080}\,H_{cd,ef}\,N_{cde,hkl}\,H_{fh,mn}\,H_{km,ln}\notag\\
&\quad{}+\frac{5381}{10080}\,H_{cd,ef}\,N_{cde,jmn}\,H_{fj,kl}\,H_{kl,mn} +\frac{369}{560}\,H_{cd,ef}\,N_{cdh,kmn}\,H_{ek,fl}\,H_{hm,ln}\notag\\
&\quad{}+\frac{153}{560}\,H_{cd,ef}\,N_{ceg,fkl}\,H_{dg,mn}\,H_{km,ln} -\frac{15}{14}\,H_{cd,ef}\,N_{ceh,flm}\,H_{dk,ln}\,H_{hk,mn}\notag\\
&\quad{}-\frac{213}{1120}\,N_{abc,gjk}\,H_{ab,lm}\,H_{cg,ln}\,H_{jk,mn} +\frac{60917}{77760}\,H_{ab,ij}\,H_{ag,bh}\,H_{gi,hj}\,S\notag\\
&\quad{}-\frac{112087}{544320}\,H_{cd,ef}\,H_{cg,dp}\,H_{ef,gp}\,S +\frac{33653}{241920}\,H_{cd,ef}\,H_{ef,ij}\,H_{ij,cd}\,S\notag\\
&\quad{}+\frac{32971}{108864}\,H_{cd,ef}\,H_{eg,dl}\,H_{cl,fg}\,S +\frac{82211}{68040}\,M_{de}\,H_{df,kl}\,H_{ef,km}\,M_{lm}\notag\\
&\quad{}-\frac{35129}{27216}\,M_{de}\,H_{dh,ei}\,H_{hl,im}\,M_{lm} -\frac{1961}{45360}\,M_{de}\,M_{de}\,H_{ij,op}\,H_{io,jp}\notag\\
&\quad{}-\frac{10369}{136080}\,M_{de}\,M_{dl}\,H_{ek,mn}\,H_{km,ln} +\frac{24509}{34020}\,M_{de}\,M_{fl}\,H_{dl,op}\,H_{ef,op}\notag\\
&\quad{}-\frac{1333}{1260}\,M_{de}\,H_{df,ik}\,N_{efi,lmn}\,H_{kl,mn} -\frac{1033}{3780}\,M_{de}\,N_{dfg,lmn}\,H_{fg,ek}\,H_{lm,kn}\notag\\
&\quad{}+\frac{106979}{816480}\,M_{de}\,H_{dh,ij}\,H_{ei,hj}\,S +\frac{3}{28}\,H_{cd,ef}\,H_{cg,lm}\,N_{dgk,eno}\,N_{fln,kmo}\notag\\
&\quad{}-\frac{3}{28}\,H_{cd,ef}\,H_{gj,cd}\,N_{egl,mno}\,N_{lmn,fjo} +\frac{3}{28}\,H_{cd,ef}\,N_{cde,mop}\,H_{fj,kl}\,N_{jkm,lop}\notag\\
&\quad{}-\frac{3}{10}\,H_{cd,ef}\,N_{ceh,dij}\,N_{fhl,imn}\,H_{jm,ln} +\frac{33}{280}\,H_{cd,ef}\,N_{egh,jlp}\,N_{ghj,cdm}\,H_{lm,fp}\notag\\
&\quad{}+\frac{11063}{120960}\,H_{cd,ef}\,N_{cde,jkl}\,H_{fj,kl}\,S -\frac{108061}{3265920}\,H_{ab,gp}\,H_{ag,bp}\,S^2\notag\\
&\quad{}-\frac{9481}{17010}\,M_{de}\,H_{dh,ei}\,M_{hm}\,M_{im} +\frac{1397}{1134}\,M_{de}\,M_{di}\,N_{ejl,imp}\,H_{jm,lp}\notag\\
&\quad{}+\frac{328519}{1224720}\,M_{de}\,H_{dh,ei}\,M_{hi}\,S -\frac{1}{240}\,N_{bcd,efg}\,H_{bh,co}\,S\,N_{eho,dfg}\notag\\
&\quad{}+\frac{3101}{17496}\,M_{de}\,M_{de}\,M_{lm}\,M_{lm} +\frac{213361}{408240}\,M_{de}\,M_{di}\,M_{em}\,M_{im}\notag\\
&\quad{}-\frac{30167}{90720}\,M_{de}\,M_{di}\,M_{ei}\,S +\frac{48971}{1306368}\,M_{de}\,M_{de}\,S^2\notag\\
&\quad{}-\frac{33}{70}\,N_{bcd,efg}\,N_{bei,fmn}\,N_{cjl,ino}\,N_{jmo,dgl} -\frac{153367}{39191040}\,S^4\,.\notag
\end{align}
}%
\endgroup

The shift \eqref{eq:W5-shift} is not merely a convenient parametrization. Modulo the cyclic identity, the
commutator $[\nabla_a,\nabla_b]G_{cdef}$, the eight-form $G_4\wedge G_4$ and the Ricci tensor, which the Einstein
equation trades for terms with fewer curvatures, the contractions of three curvatures and two four-forms span a
space of dimension seven, while the shift has four coefficients. We write the shift of the curvature as
$a\,H_{ab,cd}+b\,(H_{ac,bd}-H_{ad,bc})+c\,\mathcal K(M)_{abcd}+d\,S\,I_{abcd}$. Requiring that the expansion of
$J(\mathcal R)$ to first order in the shift reproduce the terms of class $(3,2,0)$ then gives, in a basis of this space
whose first two elements are the products of $S$ with the two cubic curvature invariants,
\begin{equation}\label{eq:W5-cubic}
\begin{pmatrix}
32&32&256&832\\ 128&128&1024&3328\\ -768&-1280&-4608&0\\ 512&1024&4608&0\\
384&768&0&0\\ 1536&2304&0&0\\ 1536&1536&0&0
\end{pmatrix}
\begin{pmatrix}a\\ b\\ c\\ d\end{pmatrix}
=
\begin{pmatrix}10/9\\ 40/9\\ -32/3\\ 64\\ -96\\ -352\\ -320\end{pmatrix}.
\end{equation}
The matrix has rank four, so that the seven equations fix the shift and impose three further conditions. The last three
rows involve only $a$ and $b$, and the third of them holds once the other two have fixed $a=-\frac16$ and
$b=-\frac1{24}$; the third and fourth rows both give $c=\frac1{24}$; and the first two rows are in the ratio $1:4$ for
every shift, so that the first fixes $d=-\frac1{288}$ and the second agrees with it. All three conditions hold for the
coefficients of $(3,2,0)$ fixed by supersymmetry at five points. The last may follow from the structure of the quartic
invariant, while the other two fail for a generic set of coefficients. All the
terms of class $(3,2,0)$ are thus generated by $J(\mathcal R)$. The form \eqref{eq:W5-recast} is not unique beyond this.
Keeping the ordinary curvature in the fourteen quadratic terms of $Q$ changes the coefficient of $T$ to
$\tfrac{436}{45}$, and the second shift $\mathcal R_{abcd}+\tfrac{29}{270}H_{ab,cd}$ in those terms removes $T$
altogether, at the price of a second shifted tensor and of much larger rational coefficients in
$\widetilde{\mathcal L}_{(0,8,0)}$.

The origin of $\mathcal R$ is an open question. A natural candidate is the curvature of the supercovariant
derivative $D_a=\nabla_a+\tfrac1{288}(\Gamma_a{}^{bcde}-8\delta_a^b\Gamma^{cde})G_{bcde}$ that appears in the
supersymmetry variation of the gravitino. For parallel flux the two-form part of its commutator,
$[D_a,D_b]=\tfrac14\mathcal R^{\rm s}_{abcd}\Gamma^{cd}+\dots$, is
\begin{equation}\label{eq:W5-susy}
\mathcal R^{\rm s}_{abcd}=R_{abcd}-\frac1{24}\big(H_{ac,bd}-H_{ad,bc}\big)-\frac1{216}\,\mathcal K(M)_{abcd}
+\frac{S}{864}\,I_{abcd}\,,
\end{equation}
which has no term in $H_{ab,cd}$, is Ricci-flat on solutions of the Einstein equation, and has the alternating
part $+\tfrac1{12}H_{[ab,cd]}$, opposite to that of $\mathcal R$. The quartic $J(\mathcal R^{\rm s})$ does not
reproduce the terms of class $(3,2,0)$, and neither do quartic spinor traces of the full commutator, with any
weights for its parts of higher degree in the gamma matrices.

\section{The action and code on GitHub}\label{app:data}

We provide the complete bosonic eight-derivative action in machine-readable form in the GitHub repository
\begin{center}
\url{https://github.com/fridrikfreyr/M-theory-eight-derivatives}
\end{center}
The directory \texttt{action/} contains the plain-text files from which we generated
Appendices~\ref{app:action} and~\ref{app:shifted}.
Table~\ref{tab:W5-files} lists the seventeen files corresponding to the sums of monomials in
Appendix~\ref{app:action}. The two remaining files give their relative weights and the contractions
in the shifted-curvature form of Appendix~\ref{app:shifted}.

The files in \texttt{action/} use the conventions of this paper and can be read independently of the code.
The Julia programs in \texttt{code/} implement the derivation from tree amplitudes, and the programs in
\texttt{verification/} reproduce selected calculations of Sections~\ref{sec:holo} and~\ref{sec:bh} and the appendices.
The script \texttt{tools/convention.py} translates the action files between the conventions of the paper and
those of the derivation. In the latter we use the numerical symbol $\varepsilon^{01\cdots10}=+1$ in place of
the tensor $\epsilon$. The plane-wave convention in the code also gives
$\langle t_8t_8R^4\rangle=-192\,stu\,M_\text{tree}$, whereas the corresponding coefficient in
Section~\ref{sec:det-perturbiner} is $+192$. This last difference affects only the amplitudes.

\begin{table}[htbp]
\centering
\begin{tabular}{@{}l c c c l c c@{}}
\toprule
file & term & & & file & term & \\
\midrule
\texttt{t8t8R4.txt} & $t_8t_8R^4$ & \eqref{eq:W5-t8} && \texttt{g142.txt} & $\mathcal L_{(1,4,2)}$ & \eqref{eq:W5-L142}\\
\texttt{E.txt} & $E$ & \eqref{eq:W5-E} && \texttt{g053.txt} & $\mathcal L_{(0,5,3)}$ & \eqref{eq:W5-L053}\\
\texttt{B32.txt} & $\mathcal L_{(2,2,2)}$ & \eqref{eq:W5-L222} && \texttt{g240.txt} & $\mathcal L_{(2,4,0)}$ & \eqref{eq:W5-L240}\\
\texttt{B33.txt} & $\mathcal L_{(0,4,4)}$ & \eqref{eq:W5-L044} && \texttt{g151.txt} & $\mathcal L_{(1,5,1)}$ & \eqref{eq:W5-L151}\\
\texttt{Lodd.txt} & $\mathcal L_{(1,3,3)}$ & \eqref{eq:W5-L133} && \texttt{g062.txt} & $\mathcal L_{(0,6,2)}$ & \eqref{eq:W5-L062}\\
\texttt{C\_trR4.txt} & $\epsilon A\Tr R^4$ & \eqref{eq:W5-CS} && \texttt{g160.txt} & $\mathcal L_{(1,6,0)}$ & \eqref{eq:W5-L160}\\
\texttt{C\_trR2sq.txt} & $\epsilon A(\Tr R^2)^2$ & \eqref{eq:W5-CS} && \texttt{g071.txt} & $\mathcal L_{(0,7,1)}$ & \eqref{eq:W5-L071}\\
\texttt{G2R3.txt} & $\mathcal L_{(3,2,0)}$ & \eqref{eq:W5-L320} && \texttt{g080.txt} & $\mathcal L_{(0,8,0)}$ & \eqref{eq:W5-L080}\\
\texttt{g231.txt} & $\mathcal L_{(2,3,1)}$ & \eqref{eq:W5-L231} && & &\\
\bottomrule
\end{tabular}
\caption{The files in \texttt{action/} and the terms of Appendix~\ref{app:action} that they contain.}
\label{tab:W5-files}
\end{table}

\bibliographystyle{JHEP}
\bibliography{refs,bib/W1,bib/W2,bib/W3,bib/W4,bib/W5}
\end{document}